\documentclass[letterpaper,twocolumn,10pt]{article}
\usepackage{usenix}

\usepackage{authblk}

\usepackage{tocloft}
\usepackage[toc]{appendix}

\newcommand{\AppendixTOC}{
  \begingroup
  \setcounter{tocdepth}{-1} % Hide all previous sections in ToC
  \addtocontents{toc}{\protect\setcounter{tocdepth}{2}} % Show up to subsections in appendix ToC
  \tableofcontents
  \addtocontents{toc}{\protect\setcounter{tocdepth}{3}} % Reset the tocdepth for the rest of the document
  \endgroup
}

\usepackage{graphicx}
\usepackage{hyperref}
\usepackage{amsmath}
\usepackage{cleveref}
\usepackage{subcaption}

\usepackage{listings}
\lstdefinestyle{default}{
  basicstyle=\ttfamily\small,  % monospaced code
  numbers=left,
  numberstyle=\tiny,
  stepnumber=1,
  frame=single,
  columns=fullflexible,
  belowcaptionskip=-20pt,
  aboveskip=8pt,
  belowskip=0pt,
  inputencoding=utf8,
  extendedchars=true,
  literate=
    {π}{{$\pi$}}1
    {α}{{$\alpha$}}1
    {β}{{$\beta$}}1
    {θ}{{$\theta$}}1
    {→}{{$\to$}}1
    {⟩}{{$\rangle$}}1
    {⟨}{{$\langle$}}1
    {≤}{{$\le$}}1
    {≥}{{$\ge$}}1
    {≠}{{$\ne$}}1
    {…}{{\ldots}}1
    {—}{{---}}1
    {–}{{--}}1
    {’}{{'}}1
    {‘}{{`}}1
    {“}{{``}}1
    {”}{{''}}1,
}

\lstdefinelanguage{qoala}
{
    morekeywords=[1]{
        add, add, sub, addm, subm,
        jmp, bez, bnz, beq, bne, blt, bge,
        set, store, load
        meas,
        create_epr, recv_epr,
        init, meas, h, rot_x, rot_y, rot_z, cnot, cphase, cx_dir, cy_dir,
        APPID, NETQASM,
        run_request, run_routine, return_result, assign
    },
    morekeywords=[2]{
        META_START, META_END,
        SUBROUTINE,
        NETQASM_START, NETQASM_END,
        REQUEST
    },
    keywordstyle=[1]\color{blue},
    keywordstyle=[2]\color{purple},
    sensitive=true,
    morecomment=[l]{//},
    morecomment=[s]{/*}{*/},
    morecomment=[s][\color{blue}]{\#\ }{\ },
    morestring=[b]",
    escapeinside={(*@}{@*)},
    literate=
        {^b0}{{\textcolor{purple}{\textasciicircum b0}}}3
        {^b1}{{\textcolor{purple}{\textasciicircum b1}}}3
        {^b2}{{\textcolor{purple}{\textasciicircum b2}}}3
        {^b3}{{\textcolor{purple}{\textasciicircum b3}}}3
        {^b4}{{\textcolor{purple}{\textasciicircum b4}}}3
        {^b5}{{\textcolor{purple}{\textasciicircum b5}}}3
        {^b6}{{\textcolor{purple}{\textasciicircum b6}}}3
        {^b7}{{\textcolor{purple}{\textasciicircum b7}}}3
        {^b8}{{\textcolor{purple}{\textasciicircum b8}}}3
        {^b9}{{\textcolor{purple}{\textasciicircum b9}}}3,
}

\lstnewenvironment{qoalacode}{\lstset{style=default,language=qoala}}{}

\lstdefinelanguage{qoalalir}{
    alsoletter = {. @},
    morekeywords=[1]{ % dialect operations / IR constructs
        module,
        qremote.remote,
        netqasm.local_routine,
        netqasm.request_routine,
        netqasm.qalloc,
        netqasm.init,
        netqasm.eprs,
        netqasm.hadamard,
        netqasm.cnot,
        netqasm.measure,
        netqasm.return,
        qoalahost.main_func,
        qoalahost.blk_meta,
        qoalahost.call,
        qoalahost.send_ints,
        qoalahost.nop_term,
        arith.extsi,
        tensor.from_elements
    },
    morekeywords=[2]{ % types and attributes-ish things
        i1, i32, f32,
        tensor, memref
    },
    morekeywords=[3]{ % common MLIR-ish markers
        return, func, attributes
    },
    keywordstyle=[1]\color{blue},
    keywordstyle=[2]\color{teal},
    keywordstyle=[3]\color{purple},
    sensitive=true,
    morecomment=[l]{//},
    morecomment=[s]{/*}{*/},
    morestring=[b]",
    escapeinside={(*@}{@*)},
    literate=
        {^bb0}{{\textcolor{purple}{\textasciicircum bb0}}}4
        {^bb1}{{\textcolor{purple}{\textasciicircum bb1}}}4
        {^bb2}{{\textcolor{purple}{\textasciicircum bb2}}}4
        {^bb3}{{\textcolor{purple}{\textasciicircum bb3}}}4
        {^bb4}{{\textcolor{purple}{\textasciicircum bb4}}}4
        {^bb5}{{\textcolor{purple}{\textasciicircum bb5}}}4
        {^bb6}{{\textcolor{purple}{\textasciicircum bb6}}}4
        {^bb7}{{\textcolor{purple}{\textasciicircum bb7}}}4
        {^bb8}{{\textcolor{purple}{\textasciicircum bb8}}}4
        {^bb9}{{\textcolor{purple}{\textasciicircum bb9}}}4
}

\lstnewenvironment{lircode}{\lstset{style=default,language=qoalalir}}{}

\lstnewenvironment{pythoncode}{\lstset{style=default,language=Python}}{}

\lstdefinelanguage{hir}{
    morekeywords=[1]{module, qnet.func, qnet.remote, qnet.return},
    morekeywords=[2]{qnet.new_qubit, qnet.measure, qnet.eprs},
    morekeywords=[3]{!qnet.qubit},
    keywordstyle=[1]\color{blue}\bfseries,
    keywordstyle=[2]\color{purple},
    keywordstyle=[3]\color{teal},
    sensitive=true,
    morecomment=[l]{//},
    morecomment=[s]{/*}{*/},
    morestring=[b]",
    basicstyle=\ttfamily\small,
}
\lstnewenvironment{hircode}{\lstset{style=default, language=hir}}{}

\lstdefinelanguage{mir}{
    morekeywords=[1]{module, func, return},
    morekeywords=[2]{qmem.qalloc, qmem.init, qmem.measure, 
                     qmem.eprs, qmem.remote},
    morekeywords=[3]{i1, i32},
    morecomment=[l]{//},
    morecomment=[s]{/*}{*/},
    sensitive=true,
    keywordstyle=[1]\color{blue}\bfseries,
    keywordstyle=[2]\color{purple},
    keywordstyle=[3]\color{teal},
    morestring=[b]",
    basicstyle=\ttfamily\small,
}
\lstnewenvironment{mircode}{\lstset{style=default, language=mir}}{}

\newcommand{\paperlisting}[4]{%
  \lstinputlisting[
    language=#1,
    style=default,
    float=false,
    breaklines=true,
    breakatwhitespace=true,
    belowcaptionskip=10pt,
    aboveskip=12pt,
    belowskip=\medskipamount,
    caption={#3},
    label={#4}
  ]{#2}%
}

\usepackage[ruled,vlined,linesnumbered,noend]{algorithm2e}

\DontPrintSemicolon

\SetKwInput{KwIn}{Input}
\SetKwInput{KwOut}{Output}
\SetKw{KwRet}{return}

\SetInd{0.5em}{1em}

\usepackage{tikz}
\usetikzlibrary{arrows.meta, positioning, fit, backgrounds, patterns, calc}
\tikzset{
  tasknode/.style={draw, rounded corners},
}

\usepackage{booktabs}
\usepackage{longtable}
\usepackage{enumitem}

\usepackage{amsmath}
\usepackage{amsfonts}
\usepackage{amssymb}

\usepackage[
    natbib=true,
    style=numeric,
    sorting=none
]{biblatex}
\usepackage{color}
\usepackage[dvipsnames]{xcolor}
\definecolor{codegreen}{rgb}{0,0.5,0}

\title{Design and Implementation of a Multi-Level Compiler Infrastructure for Quantum Internet Programs running on the Qoala Runtime}

\author[1,2]{Sacha Bernheim}
\author[1]{Bart van der Vecht}
\author[3]{Davide Ferrari}
\author[1,2]{Diego Rivera}
\author[1,2]{Stephanie Wehner}

\affil[1]{QuTech and Kavli Institute of Nanoscience, Delft University of Technology, 2628 CJ Delft, The Netherlands}
\affil[2]{Quantum Computer Science, Department of Software Technology, Faculty of Electrical Engineering, Mathematics and Computer Science, Delft University of Technology, 2628 XE Delft, The Netherlands}
\affil[3]{Quantum Software Laboratory, Department of Engineering and Architecture, University of Parma, Parma, 43124 Italy}

\begin{document}

% Tell LaTeX where to look for figures (relative to this main file)
\graphicspath{{00-introduction/assets/}{01-system_model/assets/}
              {02-design_considerations/assets/}{03-architecture/assets/}
              {04-implementation/assets/}{05-evaluation/assets/}
              {06-conclusion/assets/}{A4-runtime-execution/assets/}}

\twocolumn[
    \begin{@twocolumnfalse}

    \maketitle

    \begin{abstract}
    Quantum internet applications integrate classical control, local quantum operations, and entanglement and classical communication across loosely integrated nodes under strict protocol-level ordering constraints. While Qoala and QNodeOS provide programming and execution abstractions for such applications, there is no compiler infrastructure that systematically lowers Qoala programs to executable node-level code while enabling optimization.

    We present the first end-to-end compiler pipeline for Qoala quantum internet programs, built on an MLIR-based multi-IR architecture aligned with the Qoala execution model. On top of this pipeline we implement optimization passes and static analyses that target the dominant fidelity-loss mechanism in this setting --- qubit idle time during entanglement generation and classical communication.

    We evaluate the compiler on a rotation-merging benchmark, blind quantum computing with both teleportation and remote state preparation, a ping-pong teleportation benchmark, and a multi-node GHZ-state generation benchmark, using density-matrix simulation and correlating the simulated success probability or correlation rate with our static metrics. Block reordering yields measurable fidelity gains in latency-dominated regimes, where qubit idle time during entanglement generation dominates the error budget, while compilation overhead remains modest. The IR-derived ESP reproduces the qualitative optimized vs unoptimized gap observed in simulation, making static analysis a practical proxy when comparing compilation strategies before running full-stack simulation.
    \end{abstract}

    \vspace{2em}

    \end{@twocolumnfalse}
]

% ----------------------------------------------------------------------
% Main content
% ----------------------------------------------------------------------

\section{Introduction}
\label{sec:intro}

The emerging quantum internet aims to interconnect quantum processors over quantum communication links, enabling fundamentally new applications that are impossible or inefficient using only classical communication \cite{wehner2018quantuminternet}. Such applications include Quantum Key Distribution (QKD) \cite{bennett1984quantum}, Blind Quantum Computation (BQC) \cite{broadbent2009universal, childs2005secure}, fast agreement and consistency protocols in distributed systems \cite{benor2005fast, andronikos2023qdb}, privacy-enhancing proofs of deletion \cite{poremba2025deletion}, and tasks that exhibit exponential savings in communication complexity \cite{guerin2016exponential}. These applications consist of multiple programs running on different quantum nodes, interacting through both quantum and classical channels. Realizing such quantum applications requires new software abstractions, programming models, and system-level tools that can integrate computation and communication across nodes.

Recent experimental advances in quantum networking hardware \cite{Canteri2025PRL} are making real-world deployments increasingly plausible. In parallel, the first operating system for programmable quantum network nodes, QNodeOS, has been demonstrated on real hardware \cite{delledonnewehner2025qnodeos}. QNodeOS provides an architecture and runtime capable of executing quantum internet applications on quantum processors in platform-independent high-level software, supporting features such as multitasking and process isolation on network nodes. This is a crucial step toward a full software stack for the quantum internet. However, QNodeOS still lacks a global hybrid view of a program: classical and quantum parts are implemented and only loosely integrated on a node. This limits scheduling and program optimization strategies that can be applied.

To overcome this limitation, the Qoala architecture has been proposed as an extension of QNodeOS \cite{vandervecht2024qoala}. Specifically, Qoala introduces (i) a runtime representation that allows joint scheduling of hybrid programs, multitasking, and asynchronous execution on quantum internet nodes and (ii) a unified assembly-level program format for quantum internet programs, providing a well defined compilation target. At its core, Qoala relies on NetQASM \cite{dahlberg2021netqasm} as the low-level instruction set architecture for quantum routines. NetQASM provides a platform-independent abstraction for local quantum gates together with limited classical processing that occurs within a quantum routine. Operations such as entanglement generation requests, classical communication between nodes, or classical control flow that lies outside a quantum routine are expressed separately in the Qoala program. This separation enables Qoala to combine local quantum routines expressed in NetQASM with higher-level classical and networking instructions, giving form to a unified hybrid program representation. This combination yields an architecture that is expressly designed to be a target of compilers for quantum internet programs, for which initial compilation strategies have recently begun to be explored \cite{oslovich2025compilation}.

\paragraph{The compilation problem.}

Despite recent progress in quantum network runtimes such as Qoala, the question of how to compile quantum internet applications remains largely unexplored. Quantum internet programs differ fundamentally from both conventional quantum programs and classical distributed applications: they are hybrid classical-quantum programs executed across multiple nodes, whose correctness and performance depend not only on local computation but also on the precise ordering, timing, and interaction of classical communication and quantum-network operations.

Compilation is essential in this setting for two reasons. First, the performance of a quantum internet application is dominated by slow and probabilistic network operations, such as classical message reception and entanglement generation. Naively written programs may introduce unnecessary waiting, prolong quantum-memory lifetimes, or block local processors, leading to low overall success probabilities. Second, the Qoala runtime exposes a rich execution model that cannot be exploited effectively without compiler support.

Existing compilers are not sufficient for this task. Quantum circuit compilers assume a single global circuit and rely on aggressive reordering of operations, which is incompatible with network protocols that require strict communication order. Hybrid classical-quantum compilers target tightly coupled accelerators and do not model network latency, blocking behavior, or entanglement lifetimes. Distributed quantum computing compilers, in turn, operate under a global view of the computation and explicitly decide how to partition and schedule a monolithic circuit across nodes, whereas quantum internet applications consist of independent node-local programs that must interoperate through externally defined protocols.

As a result, compiling quantum internet applications requires a new approach. A compiler must operate on each node’s program in isolation, strictly preserve protocol-level communication semantics, and reason about hybrid task graphs with heterogeneous, non deterministic execution times. At the same time, it must exploit the structure of the Qoala execution model to improve application-level metrics such as success probability and resource utilization. Addressing this gap is the central goal of this paper.

\subsection{Related work}
\label{subsec:intro-related_works}

Program compilation is a well-studied topic in both classical \cite{aho2006compilers} and quantum computing \cite{chong2017programming} and is a vital tool in everyday practical software development. Many existing ideas and strategies can be reused for compiling quantum internet applications. However, quantum internet applications present unique challenges that need to be addressed via a dedicated compiler.

A compiler traditionally serves three main purposes: translation, optimization and error detection. In this work, we focus on the first two aspects, translation and optimization, for quantum internet programs. 

\subsubsection{Compilers for classical computing}

Compiler construction is a well-studied problem in the classical setting, with decades of research covering basic design principles and optimization techniques \cite{aho2006compilers, glass1969elementary, schneck1973survey, wexelblat1978history}. Modern compilers typically rely on one or more intermediate representations (IRs) to decouple front-end languages from back-end architectures and to enable powerful analyses and transformations (i.e. any semantics-preserving rewrite applied to the IR such as lowering, see \autoref{subsec:system_model-compilers}). A prominent example is LLVM, which provides a flexible IR and framework for lifelong program analysis and optimization across a wide range of hardware targets \cite{lattner2004llvm}. Classical optimization techniques are commonly divided into target-independent and target-dependent transformations. Target-independent optimizations rewrite a program within the same intermediate representation, preserving its semantics while improving performance or resource usage, and operate on IRs that abstract away hardware details \cite{frailey1979intermediate}. In contrast, target-dependent optimizations exploit specific architectural features, such as register allocation via graph coloring \cite{chaitin1981register} or branch prediction strategies tailored to the underlying architecture \cite{smith1981branch}.

\subsubsection{Compilers for classical networking}

In classical networking, most communication-related functionalities are accessed through system calls and networking libraries, which limits the compiler’s ability to perform network-specific optimizations directly. Instead, compilers typically contribute indirect networking optimizations by reducing communication overhead, improving overlap of computation and communication, and minimizing state that must be context-switched upon network events. For instance, MPI-aware compiler optimizations can restructure code to better overlap computation with message passing and reduce the number of network calls \cite{danalis2009mpiaware}. In parallel, there has been significant progress on compilers for network programming languages and data-plane languages (e.g., software-defined networking via OpenFlow \cite{mckeown2008openflow} and programmable data planes such as P4 \cite{bosshart2014p4}), where the compiler targets specialized network hardware and can perform domain-specific optimizations \cite{li2020modular}.

\subsubsection{Compilers for quantum computing}

\paragraph{Circuit optimizations.}

Optimizing quantum circuits remains a central topic in quantum compiler research and is the subject of extensive surveys~\cite{karuppasamy2025survey}. Circuit optimizations typically aim to reduce circuit depth, gate count, or the use of costly fault-tolerant gates.  Analytical approaches, such as T-depth optimization via matroid partitioning, provide provable guarantees for particular metrics \cite{amy2014tpar}, often focusing on minimizing the number or depth of T gates, which dominate the cost in many fault-tolerant schemes. In parallel, heuristic techniques, including peephole-style optimizations and local rewriting as in the work of Nam et al. \cite{nam2018automated}, sacrifice optimality guarantees in favor of scalability and flexibility, making it easier to adapt to hardware-specific constraints or new cost models.  More recent work explores going beyond the purely unitary circuit model by incorporating classically controlled operations and measurement-based structures \cite{raussendorf2001oneway, browne2007generalized, graphix}, for example using the ZX-calculus as a unifying graphical formalism \cite{borgna2021hybrid}. In the NISQ era, these optimizations are closely tied to hardware resource constraints such as limited qubit counts and restricted connectivity, leading to full-stack, hardware-aware compilation strategies \cite{bandic2022fullstack, murali2019fullstack, chong2017programming}, with concrete pipelines exposed through quantum instruction-set architectures \cite{cross2017openqasm, smith2016practical} and dedicated qubit-allocation passes that handle restricted connectivity \cite{siraichi2018qubit}.

\paragraph{Hybrid classical-quantum compilers.} 

Hybrid algorithms such as the Variational Quantum Eigensolver (VQE) and the Quantum Approximate Optimization Algorithm (QAOA) rely on tight classical-quantum feedback loops and have motivated compiler and runtime designs that treat classical and quantum computation in an integrated fashion \cite{farhi2014qaoa, diadamo2021distributed, liu2022layer}. Several full-stack or system-level frameworks provide programming models and compilation pipelines for heterogeneous quantum accelerators \cite{khammassi2021openql, mccaskey2020xacc}. 

More recently, multi-level IR frameworks such as MLIR have been adopted to build quantum-specific intermediate representations that support both classical and quantum optimizations within a unified infrastructure \cite{mlir, ittah2022qiro, peduri2022qssa}. 
These systems integrate compiler passes from both the classical and quantum sides and often reuse classical compiler technology to optimize quantum code as well, for example by hoisting classical computations (i.e., relocating computations that are independent of quantum measurement outcomes to reduce redundant execution) or restructuring control flow in hybrid programs. SSA-based formulations of this idea include QIRO \cite{ittah2022qiro} and QSSA \cite{peduri2022qssa}, both built on MLIR, as is the multi-dialect IBM Quantum Engine compiler \cite{healy2024qecompiler}, while QIR \cite{stade2025qir} pursues a similar goal in an LLVM-based, hardware-agnostic setting. All of these IRs assume a centralized execution model and therefore do not address coordination across multiple quantum-network nodes.

\subsubsection{Compilers for quantum networking}

By comparison, compilation for quantum networking and the quantum internet has received relatively little attention. Most existing compiler work in this area falls under the umbrella of Distributed Quantum Computing (DQC), where a single logical circuit is mapped to multiple interconnected quantum processors. Compilers such as Qurzon \cite{chatterjee2022qurzon} and frameworks \cite{cuomo2023optimized, ferrari2021compiler, ferrari2023modular, Martinez2024} partition a global circuit and insert remote controlled gates so that the computation can be executed across several nodes connected by entangling links. Several intermediate representations have also been proposed for this setting: InQuIR \cite{Nishio2023InQuIR} targets interconnected quantum processors directly, NetQIR \cite{NetQIR2024} extends QIR to distributed execution, and the InQASM compiler \cite{InQASM2025} demonstrates a two-stage InQuIR-to-NetQASM pipeline. An MLIR-based DQC compiler has also been proposed \cite{sharma2026dqc}. In these approaches, the compiler is explicitly responsible for deciding when to perform entanglement generation and remote operations in order to satisfy hardware constraints and optimize performance. Recent work also extracts entanglement demands from distributed programs at compile time and schedules the corresponding network operations \cite{vista2025entanglement, chandra2024network}.

However, this DQC setting is conceptually different from the quantum internet scenario we consider. In a quantum network (internet) application, each node runs its own program, and the application-level protocol specifies when entanglement is required, when classical messages must be exchanged, and how different nodes synchronize at the level of the application logic. Unlike a circuit compiler that has a global view and may freely split or rearrange operations within a single monolithic circuit, a network compiler must compile each node’s program separately while strictly preserving the protocol’s communication and synchronization semantics.

Closer to our setting, the NetQASM SDK \cite{dahlberg2021netqasm} translates the quantum parts of node programs written in Python into NetQASM subroutines, without optimization. Only these quantum parts are compiled: the classical logic and the communication with other nodes stay in the surrounding Python code, which runs as is. Our pipeline instead compiles the whole hybrid node program, classical and quantum parts alike. Typed choreographic programming \cite{qoreo} follows a different paradigm: a single program describes the protocol for all nodes at once and is then split into one NetQASM program per node. Even though it targets network workloads such as teleportation rather than the partitioning of a circuit, this global view departs from network programming as described above, where each node's program is written independently, possibly by a different party.

\subsection{Contributions and outline}

\begin{figure*}
    \centering
    \resizebox{\textwidth}{!}{%
    \begin{tikzpicture}[
      font=\small,
      >=Latex,
      box/.style={draw, rectangle, align=center,
                  minimum width=3.6cm, minimum height=1.2cm, inner sep=4pt},
      boxN/.style={draw, rectangle, align=center,
                   minimum width=3.2cm, minimum height=1.1cm, inner sep=4pt},
      nodeouter/.style={draw, rectangle, dashed, align=center,
                        inner sep=6pt, minimum width=4.2cm, minimum height=2.4cm},
      onlineouter/.style={draw, rectangle, dashed, align=center,
                          inner sep=10pt},
      label/.style={font=\bfseries\small},
      netlabel/.style={font=\scriptsize}
    ]
    % requires: \usetikzlibrary{positioning,fit}
    
    % --- OFFLINE ---
    \node[box] (hla) {\textbf{High-level program (Node A)}\\[-2pt]\scriptsize Python (\texttt{euqalyptus})};
    \node[box, below=1.0cm of hla] (hlb) {\textbf{High-level program (Node B)}\\[-2pt]\scriptsize Python (\texttt{euqalyptus})};

    \node[boxN, right=1.4cm of hla] (compA) {\textbf{\texttt{qoala-mlir}}\\[-2pt]\scriptsize \texttt{qoala-opt} + \texttt{qoala-translate}};
    \node[boxN, right=1.4cm of hlb] (compB) {\textbf{\texttt{qoala-mlir}}\\[-2pt]\scriptsize \texttt{qoala-opt} + \texttt{qoala-translate}};
    
    \draw[->] (hla.east) -- (compA.west);
    \draw[->] (hlb.east) -- (compB.west);
    
    \node[boxN, right=1.4cm of compA] (iqA) {\textbf{.iqoala (Node A)}};
    \node[boxN, right=1.4cm of compB] (iqB) {\textbf{.iqoala (Node B)}};
    
    \draw[->] (compA.east) -- (iqA.west);
    \draw[->] (compB.east) -- (iqB.west);
    
    \node[label, above=0.3cm of compA] {Offline};
    
    % --- ONLINE: Nodes ---
    \node[nodeouter, right=1.4cm of iqA] (nodeA) {};
    \node[nodeouter, right=1.4cm of iqB] (nodeB) {};
    
    \node[label, anchor=north] at ([yshift=-2pt]nodeA.north) {Node A};
    \node[label, anchor=north] at ([yshift=-2pt]nodeB.north) {Node B};
    
    \node[boxN] (rtA) at (nodeA.center) {\textbf{Qoala runtime}};
    \node[boxN] (rtB) at (nodeB.center) {\textbf{Qoala runtime}};
    
    \draw[->] (iqA.east) -- (rtA.west);
    \draw[->] (iqB.east) -- (rtB.west);
    
    % --- QUANTUM NETWORK ---
    \node[nodeouter, right=1.6cm of nodeA.east, yshift=-1.2cm] (qnet) {};
    \node[label] at (qnet.north) [yshift=-0.6cm] {Quantum network};
    \node[netlabel] at (qnet.center) {(classical + quantum channels)};
    
    \draw[<->] (nodeA.east) -- (qnet.west |- nodeA.center);
    \draw[<->] (nodeB.east) -- (qnet.west |- nodeB.center);
    
    % --- ONLINE OUTER BOX (nodes + network) ---
    \node[onlineouter, fit=(nodeA)(nodeB)(qnet)] (online) {};
    \node[label, anchor=north east] at ([yshift=2pt]online.north east) {Online};
    
    \end{tikzpicture}
    }
    \caption{High-level overview of the compilation and execution model for quantum internet applications. In the offline phase (left), each node's high-level program is written in Python using the \texttt{euqalyptus} SDK and compiled independently by \texttt{qoala-mlir}'s two command-line tools (\texttt{qoala-opt} for analysis, optimization and lowering, and \texttt{qoala-translate} for emitting the executable) into a node-specific \texttt{.iqoala} program. In the online phase (right), these executables are loaded into separate Qoala runtimes running on different network nodes. Each Qoala runtime executes its local program while interacting with other nodes through the quantum network via classical and quantum channels. The figure highlights that compilation is performed per node, without a global view of the application, while execution takes place in a distributed quantum-network setting.}
    \label{fig:intro}
\end{figure*}

\autoref{fig:intro} provides a high-level view of the compilation and execution model considered in this work, in which individual node programs are compiled offline and executed by separate Qoala runtimes that interact through a quantum network. Within this setting, we introduce the first compiler pipeline dedicated to quantum internet applications targeting the Qoala architecture. The pipeline comprises two components: (i) \texttt{euqalyptus}, a Python-based SDK that lets developers express single-node hybrid programs as ordinary Python code; and (ii) \texttt{qoala-mlir}, an MLIR-based compiler that lowers these programs through three intermediate representations and exposes two command-line tools, \texttt{qoala-opt} for analyses, optimizations, and lowering, and \texttt{qoala-translate} for emitting the textual \texttt{.iqoala} executable. URLs for both packages, the benchmark programs, and the evaluation scripts are listed in the \nameref{sec:code-data} section.

For very simple programs, the transformations our pipeline performs could in principle be applied by hand. Our goal, however, is to support \emph{systematic} optimization that scales beyond what manual inspection can reasonably cover: programs that mix dozens of classical and quantum blocks, control-flow-dependent communication, and protocol-induced precedence constraints, where reordering and rewriting decisions are no longer obvious from the source.

Closest to our work, Oslovich \emph{et al.}~\cite{oslovich2025compilation} study compilation strategies for Qoala programs and characterize their impact on fidelity and resource use. That work, however, operates directly on the executable-level Qoala representation, evaluates pre-defined strategies rather than transformations performed by a compiler, and does not introduce intermediate representations or a translation pipeline. We see our contribution as complementary: we provide the multi-IR compiler infrastructure on top of which such strategies can be implemented, composed, and reasoned about as MLIR passes (e.g., the selfish-vs-cooperative functionization-granularity choices of \cite{oslovich2025compilation} appear in our pipeline as a single pass parameter; see \autoref{sec:implemenation}).

This paper makes the following contributions:

\begin{itemize}
    \item \textbf{To bridge the gap between high-level quantum-internet programming and executable Qoala instructions}, we introduce the first end-to-end compiler pipeline for quantum internet programs: \texttt{euqalyptus} for the front-end and \texttt{qoala-mlir} for the lowering, optimization, and translation stages.
    \item \textbf{To enable systematic optimization under protocol-level constraints}, we propose a three-level intermediate-representation architecture aligned with the Qoala execution model: a value-based high-level IR (\texttt{qnet}) for algebraic gate-level rewrites, a memory-based middle-level IR (\texttt{qmem}) for explicit quantum-memory management and angle discretization, and a low-level IR (\texttt{qoalahost} + \texttt{netqasm} + \texttt{qremote}) shaped to mirror the iQoala block structure.
    \item \textbf{To improve execution fidelity under quantum-memory and protocol-ordering constraints}, we design and implement several optimization passes tailored to quantum-internet execution: peephole rules on HIR (Hermitian cancellation, rotation merging, Pauli-to-rotation conversion), a quantum dead-code elimination pass that exploits classical control-flow information, and a MILP-based block-reordering pass on LIR that minimizes total qubit lifetime while preserving Qoala block-type semantics.
    \item \textbf{To quantify the effect of compilation without resorting to expensive full-stack simulation}, we provide a suite of static analysis passes that operate directly on the compiler IR: gate count, qubit lifetime, estimated success probability (ESP), and quantum-memory efficiency. These metrics capture the dominant fidelity-loss mechanisms in the Qoala execution model and allow comparing compilation strategies in seconds rather than hours.
    \item \textbf{To validate the proposed pipeline}, we evaluate the compiler on representative quantum-internet benchmarks using NetSquid \cite{coopmans2021netsquid} for density-matrix simulation and \texttt{qoala-sim} \cite{qoala-sim} to emulate the Qoala runtime, and we correlate the simulation results with our static metrics. We further extrapolate to inter-node distances beyond the current SURF network topology.
\end{itemize}

This article is an extended version of our conference paper~\cite{bernheim2026multilevel}. Compared with that paper, it adds the design considerations that guide the compiler (\autoref{sec:design_considerations}); a detailed description of the implementation (\autoref{sec:implemenation}), including branching in the front-end, quantum dead code elimination, and the deadline-estimation model; three additional benchmarks (BQC with remote state preparation, ping-pong teleportation, and multi-node GHZ-state generation); and appendices with the full running example, the reference of compiler operations and flags, the complete MILP models (\autoref{apx:milp-extraction}), and the source of all benchmark programs (\autoref{apx:benchmark-programs}). It also corrects the simulation results of the conference paper, whose data is archived in~\cite{bernheim2026multilevel-data}: the version of \texttt{qoala-sim} used there applied the depolarizing noise of two-qubit gates to each qubit independently rather than jointly, which made two-qubit gates noisier than their configured fidelity. All simulations involving two-qubit gates were rerun with a corrected version of \texttt{qoala-sim}, so the results reported here supersede those of the conference paper.

The remainder of the paper is structured as follows. \autoref{sec:system_model} presents the Qoala architecture and programs and introduces the MLIR framework. \autoref{sec:design_considerations} discusses the design considerations that guide the construction of our compiler. \autoref{sec:architecture} describes our compilation pipeline, including the intermediate representations and optimization passes, from an algorithmic perspective. \autoref{sec:implemenation} details the implementation of \texttt{euqalyptus} and \texttt{qoala-mlir}, and their integration with the Qoala ecosystem. \autoref{sec:evaluation} evaluates the compiler on representative benchmarks, and correlates simulation results with our static metrics. Finally, \autoref{sec:conclusion} summarizes our findings and outlines directions for future work.

\section{System model}
\label{sec:system_model}

In this section we describe the architectural setting in which our compiler operates. We begin by reviewing the execution model of Qoala \cite{vandervecht2024qoala}, the runtime environment for quantum internet programs, and the abstractions it provides for hybrid classical-quantum computation and quantum-network operations. We then discuss the compiler-side model, detailing the intermediate representations and structural principles that underpin modern multi-level compilation frameworks, with a particular focus on MLIR \cite{mlir}. Together, these components define the assumptions, execution semantics, and constraints that guide the design of our compilation pipeline.

\subsection{About Qoala}
\label{subsec:system_model-qoala}

Qoala \cite{vandervecht2024qoala} provides a unified execution model for hybrid programs running on quantum network nodes. It extends the QNodeOS \cite{delledonnewehner2025qnodeos} architecture with a task-based runtime, a well-defined program representation, and explicit mechanisms for coordinating classical processing, local quantum operations, and quantum-network requests. Before describing our compiler design, we summarize the key elements of Qoala's runtime and programming model, as these abstractions determine both the structure of the output programs and the constraints enforced during compilation.

\subsubsection{Architecture, runtime and workflow}

Qoala \cite{vandervecht2024qoala} extends QNodeOS \cite{delledonnewehner2025qnodeos} with a well-defined hybrid execution model for quantum internet programs. A Qoala node consists of a Classical Processing System (CPS) and a Quantum Processing System (QPS), both of which can access a shared classical memory space. This shared memory is used to pass arguments and return values between classical and quantum parts of a program, as well as to synchronize execution between the CPS and the QPS.

Before execution, a user writes a high-level program, which is then compiled once by the compiler. The compiler takes as input a table of hardware capabilities relevant to the deployment scenario and produces a single \texttt{.iqoala} file (the executable). The end goal of the design is for that single executable to contain multiple capability-specific variants of the program: variants for different hardware families (e.g., NV centers \cite{hermans2022teleportation, pompili2021multinode, pompili2022entanglement} or ion traps \cite{teller2023fiber, teller2021heating}), but also for different capability profiles of the same hardware platform, for instance, different assumed inter-node distances, which directly affect network-operation durations (see \nameref{dc:network-time}). Each such variant would preserve the same high-level program logic while adapting timing parameters, instruction sequences, fidelity targets, or resource assumptions to the corresponding capability profile. The current implementation emits a single capability-specific variant per \texttt{.iqoala} file (see \autoref{sec:implemenation}); we describe the multi-variant model here because the executable format and runtime are designed around it and the rest of this section refers to it.

Upon execution on a node, with a given set of parameters, a program instance is created and the runtime initiates capability negotiation with peer nodes. During this negotiation, all participating nodes agree on which capability profile (and therefore which variant of the compiled program) to execute, and replace undetermined parts of the executable with explicit code and concrete values derived from the chosen capability profile. For example, in an entanglement-generation request, nodes must agree on the sender/receiver roles, the target fidelity of the entangled state, or the deadline by which the request must be fulfilled \cite{beauchamp2025modular, gauthier2026arqon}.

Once capability negotiation completes and a concrete variant has been selected, the runtime first interacts with the network controller \cite{beauchamp2025modular}. If the selected program variant contains entanglement-generation requests, the node submits a demand describing the required links and performance parameters. The control plane responds with a network schedule \cite{skrzypczyk2021qos}, which specifies the time slots during which the QPS may attempt entanglement with specific peer nodes. This schedule becomes an execution constraint for all quantum-communication tasks.

After obtaining the network schedule, the runtime instantiates the selected program variant and decomposes it into a task graph. A task represents the smallest unit of execution in Qoala and is executed either on the CPS or on the QPS. Indeed, during decomposition, the task graph is split into two co-dependent subgraphs: a CPS task graph and a QPS task graph. These graphs are not independent: they may contain explicit cross-graph precedences, such as a QPS task waiting for the CPS to write data into shared memory, or a CPS task that must wait for a QPS measurement result. Both subgraphs are then submitted to the node scheduler, which must respect intra-graph as well as these cross-graph precedences, in addition to quantum-memory availability and the timing limitations imposed by the network schedule.

The node scheduler decides which tasks to execute next. The CPS and QPS operate concurrently, but each is strictly single-threaded (see \nameref{dc:linear-execution}): at most one CPS task and one QPS task may run at the same time. This single-threaded execution model is a design choice of the current Qoala implementation and may be relaxed in future versions, see \nameref{dc:short-vs-long-view}. A task is available for execution only when:
\begin{itemize}
    \item all of its precedence constraints in the CPS or QPS task graph are satisfied,
    \item it does not violate precedence across graphs,
    \item for QPS tasks, sufficient quantum memory is available, and
    \item if the task is a quantum-communication task, it falls within a permitted time bin of the network schedule.
\end{itemize}

Qoala currently supports two scheduling policies:
\begin{itemize}
    \item First-Come First-Served (FCFS), which schedules tasks as soon as they become available and resources permit;
    \item Earliest-Deadline-First (EDF), which prioritizes tasks according to specified deadlines. EDF becomes particularly important in the presence of multitasking, when multiple program instances share the same CPS and QPS \cite{oslovich2025compilation}.
\end{itemize}

\subsubsection{Qoala program}
\label{subsubsec:system_model-qoala_program}

A Qoala program (written in a \texttt{.iqoala} file), consists of four sections: the meta section, the host code section, the subroutine section (called the NetQASM section in~\cite{vandervecht2024qoala}, holding the local routines) and the request section. Together, these sections describe the hybrid classical-quantum behavior executed at a single node.

Throughout this section, the iQoala snippets are drawn from a single running example: the sender side of a quantum teleportation program (\texttt{teleport}) \cite{bennett1993teleporting}. The full \texttt{.iqoala} program is the artifact our compiler emits when fed the equivalent SDK code; the SDK source and the intermediate representations through which it travels are shown in \autoref{sec:architecture}, and the complete \texttt{.iqoala} source is reproduced for reference in \autoref{apx:running-example}. By the end of \autoref{sec:architecture}, the snippets exhibited below will reappear assembled into that same final \texttt{.iqoala} executable. All snippets in this subsection use the iQoala textual syntax: the on-disk format consumed by the Qoala runtime and the textual artifact emitted by our compiler. We refer to NetQASM only inside \texttt{NETQASM\_START}\ldots\texttt{NETQASM\_END} blocks (see \autoref{fig:local-routine}), where it is the inner instruction language of local and request routines.

\paragraph{Meta section.}
The meta-section, see \autoref{fig:meta-section}, defines the name of the program, global arguments for the program, classical sockets used (mapping local socket ID to name of remote node), and EPR sockets (similar mapping). The example in \autoref{fig:meta-section} illustrates two related-but-distinct names that recur throughout the running \texttt{teleport} example. \texttt{Bob} is a \emph{symbolic name} used inside the program: it is the alias under which the program refers to the remote peer in its csocket and EPR-socket declarations (\texttt{csockets: 0 -> Bob}, \texttt{epr\_sockets: 0 -> Bob}) and in IR-level remote declarations such as \texttt{qremote.remote @Bob}. \texttt{Bob\_id}, by contrast, is a \emph{program parameter} that will hold the concrete numeric node identifier of the peer at runtime, filled in during program instantiation by capability negotiation; the host program reads \texttt{Bob\_id} to set up the actual classical send/receive operations against the runtime-assigned socket. The compiler cannot decide statically which socket IDs to use because that depends on runtime availability, so this mapping is resolved at instantiation time as well.

\begin{figure}[h!]
    \centering
    \begin{qoalacode}
META_START
  name: teleport
  parameters: Bob_id
  csockets: 0 -> Bob
  epr_sockets: 0 -> Bob
META_END
    \end{qoalacode}
\caption{Meta section of the running \texttt{teleport} example. The program is named \texttt{teleport}. \texttt{Bob} is the symbolic alias used throughout the program to refer to the remote peer; \texttt{Bob\_id} is the program parameter that receives the concrete numeric node identifier of that peer at runtime. The program declares one classical socket and one EPR socket, both mapping the local socket~0 to the peer aliased as \texttt{Bob}.}
\label{fig:meta-section}
\end{figure}

\paragraph{Host-code section.}
The host-code section specifies the program logic executed at the node. It is composed of an ordered list of blocks, each declaring a block \texttt{type} and optional \texttt{deadlines}. Each block is decomposed by the runtime into one or more tasks, which are the smallest units of execution in Qoala. Qoala defines four block types, \texttt{CL}, \texttt{CC}, \texttt{QL}, and \texttt{QC}, each corresponding to a distinct kind of host-side behavior.

Below we summarize the semantics of each block type and illustrate how a block is decomposed into tasks.

\paragraph{Classical Local (CL).}
A CL block contains arbitrary local classical computation. Since CL blocks do not interact with the network or invoke quantum routines, they are decomposed into a single \texttt{HostLocal} task (CPS). An example CL block from \autoref{fig:cl} produces exactly one node-local computation task.

\begin{figure}[h!]
    \centering
    
    \begin{subfigure}[b]{\linewidth}
        \begin{qoalacode}
^b0 { type = CL }:
  %0 = assign_cval() : 0

^b4 { type = CL }:
  send_cmsg(%0, %1)
  send_cmsg(%0, %2)
        \end{qoalacode}
        \caption{Host-code snippet consisting of two Classical Local (CL) blocks taken from the running \texttt{teleport} example. Block~\texttt{\^{}b0} assigns the immediate value \texttt{0} to \texttt{\%0}, materializing the local identifier of the classical socket to \texttt{Bob} (declared in \autoref{fig:meta-section}). Block~\texttt{\^{}b4} uses that socket identifier to send the two classical correction bits \texttt{\%1} and \texttt{\%2} (the outcomes of the Bell-state measurement) to \texttt{Bob}.}
        \label{subfig:cl-code} 
    \end{subfigure}
    
    \medskip
    \begin{subfigure}[b]{\linewidth}
        \centering
        \begin{tikzpicture}[baseline=(n1.center), node distance=8mm]
            \node[tasknode] (n1) {HostLocal(b0)};
            \node[tasknode, below=of n1] (n2) {HostLocal(b4)};
            \node[draw=none, right=of n2, align=center, font=\footnotesize, gray] (other)
                {other\\dependencies};
            \draw[->, thick] (n1) -- (n2);
            \draw[->, thick, gray, dashed] (other) -- (n2);
        \end{tikzpicture}
        \caption{Task-graph representation of the CL blocks. Each block is lowered to one CPS \texttt{HostLocal} task. The arrow from \texttt{HostLocal(b0)} encodes only the b0$\to$b4 dependency; the dashed grey arrow stands in for additional precedences that block~\texttt{\^{}b4} carries (in the running \texttt{teleport} example, \texttt{b4} also depends on the QL block \texttt{\^{}b3}, which produces the measurement results consumed here), but those originate outside the CL fragment shown.}
        \label{subfig:cl-graph}
    \end{subfigure}
\caption{Classical Local (CL) block and its task-graph representation. \textbf{(a)} CL blocks contain only local classical computation, such as message preparation or arithmetic, and never perform network receives or quantum operations. \textbf{(b)} A CL block is always lowered to a single CPS \texttt{HostLocal} task, since no quantum or communication operations are involved.}
\label{fig:cl}
\end{figure}

\paragraph{Classical Communication (CC).}
A CC block represents a classical message receive operation from another node. From the sender's point of view, sending a classical message is a purely local action: the host hands the message off to the network stack and immediately continues with the next instruction, with no waiting involved. Receiving, by contrast, depends on the peer's progress and the network latency between the two nodes (see \nameref{dc:network-time}), so it can imply arbitrarily long waiting times and is therefore the operation that defines the boundary of a CC block. As a consequence, sends remain in CL blocks alongside local classical computation, and only receives appear in CC blocks. A CC block always contains exactly one receive instruction and is decomposed into a single \texttt{HostEvent} task (CPS). The example CC block in \autoref{fig:cc} results in exactly one receive task.

\begin{figure}[h!]
    \centering
    
    \begin{subfigure}[b]{\linewidth}
        \begin{qoalacode}
^b5 { type = CC }:
  %3 = recv_cmsg(%0)
        \end{qoalacode}
        \caption{Host-code snippet of a Classical Communication (CC) block from the running \texttt{teleport} example: a single blocking receive of one classical value from socket \texttt{\%0} (the \texttt{Bob} csocket assigned in \autoref{subfig:cl-code}), bound to \texttt{\%3}.}
        \label{subfig:cc-code} 
    \end{subfigure}
    
    \medskip
    \begin{subfigure}[b]{\linewidth}
        \centering
        \begin{tikzpicture}[baseline=(n1.center), node distance=8mm]
            \node[tasknode] (n1) {HostEvent(b5)};
        \end{tikzpicture}
        \caption{Task-graph representation of the CC block, which produces one CPS event task corresponding to the message reception.}
        \label{subfig:cc-task}
    \end{subfigure}
\caption{Classical Communication (CC) block and its task-graph representation. \textbf{(a)} CC blocks contain exactly one classical \texttt{recv\_cmsg()} operation, representing the reception of a classical message from another node. \textbf{(b)} A CC block is lowered to a single CPS \texttt{HostEvent} task, since the block consists solely of a blocking receive operation with no quantum or additional classical computation.}
\label{fig:cc}
\end{figure}

\paragraph{Quantum Local (QL).}
A QL block invokes a local subroutine defined in the subroutine section. A QL block is decomposed into three tasks:
\begin{enumerate}
    \item a \texttt{PreCall} task (CPS) that allocates shared-memory buffers and initializes arguments,
    \item a \texttt{LocalRoutine} task (QPS) which executes the NetQASM routine of the subroutine,
    \item a \texttt{PostCall} task (CPS) that frees buffers and collects outputs.
\end{enumerate}
\autoref{fig:ql} illustrates an example QL block and its corresponding three-task decomposition.
The subroutine code that implements the QL block's quantum routine is shown in \autoref{fig:local-routine}.

\begin{figure}[h!]
    \centering
    
    \begin{subfigure}[b]{\linewidth}
        \begin{qoalacode}
^b3 { type = QL }:
  tuple<%1; %2> = run_subroutine() : __qoala_wrapper2
        \end{qoalacode}
        \caption{Host-code snippet of a QL block from the running \texttt{teleport} example: it invokes the local subroutine \texttt{\_\_qoala\_wrapper2} (the Bell-state measurement, see \autoref{fig:local-routine}) and binds its two classical results to \texttt{\%1} and \texttt{\%2}.}
        \label{subfig:ql-code} 
    \end{subfigure}
    
    \medskip
    \begin{subfigure}[b]{\linewidth}
        \centering
        \begin{tikzpicture}[
          every node/.style={tasknode},
          x=1pt,y=1pt
        ]
            \node[anchor=west] (p) at (0,20) {PreCall(b3, \_\_qoala\_wrapper2)};
            \node[anchor=west] (q) at (0,-20) {PostCall(b3, \_\_qoala\_wrapper2)};
            \node[fill=gray!20,anchor=east] (l)
                at (\linewidth,0) {LocalRoutine(\_\_qoala\_wrapper2)};
            
            \draw[-{Latex}] (p.east) -- (l.north);
            \draw[-{Latex}] (l.south) -- (q.east);
        \end{tikzpicture}
        \caption{Task-graph decomposition of the QL block into PreCall, LocalRoutine, and PostCall tasks.}
        \label{subfig:ql-task}
    \end{subfigure}
\caption{Quantum Local (QL) block and its task-graph representation.
\textbf{(a)} QL blocks invoke a local quantum subroutine defined in the subroutine section. 
They specify the routine to execute together with its classical input arguments, and produce classical or quantum outputs stored in shared memory. 
\textbf{(b)} A QL block is decomposed by the runtime into three tasks: a CPS \texttt{PreCall} task that allocates shared-memory buffers and prepares the routine inputs, a QPS \texttt{LocalRoutine} task executing the corresponding NetQASM code, and a CPS \texttt{PostCall} task that finalises execution and collects the routine outputs.}

\label{fig:ql}
\end{figure}

\paragraph{Quantum Communication (QC).}
A QC block invokes a request routine, which typically coordinates entanglement generation or remote operations with another node. Similar to QL blocks, a QC block is decomposed into:
\begin{enumerate}
    \item a \texttt{PreCall} task (CPS),
    \item a \texttt{MultiPair} task (QPS),
    \item a \texttt{PostCall} task (CPS).
\end{enumerate}
\autoref{fig:qc} illustrates an example QL block and its corresponding three-task decomposition. The structure of a request routine is shown in \autoref{fig:request-routine}.

We restrict ourselves to request routines without callbacks, consistent with the single-threaded execution model of Qoala's CPS and QPS, see \nameref{dc:linear-execution}.

\begin{figure}[h!]
    \centering
    
    \begin{subfigure}[b]{\linewidth}
        \begin{qoalacode}
^b1 { type = QC }:
  run_request() : __qoala_wrapper1

REQUEST __qoala_wrapper1
  callback:
        \end{qoalacode}
        \caption{Host-code snippet of a Quantum Communication (QC) block from the running \texttt{teleport} example: it invokes the request routine \texttt{\_\_qoala\_wrapper1} (full definition in \autoref{fig:request-routine}). The routine does not declare a \texttt{callback}, consistent with the single-threaded execution model.}
        \label{subfig:qc-code} 
    \end{subfigure}
    
    \medskip

    \begin{subfigure}[b]{\linewidth}
        \centering
        \begin{tikzpicture}[
                every node/.style={tasknode},
                x=1pt, y=1pt
            ]
                \node[anchor=west] (p) at (0,20) {PreCall(b1, \_\_qoala\_wrapper1)};
                \node[anchor=west] (q) at (0,-20) {PostCall(b1, \_\_qoala\_wrapper1)};
                \node[fill=gray!20, anchor=east] (m)
                    at (\linewidth,0) {MultiPair(\_\_qoala\_wrapper1)};

                \draw[-{Latex}] (p.east) -- (m.north);
                \draw[-{Latex}] (m.south) -- (q.east);
        \end{tikzpicture}
        \caption{Task-graph decomposition of the QC block, without \texttt{callback}, into a CPS PreCall task, a QPS MultiPair task executing the quantum-network request, and a CPS PostCall task finalizing execution.}
        \label{subfig:qc-task}
    \end{subfigure}

\caption{Quantum Communication (QC) block and its task-graph representation.
\textbf{(a)} QC blocks invoke a request routine, which specifies a quantum-network operation such as entanglement generation with a remote node.  Request routines may contain parameters such as fidelity targets or timing constraints; the \texttt{callback} field is syntactically required but unused under the single-threaded Qoala execution model considered here. \textbf{(b)} Each QC block is decomposed (for a request without callback) into three tasks: a CPS \texttt{PreCall} task that prepares shared-memory arguments, a QPS \texttt{MultiPair} task that carries out the quantum-network request, and a CPS \texttt{PostCall} task that finalizes the request and retrieves its outputs.}

\label{fig:qc}
\end{figure}

\paragraph{Subroutine section.}
Subroutines define the local quantum routines used by QL blocks, see \autoref{fig:local-routine}. These routines consist of NetQASM code operating on the node's local qubits and memory. Each subroutine is self-contained and purely local; it does not involve inter-node communication. 

Note that Qoala programs refer to qubits using virtual qubit identifiers, which are symbolic names assigned by the compiler rather than references to concrete physical qubits. Virtual identifiers allow the program to remain independent of the specific hardware layout and memory allocation strategy of the node. During program execution, the runtime binds each virtual identifier to an actual physical qubit available in the node’s quantum memory, taking into account the node’s architecture, memory availability, and any constraints imposed by the task graph. This indirection enables hardware-agnostic compilation and allows the runtime to make allocation decisions that maximize resource utilization and avoid conflicts between simultaneously executing tasks.

\begin{figure}[h!]
    \centering
    \begin{qoalacode}
SUBROUTINE __qoala_wrapper2
  params:
  returns: m0, m1
  uses: 0, 1
  keeps:
  request:
  NETQASM_START
    set Q0 0
    set Q1 1
    cnot Q0 Q1
    h Q0
    meas Q0 M0
    meas Q1 M1
    store M0 @output[0]
    store M1 @output[1]
  NETQASM_END
    \end{qoalacode}
\caption{Local routine from the running \texttt{teleport} example: \texttt{\_\_qoala\_wrapper2} performs the Bell-state measurement of the local qubit and the entangled half. The \texttt{uses} entry declares that virtual qubit IDs \texttt{0} (the local qubit) and \texttt{1} (the entangled qubit, produced by the request routine in \autoref{fig:request-routine}) must be allocated when the routine starts; the \texttt{keeps} entry is empty, so both qubits are released on completion. The NetQASM body applies a CNOT controlled by \texttt{Q0}, a Hadamard on \texttt{Q0}, then measures both qubits into registers \texttt{M0} and \texttt{M1}, which are stored to \texttt{@output[0]} and \texttt{@output[1]} in shared memory; the host code in \autoref{subfig:ql-code} reads them back as \texttt{\%1} and \texttt{\%2}.}
\label{fig:local-routine}
\end{figure}

\paragraph{Request section.}
Request routines define entanglement generation requests invoked by QC blocks, see \autoref{fig:request-routine}. These routines specify the required parameters. Certain fields, such as \texttt{role}, \texttt{fidelity} and \texttt{timeout}, may be left unspecified by the compiler and filled in during capability negotiation at runtime.

\begin{figure}
    \centering
    \begin{qoalacode}
REQUEST __qoala_wrapper1
  callback_type: WAIT_ALL
  callback:
  return_vars:
  remote_id: {Bob_id}
  epr_socket_id: 0
  num_pairs: 1
  virt_ids: all 1
  timeout: 1000
  fidelity: 1.0
  typ: create_keep
  role: create
    \end{qoalacode}
\caption{Request routine from the running \texttt{teleport} example: \texttt{\_\_qoala\_wrapper1} requests a single entangled pair (\texttt{num\_pairs: 1}) with the remote node whose ID is bound to \texttt{Bob\_id} via EPR socket~0 (see the meta section in \autoref{fig:meta-section}). The pair is kept in memory rather than measured directly (\texttt{typ: create\_keep}); this program acts as the \texttt{create} side of the entanglement protocol (the role is fixed at compile time here, but in general it may be left unspecified for capability negotiation to fill in at runtime). No callback is declared, and the entangled qubit is allocated in virtual qubit ID~\texttt{1} (\texttt{virt\_ids: all 1}), the same ID consumed by \autoref{fig:local-routine}.}
\label{fig:request-routine}
\end{figure}

\subsection{About compilers structure}
\label{subsec:system_model-compilers}

Our compiler follows a standard multi-level design in which programs are progressively rewritten across a sequence of intermediate representations. To situate our approach, we first review the general organization of modern compilers and the role of intermediate representations (IRs), transformations, and analyses. We then introduce the MLIR framework \cite{mlir}, whose extensible, multi-dialect structure forms the foundation of our compilation pipeline. These concepts provide the vocabulary and structural principles used throughout the remainder of this work.

\subsubsection{General compiler organization}

\begin{figure*}
    \centering
    \resizebox{\textwidth}{!}{%
        \begin{tikzpicture}[
            node distance=2.2cm,
            box/.style={rectangle, draw, minimum width=2.8cm, minimum height=1.2cm},
            irbox/.style={rectangle, draw, dashed, minimum width=6.5cm, minimum height=3.2cm},
            >=latex
        ]
            \node[box] (front) {front-end};
            \node[irbox, right=3cm of front] (ir) {Intermediate representations (IRs)};
            \node[box, right=3cm of ir] (back) {back-end};
            \node[left=1.2cm of front] (hlp) {high-level program};
            \node[right=1.2cm of back] (mc) {machine code};
        
            \draw[->] (hlp) -- (front);
            \draw[->] (front) -- (ir);
            \draw[->] (ir) -- (back);
            \draw[->] (back) -- (mc);
        
            \draw[dashed,->] (ir.south) -- ++(0,-1.2) node[below]{Static analyses};
        
            % ---- Circle arrow centered over IR and touching it ----
            % radius of the circle
            \def\R{1.3cm}
        
            % center of the circle: directly above ir.north
            \coordinate (circ) at ($(ir.north)+(0,\R)$);
        
            % label at the center (or adjust [yshift=?] if you want it higher)
            \node at (circ) {Transformations};
        
            % draw circle arrow: start at bottom of circle (touching ir.north),
            % go counterclockwise around
            \draw[->, >={Latex[length=3mm,width=2mm]}]
                (circ) ++(0,-\R)
                arc[start angle=-90, end angle=270, radius=\R];
        
        \end{tikzpicture}
    }
\caption{Generic structure of a multi-stage compiler. A front-end parses the high-level program and produces an initial intermediate representation (IR). The IR box represents the sequence of IRs processed in the middle-end through transformation passes (optimizations and lowering). Static analyses extract information without modifying the IR. Finally, the back-end performs translation only, converting the lowest-level IR into machine code or another executable format.}

    \label{fig:compiler-structure}
\end{figure*}
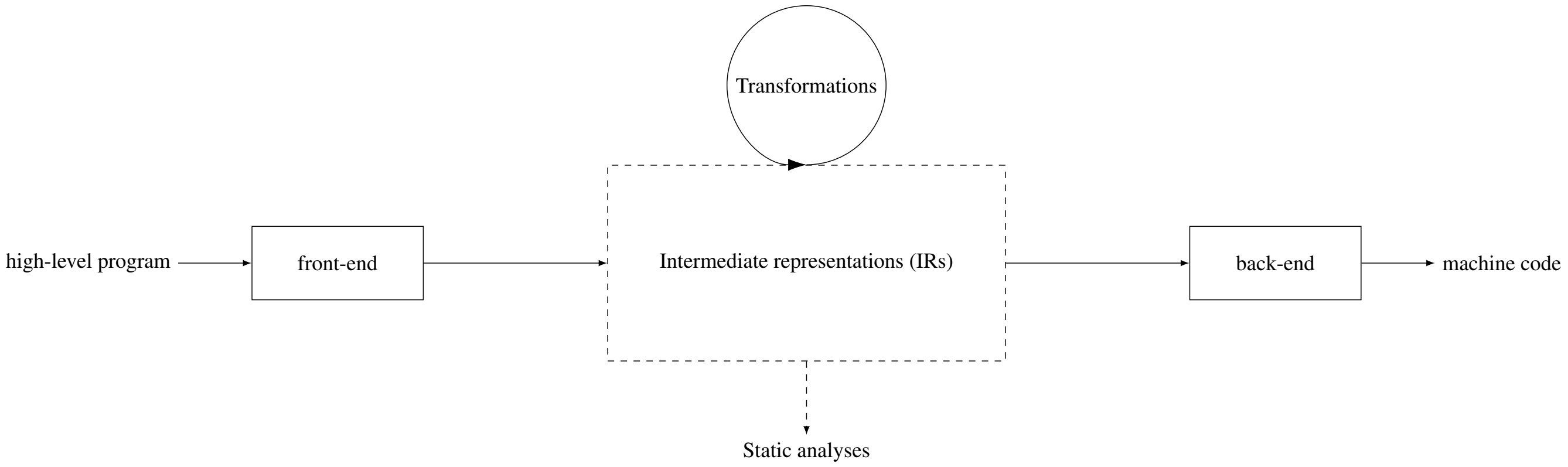

A modern compiler typically follows a multi-stage architecture in which a high-level program is progressively transformed into lower-level representations before finally being translated into executable machine code. Conceptually, the process can be divided into three steps:
\begin{enumerate}
    \item a front-end that parses the high-level source code and produces an initial IR, 
    \item a middle-end that performs transformations on a sequence of IRs, and 
    \item a back-end that translates the final IR into machine code or another executable format.
\end{enumerate}
A schematic representation of this workflow is shown in \autoref{fig:compiler-structure}.

IRs play a central role in this process. They form the layer on which the compiler performs transformations that modify the IR while preserving program semantics. Transformations fall into two classes: (i) optimizations, which rewrite the IR to improve some performance or resource metric while remaining within the same IR level, and (ii) lowering steps, which convert constructs from one IR into semantically equivalent constructs of a lower-level IR that is closer to the target execution model. In addition to transformations, the compiler may run static analyses, which extract information such as resource usage or dependencies but do not alter the IR. Each of these operations is implemented as a compiler pass, such as an optimization pass, a lowering pass, or an analysis pass. In contrast, the back-end is only responsible for translation: it takes the lowest-level IR produced by the lowering pipeline and converts it into the target machine code or executable representation, without performing additional transformations.

A major advantage of IRs is modularity. If one wishes to support a new hardware backend, a new back-end can be connected to the existing front-end and middle-end without modifying the high-level language or its transformations. Similarly, if a user prefers a different high-level language that can emit the same IR, they may reuse the existing middle-end and back-end. 

A common property of many IRs is the use of the static single assignment (SSA) form: every value is defined exactly once and is immutable thereafter. SSA provides an explicit def-use structure that greatly simplifies static analyses. Examples include liveness analysis, which determines whether a value will be read again later in the program and therefore must be preserved, and dependence analysis, which identifies ordering constraints between operations \cite{aho2006compilers, muchnick1997advanced}.

IRs may express semantics using value semantics or memory semantics. Under value semantics, operations consume input values and produce new values without observable side effects, following a pure SSA discipline; for example, an \texttt{add} operation takes two input values and produces a new result value. Under memory semantics, operations may instead have side effects on existing storage; for example, an \texttt{add} operation may update its first argument in place by adding the second argument to it, without producing a new result value.The coexistence of these two models allows a compiler to capture both pure functional computation and side-effecting interactions within a single IR framework.

Two complementary forms of program structure appear throughout the compilation process: dataflow and control flow \cite{aho2006compilers, muchnick1997advanced}. Dataflow expresses how values produced by one operation are consumed by others and is directly encoded by SSA def-use chains. Viewed graphically, dataflow forms a directed acyclic graph (DAG) in which incoming edges represent dependencies: an operation may execute only once all of its dataflow dependencies have produced their results. This explicit dependency structure is a key enabler for optimizations.

Control flow, by contrast, captures the allowed ordering of execution paths, such as those imposed by branches, loops, and conditionals. Control flow also forms a DAG at the basic-block (i.e. maximal straight-line sequences of operations with a single entry and exit point) level (ignoring loop back-edges for structural analysis), where edges indicate predecessors describing which blocks may transfer control to which others. Unlike dataflow dependencies, control-flow predecessors do not all need to complete for a block to become executable: it suffices that at least one predecessor transfers control along the corresponding edge. Together, dataflow and control flow describe the logical and temporal structure of a program and guide both analysis and transformation passes.

\subsubsection{MLIR as a compilation framework}

MLIR is built around a small set of structural primitives that form the basis of all intermediate representations. These primitives describe how programs are organized, how control flow is represented, and how different abstraction levels coexist.

\paragraph{Operations.} The fundamental unit of computation in MLIR is the operation. An operation may take operands, produce results, and carry attributes and types. Operations also define their own semantics and verification rules, making them the primary extensibility mechanism of MLIR. Every construct—arithmetic instructions, control-flow jumps, quantum gates, or networking actions—ultimately appears as an operation.

\paragraph{Dialects.} IRs are organized into one or more dialects, each dialect defining a collection of operations, types, and attributes. Dialects allow the compiler to mix generic operations (e.g. arithmetic or control-flow operations) with domain-specific ones (e.g. quantum operations). A dialect specifies the set of operations, types, and attributes relevant to a domain. MLIR allows multiple dialects to coexist inside the same program, enabling compilers to mix reusable generic dialects with domain-specific ones. For example, the \texttt{arith} dialect provides standard arithmetic operations, and the \texttt{cf} dialect provides control-flow constructs; both can be reused unchanged in a quantum-network compiler, while custom dialects can introduce operations specific to quantum local routines or requests routines.

\paragraph{Blocks.}
A block is a sequence of operations with an explicit list of block arguments and a terminating operation. Blocks represent straight-line code: all control flow into or out of a block is explicit in its terminator. In the Qoala compiler, these MLIR blocks later serve as the structural basis for Qoala blocks in the executable, a mapping that is made explicit during lowering and discussed in later sections.

\paragraph{Regions.} A region is a container for one or more blocks. 
In MLIR, certain operations, such as function definitions, loops, or conditionals, own one or more regions, which represent their bodies. For example, an \texttt{scf.for} operation contains a region whose blocks describe the loop body, and a \texttt{func.func} operation contains a region representing the function body. This design allows operations to capture structured control flow directly, and to nest control constructs hierarchically within the IR.

\paragraph{Modules.} A module is a top-level container that groups operations, functions, or program fragments into a single compilation unit. Modules often correspond to files or top-level programs and serve as the starting point for applying compiler passes.

Together, modules, regions, blocks, dialects, and operations form the structural backbone of MLIR and provide the flexibility required to represent hybrid classical-quantum programs that include networking operations at multiple abstraction levels.

\section{Design considerations}
\label{sec:design_considerations}

In this section we discuss the design considerations that guide the architecture of our compiler. In general, we want to re-use existing compilation strategies, but also need to address the unique challenges for compiling quantum internet programs,
as well as using features from Qoala, like the hybrid representation and deadlines. For optimization, the main metric we are interested in is the success probability of an application, i.e. the average percentage of time the application returns the expected outcome. These design considerations can be categorized in two main groups: fundamental and technological.

\subsection{Fundamental considerations}

Fundamental considerations concern the intrinsic properties of quantum internet programs and the semantic constraints that any correct compiler must respect, independent of the underlying hardware or implementation choices.

\paragraph{Program elements.}

Quantum network programs consist of four types of instructions: Classical Local (CL), Classical Communication (CC), Quantum Local (QL) and Quantum Communication (QC), see \autoref{subsec:system_model-qoala}. For purely CL and QL parts of the code, existing compilation techniques can be applied.

\paragraph{Hybrid classical-quantum code.} 

The compiler should leverage the fact that quantum internet programs (and Qoala executable files) contain both classical and quantum code. This enables mixed optimizations between the classical and quantum parts of a program.

\paragraph{Operations time heterogeneity and non-determinism.} 
\label{dc:network-time}

Network operations (i.e., classical communication and entanglement-generation requests) are significantly slower than local operations. Waiting to receive a classical message from another node, which may be tens to hundreds of kilometers away, incurs latencies on the order of milliseconds due to fiber propagation delays \cite{agrawal2002fiber}. Entanglement generation is even slower, as it relies on probabilistic protocols and classical heralding, and typically occurs in the millisecond-to-second regime in current experimental quantum networks \cite{krutyanskiy2019, pompili2021multinode}. In contrast, local quantum operations such as gates are executed on microsecond or sub-microsecond timescales across leading platforms \cite{bruzewicz2019, kjaergaard2020}, while local classical operations can be as fast as nanoseconds. Representative orders of magnitude for these operations are summarized in \autoref{appx:times}. Most of the execution time is then spent on network processes.

In addition, the execution time of network-related operations is inherently non-deterministic. Classical communication latency may vary due to network congestion, scheduling, or contention with other traffic, while entanglement generation relies on probabilistic physical processes and heralding protocols, whose success time depends on random photon loss and stochastic measurement outcomes \cite{hensen2015, pompili2021multinode}. As a result, even when average latencies are known, the time required to complete a given network operation can vary significantly between executions.

This variability has direct consequences for program execution. Even with optimizations that minimize the time qubits need to be alive in memory, a network operation may take too long to obtain meaningful results. Stored qubits are subject to decoherence, and the longer they remain idle in quantum memory, the more their quantum state degrades, reducing the fidelity of entangled states and, consequently, the overall success probability of the application.

For this reason, quantum internet programs are inherently probabilistic and are typically executed multiple times. Network-level operations such as entanglement generation may fail due to photon loss, finite detection efficiency, or missed timing constraints, and even successful executions may produce quantum states whose fidelity is insufficient for the application’s correctness requirements. As a result, a single execution of a quantum internet program does not necessarily yield a valid application outcome. Instead, applications are commonly evaluated in terms of their success probability, defined as the fraction of executions that produce the expected result. 
This execution paradigm makes retries a normal and essential part of program execution rather than an exceptional failure mode.

Within this execution model, the compiler should leverage the deadline annotations supported by Qoala to mark latency-sensitive blocks or tasks, enabling the runtime scheduler to prioritize their execution or decide when to abandon or retry parts of a program whose timely completion is critical.

\paragraph{Correctness guarantee of the compiler.} 
\label{dc:correctness} 

A compiler must at all times guarantee that the observable behavior of a program is preserved under transformation. For quantum internet programs, this implies that the ordering of communication operations prescribed by the application-level protocol must be respected. Here, we use the term protocol to refer to the application-level specification of how node-local programs exchange classical messages and request entanglement, including the expected ordering and synchronization of these operations.

In general, communication operations cannot be arbitrarily reordered, as other nodes may rely on a specific ordering to ensure correct coordination and message interpretation. However, the execution model admits limited forms of reordering that preserve protocol semantics. In particular, classical communication operations and entanglement-generation requests correspond to distinct physical mechanisms and do not impose direct semantic dependencies on one another at the application level. 
As a result, a classical communication operation may be safely reordered relative to an entanglement-generation request, provided that the relative ordering of operations within each class is preserved.

By contrast, two classical communication operations cannot in general be reordered, as doing so may violate the application-level communication structure or guarantees about message ordering and direction, as formalized for example by multi-party session types \cite{honda2016multiparty}. Similarly, two entanglement-generation requests cannot be reordered, since peer nodes may rely on a specific ordering of quantum-network operations to coordinate pair creation, resource reservation, or subsequent quantum processing.

\paragraph{Private programs in networked context.} 
\label{dc:private-programs} 

Qoala programs are part of multi-node applications \cite{vandervecht2024qoala}, but the compiler only acts individually on the program of a single node. This means that each program code must be compatible with the code of the programs that are to run on the other nodes. Especially, these programs may not be implemented and compiled by the same developer and compiler. For example, in a client-server application like BQC, a server node may already implement the server-side program and wait for clients adhering to its protocol to connect. Thus, the client program must be compatible with the protocol the server implements, specifically the correct order of communication operations. 

Currently, our compiler focuses on translation and optimizations, not error detection. Thus, it is the programmer's responsibility to make sure the client program contains the correct order of communication operations for protocol adherence. The compiler does not specifically know about the protocol; it will just optimize the program, and makes sure it does not re-order the internal ordering of communication operations, see \nameref{dc:correctness}.

\subsection{Technical considerations}

Technical considerations arise from practical aspects of executing programs on real quantum-network systems, including hardware limitations, runtime behavior, and the structure of the Qoala execution environment.

\paragraph{Limited memory lifetime.} 

Quantum memories suffer from decoherence, causing stored qubits to degrade over time. This poses a major challenge for execution on near-term hardware, where coherence times may range from sub-millisecond to several seconds depending on the platform \cite{pompili2021multinode, ruf2021quantum, krutyanskiy2023telecom}. For quantum internet programs, maximizing the overall success probability typically requires minimizing the time qubits spend idle in memory.  Consequently, the compiler must avoid introducing unnecessary delays on the quantum-critical path and should prefer schedules or transformations that shorten the time qubits need to remain in quantum memory.

To support this, the compiler can also introduce explicit deadlines on latency-sensitive blocks or tasks, enabling the Qoala runtime (especially under EDF scheduling) to prioritize operations whose timely execution is essential for maintaining memory quality.

\paragraph{Offline process.}
\label{dc:offline} 

Compilation in Qoala is performed entirely offline, prior to program submission and execution, in contrast to \cite{dahlberg2021netqasm, delledonnewehner2025qnodeos}. As a result, compiler passes are not subject to real-time constraints and may employ analyses or optimizations that are computationally expensive if they improve program quality. This stands in contrast to the Qoala runtime, which must make scheduling decisions under strict timing constraints. The compiler can therefore invest significant effort in restructuring the program, computing deadlines, or performing global optimizations, knowing that these computations do not impact the responsiveness of the running system.

\paragraph{Executable file.} 

The \texttt{.iqoala} file produced by the compiler serves as the executable artifact consumed by the Qoala runtime. Since this file is generated offline, its size is not a limiting factor: the compiler may embed additional metadata, annotations, or precomputed analyses if they help the runtime make better scheduling or resource-allocation decisions. Shifting work from the runtime to the compiler is especially valuable because runtime computation is the scarce resource (Qoala must react to network schedules and hardware timing constraints) whereas compile-time computation is effectively unbounded, see \nameref{dc:offline}. Accordingly, the \texttt{.iqoala} file may, and often should, include any metadata that reduces runtime workload or improves execution quality.

\paragraph{Linear execution model.}
\label{dc:linear-execution}

Both the CPS and QPS in Qoala are currently assumed to be strictly single-threaded: at any time, each subsystem can execute at most one task. The execution model is therefore linear rather than dispatcher-based, and no intra-processor concurrency is available beyond what is expressed in the task graph. A direct consequence is that network-related operations are effectively blocking at the level of task execution. 
While the QPS is executing an entanglement-generation request, no other quantum task may run. Classical message reception, however, occurs asynchronously in the background and does not block the CPS; instead, the arrival of a message makes the corresponding communication task eligible for execution. When such a communication task is scheduled, it may block until the required message is available, but while messages are in transit the scheduler may execute other CPS tasks. Thus, transformations must avoid increasing blocking durations, must respect that long-running quantum-communication tasks stall all local quantum progress, and must exploit task-level parallelism rather than relying on intra-processor multithreading.

\paragraph{Target specific optimizations.} 

The compiler should be able to exploit information about the concrete hardware on which a program will run. Qoala exposes such information through its Exposed Hardware Interface (EHI) \cite{vandervecht2024qoala}, enabling the compiler to tailor certain optimizations to device capabilities, performance characteristics, or architectural constraints. This may affect both which optimizations are applied and how they are instantiated.

\paragraph{Near-term constraints vs. long-term scalability.}
\label{dc:short-vs-long-view}

Compiler optimizations are typically developed and evaluated on relatively small programs that are tractable on today’s quantum-network hardware or in classical simulation. This is primarily because current experimental quantum networks support only a limited number of nodes and qubits, and because detailed network-level simulation of quantum communication, noise, and scheduling can be computationally expensive \cite{coopmans2021netsquid}. As a result, both experimental validation and high-fidelity simulation are currently feasible only at modest scales.

Nevertheless, quantum internet applications are expected to grow substantially in scale and complexity as hardware matures, driven by improvements in qubit coherence times, network connectivity, and entanglement distribution capabilities \cite{wehner2018quantuminternet}. The compiler therefore needs to be designed with a long-term perspective: optimizations should generalize to larger, more capable networks rather than being tailored solely to current toy workloads.

At the same time, the compiler must remain compatible with the constraints of present-day architectures. For example, current control-plane and runtime designs may restrict each program instance to issuing only a single outstanding quantum-network request at a time \cite{beauchamp2025modular, gauthier2026arqon}. Balancing forward-looking design with the realities of current hardware is essential for building a compiler infrastructure that remains useful as quantum networks evolve.

\section{Architecture}
\label{sec:architecture}

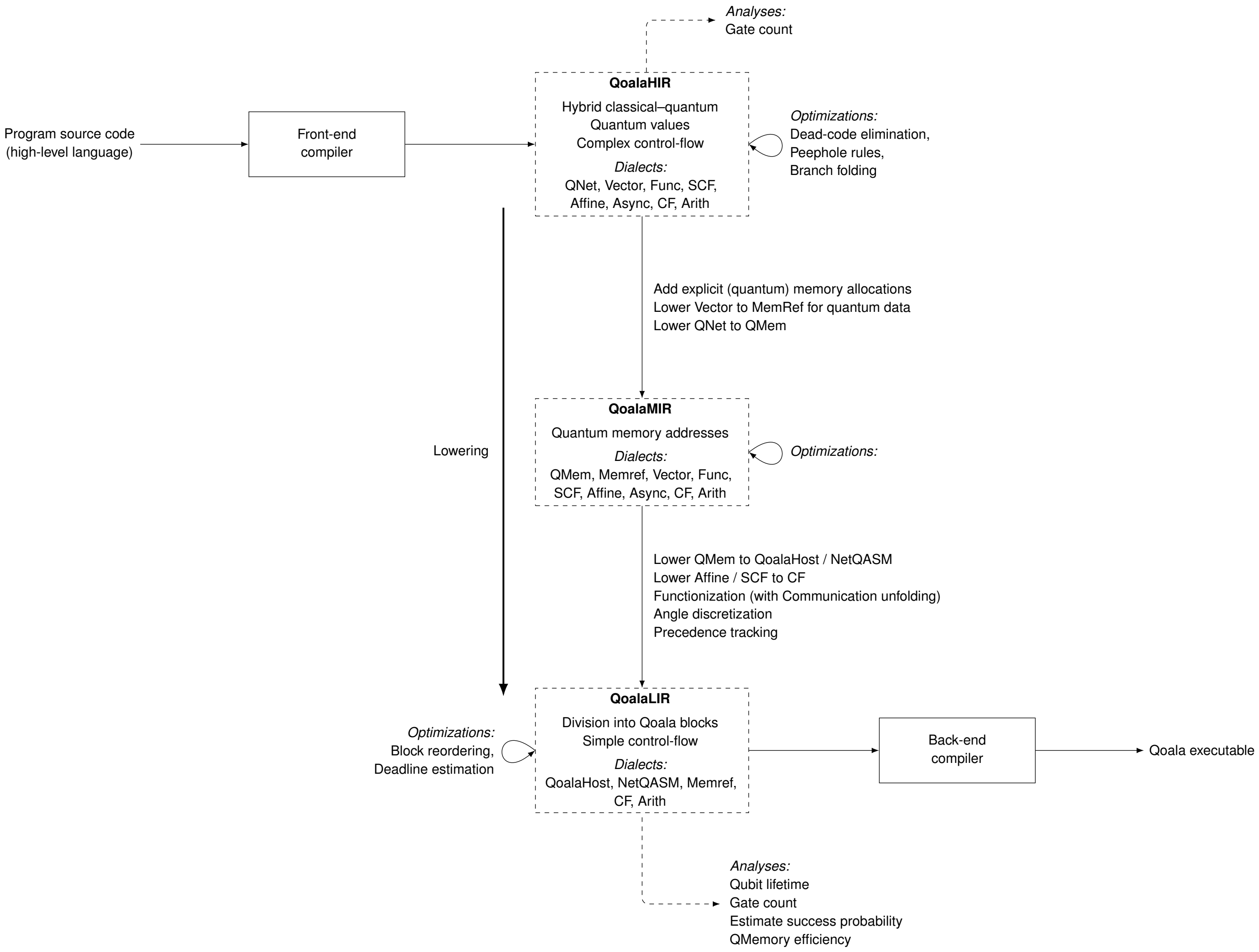
\begin{figure*}
    \centering
    \resizebox{\textwidth}{!}{%
        \begin{tikzpicture}[
          >=Latex,
          font=\sffamily,
          box/.style={draw, minimum width=3.6cm, minimum height=1.5cm,
                      align=center},
          qbox/.style={box, dashed}
        ]
    
        % Nodes
        \node[align=center] (src) {Program source code\\(high-level language)};
        
        \node[box, right=2.5cm of src] (front) {Front-end\\compiler};
        
        \node[qbox, right=3cm of front] (hir) {%
            \begin{minipage}{4.6cm}\centering
            \textbf{QoalaHIR}\\[0.4em]
            Hybrid classical--quantum\\
            Quantum values\\
            Complex control-flow\\[0.4em]
            \textit{Dialects:}\\
            QNet, Vector, Func, SCF,\\
            Affine, Async, CF, Arith
            \end{minipage}
        };
        
        \node[qbox, below=4.2cm of hir] (mir) {%
            \begin{minipage}{4.6cm}\centering
            \textbf{QoalaMIR}\\[0.4em]
            Quantum memory addresses\\[0.4em]
            \textit{Dialects:}\\
            QMem, Memref, Vector, Func,\\
            SCF, Affine, Async, CF, Arith
            \end{minipage}
        };
        
        \node[qbox, below=4.2cm of mir] (lir) {%
            \begin{minipage}{4.6cm}\centering
            \textbf{QoalaLIR}\\[0.4em]
            Division into Qoala blocks\\
            Simple control-flow\\[0.4em]
            \textit{Dialects:}\\
            QoalaHost, NetQASM, Memref,\\
            CF, Arith
            \end{minipage}
        };
        
        \node[box, right=3cm of lir] (back) {Back-end\\compiler};
        
        \node[align=center, right=2.5cm of back] (exe) {Qoala executable};
        
        % Main arrows
        \draw[->] (src) -- (front);
        \draw[->] (front) -- (hir);

        % HIR -> MIR with lowering steps
        \draw[->] (hir) -- node[right=4pt, align=left] {%
            Add explicit (quantum) memory allocations\\
            Lower Vector to MemRef for quantum data\\
            Lower QNet to QMem} (mir);
        
        % MIR -> LIR with lowering steps
        \draw[->] (mir) -- node[right=4pt, align=left] {%
            Lower QMem to QoalaHost / NetQASM\\
            Lower Affine / SCF to CF\\
            Functionization (with Communication unfolding)\\
            Angle discretization\\
            Precedence tracking} (lir);
        
        \draw[->] (lir) -- (back);
        \draw[->] (back) -- (exe);
        
        % Lowering arrow on the left
        \coordinate (ltop) at ($(hir.south)+(-3.2,0.2)$); 
        \coordinate (lbot) at ($(lir.north)+(-3.2,-0.2)$);
        \draw[very thick,->] (ltop) -- (lbot);
        \node[left=6pt] at ($(ltop)!0.5!(lbot)$) {Lowering};
        
        % Optimization loops
        \draw[->] (hir.east)
          .. controls +(1,0.8) and +(1,-0.8) .. (hir.east)
          node[midway, right=2pt, align=left] {\textit{Optimizations:}\\
            Dead-code elimination,\\
            Peephole rules,\\
            Branch folding};
        
        \draw[->] (mir.east)
          .. controls +(1,0.8) and +(1,-0.8) .. (mir.east)
          node[midway, right=2pt, align=left] {\textit{Optimizations:}};
        
        \draw[->] (lir.west)
          .. controls +(-1,0.8) and +(-1,-0.8) .. (lir.west)
          node[midway, left=2pt, align=right] {\textit{Optimizations:}\\
            Block reordering,\\
            Deadline estimation};

        % Static analysis
        \draw[dashed,->,rounded corners]
        ($(hir.north)+(0.1,0)$)
            |- ++(1.6,1.2)
        node[pos=1, right=0.1cm, align=left] {%
            \textit{Analyses:}\\
            Gate count};

        \draw[dashed,->,rounded corners]
        ($(lir.south)+(0,-0.1)$)
            |- ++(1.8,-2.0)
        node[pos=1, right=0.1cm, align=left] {%
            \textit{Analyses:}\\
            Qubit lifetime\\
            Gate count\\
            Estimate success probability\\
            QMemory efficiency};
    
        \end{tikzpicture}
    }
    \caption{Overview of the Qoala compiler architecture. A high-level program is first processed by the front-end compiler, which produces a QoalaHIR program. QoalaHIR supports hybrid classical–quantum constructs, quantum values, and complex control flow. At this level, the compiler performs HIR-level optimizations (dead-code elimination, peephole rules, branch folding) and HIR-level static analyses (gate counting). During lowering from HIR to MIR, the compiler introduces explicit quantum-memory allocations and rewrites quantum-value operations into memory-based forms. QoalaMIR separates CPS and QPS code and represents quantum data through explicit memory addresses. MIR-level optimizations (e.g., communication unfolding) are applied here. Lowering from MIR to LIR performs functionization, angle discretization, precedence tracking and conversion of memory-level quantum operations into QoalaHost and NetQASM operations. QoalaLIR organizes the program into Qoala blocks with simplified control flow and prepares it for back-end code generation. At this level, LIR-specific optimizations (block reordering, deadline estimation) and LIR-level static analyses (qubit-lifetime estimation, fidelity estimation, quantum-memory efficiency) are performed. Finally, the back-end compiler translates the QoalaLIR program into the executable \texttt{.iqoala} representation.}
    \label{fig:qoala-compiler-architecture}
\end{figure*}

The goal of this section is to describe the internal structure of our compiler and the intermediate representations (IRs) that enable optimizations and translation to Qoala programs. Our compiler follows a multi-level design in which a high-level hybrid classical-quantum program is progressively lowered through a sequence of increasingly concrete IRs, each tailored to a different stage of analysis or transformation. At the top of the pipeline, the front-end converts a Python-based hybrid program into a high-level representation with value semantics suitable for global optimizations. Subsequent IRs introduce memory semantics, explicit quantum memory management, block structure, and ultimately the constructs required by the Qoala execution model. The back-end then translates the lowest-level IR into the final \texttt{.iqoala} executable format. \autoref{fig:qoala-compiler-architecture} provides an overview of this architecture.

\subsection{Front-end}

\begin{figure*}
    \centering
    \resizebox{\textwidth}{!}{%
    \begin{tikzpicture}[
      node distance=2.4cm,
      >=stealth,
      font=\sffamily,
      block/.style={
        rectangle,
        draw,
        minimum width=3cm,
        minimum height=1.1cm,
        align=center
      },
      grayblock/.style={
        rectangle,
        draw,
        fill=gray!20,
        minimum width=3cm,
        minimum height=1.1cm,
        align=center
      }
    ]
    
    % Nodes
    \node (pycode) {Python Code};

    \node[block, right=1.6cm of pycode] (interp) {Python\\interpreter};
    \node[block, right=of interp] (ast) {Internal\\structure\\(AST)};
    \node[block, right=of ast] (hir) {Translation\\to Qoala\\HIR};

    \node[right=1.6cm of hir] (asm) {QoalaHIR program};

    % Embedded checks below the corresponding stages
    \node[below=1.6cm of interp, align=center] (syn)
        {Syntactic checks\\(Python interpreter\\+ SDK constructors)};
    \node[below=1.6cm of hir, align=center] (sem)
        {Semantic checks\\(performed during\\HIR emission)};

    % Horizontal arrows
    \draw[->] (pycode) -- (interp);
    \draw[->] (interp) -- node[above]{Parsing} (ast);
    \draw[->] (ast) -- node[above]{Translation} (hir);
    \draw[->] (hir) -- (asm);

    % Dashed connectors: the checks are embedded in those stages,
    % not run as a separate pass.
    \draw[dashed, ->] (interp) -- (syn);
    \draw[dashed, ->] (hir) -- (sem);

    \end{tikzpicture}
    }
    \caption{Structure of the Python front-end. Python code is interpreted to construct an internal representation of the program, and is then translated into QoalaHIR. There are no standalone analysis passes: syntactic well-formedness is enforced by the Python interpreter itself together with the SDK's type-aware constructors, and quantum-specific semantic checks are interleaved with HIR construction (dashed arrows). Errors in either category surface as Python exceptions during \texttt{compile()}.}
    \label{fig:frontend}
\end{figure*}
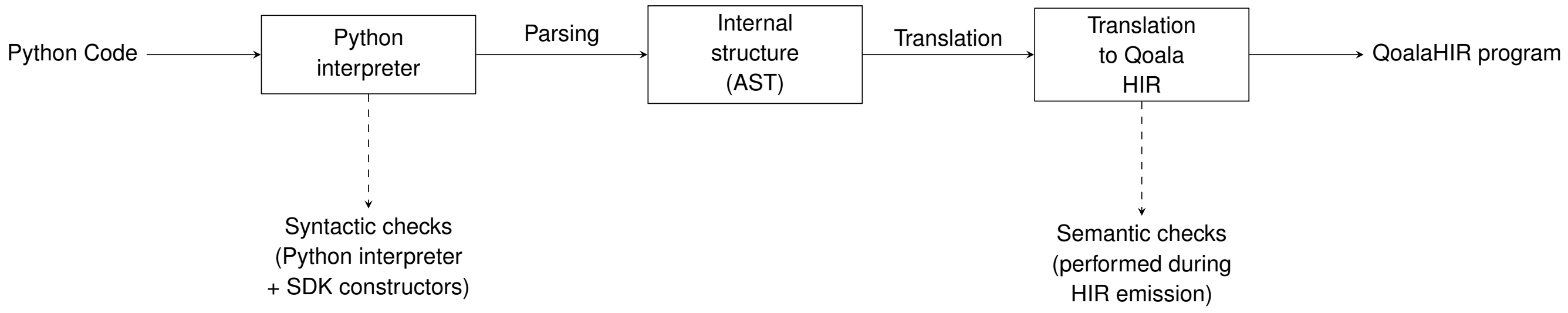

The overall structure of the front-end is shown in \autoref{fig:frontend}.

The front-end of our compiler is implemented as a Python-based SDK that allows developers to express quantum-internet program logic using standard Python syntax. Rather than building a standalone parser for a custom language, we leverage the Python interpreter to obtain the program structure: the frontend executes the user’s Python code only for the purpose of constructing an internal representation of the program, not for executing its semantics. This execution produces an Abstract Syntax Tree (AST, which is a structured, language-level representation of the program) structure that records the hybrid classical–quantum control flow and the sequence of high-level operations.

There is no separate syntactic or semantic-analysis pass in the frontend; both forms of validation are embedded in the recording machinery itself. Syntactic well-formedness is delegated to the host language: any malformed Python is rejected by the interpreter before recording begins, and the SDK's type-aware constructors enforce the additional shape constraints of a Qoala program (e.g.\ \texttt{Entangle("Bob")} raises if no \texttt{Remote("Bob")} was declared earlier in the same program, and the numeric-type wrappers reject mismatched operands). Semantic checks, that quantum-specific invariants hold, happen incrementally as the AST is walked to emit QoalaHIR: type-mismatched yields out of a branching region, missing return paths, and similar conditions are detected at HIR-construction time and reported as Python exceptions. By the time recording finishes, the internal representation has therefore already been validated, and is translated into QoalaHIR, our high-level MLIR-based intermediate representation that serves as the entry point to the compiler's optimization and lowering pipeline, without a distinct validation step in between.

A list of all available functions, types and methods is given in \autoref{subapx:front-ops}. The running \texttt{teleport} example, used throughout this section and previewed in iQoala form in \autoref{subsubsec:system_model-qoala_program}, is shown in \autoref{fig:frontend-examples-decorator}. The SDK also exposes an equivalent class-based style (\texttt{QoalaProgramBase} with a \texttt{main} method); we use the decorator form throughout the paper.

\begin{figure}
    \centering
    \begin{pythoncode}
from euqalyptus import QoalaProgram
from euqalyptus.operations import Remote
from euqalyptus.types.quantum import LocalQubit, Entangle
from euqalyptus.operations.communication import send_int, recv_int

@QoalaProgram
def teleport():
    bob = Remote("Bob")
    q_local = LocalQubit()
    q_ent = Entangle("Bob")
    q_local.cnot(q_ent)
    q_local.H()
    m_local = q_local.measure()
    m_ent = q_ent.measure()
    send_int(bob, m_local)
    send_int(bob, m_ent)
    result = recv_int(bob)

if __name__ == "__main__":
    _, module = teleport.compile(singular_comm_ops=True)
    print(str(module))
    \end{pythoncode}
    \caption{The running \texttt{teleport} example expressed via the \texttt{@QoalaProgram} decorator. The program declares the remote node \texttt{Bob}, allocates a local qubit and an EPR pair shared with \texttt{Bob}, performs a Bell-state measurement (\texttt{cnot} then \texttt{H}, then measure both qubits), sends the two correction bits to \texttt{Bob} over the classical channel, and waits for an acknowledgement. The frontend interprets this Python program to build an internal representation, validates it syntactically and semantically, and lowers it to QoalaHIR (\autoref{fig:hir-example-teleport}).}
    \label{fig:frontend-examples-decorator}
\end{figure}

\subsection{Qoala High Intermediate Representation}

QoalaHIR (or simply HIR) is the highest-level intermediate representation in the Qoala compilation pipeline and is the closest in structure to the user’s original program. It preserves the full richness of hybrid quantum–classical computation: classical control flow, classical data manipulation, and quantum operations may be freely mixed and interleaved. At this level, quantum data is treated abstractly through quantum values. These values have no explicit storage location—quantum memory is not yet modeled, and are instead manipulated as pure SSA values within the IR. The responsibility of mapping these values to concrete quantum-memory addresses is deferred to lower IR levels.

Quantum operations in QoalaHIR are expressed using the QNet dialect, which provides an abstract, platform-independent description of local quantum gates, measurements, and quantum-network operations. QoalaHIR also incorporates standard MLIR dialects for classical computation and control flow. The full list of operations supported in QoalaHIR is provided in \autoref{subapx:hir-ops}.

At this level of abstraction, the compiler performs transformations that leverage value semantics such as dead-code elimination, peephole rules, and branch folding, and runs static analyses such as gate counting, before lowering the program to QoalaMIR.

The QoalaHIR form of the running \texttt{teleport} example is shown in \autoref{fig:hir-example-teleport}.

\begin{figure}
    \centering
    \begin{hircode}
module {
  qnet.remote @Bob
  qnet.func @teleport() {
    %0 = qnet.new_qubit : !qnet.qubit
    %1 = qnet.eprs {remote = @Bob} : !qnet.qubit
    %qout0, %qout1 = qnet.cnot %0, %1
                       : !qnet.qubit, !qnet.qubit
    %2 = qnet.hadamard %qout0 : !qnet.qubit
    %3 = qnet.measure %2 : i1
    %4 = qnet.measure %qout1 : i1
    %5 = arith.extui %3 : i1 to i32
    qnet.send_int %5 {remote = @Bob} : i32
    %6 = arith.extui %4 : i1 to i32
    qnet.send_int %6 {remote = @Bob} : i32
    %7 = qnet.recv_int {remote = @Bob} : i32
    qnet.return
  }
}
    \end{hircode}

    \caption{QoalaHIR form of the running \texttt{teleport} example, generated by the front-end from \autoref{fig:frontend-examples-decorator}. Quantum data appears as pure SSA values of type \texttt{!qnet.qubit}: \texttt{qnet.new\_qubit} and \texttt{qnet.eprs} produce qubit values, \texttt{qnet.cnot} consumes two qubit values and produces two new ones, and \texttt{qnet.measure} consumes a qubit value and produces a classical \texttt{i1}. The remote node \texttt{Bob} is referenced symbolically via \texttt{qnet.remote @Bob}. The two \texttt{arith.extui} ops on \texttt{\%3} and \texttt{\%4} are not written by the user: the front-end automatically widens the \texttt{i1} measurement results to the \texttt{i32} expected by the \texttt{qnet.send\_int} signature, and analogous casts (\texttt{i32} to \texttt{f32}, etc.) are inserted whenever a send/receive operand mismatches the canonical type.}
    \label{fig:hir-example-teleport}
\end{figure}

\subsubsection{Optimization passes}

\paragraph{Quantum dead code elimination.}
\label{subsubsec:qdce}

At the QoalaHIR level, quantum data is represented as SSA values, which makes it natural to define liveness in terms of def-use chains. Our quantum dead code elimination (QDCE) pass removes quantum operations whose effects cannot influence any classically observable behavior of the program. Removing side-effect-free quantum operations whose results go unused follows directly from SSA value semantics, as already noted for QIRO~\cite{ittah2022qiro}, and concurrent work detects measurements whose outcomes the host program never uses~\cite{chen2026deadmeasurement}. What is specific to our setting is that remote entanglement operations are always kept, so that the protocol structure across nodes is preserved, and that sending a measurement outcome to another node counts as an observable use. Intuitively, a qubit value (whether locally allocated or received from a remote node) and the operations that produce it are considered live if and only if:
\begin{enumerate}
    \item its value, or a descendant in the def-use chain, reaches a measurement whose classical outcome is consumed by the classical program (for example, used in control flow, stored, or sent to another node), or
    \item it is an output of an operation that also produces another value satisfying the previous condition (e.g., the control qubit of a two-qubit gate whose state is later measured).
\end{enumerate}
Otherwise, the qubit state and all upstream operations on it are dead and can be eliminated.

By default, the QDCE pass treats all measurement operations as liveness roots. That is, any quantum computation that can reach a measurement is conservatively preserved, regardless of whether the resulting classical bit is ever used by the classical program. This choice is always correct but may over-approximate liveness in programs where measurement outcomes are produced but ignored. In other words, the default mode only removes quantum operations that cannot reach any measurement (e.g., gates applied to a qubit that is never measured); it does not look at how measurement outcomes are used, and it never removes classical operations.

Optionally, the compiler can enable a refined, classical awareness notion of liveness. When this option is active, a measurement is considered a liveness root if and only if its classical result is observably consumed by the classical program. Observable consumption includes, for example, cases where the measurement result:
(i) reaches a function return,
(ii) is used as a condition in classical control flow (e.g., branches or loops), or
(iii) is sent to another node via classical communication.

Under this refined definition, quantum operations that only influence measurements whose results are never observed may be eliminated safely. This optimization preserves program semantics while enabling more aggressive dead-code elimination in hybrid programs.

In broad terms, the pass's behavior decomposes into three policy cases: (i) fully unused local qubits — their allocation, gates, and any constant operands are removed; (ii) unmeasured EPR pairs — the \texttt{qnet.eprs} operation is preserved as part of the protocol specification across nodes (see \nameref{dc:correctness}), but purely local gates on the entangled qubit are removed; (iii) partially observed entangled subsystems — operations that can influence the measured subsystem (including two-qubit gates that generate entanglement) are preserved, while operations on unmeasured subsystems past the last point at which they can affect any measurement are eliminated. In HIR's value semantics, the SSA result of each quantum op is the new state of the qubit; if that result is not consumed on any path to a measurement, removing the op cannot affect any observable, regardless of whether the qubit is entangled with another and regardless of whether the entanglement is local (a local \texttt{qnet.cnot} between two locally initialized qubits) or remote (via \texttt{qnet.eprs}). In our analysis and transformations, we conservatively treat any multi-qubit quantum gate as potentially generating entanglement between its operands. In particular, we do not track quantum values or superposition information and therefore cannot, in general, determine whether a given two-qubit gate actually produces an entangled state (e.g., when the control qubit is in a computational basis state). This conservative assumption ensures correctness of the analysis at the cost of potentially over-approximating entanglement, which is sufficient for the purposes of dependency tracking and optimization in this work.

A formal definition of quantum liveness, worked-out examples for each of the three cases above, and the elimination algorithm are provided in \autoref{appx:qdce}.

\paragraph{Peephole rules.}

Peephole optimizations remove small, locally redundant patterns in the IR. In QoalaHIR, these optimizations are especially effective because quantum operations follow value semantics: every quantum gate produces a fresh SSA value, allowing the compiler to analyze short sequences of operations in isolation without affecting global program structure.

We implement five families of peephole rules:
\begin{itemize}
    \item \textbf{Hermitian cancellation.}  
    Many quantum operations are Hermitian and self-inverse (e.g. Pauli gates, Hadamard, CNOT when applied symmetrically). Whenever two identical Hermitian gates act consecutively on the same operand, the pair is removed since it has no net effect on the quantum state:
    \[
        U^\dagger = U \quad\Rightarrow\quad U(U(|\psi\rangle)) = |\psi\rangle.
    \]

    \item \textbf{Pauli-to-rotation conversion.}  
    Single-qubit Pauli gates ($X$, $Y$, and $Z$) are rewritten as their equivalent $\pi$-rotation forms (e.g.\ $X \equiv R_X(\pi)$). This canonicalization reduces the number of distinct quantum gate forms in the IR and enables subsequent rotation-based peephole optimizations to operate uniformly.

    \item \textbf{Rotation merging.}  
    Consecutive rotations around the same axis, including controlled rotations, can be algebraically merged into a single rotation whose angle is the sum of the individual angles. For example,
    \[
        R_X(\alpha) \, R_X(\beta) \;\equiv\; R_X(\alpha+\beta),
    \]
    and similarly for $R_Y$ and $R_Z$ gates. The pass detects such patterns and replaces them with a single combined rotation, reducing gate count while preserving semantics.

    \item \textbf{Elimination of full-turn rotation.}  
    Rotation gates whose angle is an integer multiple of $2\pi$ have no observable effect on the quantum state and are therefore removed. Because angles are represented using floating-point values at this stage, the pass applies a configurable tolerance to determine whether an angle is sufficiently close to a multiple of $2\pi$.

    \item \textbf{Angle normalization.}  
    All rotation angles are normalized to a canonical interval $(-\pi, \pi]$. This normalization improves the effectiveness of other peephole rules, such as rotation merging and trivial rotation elimination, and reduces numerical variability without changing program semantics.
\end{itemize}

These rewrites are applied greedily and locally, but because HIR uses pure value semantics, they remain globally sound: the compiler ensures that optimizing one subsequence cannot interfere with dataflow elsewhere in the program.

\subsubsection{Analysis passes}

\paragraph{Gate count.}

Gate counting is a lightweight static analysis performed on QoalaHIR to estimate the number of quantum operations executed by the program. Because HIR uses value semantics and expresses quantum operations explicitly through QNet instructions, gate counting reduces to a linear scan over the IR: for each operation that corresponds to a quantum gate (e.g., single-qubit rotations, Clifford gates, two-qubit entangling gates), the analysis increments a running tally. Measurements and classical operations are ignored.

This analysis provides a simple metric for users and developers to understand the quantum-resource footprint of a program. Gate counts could also guide optimization passes such as peephole rules or branch folding in future work.

Since HIR is purely functional with no side effects on quantum memory, the analysis requires no aliasing or dependence reasoning; each quantum gate appears once and contributes deterministically to the count. This makes gate counting extremely inexpensive and suitable for repeated use throughout early compiler passes.

\subsection{Qoala Medium Intermediate Representation.}

QoalaMIR (or simply MIR) represents the first level at which quantum data is tied to concrete storage. Unlike QoalaHIR, where quantum values are abstract SSA values, MIR assigns every quantum value an explicit quantum-memory location. Quantum operations therefore become side-effecting functions operating on integer-encoded memory addresses rather than pure value-transforming operations. This shift from value semantics to memory semantics prepares the program for later stages where concrete hardware constraints must be respected.

All quantum-network–specific operations in MIR are expressed using the QMem dialect, which serves as the memory-semantics counterpart to QNet. Classical communication operations map directly from HIR to MIR. Quantum operations no longer produce new quantum SSA values: instead, they take a memory location as input and write their effects in place. Two operations remain that yield a classical bit, \texttt{qmem.measure} and \texttt{qmem.eprs\_measure}; the latter measures the local half of a freshly generated EPR pair as part of the same operation.

In the current MIR design, the IR does not distinguish between communication qubits (i.e., qubits used to hold entangled states generated via the network) and general-purpose memory qubits used for local computation. This choice reflects the fact that distinctions between communication qubits and general-purpose memory qubits mainly influence backend concerns such as physical qubit allocation, routing, and hardware-specific scheduling, rather than the high-level dependency structure represented in the MIR. Future versions of MIR may choose to introduce separate qubit classes if doing so enables additional optimizations at the MIR level.

A complete list of QMem operations and their semantics is provided in \autoref{subapx:mir-ops}. The QoalaMIR form of the running \texttt{teleport} example is shown in \autoref{fig:mir-example-teleport}.

\begin{figure}
    \centering
    \begin{mircode}
module {
  qmem.remote @Bob
  qmem.func @teleport() {
    %0 = qmem.qalloc : i32
    qmem.init %0
    %1 = qmem.qalloc : i32
    qmem.eprs %1 {remote = @Bob}
    qmem.cnot %0, %1
    qmem.hadamard %0
    %2 = qmem.measure %0 : i1
    %3 = qmem.measure %1 : i1
    %4 = arith.extui %2 : i1 to i32
    qmem.send_int %4 {remote = @Bob} : i32
    %5 = arith.extui %3 : i1 to i32
    qmem.send_int %5 {remote = @Bob} : i32
    %6 = qmem.recv_int {remote = @Bob} : i32
    qmem.return
  }
}
    \end{mircode}

    \caption{QoalaMIR form of the running \texttt{teleport} example, obtained by lowering \autoref{fig:hir-example-teleport}. Each \texttt{!qnet.qubit} SSA value has been replaced by an explicit \texttt{i32} quantum-memory pointer produced by \texttt{qmem.qalloc} and initialized either by \texttt{qmem.init} (for local allocations) or by \texttt{qmem.eprs} (for entangled qubits, which are initialized through entanglement generation rather than explicit reset). Quantum gates such as \texttt{qmem.cnot} and \texttt{qmem.hadamard} are now side-effecting operations on these pointers and produce no SSA result; only \texttt{qmem.measure} still yields a classical \texttt{i1}.}
    \label{fig:mir-example-teleport}
\end{figure}

\subsection{Qoala Low Intermediate Representation.}

QoalaLIR (LIR) is the lowest-level intermediate representation in our compiler and the first one whose structure directly mirrors the \texttt{.iqoala} executable format described in the Qoala programming model (see \autoref{subsec:system_model-qoala}). The transition from MIR to LIR makes two aspects explicit: (i) the separation between CPS-level and QPS-level executions, and (ii) the division of the classical program into Qoala blocks whose semantics correspond to the CL, CC, QL, and QC block types used by the runtime, see \autoref{subsubsec:system_model-qoala_program}.

% All quantum instructions intended for execution on the QPS are extracted into separate MLIR functions in the \texttt{netqasm} dialect. 
All quantum instructions intended for execution on the QPS are extracted into separate MLIR functions in the \texttt{netqasm} dialect. These functions may reference remote nodes declared using the \texttt{qremote} dialect when performing network operations such as entanglement generation. These functions reside in dedicated MLIR regions and contain only NetQASM-compatible operations such as \texttt{netqasm.qalloc}, \texttt{netqasm.init}, \texttt{netqasm.measure}, and (for request routines) \texttt{netqasm.eprs}. During translation, each such function is mapped one-to-one to either a local routine or a request routine in the final \texttt{.iqoala} program, depending on whether it is a \texttt{netqasm.local\_routine} or a \texttt{netqasm.request\_routine}.

In addition to the \texttt{netqasm} and \texttt{qoalahost} dialects, QoalaLIR also introduces the \texttt{qremote} dialect, which is used exclusively to declare remote nodes that participate in quantum or classical communication. Operations in the \texttt{qremote} dialect are purely declarative: they introduce symbolic identifiers for remote peers (e.g.\ \texttt{@Alice}) that
are referenced by entanglement-generation and communication instructions, but they do not correspond to executable code on either the CPS or QPS.

In addition, LIR makes explicit the binding between remote peers and the integer socket identifiers used by \texttt{send\_cmsg} and \texttt{recv\_msg} instructions in \texttt{.iqoala} (see the meta section in \autoref{fig:meta-section}). Concretely, the \texttt{qoalahost} dialect includes declarative operations (\texttt{qoalahost.remote\_id\_ref}) that represents a runtime-assigned socket identifier for a given remote node.

The QoalaLIR form of the running \texttt{teleport} example is shown in \autoref{fig:lir-example-teleport}.

\begin{figure*}
    \centering
    \begin{lircode}
module {
  qremote.remote @Bob
  netqasm.local_routine private @__qoala_convert_float_angle(f32) -> (i32, i32)
  netqasm.local_routine @__qoala_wrapper0() -> i32 {
    %0 = netqasm.qalloc : i32
    netqasm.init %0
    netqasm.return %0 : i32
  }
  netqasm.request_routine @__qoala_wrapper1() -> i32 {
    %0 = netqasm.qalloc : i32
    netqasm.eprs %0 {remote = @Bob}
    netqasm.return %0 : i32
  }
  netqasm.local_routine @__qoala_wrapper2(%arg0: i32, %arg1: i32) -> (i1, i1) {
    netqasm.cnot %arg0, %arg1
    netqasm.hadamard %arg0
    %0 = netqasm.measure %arg0 : i1
    %1 = netqasm.measure %arg1 : i1
    netqasm.return %0, %1 : i1, i1
  }
  qoalahost.main_func @teleport() {
    qoalahost.blk_meta {block_id = "block_0", deadlines = {}, dependencies = [], predecessors = [], prev_comm = "", prev_ent = ""}
    qoalahost.remote_id_ref {classical = true, quantum = true, remote = @Bob}
    qoalahost.nop_term
  ^bb1:
    qoalahost.blk_meta {block_id = "block_1", deadlines = {}, dependencies = [], predecessors = [], prev_comm = "", prev_ent = ""}
    %0 = qoalahost.call @__qoala_wrapper0() : () -> i32
  ^bb2:
    qoalahost.blk_meta {block_id = "block_2", deadlines = {}, dependencies = [], predecessors = [], prev_comm = "", prev_ent = ""}
    %1 = qoalahost.call @__qoala_wrapper1() : () -> i32
  ^bb3:
    qoalahost.blk_meta {block_id = "block_3", deadlines = {}, dependencies = ["block_1", "block_2"], predecessors = [], prev_comm = "", prev_ent = ""}
    %2, %3 = qoalahost.call @__qoala_wrapper2(%0, %1) : (i32, i32) -> (i1, i1)
  ^bb4:
    qoalahost.blk_meta {block_id = "block_4", deadlines = {}, dependencies = ["block_0", "block_3"], predecessors = [], prev_comm = "", prev_ent = ""}
    %4 = arith.extui %2 : i1 to i32
    qoalahost.send_int %4 {remote = @Bob} : i32
    %5 = arith.extui %3 : i1 to i32
    qoalahost.send_int %5 {remote = @Bob} : i32
    qoalahost.nop_term
  ^bb5:
    qoalahost.blk_meta {block_id = "block_5", deadlines = {}, dependencies = ["block_0"], predecessors = [], prev_comm = "block_4", prev_ent = ""}
    %6 = qoalahost.recv_int {remote = @Bob} : i32
  ^bb6:
    qoalahost.blk_meta {block_id = "block_6", deadlines = {}, dependencies = [], predecessors = [], prev_comm = "", prev_ent = ""}
    qoalahost.return
  }
}
    \end{lircode}
    \caption{QoalaLIR form of the running \texttt{teleport} example, obtained by lowering \autoref{fig:mir-example-teleport}. Quantum work is split into three NetQASM routines (local-qubit init, EPR request, Bell-state measurement); the classical body lives in \texttt{qoalahost.main\_func} as seven blocks corresponding to the iQoala block types (CL, QL, QC, QL, CL, CC, CL). This module maps one-to-one onto the \texttt{.iqoala} previewed in \autoref{subsubsec:system_model-qoala_program} (full source in \autoref{apx:running-example}).}
    \label{fig:lir-example-teleport}
\end{figure*}

For classical instructions intended for execution on the CPS,, LIR introduces the \texttt{qoalahost} dialect, where the top-level program is structured as a sequence of MLIR basic blocks. Each basic block corresponds exactly to a single Qoala block in the generated \texttt{.iqoala} file—this one-to-one mapping is enforced by construction during the MIR→LIR lowering pass. The ordering and structure of these blocks follow the semantics of Qoala’s block types (CL, CC, QL, QC), ensuring that the final program respects the single-threaded execution constraints of CPS and QPS and the blocking behavior of communication and network requests.

Every block in the \texttt{qoalahost.main\_func} begins with a \texttt{qoalahost.blk\_meta} operation. These metadata fields are inserted during lowering from MIR (see \autoref{sec:lowering-mir-to-lir}) and encode the exact constraints that the Qoala runtime relies on for scheduling:
\begin{itemize}
    \item \texttt{dependencies}: dataflow and memory-ordering constraints, ensuring that side-effecting operations are executed in program order,
    \item \texttt{predecessors}: control-flow constraints between blocks,
    \item \texttt{prev\_ent}: the most recent entanglement-generating block (for QC semantics),
    \item \texttt{prev\_comm}: the most recent classical-communication block (for CC semantics),
    \item \texttt{deadlines}: optional timing constraints used by deadline-based scheduling.
\end{itemize}

These metadata fields allow LIR to faithfully encode Qoala block semantics, while giving the compiler enough structural information for LIR-level optimizations such as block reordering and deadline estimation. Because the block layout in LIR already matches the block layout of \texttt{.iqoala}, the final back-end translation becomes a mostly mechanical process.

\subsubsection{Optimization passes}

\paragraph{Block re-ordering.}

One of the key optimizations performed at the LIR level is block reordering, which seeks to reduce the total time that qubits remain allocated during program execution.  Because long qubit lifetimes lead to decoherence and reduce end-to-end fidelity, minimizing qubit lifespan is a direct proxy for improving physical success probability. LIR provides exactly the structural information needed for this optimization: each block exposes its type (CL, CC, QL, QC), its dependencies, and its causal constraints through the metadata fields \texttt{dependencies}, \texttt{predecessors}, \texttt{prev\_ent}, and \texttt{prev\_comm}. Together, these constraints induce a partial order over blocks, which we refer to as the block dependency DAG. In general, this DAG leaves many blocks unordered, creating opportunities for beneficial permutations.

The block-reordering pass formalizes this as a mixed-integer linear programming (MILP) problem; similar MILP-based formulations have been proposed for operation scheduling under precedence constraints, including on ion-trap hardware \cite{mohammadzadeh2014ilp, atallah2025mip}, and constraint programming has been used for quantum-circuit scheduling at the operation level \cite{Itoko2020}. Each block is assigned a real-valued start time (representing the start time of its first operation), and binary decision variables are introduced only for pairs of blocks that are not strictly ordered by the dependency DAG. The MILP enforces all precedence constraints defined by the LIR metadata, including those required by Qoala block semantics. In particular, QC and CC blocks must respect the causal ordering encapsulated by \texttt{prev\_ent} and \texttt{prev\_comm}, ensuring that network operations and classical communication cannot be reordered past points where they would violate the protocol that is implemented.

The objective minimized by the MILP is the sum of the lifetimes of all qubits allocated in the program; all qubits are weighted equally in this sum. A qubit’s lifetime is defined as the time interval between its allocation and its measurement; because the durations of some operations are non-deterministic, the optimizer reasons about qubit lifetimes using representative stochastic timing parameters (e.g., expected values) derived from the selected capability profile. The resulting block order places measurement blocks as early as legally possible and allocation blocks as late as possible, subject to all precedence and semantic constraints. Intuitively, this yields schedules in which classical computation and communication latency are placed in intervals where no qubits are allocated, allowing long-running CPS activities to occur while the QPS is idle and thereby reducing the time qubits must remain coherent in quantum memory.

This pass produces a new, globally optimized block ordering that remains consistent with the program's semantics and with Qoala's runtime behavior. The running \texttt{teleport} example (\autoref{fig:lir-example-teleport}) makes the effect concrete. In that module, \texttt{block\_1} calls the local-qubit initialization routine (\texttt{@\_\_qoala\_wrapper0}, a fast local routine), \texttt{block\_2} calls the EPR-request routine (\texttt{@\_\_qoala\_wrapper1}, a slow network request dominated by entanglement-generation latency), and \texttt{block\_3} performs the Bell-state measurement and depends on both. Neither \texttt{block\_1} nor \texttt{block\_2} declares a precedence on the other, so the relative order is left to the optimizer. Under the single-threaded QPS assumption, the textual order \texttt{block\_1} $\to$ \texttt{block\_2} $\to$ \texttt{block\_3} makes the local qubit become live at the end of \texttt{block\_1} and forces it to remain coherent throughout the entire entanglement attempt in \texttt{block\_2}. The MILP swaps the two so that the slow EPR request runs first on the QPS and the fast local allocation runs immediately before \texttt{block\_3}; the local qubit then only becomes live at the end of the (now-second) \texttt{block\_1}, no longer having to remain coherent through the entanglement-generation latency. Its lifetime shrinks by approximately the duration of \texttt{block\_2}, while the entangled qubit's lifetime is unchanged.

\paragraph{Deadline estimation.}

In addition to reordering blocks, the compiler must determine when each block is expected to execute so that the backend can annotate the \texttt{.iqoala} program with block-level deadlines. These deadlines are used by the Qoala runtime to decide whether blocks can be scheduled at runtime without violating qubit lifetime constraints. Because LIR already exposes the full block structure of the program, including block boundaries, CPS/QPS separation, and the ordering relations encoded in \texttt{blk\_meta}, the compiler can compute these deadlines from a cost-model approximation of the target platform: the per-platform operation timings, classical-processing latencies, and inter-node communication delays are exposed as \texttt{qoala-opt} flags (\autoref{tab:qoala-opt-flags}) and fed into the model described in \autoref{subsec:deadline-model}. The deadlines are therefore only as precise as the cost model that produced them.

We formulate deadline estimation as a global scheduling problem over the fixed block order. The compiler builds a timing model that assigns a start time to every operation, ensures that tasks within a block execute contiguously, and enforces Qoala's FCFS semantics for both CPS and QPS resources. Additionally, qubit lifetime constraints are incorporated so that no logical qubit lives longer than a target hardware-dependent bound. It is important to recall here that the compiler is not producing the runtime schedule itself: it is computing a \emph{feasibility envelope} which the runtime will use to decide, block by block, whether the configuration the compiler was optimizing for is still on track. Because runtime execution times deviate from the cost-model estimates --- classical-processing jitter, multitasking on the CPS/QPS, longer-than-expected entanglement attempts, network scheduling contention --- this envelope must include slack: time budget that the runtime can absorb without missing a deadline. Among all feasible schedules that satisfy these constraints, the objective is therefore to \emph{maximize the minimum inter-block gap}, i.e.\ the smallest amount of slack between any pair of consecutive blocks. Maximizing the smallest such gap (a max-min objective, distinct from minimizing any single gap) spreads the available slack evenly: no consecutive pair of blocks ends up with a vanishingly small budget that would cause the runtime to stall waiting for resources, nor does all the slack collapse into a single part of the schedule.

Solving this optimization problem yields, for each block, a conservative executable-time interval. The earliest permissible start time of a block becomes its Qoala deadline. These deadlines are \emph{soft}: they describe what the compiler expected to be feasible under its cost-model approximation, not a hard real-time contract. At runtime, classical processing jitter, contention for the CPS/QPS with concurrently scheduled programs, and longer-than-expected entanglement attempts can push the actual start time of a block past its annotated deadline. The Qoala runtime detects such overshoots and decides whether to keep executing, abandon, or retry depending on its own scheduling policy and on the qubit-lifetime margin the deadline encodes; the deadline annotation itself does not abort the program. Deadlines also serve as critical input to the local scheduler in the Qoala runtime~\cite{vandervecht2024qoala, oslovich2025compilation}, which uses them to prioritize blocks of one program over another when multitasking between programs sharing the same CPS/QPS.

\subsubsection{Analysis passes}

\paragraph{Qubit lifetime analysis.}

The qubit-lifetime pass operates on QoalaLIR and uses the same operation-level timing model as our LIR optimizations. Given a fixed block order and the CPS/QPS single-threaded constraints, the pass constructs a schedule that approximates the behavior of the Qoala runtime: tasks within a block are executed sequentially on their respective resource (CPS or QPS), and blocks are executed in an order consistent with their precedence constraints and the block type semantics (CL, CC, QL, QC). From this schedule, the analysis identifies, for each logical qubit $q$, the operation where it is first allocated and the operation where it is finally measured. The lifetime $l_q$ of qubit $q$ is then defined as the elapsed time between the end of its allocation and the end of its final measurement.
The pass reports summary statistics such as lifetime per qubit as well as minimum, maximum, and average qubit lifetime across the program. These metrics are later used to evaluate the impact of our optimization passes (e.g., block reordering and deadline estimation) on fidelity estimation of a program.

\paragraph{Fidelity estimation analysis.}

The fidelity-estimation pass combines structural information from QoalaLIR with device-level noise parameters to approximate the end-to-end success probability of a program without resorting to full quantum-network simulation. The architecture-overview figure (\autoref{fig:qoala-compiler-architecture}) labels this analysis ``estimate success probability'' to match the name of the underlying formula in the literature (the \emph{Estimated Success Probability}, ESP, see \autoref{eq:esp} and \cite{Murali2019, Nishio_2020})\footnote{The acronym ESP is also used in the quantum-network literature for ``Entanglement Swapping Probability''. Throughout this paper, ESP refers exclusively to the static fidelity estimator defined in \autoref{eq:esp}, not to a swapping probability.}; the goal of the analysis, however, is to estimate end-to-end \emph{fidelity}, hence the name we use throughout the prose. Using the per-qubit lifetimes computed by the previous analysis and per-gate error fidelity, the pass first evaluates a circuit-based contribution to the success probability, typically modeled as a product over gates of terms of the form $(1 - \epsilon_g)$, where $\epsilon_g$ is the error rate of gate $g$ \cite{Nishio_2020}. This is then combined with a decoherence term that depends exponentially on each qubit’s lifetime $t_q$ and characteristic relaxation and dephasing times (e.g., $T_1$ and $T_2$) for the corresponding physical memory. For entangled pairs, the analysis can either introduce virtual “partner” qubits or apply a worst-case penalty that accounts for coherence loss on remote nodes. The current model does not explicitly incorporate the intrinsic fidelity of the generated entangled pair itself; instead, it assumes that the dominant contribution of entanglement generation to the success probability arises from the time the qubits must remain coherent while waiting for successful pair creation. This waiting time is captured through the qubit lifetime $t_q$ appearing in the decoherence terms of \autoref{eq:esp}, which reflects the expected duration of the entanglement-generation process under the chosen capability profile. 
Incorporating explicit models of entanglement-generation fidelity is left to future work. The resulting estimate is inexpensive to compute and provides a coarse but actionable predictor of physical program fidelity, parameterized by the timing and noise model summarized in \autoref{eq:esp}, adapted from \cite{Murali2019, Nishio_2020, Javadi-Abhari2024, QiskitCommunity2017, Escofet2025AnalyticFidelity}:

\begin{equation}
    ESP^{*} = \prod_{g \in G} (1-\epsilon_{g}) \cdot \prod_{q \in Q} e^{-\frac{t_q}{T_1}} \cdot \left( \frac{1}{2}e^{-\frac{t_q}{T_2}}+\frac{1}{2} \right)
\label{eq:esp}
\end{equation}

The product form of \autoref{eq:esp} is exact only under the modeling hypothesis that gate-error channels and memory decoherence on different qubits are statistically independent; in particular, the model assumes no correlation between the noise affecting consecutive gates and the dephasing experienced by an idle qubit. Correlated noise (e.g., crosstalk, calibration drift shared across gates, common-mode environmental fluctuations) would couple the two products and is outside the scope of this estimator. The model is therefore intended as a fast, IR-derived comparative metric rather than a precise predictor of experimental fidelity: in addition to the correlated-noise sources above, it uses lifetimes taken from the QoalaLIR-derived schedule rather than the actual hardware schedule, and abstracts away non-Markovian noise, leakage, and the entanglement-link infidelity contribution discussed in the previous paragraph, all of which may dominate in some regimes.

This pass is used both to guide optimization heuristics and to interpret evaluation results in terms of expected physical performance.

\paragraph{Quantum-memory efficiency analysis.}\label{par:qmem-eff}

The quantum-memory efficiency pass estimates how well a program reuses available qubit memory locations, without simulating full execution. This metric should not be confused with the memory efficiency commonly reported for quantum memories, i.e., the probability of successfully retrieving a stored qubit: it is a purely structural property of the compiled program and says nothing about the physical quality of the memory.
Conceptually, the analysis distinguishes between virtual and physical qubits. Virtual qubits correspond to the total number of logical allocations in the program, i.e., the number of \texttt{qalloc} operations encountered across all QPS routines. Physical qubits correspond to the maximum number of qubits that must be simultaneously resident in hardware at any point during execution, as inferred from overlapping allocation and measurement intervals.

To compute this metric, the analysis walks the \texttt{qoalahost.main\_func}, follows calls to NetQASM routines, and tracks the interplay between allocations and measurements: each \texttt{qalloc} increases the virtual-qubit count, while measurements release memory that can be reused by subsequent allocations instead of increasing the physical footprint. 
The resulting efficiency metric is defined by \autoref{eq:qmem-eff}, where higher values indicate more effective reuse of quantum memory.

\begin{equation}
    Q_\mathrm{eff} = 1 - \frac{\text{number of physical qubits}}{\text{number virtual qubits}}
\label{eq:qmem-eff}
\end{equation}

Programs that allocate many short-lived qubits and aggressively recycle memory positions achieve higher values of $Q_\mathrm{eff}$, whereas programs that keep many qubits alive concurrently yield lower efficiency. Edge cases such as a single allocate–measure pair naturally result in $Q_\mathrm{eff} = 0$, reflecting that no reuse is possible rather than indicating suboptimal program structure. In this work, $Q_\mathrm{eff}$ is used as an evaluation metric to compare unoptimized and optimized versions of the same program and to quantify how compiler transformations affect memory reuse. While the metric could in principle be incorporated into future optimization objectives, the current compiler does not attempt to directly maximize $Q_\mathrm{eff}$. This distinguishes our setting from circuit compilers that reduce qubit count through reuse as an explicit optimization objective \cite{fang2025dynamic}: our backend simply reuses a virtual qubit identifier once its qubit has been measured (\autoref{subsec:backend-virtid}).

\subsection{Back-end}

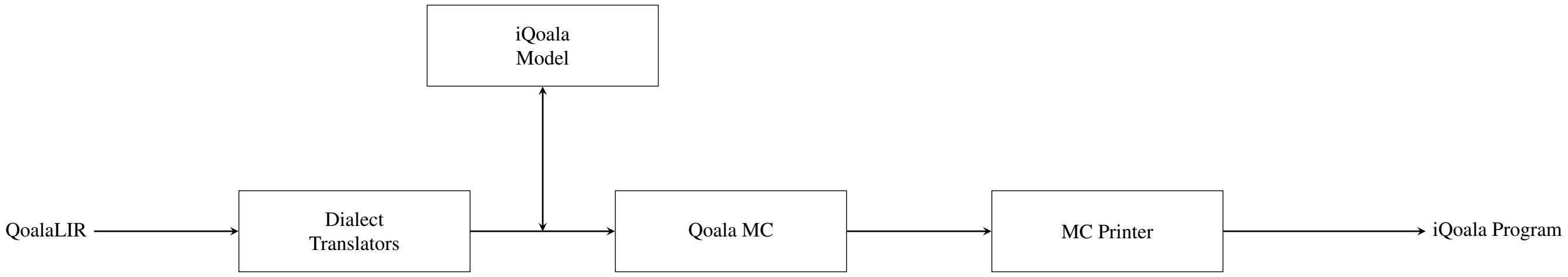
\begin{figure*}
    \centering
    \resizebox{\textwidth}{!}{%
    \begin{tikzpicture}[
        >=stealth,
        node distance=3.5cm,
        block/.style={
            draw,
            rectangle,
            minimum width=4cm,
            minimum height=1.4cm,
            align=center
        }
    ]
    \usetikzlibrary{calc}
    
    \node (lir)   {QoalaLIR};
    
    % main boxes in a row
    \node[block, right=2.5cm of lir]   (dialect) {Dialect\\Translators};
    \node[block, right=2.5cm of dialect] (mc)    {Qoala MC};
    \node[block, right=2.5cm of mc]      (printer) {MC Printer};
    
    \node[right=of printer] (fmt) {iQoala Program};
    
    % model on top, centered between dialect and mc
    \node[block, above=2.5cm of $(dialect)!0.5!(mc)$] (model) {iQoala\\Model};
    
    % horizontal arrows
    \draw[->, thick] (lir.east) -- (dialect.west);
    \draw[->, thick] (dialect.east) -- (mc.west);
    \draw[->, thick] (mc.east) -- (printer.west);
    \draw[->, thick] (printer.east) -- (fmt.west);
    
    % vertical bidirectional arrow between middle of DT→MC arrow and model
    \coordinate (midDM) at ($(dialect.east)!0.5!(mc.west)$);
    \draw[<->, thick] (model.south) -- (midDM);
    
    \end{tikzpicture}
    }
    \caption{Overview of the Qoala backend translation pipeline. The backend takes a fully lowered QoalaLIR module and translates it into the final \texttt{.iqoala} executable format. Each MLIR operation is dispatched to a Dialect Translator, which converts it into target-independent machine-code objects in the Qoala MC layer. The MC layer uses the iQoala Model, a structured representation of executable sections, routines, metadata, and labels, to construct a complete iQoala program. Finally, the MC Printer emits a textual \texttt{.iqoala} file. The iQoala Model is referenced throughout translation, guiding section layout and instruction formatting, while remaining agnostic to the higher-level MLIR dialects.}
    \label{fig:backend}
\end{figure*}

The back-end of the compiler translates a fully lowered QoalaLIR module into the final \texttt{.iqoala} executable format. Its overall structure is shown in \autoref{fig:backend}. The backend is organized as a sequence of dialect-specific translators that lower QoalaLIR operations into a machine-code–like intermediate model, followed by a printer that emits the textual executable.

The backend consumes a QoalaLIR program in which:
(i) CPS and QPS execution are explicitly separated,
(ii) quantum routines are isolated into NetQASM local and request routines, and
(iii) all runtime-relevant metadata (dependencies, predecessors, deadlines, and communication ordering) is fully materialized.

During translation, each QoalaLIR component maps directly to a corresponding section of the executable: NetQASM routines become local or request routines, QoalaHost blocks become host blocks, and block metadata populates the corresponding fields in the \texttt{.iqoala} file. Because QoalaLIR already enforces a structure compatible with the executable format, the backend is purely translational: it performs no optimizations and serves only to emit the final \texttt{.iqoala} program.

\section{Implementation}
\label{sec:implemenation}

Our compiler is implemented as an MLIR-based compilation pipeline together with a backend that emits Qoala executables. The implementation is split across (i) a front-end SDK (\texttt{euqalyptus}) used to construct quantum-internet programs from Python, and (ii) the \texttt{qoala-mlir} compiler, which lowers these programs through a sequence of MLIR dialects down to Qoala's \texttt{.iqoala} format. Source URLs are listed in the \nameref{sec:code-data} section.

The compiler exposes a set of command-line flags to control compilation strategy (e.g., optimization passes). We list these options in \autoref{apx:flags}.

In the current prototype, the compiler targets a single capability profile per executable, i.e., it emits one \texttt{.iqoala} program specialized to a given set of hardware and network parameters. Qoala’s executable format can in principle contain multiple capability-specific variants that are selected at runtime during capability negotiation (see \autoref{subsec:system_model-qoala}), but supporting multi-variant emission is left for future work alongside a concrete capability-negotiation design.

The remainder of this section describes the key implementation components of the compilation pipeline and backend, focusing on the concrete lowering steps and analyses used in the evaluation.

\subsection{Branching in the front-end}
\label{subsec:impl-branching}

The SDK exposes conditional execution through a context-manager idiom: the user writes \texttt{with if\_cond(c) as (t, f):} and nests the two arms inside \texttt{with t:} / \texttt{with f:} blocks. Compared to the rest of the SDK surface, branching is the one place where the recording strategy outlined in \autoref{sec:architecture} cannot proceed by simple, in-order capture of SDK calls. This subsection describes why, and how the implementation works.

\subsubsection{Why scoped wrappers are necessary}

Three properties of the surrounding system constrain the design:

\begin{enumerate}
  \item \textbf{The SDK runs ordinary Python.} \texttt{with if\_cond(...):} executes its body unconditionally; we observe the SDK calls, but not Python control flow itself. The conditional has to be reconstructed from what the body records, not from what Python actually executes.

  \item \textbf{HIR has linear, value-based quantum semantics.} A gate consumes its qubit operand and produces a fresh result (\texttt{\%q' = qnet.x \%q}). When such a call is recorded inside a branch arm, the resulting SSA value is only valid inside the corresponding region: the post-branch ``current value'' of the qubit must be the SSA result of the enclosing branching operation, not the in-region rewrite.

  \item \textbf{\texttt{scf.if} is value-producing and symmetric.} MLIR's structured branch terminates each arm with \texttt{scf.yield}, and both arms must yield values of identical types. A qubit conditionally rotated in the \texttt{then} arm must therefore have a counterpart yielded by the (possibly empty) \texttt{else} arm, and the type list of the \texttt{scf.if} has to be fixed when the operation is created, before either arm is recorded.
\end{enumerate}

A naive implementation, in which gate calls inside a \texttt{with t:} body simply mutate the captured Python identifier, fails on (3): the post-branch identifier ends up bound to a region-local SSA value, and the \texttt{else} arm has no obvious value to yield. Worse, because Python's \texttt{with} does not isolate scope, this corruption leaks across the rest of the function.

\subsubsection{Scoped wrappers}

To bridge these constraints, the SDK introduces two scoped wrappers, exposed as \texttt{ScopedVar} for classical values and \texttt{ScopedQubit} for quantum values. A scoped wrapper is a recording proxy created at the boundary of a branch and used as a stand-in for a value that must survive the branch. In the receiver side of \texttt{teleport} (see \autoref{fig:receive-teleport-py}), \texttt{cond\_qubit = ScopedQubit(q\_ent)} marks the entangled qubit \texttt{q\_ent} as a value to be plumbed through the conditional Z correction. The wrapper exposes the same interface as the value it wraps (a \texttt{ScopedQubit} offers \texttt{X}, \texttt{Z}, \texttt{measure}, etc.), so user code inside and after the branch looks unchanged.

The mechanism rests on three coordinated parts:

\paragraph{Capture-and-replay.}
The proxy keeps a reference to the captured original and intercepts every quantum-method call via a method-resolution hook. While the surrounding branch is open, intercepted calls are dispatched against the captured original, so the recorded ops are appended to the correct branch region with the correct operand SSA values. The proxy also remembers the chain of operations applied through it, which gives the implementation the in-region ``current value'' of the wrapped qubit when the time comes to emit \texttt{scf.yield}.

\paragraph{Lock-on-exit and identifier reuse.}
When the \texttt{with if\_cond(...)} context exits, every used scoped wrapper is marked. From that point on the proxy's method dispatch swaps targets: subsequent quantum-method calls are routed to the base operation rather than to the captured original. The proxy's \texttt{ir\_value} is bound to the corresponding SSA result of the emitted \texttt{scf.if}. The user's Python identifier (\texttt{cond\_qubit} in the example) therefore continues to denote ``the qubit'', but ``the qubit'' now means the post-branch SCF result. The subsequent \texttt{cond\_qubit.measure()} thus emits \texttt{qnet.measure} on the SCF result, which is exactly what HIR requires.

\paragraph{Yields and dummy yields.}
Inside the \texttt{with t:} body, \texttt{t.yield\_value(cond\_qubit)} registers the wrapper as one of the values to be yielded out of the \texttt{then} region; the corresponding \texttt{scf.yield} terminator is emitted with the in-region current value. The other arm is treated symmetrically: if it is empty, an automatic \texttt{insert\_dummy\_yield\_value} pass synthesizes a \texttt{scf.yield} carrying the captured original (the unmodified qubit), so both regions agree on yielded types. This reduces a "do X if c, otherwise leave the qubit alone" idiom to a structurally well-formed \texttt{scf.if} with two yields.

A complementary mechanism, type-restriction, keeps user code well-formed at the parent block level. While the branching context is open but before the user enters either arm, the parent block is locked to admit only valid declarations. This prevents accidental ops from being recorded between \texttt{if\_cond(...)} and the inner \texttt{with t:} block, which would otherwise be ambiguous about which region they belong to. It also forces the user to declare the scoped wrappers in lexical order, before any arm opens, so the type list of the \texttt{scf.if} can be fixed as required by constraint~(3).

\subsubsection{Worked example: receiver-side teleportation}

The receiver-side teleportation program in \autoref{fig:receive-teleport-py} exercises all three parts of the mechanism: it declares one scoped qubit, applies a conditional Z correction inside the \texttt{then} arm, yields the wrapper, and reuses the same Python identifier after the \texttt{with} block to perform the final measurement. The corresponding HIR emitted by the front-end is shown in \autoref{fig:receive-teleport-hir}: the body of the \texttt{scf.if} contains the recorded \texttt{qnet.z} on the captured original \texttt{\%0}; the \texttt{else} region is synthesized by the front-end to \texttt{scf.yield} the unmodified \texttt{\%0}; the post-branch \texttt{qnet.measure} consumes the \texttt{scf.if} result \texttt{\%4}, not either of the in-region SSA values.

\begin{figure}
    \centering
    \begin{pythoncode}
@QoalaProgram
def teleport():
    alice = Remote("Alice")
    q_ent = Entangle("Alice")
    x_corr = recv_int(alice)
    z_corr = recv_int(alice)
    with if_cond(z_corr == 1) as (t, f):
        cond_qubit = ScopedQubit(q_ent)
        with t:
            cond_qubit.Z()
            t.yield_value(cond_qubit)
    meas = cond_qubit.measure()
    return_results(meas)
    \end{pythoncode}
    \caption{Receiver-side teleportation written in the SDK. \texttt{ScopedQubit(q\_ent)} declares the entangled qubit as a scoped wrapper before either arm opens. \texttt{cond\_qubit.Z()} inside \texttt{with t:} records a Z gate into the \texttt{then} region; \texttt{t.yield\_value(cond\_qubit)} marks the wrapper as a yield value of the branching op. The (empty) \texttt{else} arm is filled in automatically by the front-end with a \texttt{scf.yield} of the unmodified qubit. After the \texttt{with}, \texttt{cond\_qubit} denotes the post-branch SCF result, on which \texttt{measure()} is recorded.}
    \label{fig:receive-teleport-py}
\end{figure}

\begin{figure}
    \centering
    \begin{hircode}
module {
  qnet.remote @Alice
  qnet.func @teleport() {
    %0 = qnet.eprs {remote = @Alice} : !qnet.qubit
    %1 = qnet.recv_int {remote = @Alice} : i32
    %2 = qnet.recv_int {remote = @Alice} : i32
    %c1_i32 = arith.constant 1 : i32
    %3 = arith.cmpi eq, %2, %c1_i32 : i32
    %4 = scf.if %3 -> (!qnet.qubit) {
      %6 = qnet.z %0 : !qnet.qubit
      scf.yield %6 : !qnet.qubit
    } else {
      scf.yield %0 : !qnet.qubit
    }
    %5 = qnet.measure %4 : i1
    qnet.return %5 : i1
  }
}
    \end{hircode}
    \caption{QoalaHIR emitted by the front-end for \autoref{fig:receive-teleport-py}. The \texttt{scf.if} yields a single \texttt{!qnet.qubit}: the \texttt{then} region is the body recorded inside \texttt{with t:} (a \texttt{qnet.z} on the captured \texttt{\%0}, then \texttt{scf.yield}); the \texttt{else} region is the front-end-synthesized \texttt{scf.yield \%0}. The post-branch \texttt{qnet.measure} consumes the \texttt{scf.if} result \texttt{\%4} and the function returns the resulting \texttt{i1} directly.}
    \label{fig:receive-teleport-hir}
\end{figure}

Scoped wrappers are a recording-time artifact only; they leave no trace in the emitted IR. From the moment HIR is produced, the rest of the pipeline sees a standard \texttt{scf.if} and treats it like any other structured-control-flow op. The fate of the \texttt{scf.if} during the subsequent lowerings is described in \autoref{sec:lowering-hir-to-mir} and \autoref{sec:lowering-mir-to-lir}; one downstream consequence specific to branches that yield values is the \texttt{copy\_cval} reification performed by the backend translator (\autoref{para:copy-cval}).

\subsection{Quantum Dead Code Elimination in HIR}

Once the front-end has produced QoalaHIR, the compiler runs a sequence of HIR-level passes that exploit the dialect's pure value-based semantics to simplify the program before lowering. We describe them in pipeline order, starting with quantum dead code elimination.

The quantum dead code elimination (QDCE) pass is implemented as a backward liveness analysis over the SSA def-use graph inside a \texttt{qnet.func}.  The pass computes a set of live quantum operations and removes candidate operations that are not live. The implementation is summarized in \autoref{apx:qdce-algorithm}.

\paragraph{Candidates and liveness roots.}
QDCE only considers a restricted set of QNet operations as candidates for erasure: local qubit allocations and (side-effect-free) unitary gates, namely \texttt{qnet.new\_qubit}, the Pauli gates \texttt{x}, \texttt{y}, \texttt{z}, single-qubit rotations (\texttt{rot\_x}, \texttt{rot\_y}, \texttt{rot\_z}), \texttt{hadamard}, and multi-qubit unitaries such as \texttt{cnot}, \texttt{cz}, and \texttt{crot\_x}. Operations outside this set are preserved, with one exception: when classical awareness is enabled, measurements that are not live are erased as well.

The analysis is seeded from two kinds of roots, i.e., operations
whose effects are considered externally observable and thus cannot be removed.
Liveness is propagated backward from these roots to all operations that
contribute to their operands via SSA def-use chains: (i) all \texttt{qnet.measure} operations are treated as liveness roots (current conservative choice), and (ii) remote entanglement operations (\texttt{qnet.eprs} and \texttt{qnet.eprs\_measure}) are marked live unconditionally to avoid changing the protocol-level structure across nodes.

\paragraph{Backward propagation.}
Starting from the worklist of roots, the pass propagates liveness backwards by repeatedly adding the defining operations of every operand value. Because QNet quantum data is SSA, this is a pure def-use traversal; no CFG analysis is required.

\paragraph{Erasure and ordering.}
After the live set is computed, the pass walks the function again and collects candidate operations that are not in the live set. These operations are erased in reverse program order to avoid transient SSA use-after-def violations during deletion. As a diagnostic aid, the pass emits a warning for each removed \texttt{qnet.new\_qubit}.

When classical awareness is enabled, the definition of liveness roots is refined. A \texttt{qnet.measure} operation is treated as a liveness root only if its classical result is observably consumed by the classical program, for example by reaching a function return, influencing classical control flow, or being exported via classical communication. Measurements whose results are produced but never consumed are therefore not considered roots.

\subsection{Peephole rules in HIR}

This subsection describes the implementation of the peephole optimizations introduced in the architecture overview. The pass is implemented as a greedy pattern-rewrite pass over the \texttt{qnet.func} operation using MLIR’s declarative rewriting infrastructure. Each optimization is encoded as a local rewrite rule that matches a short SSA fragment and replaces it with an equivalent, simpler fragment.

Because QoalaHIR uses pure value semantics for quantum data, every quantum operation consumes SSA values and produces fresh ones, these rewrites can be expressed and applied without global control-flow analysis. All transformations rely exclusively on local def–use relationships and single-use guarantees, which ensures semantic preservation.

\paragraph{Hermitian cancellation.}
Hermitian cancellation is implemented by the \texttt{CancelHermitianPairPattern}. The pattern matches two consecutive Hermitian operations of the same kind and eliminates both when they cancel.

Concretely, the rewrite proceeds as follows. Given a Hermitian operation $U$ producing SSA values that are immediately consumed by another instance of the same operation $U$, the pattern checks that:
(i) the two operations have identical opcode and arity,
(ii) each result of the first operation has exactly one use,
(iii) the operands of the second operation are exactly the results of the first, and
(iv) the input and output types align wire-wise.

If these conditions hold, the second operation is replaced with the original operands of the first operation, effectively bypassing both gates. The first operation then becomes dead and is erased. This ensures that cancellation only occurs for strictly adjacent operations and cannot interfere with other uses elsewhere in the program.

\paragraph{Pauli-to-rotation conversion.}
Pauli-to-rotation conversion is implemented by a family of rewrite patterns
(\texttt{PauliToRotationPattern}) that target single-qubit Pauli operations
(\texttt{X}, \texttt{Y}, and \texttt{Z}) and rewrite them into their equivalent
$\pi$-rotation forms (\texttt{RotX}, \texttt{RotY}, and \texttt{RotZ},
respectively).

The pattern applies only to single-qubit Pauli gates and first checks that the
operation implements the \texttt{QubitOpIface} and does not act on multiple
qubits. When a match is found, the rewrite materializes a floating-point constant
$\pi$ and replaces the Pauli gate with the corresponding rotation operation,
passing through the original qubit operand unchanged and using $\pi$ as the
rotation angle. The results of the original Pauli operation are replaced by the
results of the newly created rotation.

This transformation is semantics-preserving and serves primarily as a
canonicalization step: by expressing Pauli gates uniformly as rotations, it
reduces the number of distinct quantum gate forms in the IR and enables other
rotation-based peephole optimizations—such as rotation merging, angle
normalization, and full-turn elimination—to apply uniformly.

\paragraph{Rotation merging.}
Rotation merging is implemented by the \texttt{FoldRotationPairPattern}, which applies to operations implementing the \texttt{RotationOpIface}. The pattern matches two consecutive rotations about the same axis and folds them into a single rotation with a combined angle.

In QoalaHIR, rotations come in two flavours: float-angle rotations such as \texttt{qnet.rot\_x \%q, \%a : f32}, and integer-angle rotations such as \texttt{qnet.rot\_x\_int \%q, \%n, \%e} that encode an angle of the form $\theta = n\pi/2^{e}$ (see \autoref{subapx:hir-ops}). Both forms originate at the user level: the front-end SDK accepts either an explicit \texttt{angle=} argument (recorded as the float form) or an integer pair \texttt{(n, d)} (recorded as the int form); see \autoref{subapx:front-ops}. The peephole pass therefore registers six rotation-merging patterns: float--float, int--int, and the two cross combinations float--int and int--float for each direction. The cross patterns rewrite the first operand to the format of the second so that the merged rotation can be expressed in a single dialect form.

The matcher first identifies a rotation whose target operand is defined by another rotation. It then enforces several structural constraints: both rotations must act on the same axis; their control structures must match (either trivially or via pass-through SSA wiring); all results of the first rotation must be used exclusively by the second; and both rotation angles must be compile-time constants.

When a match is found, the pass computes the sum of the two angles, updates the second rotation in place with the merged angle, rewires its operands to bypass the first rotation entirely, and erases the first operation. This transformation applies uniformly to controlled and uncontrolled rotations and to all combinations of float and integer encodings, and preserves SSA dominance and typing invariants.

\paragraph{Elimination of full-turn rotations.}
The pass also optionally eliminates rotations whose angle is an integer multiple of $2\pi$, since such operations have no net effect on the quantum state. The float variant uses a configurable tolerance~$\varepsilon$ when comparing angles, while the integer variant tests $n \pi / 2^{e}$ exactly against multiples of $2\pi$ on the integer pair $(n, e)$, so no tolerance is needed there. For correctness, this rewrite is restricted to uncontrolled rotations; controlled rotations are conservatively preserved even if their angle is a full turn.

When a match is found, the rotation operation is replaced by a direct passthrough of its target qubit, and the rotation is removed.

\paragraph{Angle normalization.}
To ensure a canonical representation of rotation angles, the pass optionally normalizes constant rotation angles into the interval $(-\pi, \pi]$. This rewrite applies only to rotations with compile-time constant angles. If an angle already lies in the canonical range, no change is made; otherwise, it is replaced by its normalized equivalent.

\paragraph{Greedy application and termination.}
All peephole rules are applied using MLIR’s greedy rewrite driver. The pass repeatedly applies all enabled patterns until a fixed point is reached, ensuring that newly exposed optimization opportunities are exploited without requiring explicit iteration logic.

Termination is guaranteed because each successful rewrite strictly reduces the number of quantum operations in the IR. Since the rules are local, confluent on overlapping patterns, and do not introduce new operations of the same form, the final result is independent of the order in which matches are discovered.

Overall, the peephole pass provides a lightweight yet effective mechanism for reducing gate count and simplifying quantum instruction sequences, while remaining fully compatible with the value-based semantics of QoalaHIR.

\subsection{Gate count analysis in HIR}

The gate count analysis is implemented as a lightweight, single-pass traversal over the QoalaHIR module. It operates entirely at compile time and does not modify the IR. Its purpose is to extract simple quantitative metrics about quantum resource usage, both globally and per logical qubit.

The analysis walks the module and inspects every operation implementing the \texttt{QubitOpIface}. Logical qubits are assigned unique identifiers at their point of creation, namely at \texttt{qnet.new\_qubit} and \texttt{qnet.eprs} operations. Each SSA value representing a qubit result is mapped to the identifier of the qubit it originates from, and this identifier is propagated through the def-use chain as subsequent quantum operations produce new SSA values.

For every quantum gate operation encountered after initialization, the analysis increments a global gate counter. Gates are further classified as single-qubit or two-qubit operations using the interface-provided predicate, allowing the analysis to maintain separate tallies for one-qubit and two-qubit gates. Measurements and classical operations are ignored for the purpose of gate counting.

In addition to global counts, the analysis records per-qubit statistics. For each logical qubit identifier, it tracks:
(i) the total number of gates applied to that qubit,
(ii) the number of single-qubit gates, and
(iii) the number of two-qubit gates.
This is achieved by propagating the qubit identifier from each gate operand to its corresponding result and attributing the gate to the originating qubit. The analysis relies on the QNet invariant that the ordering of qubit operands and qubit results is preserved across quantum operations.

Because QoalaHIR uses strict SSA value semantics for quantum data and forbids implicit aliasing of qubits, no alias analysis or dependence reasoning is required. Each quantum gate is encountered exactly once during the traversal and contributes deterministically to the final counts. As a result, gate counting is extremely inexpensive and can be safely executed repeatedly during early and mid-level compilation stages.

The resulting metrics are intended primarily for reporting and diagnostic purposes, but they also provide a foundation for future optimization heuristics, such as gate-cost–aware rewrites.

\subsection{Lowering QoalaHIR to QoalaMIR}
\label{sec:lowering-hir-to-mir}

After the HIR-level passes, the program is lowered to QoalaMIR. This lowering converts the abstract, value-based quantum semantics of HIR into the explicit memory model required at MIR. In HIR, quantum data appears as SSA values of type \texttt{!qnet.qubit}; their locations are implicit in the dataflow graph. MIR, in contrast, requires every qubit to occupy an explicit quantum-memory slot, represented as an integer pointer (\texttt{i32}). As a consequence, quantum operations in MIR become side-effecting instructions acting on addresses rather than value-transforming expressions. Structured control flow inherited from HIR is preserved: an \texttt{scf.if} that yielded \texttt{!qnet.qubit} in HIR is simply retyped to yield \texttt{i32} in MIR, using upstream MLIR's standard support for converting yielded types of \texttt{scf} ops, while each \texttt{qnet.*} op inside the regions is lowered exactly as it would be outside a branch.

\subsubsection{Quantum memory allocation}

The first step in lowering a HIR program is to introduce explicit quantum allocation. Each occurrence of a value-creating allocation such as \texttt{qnet.new\_qubit} is rewritten to a MIR sequence that allocates and initializes a concrete memory location; the transformation is illustrated in \autoref{fig:lower-new-qubit}. A mapping is maintained from every HIR quantum SSA value to its MIR pointer, and all subsequent quantum operations reuse this pointer.

\begin{figure}
  \centering
  \begin{subfigure}[b]{\linewidth}
    \begin{hircode}
module {
  qnet.func @main() {
    %q = qnet.new_qubit : !qnet.qubit
    qnet.return
  }
}
    \end{hircode}
    \caption{HIR: allocation via \texttt{qnet.new\_qubit}.}
  \end{subfigure}

  \begin{subfigure}[b]{\linewidth}
    \begin{mircode}
module {
  qmem.func @main() {
    %p = qmem.qalloc : i32
    qmem.init %p
    qmem.return
  }
}
    \end{mircode}
    \caption{MIR: explicit pointer allocation and initialization.}
  \end{subfigure}
  \caption{Lowering of a HIR quantum allocation to MIR memory-based allocation.}
  \label{fig:lower-new-qubit}
\end{figure}

\subsubsection{Local quantum operations}

HIR quantum operations, which return new values, are translated into MIR instructions that operate on existing quantum memory locations and therefore do not produce SSA values. For example, a rotation on a quantum value in HIR becomes a side-effecting operation on a pointer in MIR; see \autoref{fig:lower-rot-x}. Two-qubit operations follow the same principle: the operand and result values in HIR collapse to the same pair of MIR pointers, and only side effects remain. Measurement is the only quantum operation that preserves a classical return value in both HIR and MIR.

\begin{figure}
  \centering
  \begin{subfigure}[b]{\linewidth}
    \begin{hircode}
module {
  qnet.func @main() {
    %angle = arith.constant 3.14 : f32
    %q = qnet.new_qubit : !qnet.qubit
    %r = qnet.rot_x %q, %angle : !qnet.qubit
    qnet.return
  }
}
    \end{hircode}
    \caption{HIR: value-returning rotation on a qubit.}
  \end{subfigure}

  \begin{subfigure}[b]{\linewidth}
    \begin{mircode}
module {
  qmem.func @main() {
    %angle = arith.constant 3.14 : f32
    %p = qmem.qalloc : i32
    qmem.init %p
    qmem.rot_x %p, %angle
    qmem.return
  }
}
    \end{mircode}
    \caption{MIR: in-place rotation on a qubit pointer.}
  \end{subfigure}
  \caption{Lowering of a local quantum rotation from HIR to MIR.}
  \label{fig:lower-rot-x}
\end{figure}

\subsection{Lowering from QoalaMIR to QoalaLIR}
\label{sec:lowering-mir-to-lir}

% Lowering QoalaMIR to QoalaLIR bridges the gap between a single mixed classical--quantum function in the \texttt{qmem} dialect and the execution structure expected by the Qoala runtime and executable format. Concretely, this lowering (i) extracts quantum code into standalone quantum routines (that runs on the QPS), (ii) normalizes quantum gate parameters to the NetQASM-supported encoding, (iii) translates the remaining \texttt{qmem} operations into their corresponding QoalaLIR operations in the \texttt{qoalahost} and \texttt{netqasm} dialects, and (iv) computes and materializes the block-level ordering constraints required by the Qoala runtime as \texttt{qoalahost.blk\_meta} annotations. The resulting QoalaLIR module therefore makes explicit the CPS/QPS separation, routine boundaries, and block-level structure required for subsequent backend translation to \texttt{.iqoala}.

Lowering QoalaMIR to QoalaLIR bridges the gap between a single mixed classical-quantum function in the \texttt{qmem} dialect and the execution structure expected by the Qoala runtime and executable format. This lowering proceeds through a sequence of conceptual steps.

First, standard MLIR canonicalizations are applied, including the lowering of
structured control flow (\texttt{scf}) to the unstructured control-flow
(\texttt{cf}) dialect. This step relies entirely on existing MLIR
infrastructure and is not specific to Qoala.

Second, quantum gate parameters expressed as floating-point values are
discretized into the integer-based encoding supported by NetQASM. This
angle discretization step ensures that all quantum operations can be
represented faithfully in the target executable format.

Third, the compiler performs functionization, which extracts quantum
operations into standalone quantum routines executed on the QPS and restructures
the remaining code into a block-structured host program executed on the CPS.
This step introduces explicit routine boundaries, remote-node references, and
QoalaHost blocks corresponding to the runtime’s CL, CC, QL, and QC block types.

Fourth, the resulting operations are translated into their corresponding
QoalaLIR dialects: quantum routines are expressed in the \texttt{netqasm}
dialect, classical host code in the \texttt{qoalahost} dialect, and remote peers
are declared via the \texttt{qremote} dialect.

Finally, the lowering computes and materializes the block-level ordering
constraints required by the Qoala runtime. These constraints are encoded
explicitly as \texttt{qoalahost.blk\_meta} annotations, capturing control-flow,
data dependencies, communication ordering, and quantum side effects.

The resulting QoalaLIR module therefore makes explicit the CPS/QPS separation,
routine boundaries, and block-level execution constraints required for
subsequent backend translation to \texttt{.iqoala}.

\subsubsection{Angle discretization}
\label{subsubsec:angle-discretization}

Up to QoalaMIR, rotation gates may be expressed either with a floating-point angle (e.g.\ \texttt{qmem.rot\_x~\%q, \%a\_f32}) or with an integer pair $(n,e)$ encoding an angle of the form shown in \autoref{eq:angle-form}. This reflects the front-end Qoala API, where users may supply angles either as floats or in discretized integer form.

At the QoalaLIR level, however, all quantum instructions are emitted in the NetQASM dialect, whose instruction set \cite{dahlberg2021netqasm} only supports the integer representation \autoref{eq:angle-form}. The lowering from MIR to LIR therefore performs an angle discretization pass that rewrites every floating-angle rotation into its integer-encoded counterpart.

\begin{equation}
  \theta = \frac{n\pi}{2^k}, \quad n \in \mathbb{Z},\; k \in \mathbb{N}
  \label{eq:angle-form}
\end{equation}

\paragraph{Rewrite strategy.}
The pass is implemented as an MLIR pattern that targets all QMem rotation operations with a floating-point angle operand. \autoref{fig:rot-rewrite} shows the transformation performed by the pass.

\begin{figure}
  \centering
  \begin{subfigure}[b]{\linewidth}
    \begin{mircode}
%a = arith.constant 0.42 : f32
qmem.rot_x %q, %a : f32
    \end{mircode}
    \caption{Floating-angle rotation in MIR.}
  \end{subfigure}

  \begin{subfigure}[b]{\linewidth}
    \begin{mircode}
qmem.rot_x_int %q, %nVal, %expVal
    \end{mircode}
    \caption{Integer-angle form after discretization.}
  \end{subfigure}

  \caption{Rewriting a floating-angle rotation into its integer NetQASM form.}
  \label{fig:rot-rewrite}
\end{figure}

To support run-time discretization when angles are not compile-time constants, the pass ensures (unconditionally) that the MIR module contains the helper declaration shown in \autoref{fig:angle-conv-decl}. This function is implemented by the runtime as a system call, analogous to how certain classical architectures expose expensive floating-point operations.

\begin{figure}
  \centering
  \begin{lircode}
netqasm.local_routine private @__qoala_convert_float_angle(f32) -> (i32, i32)
  \end{lircode}
  \caption{Helper function inserted into every MIR module to support run-time angle discretization.}
  \label{fig:angle-conv-decl}
\end{figure}

\paragraph{Compile-time vs.\ run-time discretization.}
If the angle operand is constant, the pass performs discretization statically.  
The numerical value $a$ is extracted and the pass invokes a dedicated search procedure that finds integers $(n,e)$ defined in \autoref{eq:angle-surface} within a fixed tolerance.
\begin{equation}
  a \approx f(n,e) = \frac{n\pi}{2^{e}},
  \label{eq:angle-surface}
\end{equation}

The discretization procedure performs a structured search over the integer
parameter space. Starting from a coarse approximation, the search exploits the monotonic structure of the surface to efficiently locate a pair $(n,e)$ whose corresponding angle $f(n,e)=n\pi/2^e$ closely approximates the target angle $a$.

Intuitively, the procedure first identifies an appropriate numerator $n$ by
considering the $e=0$ slice, then refines the approximation by increasing the
exponent $e$ while tracking the contour of constant angle. At each step, the
algorithm evaluates the two integer points bracketing the target angle and
retains the pair that minimizes the approximation error $|a - f(n,e)|$.
The search terminates either when an exact or near-exact match is found, or
when a fixed iteration budget is reached. A negative angle is discretized through its absolute value and then mapped to the equivalent non-negative angle $n\pi/2^e$ with $n \ge 0$, since rotations are $2\pi$-periodic.

The full pseudocode for this discretization algorithm is provided in \autoref{apx:angle-discretization}.

When the angle is not statically known, for instance because it depends on classical data received from another node, the pass emits a call to the helper function, as shown in \autoref{fig:runtime-discr}.  

\begin{figure}
  \centering
  \begin{mircode}
%n, %e = qoalahost.call @__qoala_convert_float_angle(%a_f32)
qmem.rot_x_int %q, %n, %e
  \end{mircode}
  \caption{Run-time angle discretization for non-constant angles.}
  \label{fig:runtime-discr}
\end{figure}

After this pass completes, every rotation in MIR is expressed using integer parameters $(n,e)$, ensuring that the subsequent MIR$\rightarrow$LIR lowering becomes purely structural.

\subsubsection{Functionization of quantum operations}
\label{subsubsec:impl-functionization}

Before lowering to QoalaLIR, all quantum and classical operations reside in a single \texttt{qmem.func} that represents the program’s main entry point. The first step in the lowering from MIR to LIR is therefore functionization, which partitions this monolithic function into a classical host program and a set of explicit quantum routines.

Functionization proceeds in two conceptually distinct phases. First, the pass extracts quantum routines from the monolithic function. Sequences of quantum-memory operations that operate on the same logical qubit or set of qubits are identified and extracted into separate MLIR functions, and each such sequence is replaced in the host program by a single \texttt{qoalahost.call}. Depending on their contents, extracted routines are classified as either local routines or request routines: routines containing only local quantum operations are lowered to \texttt{netqasm.local\_routine}, while routines that perform entanglement generation are lowered to \texttt{netqasm.request\_routine}. This distinction is preserved explicitly in QoalaLIR.

Conceptually, this extraction identifies contiguous groups of quantum operations that form a quantum-operation closure. Operations that perform classical communication or receive data from the network act as barriers and are not included in such groups, ensuring that communication semantics are preserved. Each closure is extracted into its own routine, with explicit arguments for values defined outside the group and explicit return values for results that are used later in the program.

The size and composition of these quantum routines is configurable. In particular, the compiler exposes a tunable upper bound on the number of quantum operations that may be placed in a single routine, allowing different compilation strategies ranging from selfish, where the maximum number of operations is grouped together, to cooperative, where group size is restricted \cite{oslovich2025compilation}. One
exception is enforced unconditionally: a logical qubit allocation and its corresponding initialization (either a local initialization or an entanglement-generating operation) are always grouped into the same routine and are never separated.

Entanglement-generation operations may optionally be grouped by remote node, placing all requests targeting the same peer into a single request routine. When this option is enabled, the corresponding \texttt{qoalahost.call} operations are also emitted at the beginning of the host program, before any local quantum or classical processing. This design choice reflects current constraints of near-term quantum-network hardware and backends and aligns with the near-term versus long-term design considerations discussed in \nameref{dc:short-vs-long-view}.

Second, functionization performs blockization of the host program. Each call to a quantum routine is wrapped in its own QoalaHost block, as are classical send operations. Remaining classical instructions are grouped into blocks subject only to control-flow and dataflow constraints. This block structure makes the interaction between classical control, classical communication, and quantum execution explicit and prepares the program for subsequent precedence analysis and ordering.

After functionization, the module consists of:
(i) a \texttt{qoalahost.main\_func} containing classical control flow, classical
communication, and calls to quantum routines, and
(ii) a collection of local and request routines, each encapsulating a self-contained unit of quantum computation.

A subsequent lowering pass, run before the structural dialect mapping of \autoref{subsubsec:impl-dialect-mapping}, materializes explicit host-level references to remote nodes wherever classical communication is present. For each remote peer that appears as a target of send or receive operations, the pass inserts a \texttt{qoalahost.remote\_id\_ref} operation that produces a host-level representation of a runtime-assigned socket identifier; this bridges the gap between the symbolic remote-node declarations used in earlier IRs and the explicit socket identifiers required by the \texttt{.iqoala} execution model. We mention this step here because it is logically tied to functionization (it sets up the operands its emitted \texttt{qoalahost.call}s will need), but it is not part of the functionize pass itself.

\subsubsection{Dialect mapping to QoalaHost and NetQASM}
\label{subsubsec:impl-dialect-mapping}

After functionization and angle discretization, the program is still expressed in terms of the MIR-level QMem dialect. The next step performs a structural lowering to the two LIR dialects that directly mirror Qoala execution: \texttt{qoalahost} for CPS-side operations and \texttt{netqasm} for QPS-side routines.

Concretely, each extracted QMem function (produced by functionization) is rewritten into either a \texttt{netqasm.local\_routine} or a \texttt{netqasm.request\_routine}, depending on whether it contains a quantum-network operation such as \texttt{qmem.eprs}/\texttt{qmem.eprs\_measure}. QMem quantum instructions are mapped one-to-one to their NetQASM counterparts (e.g., \texttt{qmem.qalloc} $\rightarrow$ \texttt{netqasm.qalloc}, \texttt{qmem.init} $\rightarrow$ \texttt{netqasm.init}, \texttt{qmem.measure} $\rightarrow$ \texttt{netqasm.measure}), preserving program order and operands.

On the host side, the MIR main function is lowered into a \texttt{qoalahost.main\_func} whose body is partitioned into basic blocks. Each block contains only CPS-executed operations (classical computation, classical communication primitives, and routine invocations) and ends with a \texttt{qoalahost} terminator (e.g., \texttt{qoalahost.call}, \texttt{qoalahost.recv\_*}, or \texttt{qoalahost.nop\_term}). This produces the final LIR structure on which subsequent scheduling-oriented analyses operate.

\subsubsection{Block-level precedence tracking}
\label{subsubsec:precedences}

At this stage, the \texttt{qoalahost.main\_func} consists of a sequence of classical-control blocks, each optionally containing classical communication operations or calls to NetQASM routines. Although MLIR's SSA form captures explicit dataflow dependencies between classical values, it does not by itself encode the ordering constraints induced by quantum side effects, communication semantics, or the structure of Qoala blocks. In particular, quantum operations are encapsulated inside called routines and act on implicit quantum state rather than SSA values, so their interactions are not visible through standard def-use chains.

Importantly, unlike classical execution models, the Qoala runtime does not implicitly execute blocks strictly in the order in which they appear in the
\texttt{.iqoala} file. Instead, blocks are treated as tasks whose execution order
is determined dynamically based on explicit dependency information. As a result,
correct execution cannot rely on lexical block order alone and requires
precedences to be made explicit.

As a result, the semantics of Qoala require a richer notion of precedence between blocks. The runtime must respect ordering constraints arising from:

\begin{itemize}
  \item explicit control-flow edges between blocks,
  \item SSA data dependencies (producer-consumer relationships),
  \item ordering requirements among classical send/receive instructions,
  \item ordering of calls to NetQASM request routines, and
  \item memory side effects inside called routines (in principle: read-read, read-write, and write-write conflicts; see below for what the implementation actually models).
\end{itemize}

To make these constraints explicit, the lowering pipeline runs a precedence tracking pass. This pass constructs a block-level dependency graph for \texttt{qoalahost.main\_func} and encodes the result in a \texttt{qoalahost.blk\_meta} operation inserted at the beginning of each block. Downstream analyses and schedulers use this information to enforce correct execution order.

\paragraph{Collecting call-site memory effects.}
For every \texttt{qoalahost.call} in the main function, the pass resolves the callee (NetQASM routine) and scans its body for operations implementing \texttt{MemoryEffectOpInterface}. Effects are resolved back to caller-level SSA values by instantiating the callee’s memory effects at the call site. Concretely, a memory effect that targets a routine argument is interpreted as targeting the corresponding value passed by the caller. Each call site therefore yields a concrete set of read and write effects on SSA values in the host program.

Two call sites conflict if they access the same SSA value and at least one performs a write. In the current implementation, every QMem operation (and therefore every NetQASM operation it lowers to) declares a \texttt{MemWrite} effect on each of its qubit operands; \texttt{MemRead} is not used. Concretely, this means any two call sites that share a qubit-typed SSA operand are treated as conflicting, regardless of what the routines actually do with the qubit, and a precedence edge is added between the corresponding blocks. The richer read/write taxonomy in the bullet above is therefore the abstract framework; today the conservative ``any-share-is-a-conflict'' instantiation suffices and avoids reasoning about quantum no-cloning at the precedence level. To avoid introducing cycles, precedence edges are oriented according to the existing lexical block order. Reordering calls to quantum routines is semantically unsafe, as it may change the sequence of side effects on quantum memory; therefore, the compiler only introduces precedence constraints that are consistent with the original program order.

\paragraph{Building the block dependency graph.}
The pass constructs a mapping by aggregating the following sources:

\begin{enumerate}
  \item \textbf{Control-flow predecessors:} for every block, all direct Control Flow Graph (CFG) predecessors.
  \item \textbf{SSA dependencies:} if an operation in block $B$ uses a value produced in block $A$,
        then $B$ depends on $A$.
  \item \textbf{Classical communication ordering:} the $i$-th communication operation depends on the
        $(i\!-\!1)$-th; if they occur in different blocks, a block-level precedence edge is added.
  \item \textbf{Request routine ordering:} analogous to communication, but for NetQASM
        \texttt{request\_routine} calls.
  \item \textbf{Memory side-effect conflicts:} as described above.
\end{enumerate}

After collecting all edges, the pass performs a transitive reduction to remove redundant
dependencies, keeping the graph minimal but semantically equivalent.

\paragraph{Floater-to-branch propagation.}
When the program is targeted at the online runtime scheduler, the precedence pass performs an additional rewrite step before annotating blocks. The runtime walks the host's block sequence following its terminators: when a block ends in a \texttt{cf.cond\_br}, control jumps to one of the two successors and any block placed after the conditional in lexical order is reachable only through that branch. A \emph{floater} block, defined as a block with no CFG predecessors that is not a pure-CF bridge between two other blocks, is therefore reachable only through sequential fall-through. If such a floater appears \emph{after} a conditional-branch block~$C$ but is transitively needed by some block reachable after $C$, the runtime would skip over it and the values it defines would be missing.

The pass repairs this in two complementary ways. (i) If a floater $F$ already lies before $C$ in the IR, the pass adds $F$ as an explicit dependency of $C$, so that the block-reordering MILP cannot move $F$ past $C$. (ii) If $F$ lies after $C$, the pass checks whether $F$'s own constraints (data dependencies, the latest classical-communication and request-routine predecessors) are satisfiable before $C$; if they are, the pass calls \texttt{moveBefore} on $F$ to permute it ahead of $C$ in the IR and adds the dependency edge as well. Bridge blocks and blocks with explicit CFG predecessors are never moved. This is the only place in the pipeline where the precedence-tracking pass mutates the order of blocks; downstream MILP-based reordering operates on the resulting graph as a fixed input. When the static-scheduler mode is selected, only step (i) is needed and EPR-request blocks are exempt so that they remain pipelined with their corrections.

\paragraph{Annotating blocks.}
Each block $B$ is assigned a unique identifier (\texttt{block\_0}, \texttt{block\_1}, \dots) and is
annotated with:

\begin{itemize}
  \item its ID,
  \item the list of control-flow predecessors,
  \item the list of dependencies (dataflow predecessors and side-effect order),
  \item the previous communication block (if any),
  \item the previous request-routine block (if any).
\end{itemize}

This information is packaged into \texttt{qoalahost.blk\_meta <id, predecessors, dependencies, prev\_comm, prev\_ent>} which is inserted as the first operation of the block. This information is used when re-ordering blocks, see \autoref{subsec:reordering}, and is also added to the meta information of blocks in \texttt{.iqoala} programs. It's used by the runtime to build the dependency graph of tasks instead of considering the program as linear, see \autoref{apx:non-linear}.

\subsection{Block re-ordering MILP model in LIR}
\label{subsec:reordering}

Once the program is in QoalaLIR form, the compiler runs a series of LIR-level scheduling-oriented analyses and transformations. We describe them in pipeline order, starting with block re-ordering.

Lowering a Qoala program to an efficient executable requires determining a legal
and latency-efficient block order for the block structure produced by
functionization and precedence analysis. Although the Qoala compiler exposes a
partial order through the precedence DAG, many blocks remain unordered, enabling
local reordering for optimization.

We formulate block reordering as a Mixed-Integer Linear Program (MILP).
The MILP introduces abstract start-time variables for operations as auxiliary variables whose sole purpose is to enforce relative ordering constraints.
These variables do not represent an executable runtime schedule; instead, they are used to derive a consistent total order of blocks that respects:
(i) intra-task operations serialization,
(ii) block-level precedence constraints,
(iii) the fixed internal structure of QL/QC blocks and,
(iv) exclusive access to classical and quantum resources via FCFS constraints
Among all block orders satisfying these constraints, the objective is to minimize the total lifetime of all logical qubits.

Importantly, the MILP does not produce a runtime execution schedule; it produces an optimized block order that is materialized by permuting blocks in \texttt{qoalahost.main\_func}. Actual task scheduling and execution remain the responsibility of the Qoala runtime. In \autoref{apx:reordering-ops} we propose a similar formulation at operation granularity.

\subsubsection{Sets and parameters}

Let $O$ denote the set of all operations in the program. We distinguish classical operations $O_C = O_{CL} \cup O_{CC}$ and quantum operations $O_Q = O_{QL} \cup O_{QC}$, where: $O_{CL}$ and $O_{QL}$ are local (intra-node) operations, and $O_{CC}$ and $O_{QC}$ are communication operations involving remote nodes. Each operation $o \in O$ has a fixed duration $\mathrm{dur}(o)$, provided by the backend timing model. In near-term systems, the actual duration of some operations can vary between executions (e.g., entanglement generation is probabilistic); the model nevertheless takes each duration to be a fixed representative value (e.g., the expected value). All times in the model are expressed as non-negative integers in units of one ``tick'', which we equate to one nanosecond; this matches the resolution at which the Qoala runtime keeps wall-clock time and lets us encode every start time, duration, and gap as an integer SCIP variable rather than a continuous one.

Let $B$ be the set of compiler-generated blocks. Each block $b \in B$ consists of an ordered list of operations $\mathrm{ops}(b) = \bigl[o_{b,1}, \dots, o_{b,\mathrm{len}(b)}\bigr] \subseteq O$, and is assigned a block type $\mathrm{type}(b) \in \{\mathrm{CL}, \mathrm{CC}, \mathrm{QL}, \mathrm{QC}\}$, determined by the structure of its operations: classical blocks contain only classical operations, quantum-local blocks contain a local quantum routine call, and quantum-communication blocks contain a remote entanglement or communication call. By construction, quantum blocks follow a structured pattern consisting of a classical pre-task, a quantum task, and a classical post-task.

The compiler further produces a block-level precedence DAG $G = (B,E)$, where an edge $(b,b') \in E$ indicates that all operations in block $b$ must complete before any operation in block $b'$ may begin. We write $E^+$ for the transitive closure of this relation.

From each block we derive a sequence of tasks. A task is defined as a maximal contiguous subsequence of operations within a block that must execute atomically on a single resource class, either classical (\textsf{C}) or quantum (\textsf{Q}). For a task $\tau$, we define:
\begin{itemize}
  \item $\mathrm{block}(\tau) \in B$, the block to which the task belongs;
  \item $\mathrm{group}(\tau) \in \{\textsf{C}, \textsf{Q}\}$, its resource group;
  \item $\mathrm{ops}(\tau)$, the ordered list of operations belonging to task $\tau$, which is a contiguous subsequence of $\mathrm{ops}(\mathrm{block}(\tau))$;
  \item $\mathrm{first}(\tau)$, the first operation in $\mathrm{ops}(\tau)$;
  \item The total task duration
  \begin{equation}
      \mathrm{dur}(\tau) = \sum_{o \in \mathrm{ops}(\tau)} \mathrm{dur}(o)
    \label{eq:task-dur}
  \end{equation},
\end{itemize}

Let $Q$ denote the set of logical qubits used in the program. Each qubit $q \in Q$ is associated with: (i) a unique allocation operation $\mathrm{alloc}(q) \in O_Q$ (either a local initialization or an entanglement-generation operation), and (ii) a unique measurement operation $\mathrm{meas}(q) \in O_{QL}$. The lifetime of a qubit is then the time elapsed between the completion of its allocation and the completion of its measurement. Qubits that are never measured by the program (e.g.\ qubits whose final state is communicated through a non-measurement-based protocol) are dropped from the objective in the current implementation; principled handling of meas-less qubits is left to future work.

Finally, we introduce a sufficiently large constant $M$ used in so-called big-$M$ disjunctive constraints, a standard modeling technique in mixed-integer linear programming for encoding conditional ordering constraints \cite{wolsey1998integer, NemhauserWolsey1988}. We choose
\begin{equation}
  M = 2 \sum_{o \in O} \mathrm{dur}(o),
  \label{eq:reordering-bigM}
\end{equation}
which safely upper-bounds any feasible execution horizon.

\paragraph{Construction from IR.}
In \autoref{apx:milp-extraction}, we describe how the sets $B$, $T$, $Q$, the block types, task decomposition, precedence edges, and qubit allocation/measurement pairs are systematically extracted from the QoalaHost MLIR representation.

\subsubsection{Decision variables}

For each operation $o \in O$, the model uses an integer start-time variable $\mathrm{start}(o) \in \mathbb{Z}_{\ge 0}$ (in ticks).

For each unordered block pair $(b,b')$, we introduce a binary variable $z_{bb'} \in \{0,1\}$ indicating which block is first:
\begin{equation}
  z_{bb'} =
  \begin{cases}
    1, & \text{if block $b$ precedes block $b'$},\\
    0, & \text{if block $b'$ precedes block $b$}.
  \end{cases}
  \label{eq:zbb-def}
\end{equation}

For each qubit $q \in Q$, its lifetime is defined as:
\begin{equation}
  l_q = \mathrm{start}(\mathrm{meas}(q)) - \mathrm{start}(\mathrm{alloc}(q))
  \label{eq:qubit-lifetime}
\end{equation}

Note that \autoref{eq:qubit-lifetime} should be $l_q = \mathrm{start}(\mathrm{meas}(q)) + \mathrm{dur}(\mathrm{meas}(q)) - \Bigl(\mathrm{start}(\mathrm{alloc}(q)) + \mathrm{dur}(\mathrm{alloc}(q)) \Bigr)$. However, $\mathrm{dur}(\mathrm{meas}(q))$ and  $\mathrm{dur}(\mathrm{alloc}(q))$ are constants and do not change the optimization results.

\subsubsection{Constraints}

\paragraph{Intra-task serialization.}
For a task $\tau$ whose operations are $\mathrm{ops}(\tau) = [o_{\tau,1},\dots,o_{\tau,n_\tau}]$,
\begin{equation}
  \mathrm{start}(o_{\tau,i+1})
  =
  \mathrm{start}(o_{\tau,i})
  +
  \mathrm{dur}(o_{\tau,i}),
  \quad i = 1,\dots,n_\tau-1.
  \label{eq:reorder-intra-task}
\end{equation}

\paragraph{Block precedence.}
For each $(b,b') \in E^+$, we impose:
\begin{equation}
  \mathrm{start}(\mathrm{first}(\tau^{b'}))
  \ge
  \mathrm{start}(\mathrm{first}(\tau^{b})) + \mathrm{dur}(b),
  \label{eq:block-dag}
\end{equation}
where $\mathrm{dur}(b)$ is the sum of durations of all tasks in $b$. As an implementation detail, the SCIP encoding does not materialize $\mathrm{dur}(b)$ as a constant: it constrains $\mathrm{start}$ of the first operation of $\tau^{b'}$ to be at least $\mathrm{start}(\mathrm{last}(b)) + \mathrm{dur}(\mathrm{last}(b))$, where $\mathrm{last}(b)$ is the last operation of $b$. The intra-task and intra-block constraints already chain the operations of $b$ in series, so $\mathrm{start}(\mathrm{last}(b)) + \mathrm{dur}(\mathrm{last}(b)) = \mathrm{start}(\mathrm{first}(\tau^{b})) + \mathrm{dur}(b)$, which makes the two encodings equivalent at every feasible solution.

\paragraph{Intra-block precedence.}
Quantum blocks have a fixed internal order $\tau_1 \to \tau_2 \to \tau_3$, encoded as:
\begin{equation}
  \mathrm{start}(\mathrm{first}(\tau_2))
  \ge
  \mathrm{start}(\mathrm{first}(\tau_1)) + \mathrm{dur}(\tau_1),
  \label{eq:intra-block-1}
\end{equation}
\begin{equation}
  \mathrm{start}(\mathrm{first}(\tau_3))
  \ge
  \mathrm{start}(\mathrm{first}(\tau_2)) + \mathrm{dur}(\tau_2).
  \label{eq:intra-block-2}
\end{equation}

% \paragraph{Qubit lifetime feasibility.}
% For every qubit $q \in Q$, the total lifetime must be strictly positive:
% \begin{equation}
%   l_q \ge 0,
%   \qquad \forall q \in Q.
% \end{equation}

\paragraph{FCFS ordering between blocks on the same resource.}
Here, “first” refers to the relative order decided by the MILP variables $z_{bb'}$, not to the original textual order of blocks in the intermediate representation.
When two blocks $b, b'$ contain tasks using the same resource group, a
First-Come-First-Served (FCFS) constraint is imposed by introducing a binary
variable $z_{bb'} \in \{0,1\}$ that selects which block is ordered first.

If both are quantum blocks, each decomposed into three tasks $\tau_i^b$ and $\tau_i^{b'}$ for $i=1,2,3$, we enforce FCFS independently for every corresponding task pair:
\begin{equation}
  \mathrm{start}(\mathrm{first}(\tau_i^{b'}))
  \ge
  \mathrm{start}(\mathrm{first}(\tau_i^b)) + \mathrm{dur}(\tau_i^b)
  - M(1 - z_{bb'}),
  \label{eq:fcfs-q-forward}
\end{equation}
\begin{equation}
  \mathrm{start}(\mathrm{first}(\tau_i^b))
  \ge
  \mathrm{start}(\mathrm{first}(\tau_i^{b'})) + \mathrm{dur}(\tau_i^{b'})
  - M z_{bb'}.
  \label{eq:fcfs-q-backward}
\end{equation}

If at least one of the two blocks is classical (and therefore consists of a single task), we apply FCFS only to the classical-level tasks.  In particular, when one block is classical and the other is quantum, the constraints below decide whether the classical block executes before or after the pre-task (first classical task) of the quantum block:
\begin{equation}
  \mathrm{start}(\mathrm{first}(\tau^{b'}))
  \ge
  \mathrm{start}(\mathrm{first}(\tau^{b})) + \mathrm{dur}(\tau^{b})
  - M(1 - z_{bb'}),
  \label{eq:fcfs-c-forward}
\end{equation}
\begin{equation}
  \mathrm{start}(\mathrm{first}(\tau^{b}))
  \ge
  \mathrm{start}(\mathrm{first}(\tau^{b'})) + \mathrm{dur}(\tau^{b'})
  - M z_{bb'}.
  \label{eq:fcfs-c-backward}
\end{equation}
Together, \eqref{eq:fcfs-q-forward}–\eqref{eq:fcfs-c-backward} ensure that, for any pair of blocks sharing a resource (classical or quantum), tasks are executed in a globally FCFS-consistent order without overlap.

\subsubsection{Objective}

The primary objective of the reordering model is to minimize the total lifetime of all logical qubits:
\begin{equation}
  \min \sum_{q \in Q} l_q .
  \label{eq:objective-primary}
\end{equation}

This objective captures the quantum footprint of the program by directly penalizing orders in which qubits remain allocated for long periods before measurement. Since multiple orders may attain the same optimal value of \autoref{eq:objective-primary}, the model employs an exact two-phase lexicographic optimization procedure.

In Phase 1, the MILP is solved with objective \autoref{eq:objective-primary}, yielding the optimal value $z^\star$. In Phase~2, the model is re-solved with the additional constraint
\begin{equation}
  \sum_{q \in Q} l_q = z^\star ,
  \label{eq:primary-fixed}
\end{equation}
which fixes the primary objective exactly. A secondary objective is then introduced to select a canonical solution among all primary-optimal orders. The tie-breaker uses the qubit-allocation order $\pi$ produced by the primary solution: qubits are ranked $0, \dots, K-1$ in the order in which their allocation operations start, and we then minimize a weighted sum of measurement start times,
\begin{equation}
  \min \sum_{q \in Q} (K - \pi(q)) \cdot \mathrm{start}(\mathrm{meas}(q)),
  \label{eq:reorder-secondary}
\end{equation}
where $\pi(q) \in \{0,\dots,K-1\}$ is the rank of $q$'s allocation in the primary schedule, so weights run from $K$ (earliest-allocated qubit) down to $1$ (last-allocated). Among primary-optimal solutions the secondary objective therefore prefers the one in which qubits allocated earlier are also measured earlier, producing a stable and deterministic ordering without affecting the optimal qubit-lifetime value.

The use of a two-phase lexicographic formulation, together with solver-level determinism guarantees, is discussed in detail in \autoref{apx:scip-determinism}.

\subsubsection{Correctness}
\label{subsec:reordering-correctness}
The reordering pass is structured to preserve externally observable program behavior. Block-precedence constraints (\autoref{eq:block-dag}) prevent the MILP from reordering any pair of blocks already ordered by the precedence DAG $E^+$, which captures protocol-induced communication ordering (\texttt{prev\_comm}, \texttt{prev\_ent}), control-flow dependencies, and side effects on shared quantum state propagated by the precedence-tracking pass during lowering. Intra-block-structure constraints (\autoref{eq:intra-block-1}--\autoref{eq:intra-block-2}) keep the pre/routine/post decomposition of every quantum block in fixed order, so CPS--QPS hand-off semantics are unchanged. FCFS resource-exclusivity constraints (\autoref{eq:fcfs-q-forward}--\autoref{eq:fcfs-c-backward}) enforce a feasible schedule on every shared classical and quantum resource. Any feasible MILP solution therefore corresponds to a total order that is consistent with the partial order produced by lowering; reordering only resolves freedoms left open by that partial order and never alters the values produced, sent, or observed by any block. We do not yet provide a mechanized correctness proof; \autoref{sec:evaluation} instead checks observable correctness by comparing decrypted simulation outputs against the deterministic expected values of each benchmark.

\subsubsection{Scalability}
\label{subsec:reordering-scalability}
The model contains an integer start-time variable per operation, i.e.\ $O(|O|)$ continuous-domain variables, and a binary ordering variable $z_{bb'}$ per unordered block pair, i.e.\ up to $|B|(|B|-1)/2$ binary variables. The constraint count is dominated by the FCFS disjunctions, which also scale as $O(|B|^{2})$. As program size grows, $|B|$ grows roughly linearly while the count of unordered block pairs grows quadratically, so solve time is expected to grow super-linearly in $|B|$. Compilation in Qoala is performed offline, prior to runtime submission, and is not subject to real-time constraints (see \nameref{dc:offline}); we are therefore willing to pay a seconds-scale solve cost because the resulting block order materially shortens qubit lifetimes and thereby improves execution fidelity at runtime. \autoref{sec:evaluation} reports the measured solve times on the BQC benchmark.

\subsubsection{Post-processing}

The MILP solver produces a concrete order by assigning a start time $\mathrm{start}(o)$ to every modeled operation $o \in O$. To turn this ordering into an executable QoalaLIR program, we post-process the solution by translating these start times into a total order of blocks and then reordering the blocks in the \texttt{qoalahost.main\_func} accordingly.

\paragraph{From operation times to a block order.}
For each modeled block $b \in B$, we extract a representative start time from the solution. In the implementation, blocks are ordered by the start time of their first operation (equivalently, by the start time of the first task in $\mathrm{tasks}(b)$). Sorting blocks by this key yields an ordered list of block identifiers
\begin{equation}
  \mathrm{orderedIds}
  =
  [\mathrm{id}(b_{\pi(1)}),\dots,\mathrm{id}(b_{\pi(|B|)})],
  \label{eq:milp-ordered-block-ids}
\end{equation}
where $\pi$ is the permutation induced by the MILP start times.

\paragraph{In-place reordering of \texttt{qoalahost.main\_func}.}
The rewriter then permutes the MLIR blocks of the \texttt{qoalahost.main\_func} to match the MILP order in \autoref{eq:milp-ordered-block-ids}. Each MLIR block carries a \texttt{qoalahost.blk\_meta} operation with a string \texttt{block\_id}; we first build a map from block identifiers to MLIR blocks and then move blocks using MLIR's \texttt{moveBefore} operation.

Two special cases are handled explicitly in the implementation:

\begin{itemize}
  \item \textbf{Pinned entanglement-request blocks.}
  When entanglement requests are grouped, blocks that call a \texttt{netqasm.request\_routine} (i.e., QC blocks) are moved to the beginning of the function in their original IR order and are excluded from the MILP-based permutation. This preserves the intended ``single request routine per program'' structure while still allowing the remaining blocks to be reordered, see \nameref{dc:short-vs-long-view}.

  \item \textbf{Return block placement.}
  Any block containing a \texttt{qoalahost.return} is kept as the final block in the function body. After applying the reordering, the implementation moves this return block (if present) to the end to maintain a well-formed main function.
\end{itemize}

\subsection{Deadline estimation MILP model in LIR}
\label{subsec:deadline-model}

After block reordering, the compiler holds a fixed linear sequence of QoalaHost blocks $B = [b_1, b_2, \dots, b_{|B|}]$, but the runtime must still decide when each block should execute. Since blocks may contain both classical and quantum tasks, and since qubit lifetimes impose global timing restrictions, the compiler annotates each block with deadlines indicating the latest times by which the block should ideally begin execution. These deadlines are soft: missing one does not abort the program but signals to the runtime that the configuration the compiler optimized for is off track. The runtime then decides whether to keep executing, abandon, or retry, depending on its scheduling policy and on the qubit-lifetime margin the deadline encodes; see the corresponding paragraph in \autoref{sec:architecture} for the architectural rationale.

To compute these deadlines, we solve a global timing model at the LIR level. The model assigns concrete start times to all operations while respecting
(i) intra-task serialization,
(ii) intra-block task sequencing,
(iii) the fixed block order,
(iv) minimum inter-block gap consistency,
(v) qubit lifetime feasibility,
(vi) program horizon bound,
(vii) group-consistent FCFS ordering between consecutive blocks.
The model is not producing a runtime schedule: it is computing a feasibility envelope from which per-block deadlines are derived. The runtime executes blocks subject to jitter, multitasking with other programs on the same CPS/QPS, and longer-than-expected entanglement attempts; the envelope must therefore include slack the runtime can absorb without missing a deadline. Concretely, we introduce a non-negative gap variable $G_i$ between every consecutive block pair (see \autoref{eq:gap-def}), and among all feasible global solutions we maximize the minimum gap $g_{\min} = \min_i G_i$. This max-min objective is genuinely distinct from minimizing any single gap and from minimizing the gap sum: it spreads slack time uniformly across the program, so that no consecutive pair of blocks is forced into an unrealistically small time window and no single part of the schedule monopolizes the available margin.

Importantly, the solution of this model is not interpreted as a concrete execution schedule. Instead, the derived timing information is post-processed
into relative block deadlines, which are embedded in \texttt{qoalahost.blk\_meta} and later consumed by the Qoala node scheduler. A related, finer-grained operation-level formulation is provided in
\autoref{apx:deadlines-ops}.

\paragraph{From block ordering to executable deadlines.} 
At first glance, the deadline-estimation model may appear redundant with the
block reordering MILP introduced in \autoref{subsec:reordering}, since both
formulations introduce start-time variables and reason about temporal
relationships between operations. However, the two MILPs serve fundamentally
different purposes and operate under different degrees of freedom.

The block reordering MILP is a combinatorial ordering model: its goal is
to choose a total order of blocks that satisfies precedence and resource
constraints while minimizing qubit lifetimes. The start-time variables in that
model are purely auxiliary and are used only to induce a consistent block
ordering; the resulting values are not interpreted as a runtime schedule.

In contrast, the deadline-estimation MILP assumes that the block order is
already fixed and immutable. Its purpose is to compute a timing envelope
for that fixed order by assigning concrete start times to operations so as to
maximize the \emph{smallest} inter-block gap (and thereby spread slack evenly,
not minimize it), subject to qubit-lifetime and resource-feasibility
constraints. The slack is what gives the runtime room to absorb deviations
from the cost model; the solution of this second model is used directly to
derive block-level deadlines consumed by the Qoala runtime.

Because the two models optimize different objectives over different decision
spaces, ordering versus timing, they cannot be meaningfully combined into a
single MILP without either over-constraining the optimization or losing the
ability to extract interpretable deadlines. Separating them also improves
solver robustness and allows each model to remain conceptually and
computationally tractable.

\subsubsection{Sets and parameters}

The sets and most parameters are identical to those of the block reordering model (\autoref{subsec:reordering}), and are derived from the same compiler analysis (see \autoref{apx:milp-extraction}). We briefly restate them here for completeness and highlight the differences.

Let $O$ denote the set of all operations in the program, where each operation $o \in O$ has a fixed duration $\mathrm{dur}(o)$.

Operations are grouped into a set $T$ of tasks, where each task $\tau \in T$ is a maximal contiguous sequence of operations executed on a single resource group (\textsf{C} or \textsf{Q}).  
For each task $\tau$, let $\mathrm{ops}(\tau)$ denote its ordered operations, $\mathrm{first}(\tau)$ its first operation, and its total duration (see \autoref{eq:task-dur}).

The global block order is a fixed list $B = [b_1,\dots,b_{|B|}]$, obtained after block reordering. Each block $b_i$ consists of an ordered sequence of tasks $[\tau^{b_i}_1,\dots,\tau^{b_i}_{k_i}]$ whose internal structure is fixed by the compiler.

Let $Q$ be the set of logical qubits. Each qubit $q \in Q$ is allocated at an operation $\mathrm{alloc}(q)$ and later measured at an operation $\mathrm{meas}(q)$. The maximum allowed qubit lifetime is given by the parameter $L_{\max}$.

Unlike the reordering model, which uses a big-$M$ constant for disjunctive ordering, the deadline model uses a global program horizon bound
\begin{equation}
  H = 2 \sum_{o \in O} \mathrm{dur}(o),
  \label{eq:deadline-H}
\end{equation}
which bounds the completion time of every timing assignment the model produces. Although $H$ takes the same value as the big-$M$ constant of \autoref{eq:reordering-bigM}, the two play different roles. $M$ is a purely technical constant: it only needs to be large enough that, depending on the value of $z_{bb'}$, the right-hand side of one of the two disjunctive constraints becomes sufficiently negative for that constraint to be trivially satisfied. $H$, in contrast, is a modeling parameter: it is an explicit upper bound on the completion time of the program (\autoref{eq:deadline-horizon}), and can be set to a tighter value to constrain the derived deadlines further. Because the tasks of a block run back to back (\autoref{eq:deadline-intra-task} and~\ref{eq:deadline-intra-block}) and consecutive blocks do not overlap (\autoref{eq:deadline-block-precedence}), the completion time of the program is the total duration $\sum_{o \in O} \mathrm{dur}(o)$ plus the sum of the gaps $G_i$ defined below. Unless the qubit-lifetime constraint binds, the optimal minimum gap is therefore $\lfloor (H - \sum_{o \in O} \mathrm{dur}(o)) / (|B| - 1) \rfloor$: $H$ sets the slack budget that the derived deadlines share out. With the default of \autoref{eq:deadline-H}, the runtime receives as much total slack as the nominal duration of the program itself. In future work, $H$ could instead be derived from the requirements of the application, for instance from the fidelity it must reach.

By the time the deadline model is invoked, the block re-ordering pass has already produced the totally ordered sequence $b_1, \dots, b_{|B|}$, and the deadline model assumes this linear chain $b_1 \prec b_2 \prec \dots \prec b_{|B|}$ as its precedence graph: the inter-block gap variables introduced below are defined per consecutive pair, and the program-horizon constraint anchors a single tail block. Generalising the model to a non-linear DAG would require revisiting both, and is left for future work.

\subsubsection{Decision variables}

For each operation $o \in O$, introduce an integer start time $\mathrm{start}(o) \in \mathbb{Z}_{\ge 0}$ (in ticks; same convention as in \autoref{subsec:reordering}).

For every consecutive block pair $(b_i, b_{i+1})$, define the inter-block gap
\begin{equation}
  G_i
  =
  \mathrm{start}(\mathrm{first}(\tau^{b_{i+1}}_1))
  -
  \Bigl(
    \mathrm{start}(\mathrm{last}(\tau^{b_i}_{k_i}))
    +
    \mathrm{dur}(\mathrm{last}(\tau^{b_i}_{k_i}))
  \Bigr).
  \label{eq:gap-def}
\end{equation}

We introduce one scalar variable $g_{\min} \in \mathbb{Z}_{\ge 0}$ (in ticks) representing the minimum inter-block gap across the entire block sequence.

\subsubsection{Constraints}

\paragraph{Intra-task serialization.}
For a task $\tau$ whose operations are $\mathrm{ops}(\tau) = [o_{\tau,1},\dots,o_{\tau,n_\tau}]$,
\begin{equation}
  \mathrm{start}(o_{\tau,i+1})
  =
  \mathrm{start}(o_{\tau,i})
  +
  \mathrm{dur}(o_{\tau,i}),
  \quad i = 1,\dots,n_\tau-1.
  \label{eq:deadline-intra-task}
\end{equation}

\paragraph{Intra-block task sequencing.}
Within each block $b_i$ the task order is fixed:
\begin{equation}
\begin{aligned}
  \mathrm{start}(\mathrm{first}(\tau^{b_i}_{j+1}))
  &=
  \mathrm{start}(\mathrm{last}(\tau^{b_i}_{j}))
  +
  \mathrm{dur}(\mathrm{last}(\tau^{b_i}_{j})), \\
  &\qquad j = 1,\dots,k_i-1
\end{aligned}
\label{eq:deadline-intra-block}
\end{equation}

\paragraph{Block precedence.}
Consecutive blocks must not overlap:
\begin{equation}
  \mathrm{start}(\mathrm{first}(\tau^{b_{i+1}}_1))
  \ge
  \mathrm{start}(\mathrm{last}(\tau^{b_i}_{k_i}))
  +
  \mathrm{dur}(\mathrm{last}(\tau^{b_i}_{k_i})).
  \label{eq:deadline-block-precedence}
\end{equation}

If at least one of the blocks is classical (thus having a single task), we impose FCFS only on the first tasks:
\begin{equation}
  \mathrm{start}(\mathrm{first}(\tau^{b_{i+1}}))
  \ge
  \mathrm{start}(\mathrm{first}(\tau^{b_i}))
  +
  \mathrm{dur}(\tau^{b_i}).
  \label{eq:deadline-fcfs-c}
\end{equation}

\paragraph{Minimum-gap consistency.}
Each inter-block gap must be at least $g_{\min}$:
\begin{equation}
  G_i \ge g_{\min}.
  \label{eq:deadline-min-gap}
\end{equation}

\paragraph{Qubit lifetime feasibility.}
For every qubit $q \in Q$, the total lifetime must not exceed $L_{\max}$ and be strictly positive:
\begin{equation}
\begin{split}
  0 \le \mathrm{start}(\mathrm{meas}(q))
  +
  \mathrm{dur}(\mathrm{meas}(q)) \\
  \quad -
  \bigl(
    \mathrm{start}(\mathrm{alloc}(q))
    +
    \mathrm{dur}(\mathrm{alloc}(q))
  \bigr)
  \le L_{\max}.
\end{split}
\label{eq:deadline-lifetime}
\end{equation}

\paragraph{Program horizon bound.}
Let the last block $b_{|B|}$ have tasks $[\tau^{b_{|B|}}_1,\dots,\tau^{b_{|B|}}_{k_{|B|}}]$. Then the program must finish before $H$:
\begin{equation}
  \mathrm{start}(\mathrm{last}(\tau^{b_{|B|}}_{k_{|B|}}))
  +
  \mathrm{dur}(\mathrm{last}(\tau^{b_{|B|}}_{k_{|B|}}))
  \le H.
  \label{eq:deadline-horizon}
\end{equation}

\paragraph{Group-consistent FCFS ordering.}
If two consecutive blocks execute on the same resource type, their corresponding tasks must respect FCFS ordering.

If both $b_i$ and $b_{i+1}$ are structured quantum blocks with three tasks each, then for $j \in \{1,2,3\}$:
\begin{equation}
  \mathrm{start}(\mathrm{first}(\tau^{b_{i+1}}_{j}))
  \ge
  \mathrm{start}(\mathrm{first}(\tau^{b_i}_{j}))
  +
  \mathrm{dur}(\tau^{b_i}_{j}).
  \label{eq:deadline-fcfs-q}
\end{equation}

\subsubsection{Objective}

The objective of the deadline estimation model is to maximize the minimum gap between any two consecutive blocks:
\begin{equation}
  \max\; g_{\min}.
  \label{eq:deadline-objective}
\end{equation}

Maximizing $g_{\min}$ distributes slack time uniformly across the fixed block sequence, preventing timing assignments in which consecutive blocks are forced into unnecessarily tight execution windows unless required by qubit-lifetime constraints. The resulting value $g_{\min}^\star$ is used to derive per-block deadlines that are embedded in \texttt{qoalahost.blk\_meta} and consumed by the node scheduler.

As in the reordering model, the objective \autoref{eq:deadline-objective} may admit multiple optimal timing assignments. To ensure a unique and deterministic solution, the model is solved using an exact two-phase lexicographic optimization procedure.

In Phase 1, the MILP is solved with objective \autoref{eq:deadline-objective}, yielding the optimal value $g_{\min}^\star$. In Phase~2, the model is re-solved with the additional constraint
\begin{equation}
  g_{\min} = g_{\min}^\star,
  \label{eq:deadline-primary-fixed}
\end{equation}
which fixes the primary objective exactly. A secondary deterministic objective is then introduced to select a canonical timing assignment among all primary-optimal solutions. We enumerate all modeled operations in the order in which they appear in the intermediate representation, $o_0, \dots, o_{N-1}$, and minimize
\begin{equation}
  \min \sum_{i=0}^{N-1} (i+1) \cdot \mathrm{start}(o_i),
  \label{eq:deadline-secondary}
\end{equation}
which is a stable, IR-order–derived tie-breaker over the feasible region defined by $g_{\min} = g_{\min}^\star$. It does not alter any primary-optimal value of $g_{\min}$.

Details on the solver configuration, determinism guarantees, and the rationale for the two-phase formulation are shared with the reordering model and discussed in \autoref{apx:scip-determinism}.

\subsubsection{Post-processing}

Solving the deadline-estimation MILP yields a global timing assignment, i.e., start times $\mathrm{start}(o)$ for all modeled operations $o \in O$, and therefore implicit gap values $G_i$ for consecutive block pairs via \autoref{eq:gap-def}. The compiler converts this timing assignment into relative block deadlines that can be embedded in \texttt{qoalahost.blk\_meta} and consumed by the node scheduler.

Let $\langle b_1,\dots,b_{|B|}\rangle$ be the fixed block order used by the deadline model (in this model, the precedence graph is the linear chain induced by this order). The compiler chooses the first block $b_1$ as a reference block and computes its end time
\begin{equation}
  t_{\mathrm{ref,end}}
  =
  \mathrm{start}(o^{b_1}_{\mathrm{last}})
  +
  \mathrm{dur}(o^{b_1}_{\mathrm{last}}),
  \label{eq:deadline-ref-end}
\end{equation}
where $o^{b_1}_{\mathrm{last}}$ is the last modeled operation in $b_1$.

For every block $b_i$ (including $b_1$), let $o^{b_i}_{\mathrm{first}}$ be its first modeled operation. The model defines the relative deadline offset of $b_i$ w.r.t.\ the reference block as
\begin{equation}
  d(b_i)
  =
  \mathrm{round}\!\Bigl(\mathrm{start}(o^{b_i}_{\mathrm{first}}) - t_{\mathrm{ref,end}}\Bigr),
  \label{eq:deadline-offset}
\end{equation}
with $d(b_1)$ left undefined (or treated as $0$) since $b_1$ is the reference.

In practice, \autoref{eq:deadline-offset} can yield negative values if the timing assignment places the start of a later block before the reference block has completed (e.g., due to numerical tolerances or because some blocks are excluded from timing anchors). To avoid non-monotone deadline annotations, the compiler enforces a simple correction rule:
\begin{equation}
  d(b_i) \leftarrow \max\!\bigl(d(b_i),\ d_{\mathrm{last}} + 1\bigr),
  \label{eq:deadline-nonnegative-fix}
\end{equation}
where $d_{\mathrm{last}}$ is the most recently assigned valid deadline in the ordered traversal of blocks. This ensures that deadlines are strictly increasing along the block order and can be interpreted as a consistent time-budget sequence by the runtime.

The resulting deadlines are then written into \texttt{qoalahost.blk\_meta} as a dictionary attribute mapping the reference block identifier to the relative offset. For each block $b_i \ne b_1$, the compiler emits:
\begin{equation}
  \texttt{blk\_meta.deadlines}[\,\texttt{id}(b_1)\,] \;=\; d(b_i),
  \label{eq:deadline-annotation}
\end{equation}
where $\texttt{id}(b)$ is the block identifier stored in the metadata. The reference block itself carries no deadline entry. This makes the deadline information self-contained in the executable: the runtime can compare the completion time of $b_1$ against the annotated offsets to decide which blocks are “on time” and therefore eligible for execution, without reconstructing or re-optimizing the global timing model.

\subsection{Quantum memory efficiency analysis in LIR}

The quantum-memory efficiency analysis is implemented as a lightweight static pass over \texttt{qoalahost.main\_func}. Its purpose is to estimate, without scheduling or simulation, how effectively a program reuses qubit memory locations during execution.

The analysis distinguishes between virtual qubits and physical qubits. Virtual qubits correspond to the total number of logical allocations encountered in the program, while physical qubits approximate the maximum number of qubits that must be
simultaneously resident in hardware.

Concretely, the pass walks the main function in program order and inspects every \texttt{qoalahost.call} operation. For each call, it traverses the body of the invoked
NetQASM routine and processes quantum-memory operations as follows:
\begin{itemize}
  \item Every \texttt{netqasm.qalloc} operation increments the virtual-qubit counter.
  \item If no previously measured qubit is available for reuse, the physical-qubit counter
        is incremented; otherwise, a freed memory slot is reused.
  \item Every measurement operation increments a reuse buffer, indicating that a physical
        qubit has been freed and can be reassigned by a subsequent allocation.
\end{itemize}

This mechanism conservatively models qubit reuse by treating measurement as the sole
operation that releases quantum memory. The reuse buffer ensures that sequences of
short-lived qubits do not artificially inflate the physical-qubit estimate.

At the end of the traversal, the analysis computes the efficiency metric
$Q_\mathrm{eff}$ defined in \autoref{eq:qmem-eff}. Programs that allocate many qubits
sequentially and measure them promptly achieve a higher efficiency, while programs that
keep many qubits alive concurrently result in a lower value.

The current implementation does not model entanglement callbacks or asynchronous
entanglement completions; entanglement requests are treated as ordinary allocations within
the called routine. This approximation is sufficient for static comparison across programs
and compiler optimizations, and can be refined in future work as runtime semantics are
extended.

\subsection{Fidelity estimate analysis in LIR}

The QoalaLIR fidelity-estimation analysis is implemented as an MLIR analysis over
\texttt{qoalahost.main\_func} that combines (i) qubit-lifetime information derived
from LIR-level timing analyses and (ii) a qubit-wise count of logical quantum
gates extracted from the called \texttt{netqasm} routines. The output is an
inexpensive approximation of end-to-end success probability used for
evaluation and for guiding optimization heuristics in future works.

\paragraph{LIR-level gate counting.}
Although gate-counting information is also available at earlier stages (QoalaHIR), we intentionally recompute gate counts at the LIR level rather than
reusing cross-level analysis results. This avoids relying on analysis state that
may be invalidated by lowering transformations and ensures that the estimate is
computed from the exact \texttt{netqasm} code that will be emitted to the
executable backend.

Concretely, the analysis walks the \texttt{qoalahost.main\_func} and visits every
\texttt{qoalahost.call}. For each call, it resolves the callee NetQASM routine
and counts quantum operations in its body. Gates are aggregated per logical
qubit identifier, and split into one-qubit and two-qubit categories (reflecting
their different error models). Measurement operations are excluded from the gate
count in the current model (readout error is not modeled explicitly).

\paragraph{Combining gate errors and decoherence.}
The fidelity estimate is computed per qubit and then aggregated across qubits.
For each qubit $q$ with lifetime $t_q$, one-qubit gate count $n^{(1)}_q$, and
two-qubit gate count $n^{(2)}_q$, we compute:
\begin{equation}
ESP_q \;=\;
\Bigl(1-\epsilon_1\Bigr)^{n^{(1)}_q}
\cdot
\Bigl(1-\epsilon_2\Bigr)^{n^{(2)}_q}
\cdot
\left(\tfrac{1}{2}e^{-t_q/T_2}+\tfrac{1}{2}\right),
\label{eq:esp-impl-qubit}
\end{equation}
and the program-level estimate is given by
\begin{equation}
ESP^{*} \;=\; \prod_{q \in Q} ESP_q.
\label{eq:esp-impl-total}
\end{equation}

Compared to the architecture-level expression in \autoref{eq:esp}, the current
implementation omits the $T_1$-dependent relaxation term. This choice is
motivated by the target platforms considered in this work, namely NV
centers~\cite{hermans2022teleportation, pompili2021multinode, pompili2022entanglement}
and trapped ions~\cite{teller2023fiber, teller2021heating}, which typically
satisfy $T_1 \gg T_2$~\cite{abobeih2018onesecond, bruzewicz2019}; on these devices decoherence is dominated by dephasing,
and $T_1$-induced relaxation contributes negligibly over the program
timescales we consider. The model therefore focuses on $T_2$, together with the
gate-error contributions. As in the architecture-level expression
(\autoref{eq:esp}), the product form assumes that gate-error channels and
memory decoherence are statistically independent.

\subsection{Backend and translation}

After the LIR-level analyses and transformations have completed, the backend translates the resulting QoalaLIR module into a textual \texttt{.iqoala} executable. Consistent with standard compiler structure, the backend is intentionally restricted to translation and emission: all semantic transformations and optimizations are completed prior to this stage, and the backend preserves the structure and ordering constraints encoded in QoalaLIR exactly.

\subsubsection{Translation structure}
The backend follows the general design pattern of MLIR’s \texttt{mlir-translate} tools and the conceptual layering of the LLVM backend. Translation proceeds by dispatching each QoalaLIR operation to a dialect-specific translator that constructs a machine-code–like intermediate representation, which we refer to as the iQoalaMC layer. This intermediate model captures the structure of the executable without committing to a concrete textual encoding.

The iQoalaMC layer represents:
(i) QoalaHost instructions corresponding to CPS execution,
(ii) NetQASM instructions belonging to local and request routines executed on the QPS,
(iii) operands such as registers, immediates, and memory references, and
(iv) the overall layout of the executable, including the meta section, host section, subroutine section, and request section.
By separating structural modeling from textual emission, the backend cleanly decouples translation logic from formatting concerns.

\subsubsection{Dialect translators}
Each MLIR dialect used at the LIR level provides a corresponding translator in the backend. QoalaHost operations are translated into host-section instructions, while \texttt{netqasm.local\_routine} and \texttt{netqasm.request\_routine} functions are translated into local and request routines, respectively. During this process, block-level metadata produced earlier in the pipeline, such as dependencies, predecessors, deadlines, and communication-ordering constraints, is copied verbatim into the corresponding fields of the iQoalaMC representation. This ensures that all ordering and scheduling constraints required by the Qoala runtime are preserved without reinterpretation.

\paragraph{Block arguments and \texttt{copy\_cval}.}
\label{para:copy-cval}
The MIR$\rightarrow$LIR lowering eliminates structured control flow by rewriting \texttt{scf} ops to the unstructured \texttt{cf} dialect (\autoref{sec:lowering-mir-to-lir}). When \texttt{scf.if} yielded values across its arms, the resulting \texttt{cf.cond\_br} carries the yielded values as block arguments of its destination block. The iQoala executable format has no analogue of block arguments: blocks are plain sequences of instructions selected by jumps. The translator therefore reifies each block argument as a register and, immediately before every \texttt{cf.br} or \texttt{cf.cond\_br}, emits a \texttt{copy\_cval} instruction per block argument that copies the source value into the block-argument register. The conditional or unconditional jump is then emitted as usual. This keeps the branching front-end mechanism described in \autoref{subsec:impl-branching} consistent end-to-end while staying within the iQoala instruction set.

\subsubsection{Executable model and printing}
The backend maintains a shared iQoala Model, which serves as a structured in-memory representation of the executable being constructed. This model stores sections, routines, labels, and metadata in a form that mirrors the \texttt{.iqoala} file format.
Once translation is complete, a dedicated printer traverses the model and emits the final textual executable, generating the appropriate section headers, instruction encodings, and metadata fields.

Because QoalaLIR already enforces a structure compatible with the executable format, the backend performs no additional analysis or optimization and functions purely as a lowering and printing layer. This design keeps the backend simple and robust, and ensures that the semantics established by earlier compiler passes are preserved exactly in the generated \texttt{.iqoala} program.

\subsubsection{VirtID allocation}
\label{subsec:backend-virtid}

Virtual qubit identifiers (VirtIDs) provide a symbolic abstraction over physical quantum memory, allowing programs to remain hardware-agnostic while enabling the runtime to bind virtual qubits to concrete physical resources at execution time (see \autoref{subsubsec:system_model-qoala_program}). In the backend, VirtID allocation is therefore a purely symbolic process whose goal is to assign consistent identifiers to quantum allocations in the emitted \texttt{.iqoala} executable.

VirtIDs are assigned during backend translation under the assumption of linear execution, consistent with Qoala’s single-threaded CPS and QPS execution model. The backend processes each NetQASM routine in program order and maintains a pool of available VirtIDs. This local linearity does not extend to block-level execution: the runtime may interleave or delay blocks subject to
explicit precedence constraints, which are tracked separately during MIR-to-LIR
lowering, see \autoref{subsubsec:precedences}. Whenever a \texttt{netqasm.qalloc} operation is encountered, the backend assigns it a VirtID drawn from this pool; if no VirtID is currently available, a fresh identifier is created. Conversely, when a qubit is measured and its value is no longer needed, the corresponding VirtID is returned to the pool and may be reused by subsequent allocations.

This strategy maximizes reuse of VirtIDs while preserving correctness. For example, two consecutive allocate–measure sequences may reuse the same VirtID, whereas two allocations that overlap in lifetime must be assigned distinct identifiers. The resulting VirtID assignments accurately reflect the maximum number of simultaneously live qubits required by the program, while avoiding unnecessary proliferation of virtual identifiers.

The choice of VirtID allocation can influence runtime behavior and scheduling decisions. We discuss the implications of VirtID reuse in more detail, and motivate its importance for execution, in \autoref{apx:virtids}.

\section{Evaluation}
\label{sec:evaluation}

This section evaluates the compiler pipeline and the optimization and analysis passes through both density-matrix simulations and IR-level static analyses. The aim of the evaluation is twofold: first, to quantify how much our compile-time transformations affect end-to-end execution fidelity in regimes where qubit-memory decoherence and communication latency dominate the error budget; and second, to verify that the static metrics computed directly from the compiler IR (\autoref{sec:architecture}) are reliable enough to be used as a fast proxy for full-stack simulation when comparing compilation strategies.

\subsection{Assumptions}
\label{sec:eval-assumptions}

For all experiments, we make a number of simplifying assumptions in order to isolate the effect of compilation from runtime-level concerns. These assumptions are conservative for our purposes: relaxing any of them only adds extra constraints to the runtime, which can only hide --- not invent --- additional improvements that the compiler might exploit.

\begin{itemize}
    \item \textbf{Single-application execution.} The network runs only the program under evaluation. There is no multitasking with other programs and no contention for either the CPS or the QPS. The Qoala runtime's task-graph builder therefore executes our program's tasks under FCFS scheduling, with no interference from other tenants.

    \item \textbf{No network schedule.} We do not model a separate network controller or a network-level schedule that would arbitrate entanglement-generation requests against other programs' demands. Each \texttt{qnet.eprs} request becomes immediately executable as soon as its predecessors complete, rather than being constrained to specific time bins issued by a quantum-network scheduler. This is consistent with the single-application assumption above.

    \item \textbf{Entanglement requests are not grouped.} The \texttt{--qoala-opt-group-ent-reqs} flag is left at its default value of \texttt{false}, so each \texttt{qnet.eprs} operation is lowered to its own \texttt{netqasm.request\_routine} and to its own QC block in LIR. The block reorderer therefore sees one block per request and is free to interleave their scheduling with other LIR blocks.

    \item \textbf{Singular classical communication.} All programs are compiled with \texttt{singular\_comm\_ops=True}, so multi-value classical communication ops never appear in HIR. Each scalar send or receive becomes its own LIR block, which gives the block-reordering MILP the maximum amount of flexibility: every individual classical message is a unit that can in principle be moved relative to other LIR blocks subject to the dependency DAG.

    \item \textbf{Generic, hardware-agnostic IR flavour.} The compiler emits a single hardware-agnostic \texttt{.iqoala} variant per program. Cost-model parameters used by the analysis-print passes and by the MILP objective are configured through the \texttt{--qoala-opt-*} flags using the trapped-ion configuration of \autoref{tab:eval_params}.

    \item \textbf{Entangled pairs are kept in memory.} All entanglement requests use \texttt{create\_keep} rather than \texttt{measure\_directly}, so the local half of every EPR pair is materialized in quantum memory and consumes a VirtID slot. This is the more demanding case from a qubit-lifetime perspective and therefore the more interesting one for the block-reordering and lifetime-analysis passes.
\end{itemize}

\subsection{Parameters}
\label{sec:eval_params}

\autoref{tab:eval_params} summarizes the hardware, network, and link-model parameters used throughout this section. The values are taken from the trapped-ion repeater literature \cite{avis2023repeater, krutyanskiy2023telecom} and from the anticipated trapped-ion values of \cite{oslovich2025compilation}, which that work obtained through private communication with experimental groups \cite{northup2025private}, with classical timing constants for QNodeOS \cite{delledonnewehner2025qnodeos} and the host CPU \cite{fog2022instruction}.

\begin{table}[t]
\caption{Hardware and network parameters used in the evaluation. All experiments use the same values unless noted otherwise. ``Single-/two-qubit gate duration'' refers to the physical gate operation, whereas ``quantum instruction time'' is an approximate per-instruction execution overhead, excluding the gate duration, derived in~\cite{oslovich2025compilation} from the QNodeOS experiment~\cite{delledonnewehner2025qnodeos}; following~\cite{oslovich2025compilation}, the two values are additive when modelling end-to-end execution time. ``Classical instruction time'' refers analogously to the CPS classical-instruction execution overhead; the $15$\,ns value is the estimate of~\cite{oslovich2025compilation}, derived from published instruction latencies~\cite{fog2022instruction}.}
\label{tab:eval_params}
\centering
\renewcommand{\arraystretch}{0.95}
\begin{tabular}{l c}
\hline
\textbf{Parameter} & \textbf{Value} \\
\hline
Single-qubit gate duration & $26.6~\mu$s \cite{avis2023repeater} \\
\hline
Two-qubit gate duration & $107~\mu$s \cite{krutyanskiy2023telecom} \\
\hline
Single-qubit gate fidelity & $0.99$ \cite{avis2023repeater} \\
\hline
Two-qubit gate fidelity & $0.95$ \cite{krutyanskiy2023telecom} \\
\hline
Quantum instruction time & $50~\mu$s \cite{oslovich2025compilation} \\
\hline
Classical instruction time & $15$ ns \cite{oslovich2025compilation} \\
\hline
Memory dephasing time ($T_2$) & $10$ s \cite{oslovich2025compilation} \\
\hline
Ion preparation time $t_{\mathrm{prep}}$ & $200~\mu$s \cite{oslovich2025compilation} \\
\hline
Attenuation $\alpha$ & $0.2$ dB/km \cite{oslovich2025compilation} \\
\hline
$\eta_{\mathrm{ion}}$ & $0.5/0.87$ \cite{oslovich2025compilation} \\
\hline
$\eta_{\mathrm{FC}}$ & $0.7$ \cite{oslovich2025compilation} \\
\hline
$\eta_{\mathrm{det}}$ & $0.9$ \cite{oslovich2025compilation} \\
\hline
Penalty factor $\eta_{\mathrm{penalty}}$ & $0.2$ \cite{oslovich2025compilation} \\
\hline
Entangled-pair fidelity & $0.95$ \cite{oslovich2025compilation} \\
\hline
\end{tabular}
\end{table}

\subsubsection{Entanglement-generation model}
\label{sec:eval-link-model}

We model entanglement generation as a geometric process: each attempt takes a fixed cycle time $t_{\mathrm{cycle}}$ and succeeds with probability $p_{\mathrm{succ}}$. The expected link-generation time is therefore
\begin{equation}
\mathbb{E}[T_{\mathrm{link}}]=\frac{t_{\mathrm{cycle}}}{p_{\mathrm{succ}}}.
\label{eq:eval-elink}
\end{equation}
The cycle time decomposes into the classical round-trip latency $t_{\mathrm{class}}$ and the ion-preparation time $t_{\mathrm{prep}}$:
\begin{equation}
t_{\mathrm{cycle}} = t_{\mathrm{class}} + t_{\mathrm{prep}}.
\label{eq:eval-tcycle}
\end{equation}
We use the trapped-ion link model of \cite{oslovich2025compilation}, in which the success probability is
\begin{equation}
p_{\mathrm{succ}}=
\frac{1}{2}\eta_{\mathrm{penalty}}
\left(\eta_{\mathrm{ion}}\eta_{\mathrm{FC}}\eta_{\mathrm{det}}\right)^2
10^{-(\alpha/10)(d/2)},
\label{eq:eval-psucc}
\end{equation}
where $\alpha$ is the fiber attenuation (\,dB/km) and $d$ is the inter-node distance (\,km). Following~\cite{oslovich2025compilation}, classical communication latency is modeled as
\begin{equation}
t_{\mathrm{class}} = h\cdot 244~\mu \mathrm{s} + 155~\mu \mathrm{s} +
\frac{d}{2\times10^{5}\ \mathrm{km/s}},
\label{eq:eval-tclass}
\end{equation}
where $h$ is the number of intermediate classical hops; the first term accounts for per-hop processing latency, the constant offset for end-host latency, and the last term for fiber-propagation delay.

\subsubsection{Experimental setup}
\label{sec:eval-setup}

All simulation experiments are conducted using the NetSquid quantum network simulator \cite{coopmans2021netsquid}, with the Qoala runtime emulated by \texttt{qoala-sim} \cite{qoala-sim}. For all benchmarks except the GHZ chain of \autoref{sec:eval_ghz}, which uses $n$ nodes, the network consists of two nodes, referred to as \emph{client} and \emph{server}, that execute their respective compiled programs independently and interact only through classical messaging and entanglement generation, as specified by the program protocol. In the GHZ chain, every pair of neighbouring nodes uses the link and classical-latency parameters of the chosen configuration. Each experiment is repeated $10{,}000$ times, with each iteration sampling fresh quantum state and entanglement-generation outcomes. Two-qubit gates apply their depolarizing noise jointly to both qubits, so that each gate reaches exactly the two-qubit gate fidelity of \autoref{tab:eval_params}; this corrects the per-qubit noise model used for the conference version of this paper (see \autoref{sec:intro}). The exact versions of NetSquid and \texttt{qoala-sim} used for all experiments are recorded in the evaluation repository referenced in the \nameref{sec:code-data} section.

For each compiled program, two variants are produced: an \emph{unoptimized} variant in which the compiler runs only the mandatory lowering passes (\texttt{lower-qoala-hir-to-mir}, \texttt{lower-float-rotations}, \texttt{lower-qoala-mir-to-lir}, \texttt{qoalahost-add-block-precedences}), and an \emph{optimized} variant in which all relevant optimization passes for the experiment in question are additionally enabled (e.g.\ \texttt{qnet-peephole-optimizations} for the rotation-merging benchmark, \texttt{qoalahost-reorder-blocks} for the BQC benchmark). Both variants are emitted from the same \texttt{euqalyptus} source program, isolating the effect of the optimization pipeline alone.

Compilation runs and simulation iterations are executed on a workstation with a 13th Gen Intel\textsuperscript{\textregistered} Core\textsuperscript{TM} i7-1355U CPU. Eleven CPU cores are dedicated to the evaluation; each compilation and each simulation iteration occupies a single core, allowing the $10{,}000$ repetitions to run in parallel.

\subsection{Rotation merging experiment}
\label{sec:eval_rotation}

The rotation-merging application follows~\cite{oslovich2025compilation}, where the optimized server program was written by hand; here, our pipeline derives it automatically. The experiment exercises both peephole optimization on HIR and block reordering on LIR in a setting where the optimal schedule and the optimal optimized program are easy to verify by hand.

\paragraph{Program.}
The client holds no qubits: it computes $n$ rotation angles classically and sends them sequentially to the server over the classical channel. The server allocates a single qubit, receives the $n$ angles one by one, and applies the corresponding $\mathrm{R}_Y$ rotations before measuring the qubit in the $Z$ basis. The angles are chosen so that their sum is an integer multiple of $\pi$, yielding a deterministic expected measurement outcome that we use as the success criterion. The full source of both the client and the server programs is reproduced in \autoref{apx:benchmark-rotation}.

\paragraph{Compilation strategies.}
The unoptimized variant applies all $n$ rotations as separate gates and initialises the qubit at the start of the program, so the qubit is live during the entire classical communication phase and accumulates dephasing throughout. The optimized variant applies two passes: first, \texttt{qnet-peephole-optimizations} symbolically accumulates all $n$ rotation angles and emits a single fused $\mathrm{R}_Y$ gate; second, \texttt{qoalahost-reorder-blocks} pushes the qubit-allocation block past all classical-receive blocks, so that the qubit is allocated only after the last angle has arrived from the client.

\begin{figure}[t]
    \centering
    \includegraphics[width=\linewidth]{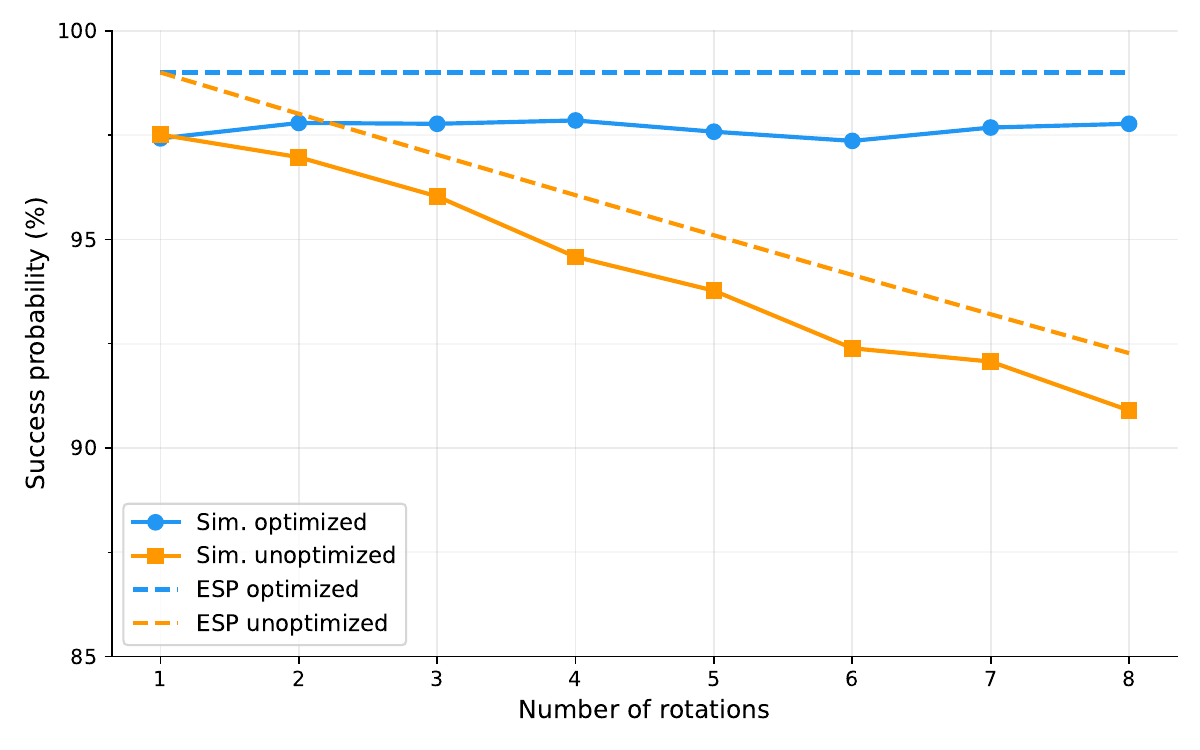}
    \caption{Rotation-merging experiment: success probability as a function of the number of rotation angles $n$, simulated over $10{,}000$ density-matrix iterations. Solid lines show simulated success rates for the optimized and unoptimized variants; dashed lines show the corresponding ESP derived from the static qubit-lifetime analysis.}
    \label{fig:rotation_success}
\end{figure}

\paragraph{Results.}
\autoref{fig:rotation_success} shows the success probability and the static Estimated Success Probability (ESP) as a function of $n$. The optimized variant consistently improves fidelity: rotation merging lowers the gate count from $n$ to $1$, and block reordering eliminates the dephasing exposure during classical communication. Because $T_2 = 10\,\text{s}$ is long compared with the classical-communication phase, the qubit-lifetime term of the ESP is close to $1$ in this configuration (it differs from $1$ by less than $2\times10^{-5}$), so both the ESP and the gap between the two variants are dominated by the gate count ($n$ gates against one), i.e.\ by rotation merging; the dephasing that block reordering removes is negligible here. The mean absolute error (MAE) between ESP and simulated success probability across the eight angle counts $n=1,\dots,8$ is $0.013$ (optimized) and $0.013$ (unoptimized). The ESP lies above the simulated rate at every $n$ by a roughly constant amount, which comes from noise that the ESP model does not include. The dependence on $n$ is captured: the unoptimized simulated rate decreases by about $1\%$ per additional rotation, as the factor $0.99^{n}$ in the ESP predicts.

\subsection{BQC experiment}
\label{sec:eval_bqc}

We evaluate block reordering on a blind quantum computing (BQC) protocol over a 1-D cluster state \cite{broadbent2009universal}. This benchmark stresses the qubit-lifetime axis of the optimization more than the rotation-merging experiment because both nodes hold qubits, and the entire protocol's success probability is sensitive to memory dephasing on either side. We implement the client's state preparation by teleportation rather than by the more common remote state preparation (RSP) \cite{bennett2001remote}, because teleportation involves more operations and therefore gives the compiler more opportunities to optimize; the RSP variant is evaluated separately in \autoref{sec:eval_bqc_rsp}.

\paragraph{Program.}
The client prepares and teleports $n$ qubits to the server. The server entangles the received qubits into a 1-D cluster state by applying CZ gates between adjacent pairs, then performs a sequence of adaptive measurements according to the BQC protocol. In practice, BQC is usually instantiated with remote state preparation (RSP) rather than teleportation, because RSP requires only a single client-side qubit (the EPR half) and a single classical correction bit per prepared state, whereas teleportation needs both a data qubit and an EPR half plus two classical correction bits. We nevertheless evaluate the teleportation variant here precisely because it contains more operations: the additional client-side qubit allocation, the Bell-state measurement, and the measurement-conditioned $Z^a X^b$ correction on the server give the block-reordering pass more opportunities to act on. The BQC server program is a branching program: the receiver-side Pauli corrections following each teleportation (expressed via the \texttt{ScopedQubit} mechanism described in \autoref{subsec:impl-branching}), and the per-step adaptive measurement bases, are conditioned at runtime on classical measurement outcomes communicated between the nodes, exercising the compiler's handling of measurement-conditioned control flow rather than a purely straight-line schedule. Correctness is verified by checking that the decrypted final output equals the deterministic expected value for the chosen circuit. The optimization at compile time reorders blocks so that the operations on already-entangled qubits execute as early as legally possible, reducing the time those qubits spend idle in quantum memory. The full source of both the client and the server programs is reproduced in \autoref{apx:benchmark-bqc}.

\paragraph{Hardware configurations.}
We evaluate the BQC protocol over four hardware configurations of increasing inter-node distance, drawn from the SURF network topology \cite{rabbie2022surf}: Delft\,1--Den\,Haag\,2 (19.8\,km, 0 hops); Rotterdam\,3--Leiden\,3 (95.4\,km, 5 hops); and two extrapolated configurations at 150\,km (6 hops) and 200\,km (8 hops). For each configuration we report the physical distance $d$, the hop count $h$, the classical-communication time $t_{\mathrm{class}}$ from \autoref{eq:eval-tclass}, and the expected entanglement-generation time $\mathbb{E}[T_{\mathrm{link}}]$ from \autoref{eq:eval-elink}.

\begin{figure*}[t!]
  \centering
  \begin{subfigure}[t]{0.48\textwidth}
    \centering
    \includegraphics[width=\linewidth]{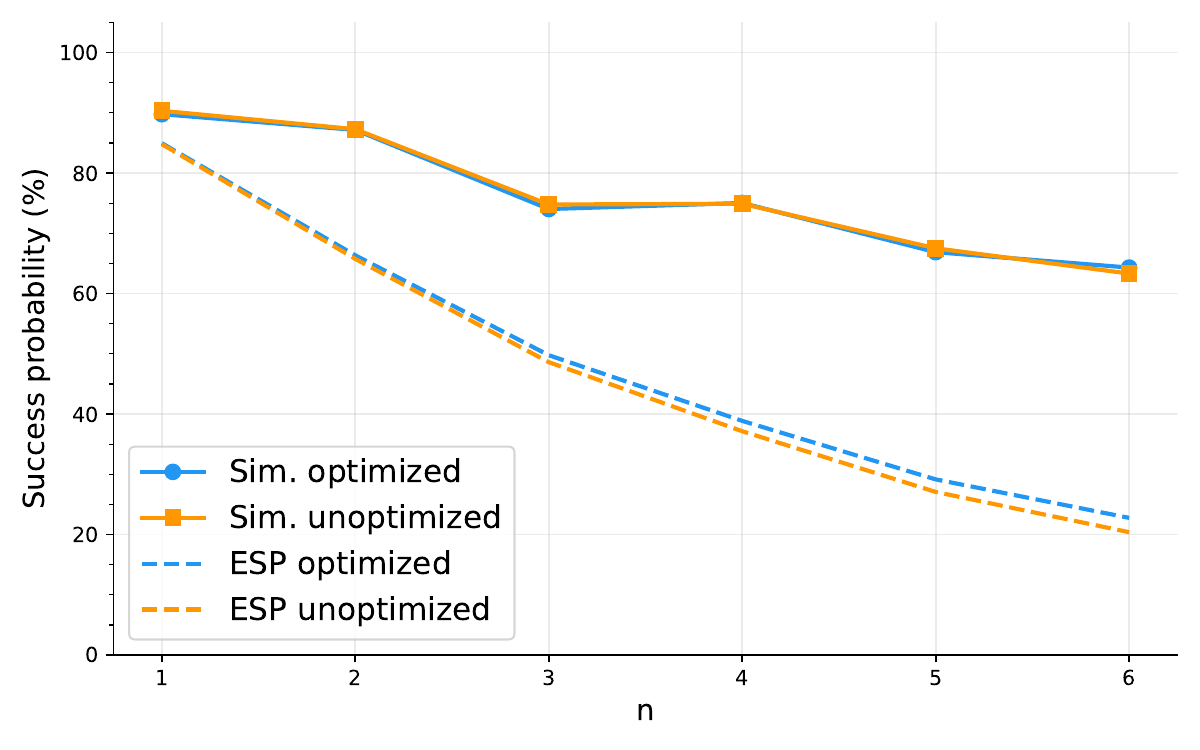}
    \vspace{-0.8cm}
    \caption{Delft~1 -- Den~Haag~2. $d = 19.8\,\text{km}$, $h=0$ hops, $t_{\mathrm{class}} = 0.254\,\text{ms}$, $\mathbb{E}[T_{\mathrm{link}}] \approx 36.0\,\text{ms}$.}
    \label{fig:success_a}
  \end{subfigure}\hfill
  \begin{subfigure}[t]{0.48\textwidth}
    \centering
    \includegraphics[width=\linewidth]{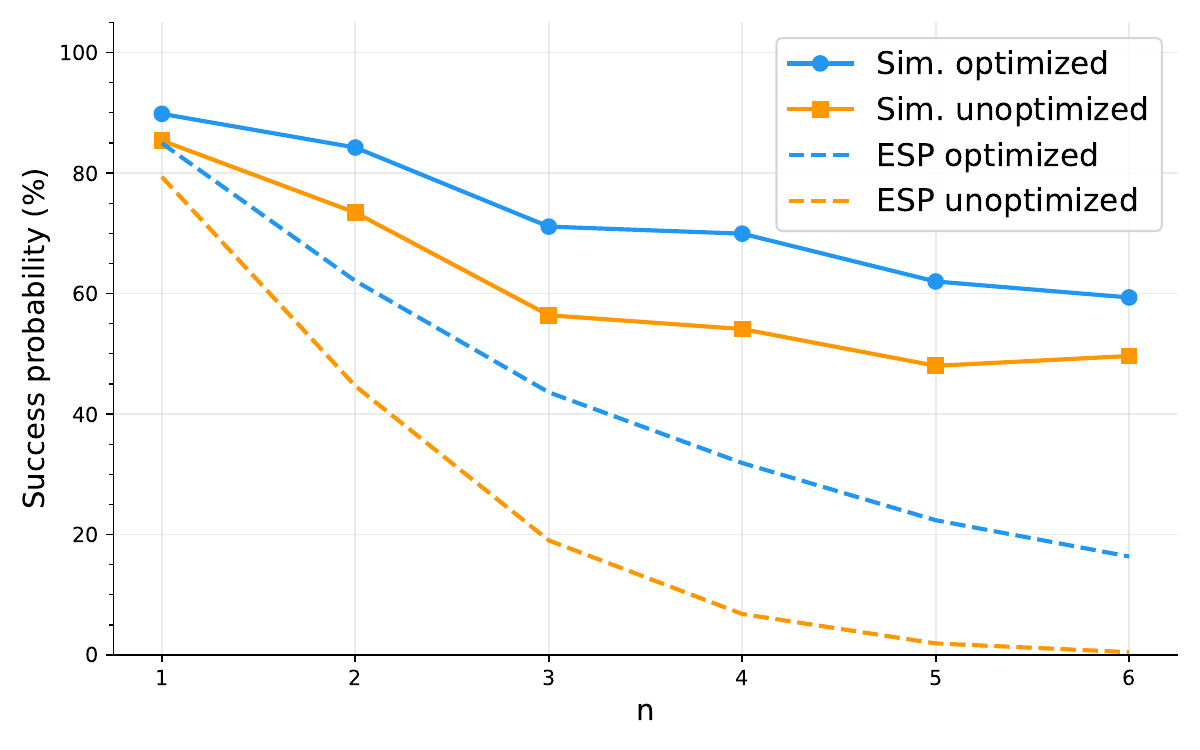}
    \vspace{-0.8cm}
    \caption{Rotterdam~3 -- Leiden~3. $d = 95.4\,\text{km}$, $h=5$ hops, $t_{\mathrm{class}} \approx 1.85\,\text{ms}$, $\mathbb{E}[T_{\mathrm{link}}] \approx 1.4\,\text{s}$.}
    \label{fig:success_c}
  \end{subfigure}

  \begin{subfigure}[t]{0.48\textwidth}
    \centering
    \includegraphics[width=\linewidth]{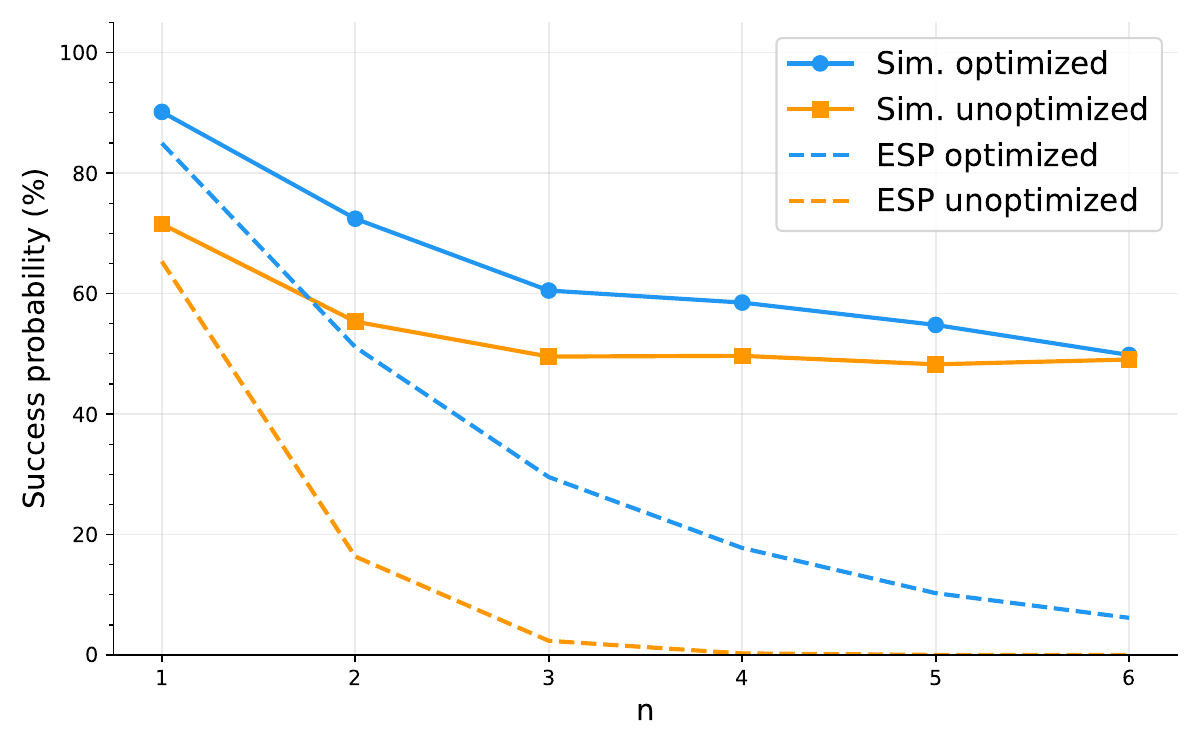}
    \vspace{-0.8cm}
    \caption{Extrapolated, $d = 150\,\text{km}$, $h=6$ hops, $t_{\mathrm{class}} \approx 2.37\,\text{ms}$, $\mathbb{E}[T_{\mathrm{link}}] \approx 6.2\,\text{s}$.}
    \label{fig:success_d}
  \end{subfigure}\hfill
  \begin{subfigure}[t]{0.48\textwidth}
    \centering
    \includegraphics[width=\linewidth]{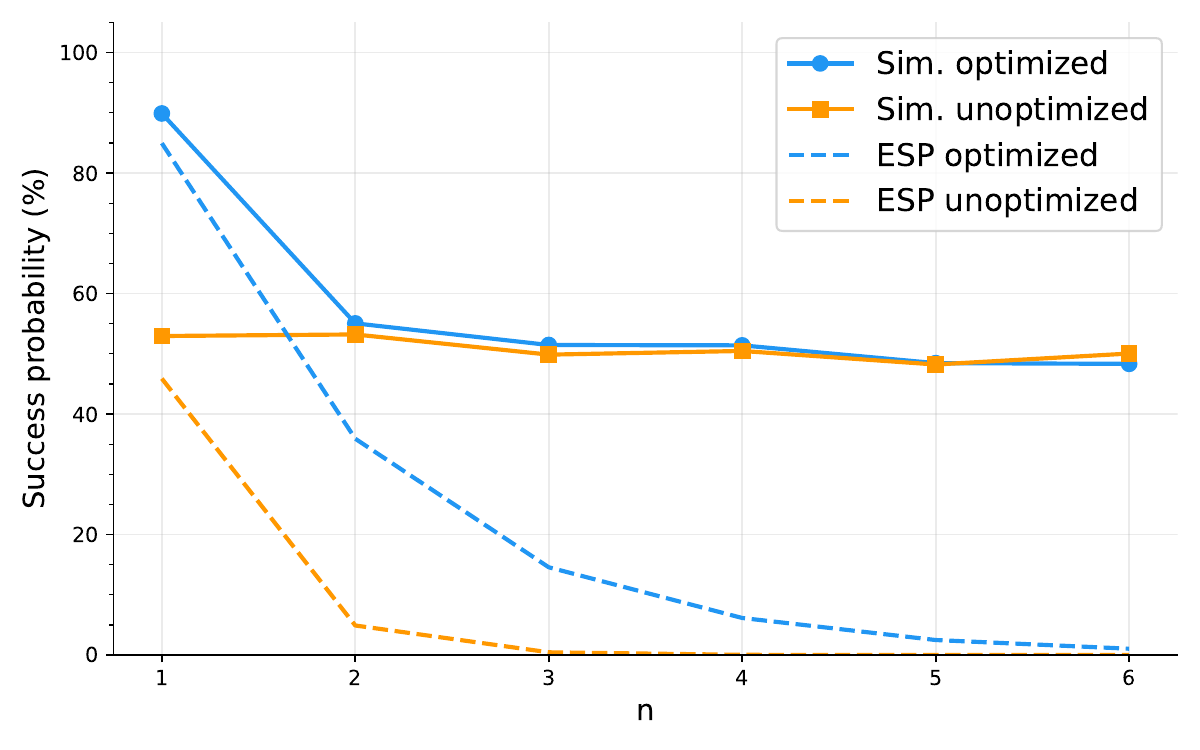}
    \vspace{-0.8cm}
    \caption{Extrapolated, $d = 200\,\text{km}$, $h=8$ hops, $t_{\mathrm{class}} \approx 3.11\,\text{ms}$, $\mathbb{E}[T_{\mathrm{link}}] \approx 25.2\,\text{s}$.}
    \label{fig:success_e}
  \end{subfigure}

  \caption{BQC success probability as a function of cluster-state size $n$ for four hardware configurations of increasing inter-node distance taken from the SURF network topology \cite{rabbie2022surf}. Solid lines show the simulated success rate, averaged over $10{,}000$ density-matrix iterations, for the optimized (block-reordered) and unoptimized compilation variants. Dashed lines of the same color show the corresponding application-level ESP, computed as the product of per-node analytical ESP values. Subfigure captions report the physical distance $d$, hop count $h$, classical-communication time $t_{\mathrm{class}}$, and expected entanglement-generation time $\mathbb{E}[T_{\mathrm{link}}]$ for each configuration.}
  \label{fig:success}
\end{figure*}

\paragraph{Simulation results.}
\autoref{fig:success} plots the simulated success probability as a function of $n$ for each configuration, with the corresponding ESP shown as dashed lines. The qualitative pattern is consistent across configurations and reveals three regimes:

\begin{itemize}
    \item \emph{Low-latency regime} (\autoref{fig:success_a}, $\mathbb{E}[T_{\mathrm{link}}] \approx 36$\,ms). The optimized and unoptimized variants overlap. At these distances, gate-error contributions to the success probability dominate qubit-memory dephasing, so reordering blocks to shrink qubit lifetimes does not move the overall fidelity needle.
    \item \emph{Intermediate regime} (\autoref{fig:success_c}, \autoref{fig:success_d}; $\mathbb{E}[T_{\mathrm{link}}] \approx 1.4$\,s and $\approx 6.2$\,s). The optimized variant is ahead at every $n$. In the Rotterdam~3 -- Leiden~3 configuration, the gap grows from $0.044$ at $n=1$ to $0.159$ at $n=4$ ($0.700$ vs $0.541$) and is still $0.098$ at $n=6$; at $150$\,km, it is largest at small $n$ ($0.902$ vs $0.716$ at $n=1$) and shrinks as both variants approach $0.5$. At these communication latencies, the time qubits spend waiting for an EPR pair to be generated becomes the dominant fidelity-loss term, and the block reorderer's ability to delay qubit allocation until the last legal moment translates directly into a higher overall success probability.
    \item \emph{Extreme-latency regime} (\autoref{fig:success_e}; $\mathbb{E}[T_{\mathrm{link}}] \approx 25$\,s). Both variants suffer significant fidelity loss because entanglement-generation latency dominates the entire computation, and only at $n=1$ does the optimized variant retain a high success probability ($0.899$ vs $0.530$); for $n \geq 2$, both variants stay within $0.02$ of each other, close to $0.5$.
\end{itemize}

The intermediate regime is where compile-time block reordering is most effective: communication latency is significant enough for qubit idle time to matter, but not so large that decoherence completely overwhelms the computation regardless of schedule.

\paragraph{Estimated Success Probability (ESP).}
The dashed curves in \autoref{fig:success} show the per-node ESP computed from static gate counts and LIR-derived qubit lifetimes (\autoref{eq:esp}), with the two-node application-level ESP obtained as the product of the per-node values. Across all configurations, ESP reproduces the qualitative optimized-vs-unoptimized gap observed in simulation. Crucially, ESP is computed in seconds from the LIR module alone, whereas a single density-matrix simulation point in \autoref{fig:success} takes hours to produce, making ESP a practical proxy for ranking compilation strategies before running the much more expensive full simulation. Quantitatively, in the Rotterdam~3 -- Leiden~3 configuration ($n=1,\dots,6$), the MAE between ESP and simulated success probability is $0.29$ (optimized) and $0.36$ (unoptimized). The absolute gap is significantly larger than for the rotation experiment because the BQC protocol involves teleported qubits whose entanglement-link infidelity and remote-side decoherence are not currently part of the analytic model. The \emph{ordering} of compiled variants is nonetheless preserved: ESP correctly ranks optimized above unoptimized in every $(n, \mathrm{configuration})$ point evaluated, which is the property a compiler-internal metric needs.

\begin{figure}[t]
    \centering
    \begin{subfigure}{\linewidth}
        \centering
        \includegraphics[width=\linewidth]{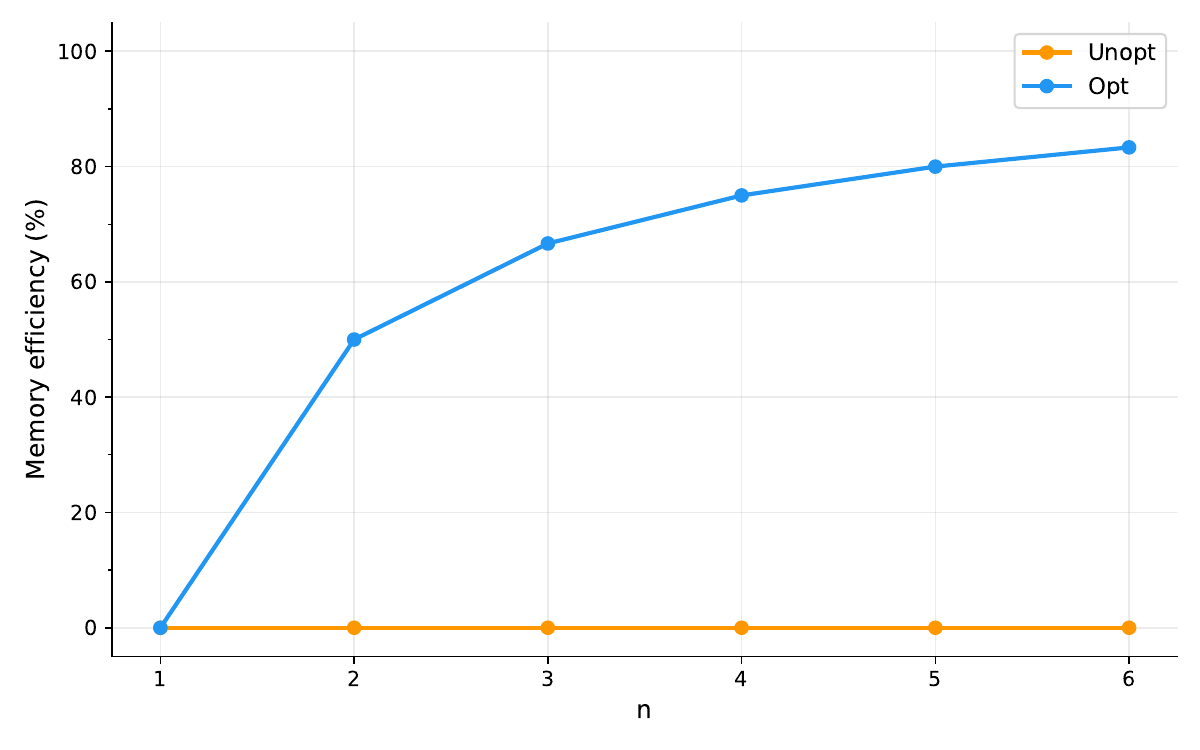}
        \vspace{-0.8cm}
        \caption{Client-side quantum-memory efficiency.}
        \label{fig:qmem-eff-client}
    \end{subfigure}

    \begin{subfigure}{\linewidth}
        \centering
        \includegraphics[width=\linewidth]{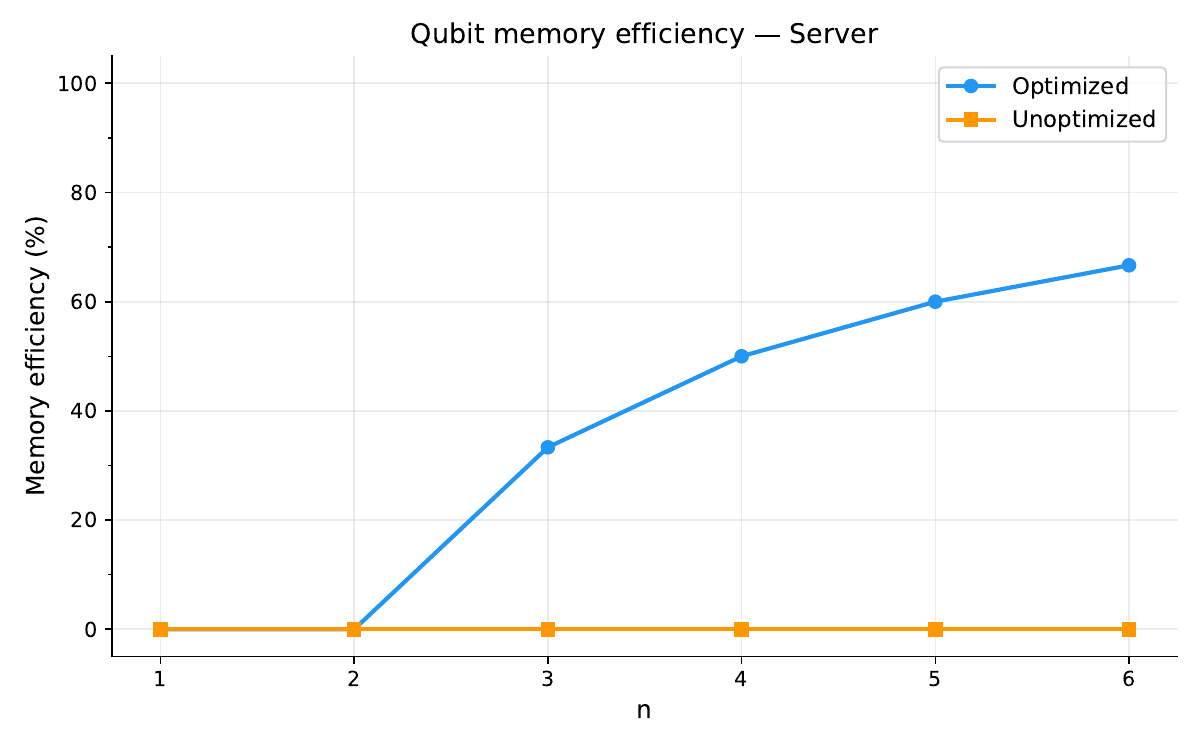}
        \vspace{-0.8cm}
        \caption{Server-side quantum-memory efficiency.}
        \label{fig:qmem-eff-server}
    \end{subfigure}

    \caption{Quantum-memory efficiency $Q_\mathrm{eff}$ in the BQC experiment as a function of cluster-state size $n$. Higher $Q_\mathrm{eff}$ indicates greater reuse of physical qubits over the program's execution.}
    \label{fig:qmem-eff}
\end{figure}

\paragraph{Quantum-memory efficiency.}
\autoref{fig:qmem-eff} shows the per-node $Q_\mathrm{eff}$ derived from QoalaLIR for each $n$ in the BQC benchmark. The optimized variants yield uniformly higher $Q_\mathrm{eff}$ on both client and server sides, indicating that block reordering reduces the temporal overlap between allocation and measurement intervals and therefore enables more virtual-qubit reuse without increasing the physical-qubit footprint. The improvement is consistent with the simulated fidelity gap: programs that reuse VirtIDs more aggressively keep individual qubit lifetimes shorter. This higher reuse is a side-effect of minimizing qubit lifetimes; the compiler does not optimize for reuse itself (see \nameref{par:qmem-eff}).

\begin{figure}[t]
    \begin{subfigure}{\linewidth}
        \centering
        \includegraphics[width=\linewidth]{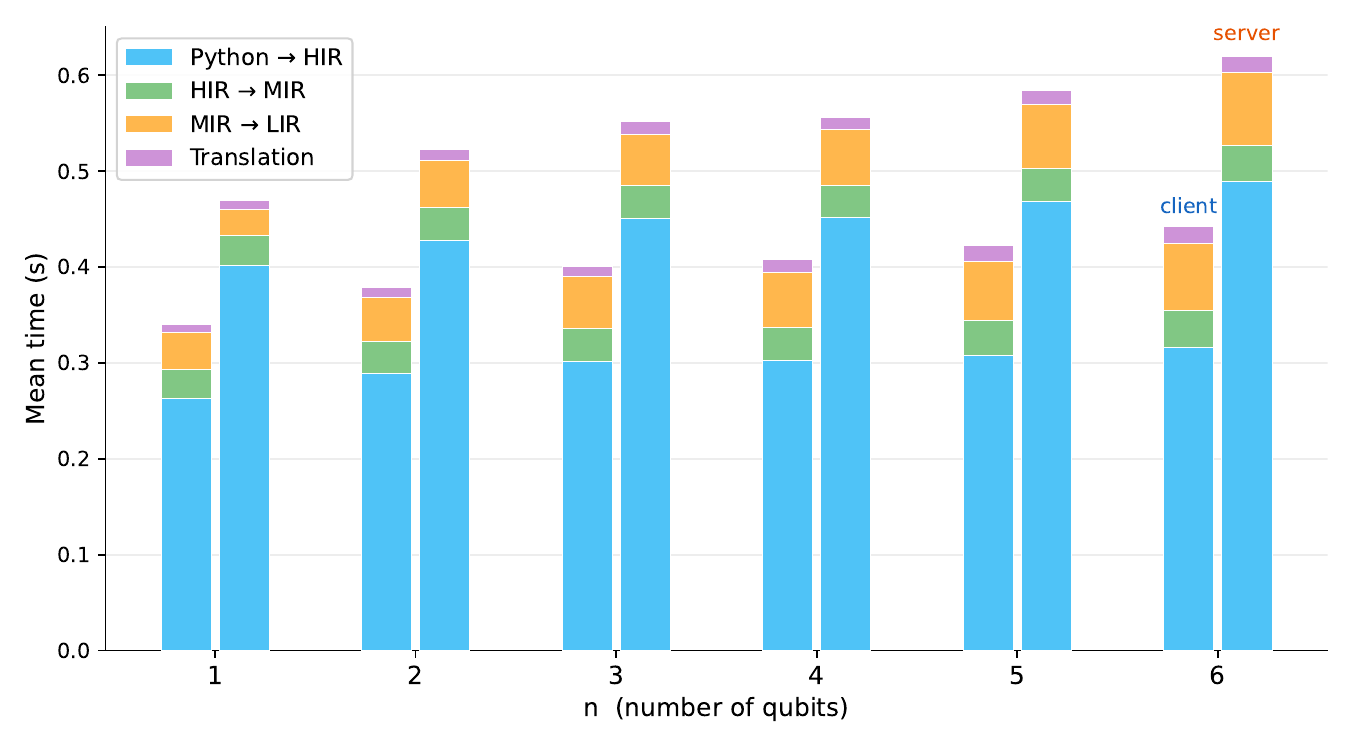}
        \vspace{-0.8cm}
        \caption{Lowering and translation stages: Python $\to$ HIR, HIR $\to$ MIR, MIR $\to$ LIR, and executable translation. These stages grow mildly with $n$ and constitute only a small fraction of the total compilation time at large $n$.}
        \label{fig:lowering-times}
    \end{subfigure}

    \begin{subfigure}{\linewidth}
        \centering
        \includegraphics[width=\linewidth]{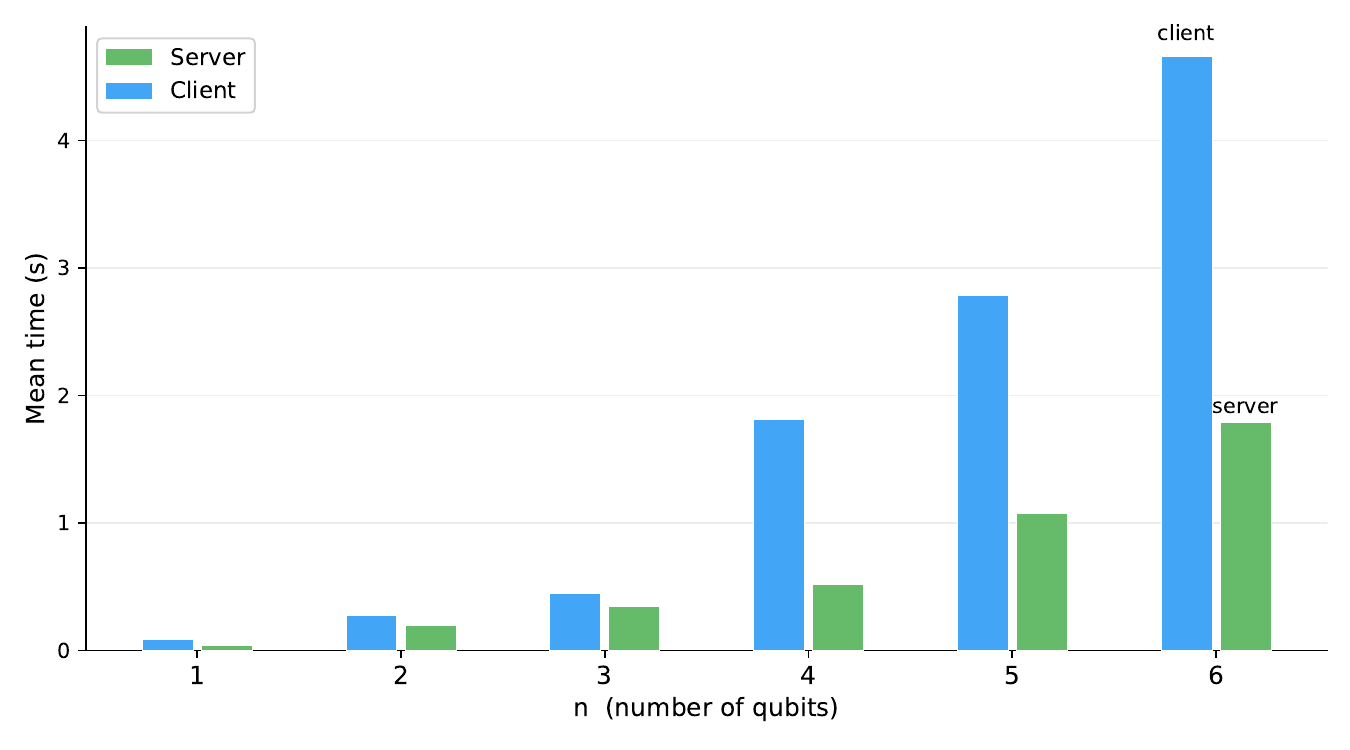}
        \vspace{-0.8cm}
        \caption{Block-reordering stage (MILP scheduling). Client bars are split by parity of $n$ to expose two independent scaling trajectories.}
        \label{fig:reordering-times}
    \end{subfigure}

    \caption{Compilation times for the BQC benchmark (Rotterdam~3 -- Leiden~3 configuration, $n = 1$--$6$), averaged over $10{,}000$ compilation runs. Client and server are compiled separately.}
    \label{fig:compilation-times}
\end{figure}

\paragraph{Compilation time.}
\autoref{fig:compilation-times} reports compilation times for the BQC benchmark, broken down by stage. The lowering and translation stages (\autoref{fig:lowering-times}) -- Python\,$\to$\,HIR, HIR\,$\to$\,MIR, MIR\,$\to$\,LIR, and LIR\,$\to$\,\texttt{.iqoala} translation -- grow only mildly with $n$ and constitute a small fraction of total compilation time at moderate-to-large $n$. The block-reordering stage (\autoref{fig:reordering-times}), which solves a MILP whose size is proportional to the number of LIR blocks, is the dominant cost and grows super-linearly with $n$. Concretely, on the Rotterdam~3 -- Leiden~3 configuration, the mean reorder pass time grows from $0.08~\mathrm{s}$ at $n=1$ to $4.66~\mathrm{s}$ at $n=6$ on the client side ($p_{95}=5.07~\mathrm{s}$ at $n=6$), and from $0.04~\mathrm{s}$ to $1.79~\mathrm{s}$ on the server side, averaged over $10{,}000$ compilation runs. This growth is consistent with the $O(|B|^{2})$ scaling expected from the MILP formulation (\autoref{subsec:reordering-scalability}). On the client side, the data exhibits two distinct scaling trajectories visible as parity-dependent bars: odd and even values of $n$ produce structurally different compiled programs and therefore different MILP instances. The compilation time of the optimized variant remains tractable for the cluster sizes used in the simulations of \autoref{fig:success}, and the cost is amortized over the $10{,}000$ simulation iterations a single compilation enables.

\subsection{BQC with remote state preparation}
\label{sec:eval_bqc_rsp}

Because RSP is the more common way of instantiating BQC in practice, and as in the BQC application of~\cite{oslovich2025compilation}, we additionally evaluate the BQC protocol of \autoref{sec:eval_bqc} using remote state preparation (RSP) for the per-step $|+\rangle$ preparation, in place of teleportation. RSP collapses the per-qubit cost on the client side from one local data qubit plus one EPR half to a single EPR half, and from two classical correction bits ($a, b$) to one ($m$): the client measures its EPR half in the $X$ basis, which projects the server's half onto $Z^m\!\,|+\rangle$, and the server applies $Z^m$ to recover $|+\rangle$. After the correction the server holds exactly the same $|+\rangle$ state as in the teleportation variant, so the downstream line-graph construction and adaptive-measurement schedule of \autoref{sec:eval_bqc} are unchanged. This makes RSP a direct comparison point: same MBQC computation, fewer qubits in flight on the client side, fewer classical messages. The full source is reproduced in \autoref{apx:benchmark-bqc-rsp}.

\begin{figure}[t]
    \centering
    \includegraphics[width=\linewidth]{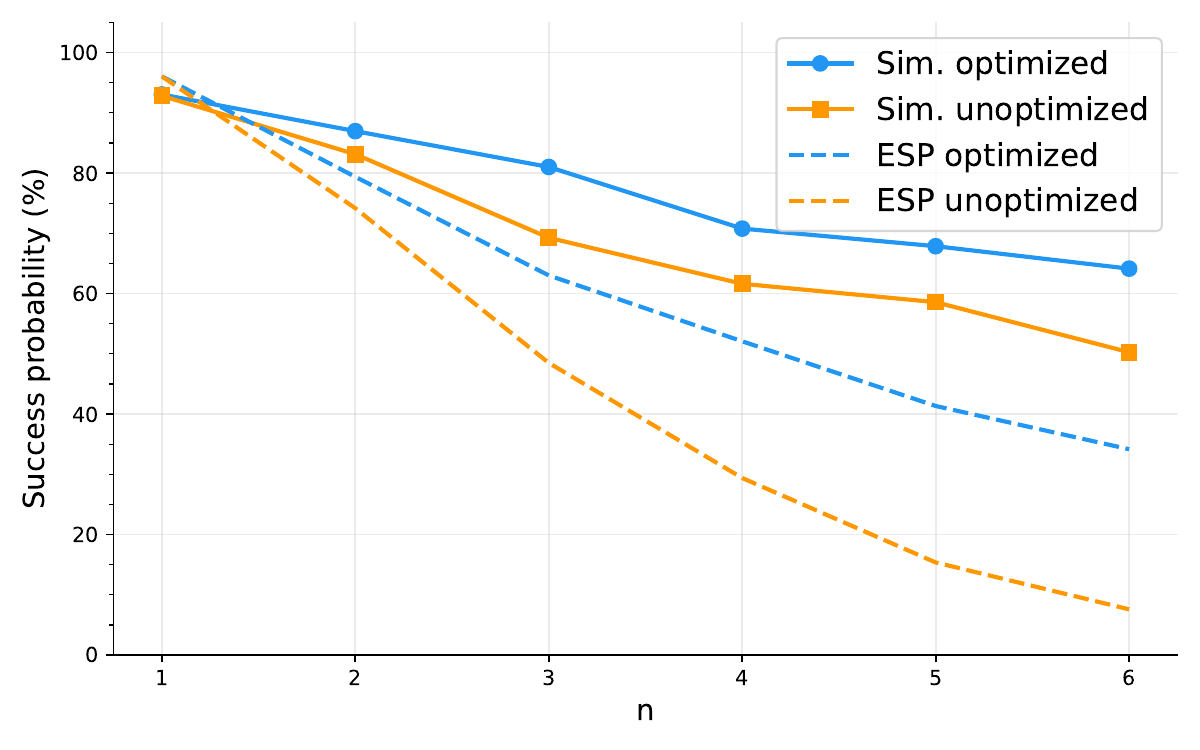}
    \caption{BQC with remote state preparation, Rotterdam~3 -- Leiden~3 configuration. Solid lines are simulated success rates averaged over $10{,}000$ density-matrix iterations; dashed lines are the application-level ESP (per-node product) computed from the static qubit-lifetime analysis.}
    \label{fig:bqc-rsp-success}
\end{figure}

\paragraph{Simulation results.}
\autoref{fig:bqc-rsp-success} shows the simulated success probability and the corresponding application-level ESP as a function of $n$ in the Rotterdam~3 -- Leiden~3 configuration. Optimization once again provides little benefit at $n=1$ and increasing benefit as $n$ grows, with the optimized variant retaining a meaningful margin even at the largest $n$. At the same $n$, BQC-RSP success probabilities are uniformly higher than for the teleportation variant of \autoref{fig:success_c} -- e.g.\ at $n=6$, $0.641$ (RSP, optimized) versus $0.594$ (teleportation, optimized) -- consistent with RSP using fewer qubits and one fewer classical correction per round. The MAE between ESP and simulated success probability over $n=1,\dots,6$ is $0.17$ (optimized) and $0.25$ (unoptimized); the gap is larger than for the rotation experiment because both nodes hold qubits and the analytic model does not yet capture the entanglement-link infidelity contribution, but the optimized-vs-unoptimized ordering is preserved at every $n$.

\begin{figure}[t]
    \centering
    \begin{subfigure}{\linewidth}
        \centering
        \includegraphics[width=\linewidth]{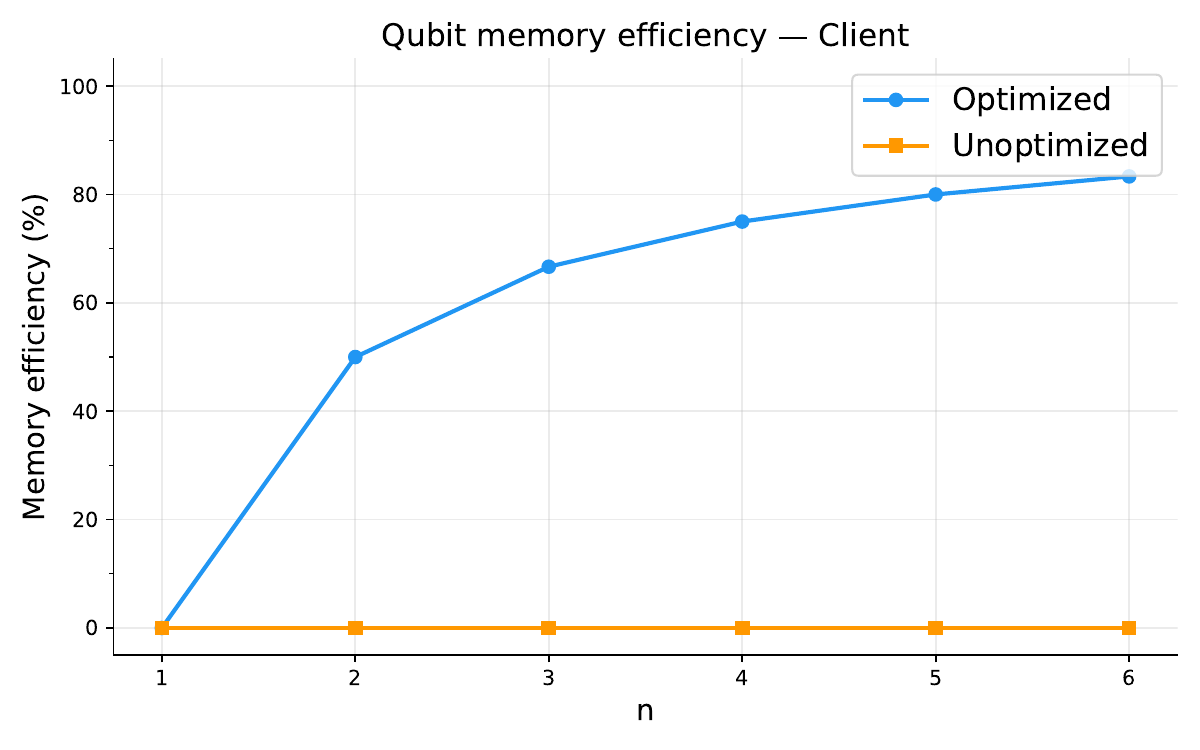}
        \vspace{-0.8cm}
        \caption{Client-side quantum-memory efficiency.}
        \label{fig:bqc-rsp-qmem-eff-client}
    \end{subfigure}

    \begin{subfigure}{\linewidth}
        \centering
        \includegraphics[width=\linewidth]{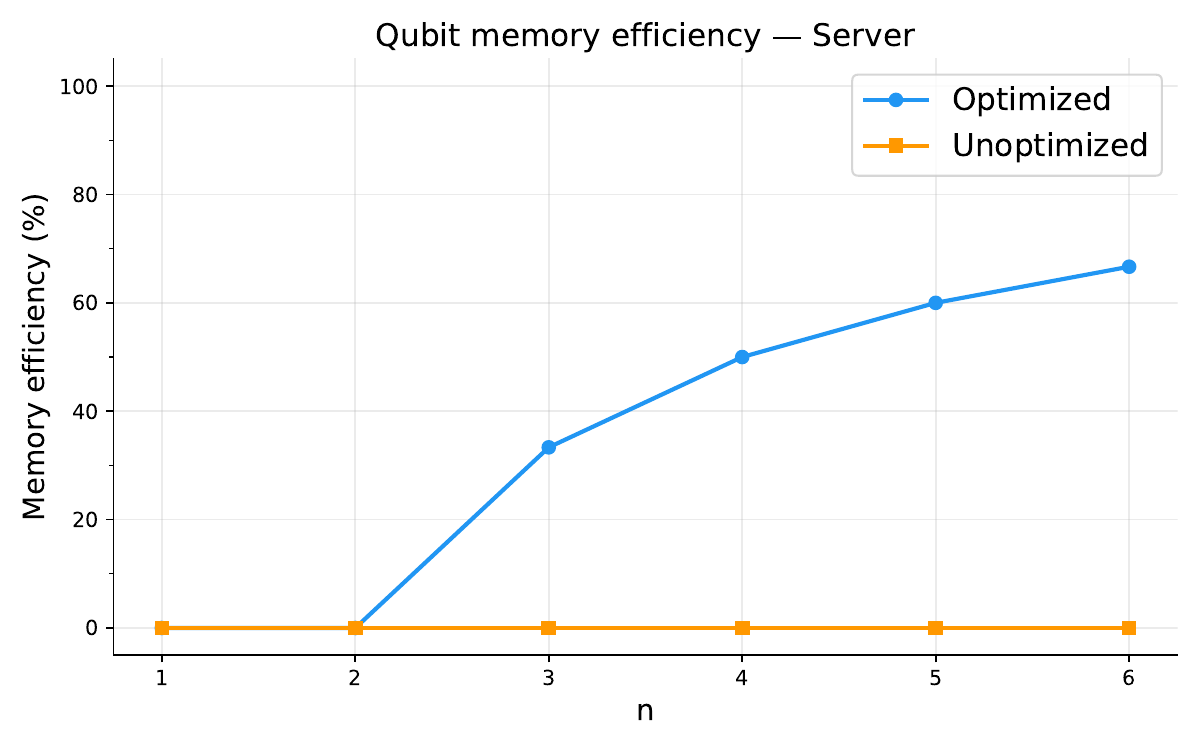}
        \vspace{-0.8cm}
        \caption{Server-side quantum-memory efficiency.}
        \label{fig:bqc-rsp-qmem-eff-server}
    \end{subfigure}

    \caption{Quantum-memory efficiency $Q_\mathrm{eff}$ in the BQC-RSP experiment, Rotterdam~3 -- Leiden~3, as a function of $n$.}
    \label{fig:bqc-rsp-qmem-eff}
\end{figure}

\paragraph{Quantum-memory efficiency.}
\autoref{fig:bqc-rsp-qmem-eff} shows the per-node $Q_\mathrm{eff}$ derived from QoalaLIR for the RSP variant. Both sides see uniform improvements between the unoptimized and optimized variants, mirroring the structural gain observed for the teleportation BQC variant: the reorderer interleaves entanglement-generation blocks with their consuming measurements rather than allocating all client EPR halves upfront, freeing VirtID slots earlier and lowering the maximum number of physically resident qubits.

\subsection{Ping-pong teleportation}
\label{sec:eval_pingpong}

The ping-pong benchmark teleports a single $|+\rangle$ payload back and forth between two nodes a fixed number of times. We refer to one teleportation as a \emph{trip}, and let $n$ denote the number of trips: $n=1$ is a single teleportation from client to server, $n=2$ adds a second teleportation back to the client, $n=3$ adds a third one to the server, and so on. The same logical qubit is therefore alternately held by each node, and survives across $n$ rounds of entanglement generation and classical correction. We choose $|+\rangle$ rather than $|0\rangle$ as the payload so that it accumulates measurable dephasing during the time it sits in memory. Whichever node holds the payload after the last trip measures it in the $X$ basis; the deterministic expected outcome ($0$) is the success criterion. The user-written source applies an intentional worst-case ordering: the payload is allocated first, then all $n$ EPR pairs are generated, and only then do the Bell measurements and corrections run, so that without compiler optimization both the payload and every EPR half spend the entire entanglement-generation phase decohering in memory. The full source is reproduced in \autoref{apx:benchmark-ping-pong}.

\begin{figure}[t]
    \centering
    \includegraphics[width=\linewidth]{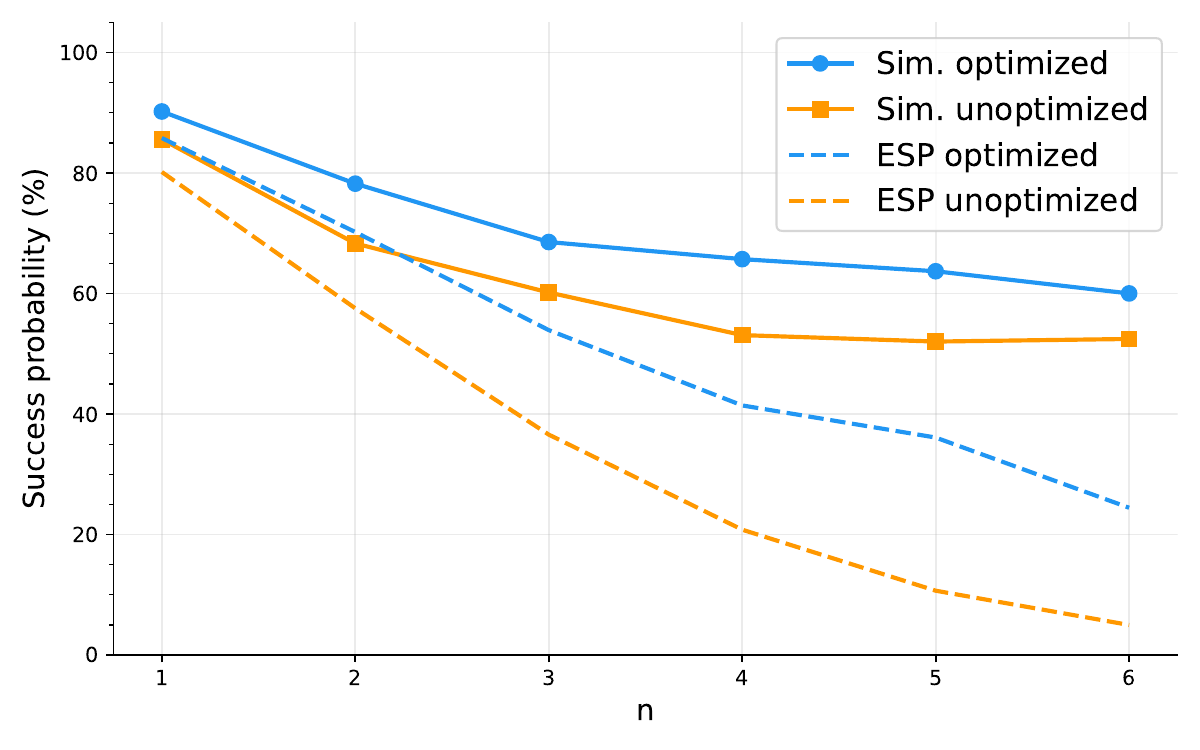}
    \caption{Ping-pong teleportation, Rotterdam~3 -- Leiden~3 configuration. Solid lines: simulated success probability over $10{,}000$ density-matrix iterations. Dashed lines: application-level ESP from the static qubit-lifetime analysis. $n$ is the number of teleportation trips of the single $|+\rangle$ payload.}
    \label{fig:ping-pong-success}
\end{figure}

\paragraph{Simulation results.}
\autoref{fig:ping-pong-success} shows the simulated success probability and the corresponding application-level ESP as a function of $n$ in the Rotterdam~3 -- Leiden~3 configuration. The optimization gap is substantial across all $n$: even at $n=1$, where the program is essentially a single teleportation, the optimized variant recovers $0.902$ versus $0.856$ unoptimized, because the optimizer can already overlap the EPR generation with the payload preparation. The gap widens with $n$ as the unoptimized worst-case ordering forces all $n$ EPR halves to coexist in memory. The MAE between ESP and simulation over $n=1,\dots,6$ is $0.19$ (optimized) and $0.27$ (unoptimized); as with BQC-RSP, ESP under-predicts absolute fidelity because the analytic model does not account for entanglement-link infidelity contributions, but the ordering of compiled variants is preserved at every $n$.

\begin{figure}[t]
    \centering
    \begin{subfigure}{\linewidth}
        \centering
        \includegraphics[width=\linewidth]{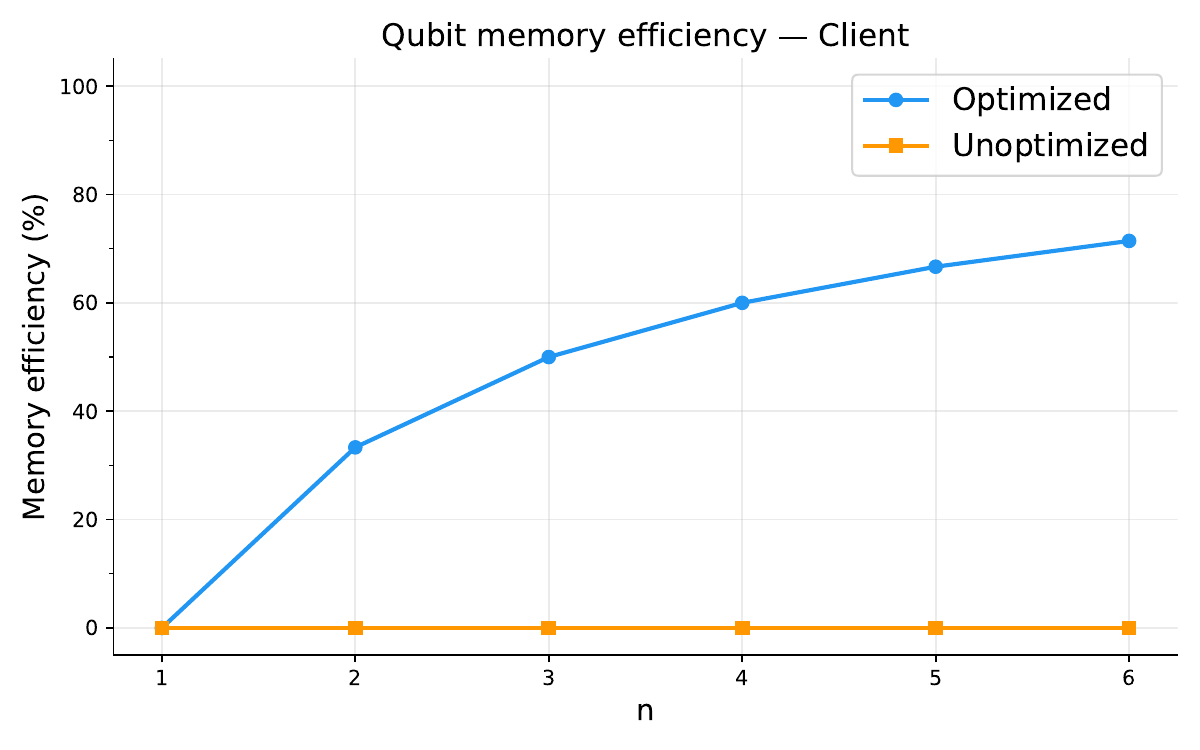}
        \vspace{-0.8cm}
        \caption{Client-side quantum-memory efficiency.}
        \label{fig:ping-pong-qmem-eff-client}
    \end{subfigure}

    \begin{subfigure}{\linewidth}
        \centering
        \includegraphics[width=\linewidth]{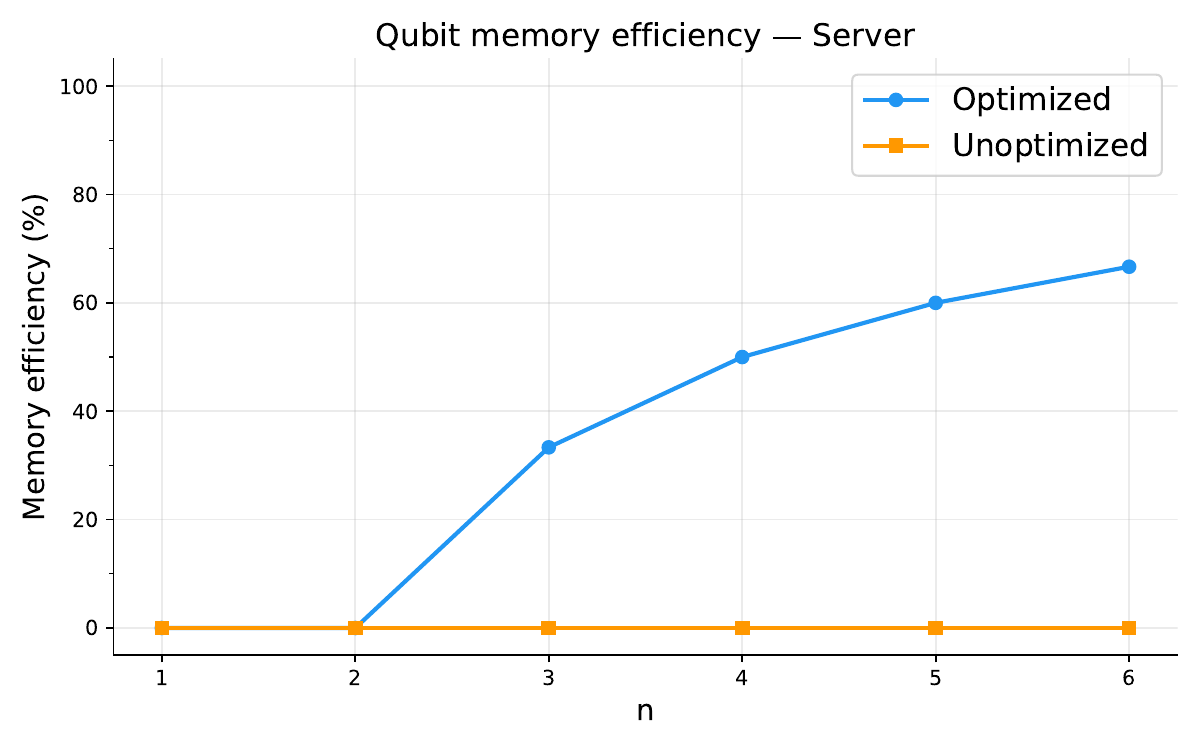}
        \vspace{-0.8cm}
        \caption{Server-side quantum-memory efficiency.}
        \label{fig:ping-pong-qmem-eff-server}
    \end{subfigure}

    \caption{Quantum-memory efficiency $Q_\mathrm{eff}$ in the ping-pong experiment, Rotterdam~3 -- Leiden~3, as a function of the number of trips $n$.}
    \label{fig:ping-pong-qmem-eff}
\end{figure}

\paragraph{Quantum-memory efficiency.}
\autoref{fig:ping-pong-qmem-eff} shows the per-node $Q_\mathrm{eff}$ for the ping-pong benchmark. Both nodes exhibit large gaps between the optimized and unoptimized variants -- larger than for either BQC variant -- because the worst-case ordering of the user-written source keeps all $n$ EPR halves resident throughout the program, whereas the optimized order pipelines each trip and releases each EPR half as soon as it is consumed.

\subsection{GHZ-state generation across a chain of nodes}
\label{sec:eval_ghz}

The previous benchmarks all involve two nodes. We additionally evaluate the compiler on an $n$-node Greenberger-Horne-Zeilinger (GHZ) state generation protocol. GHZ states are a common building block for $n$-party quantum-internet applications --- conference-key agreement \cite{murta2020conference}, anonymous transmission \cite{Christandl2004QuantumAT}, multi-party voting \cite{centrone2022voting} --- so a GHZ-generation benchmark is directly relevant beyond its role as a stress test for the compiler. As for the BQC benchmark of \autoref{sec:eval_bqc}, we deliberately implement the GHZ chain using full quantum teleportation rather than a more compact construction (e.g.\ a chain of remote CNOTs realised via measurement-and-Pauli-frame), because the teleportation variant contains more operations per node --- an additional local qubit allocation, a Bell-state measurement, and a measurement-conditioned $Z^a X^b$ correction --- and therefore gives the block-reordering pass more opportunities to act on.

\paragraph{Program.}
The protocol is based on the GHZ-state distribution protocol of \cite{Meignant2019Distributing}, which builds an $n$-party GHZ state from Bell pairs shared between neighbouring nodes using local operations and classical communication. It runs across $n$ nodes arranged in a chain. The start node prepares a local $|+\rangle$ payload, CNOTs it with a second local qubit, and teleports that second qubit to the next node along the chain; the payload itself is kept and $X$-basis measured ($H$ followed by a $Z$-basis measurement) at the end of the start program. Each middle node prepares its own long-lived local $|+\rangle$ qubit, receives the teleported qubit from its predecessor (with the $Z^a X^b$ correction from the Bell-measurement outcomes), CNOTs that received qubit with its local $|+\rangle$ (splicing the local qubit into the chain), then teleports the received qubit onward to the next node along the chain and finally $X$-basis measures its local qubit. The end node simply receives the final teleported qubit (with its Pauli correction) and $X$-basis measures it. Each node therefore produces one classical bit, and the joint distribution over those $n$ bits encodes the multi-party GHZ correlation. The full source for the three node-type programs (start, middle, end) is reproduced in \autoref{apx:benchmark-ghz}.

\begin{figure}[t]
    \centering
    \includegraphics[width=\linewidth]{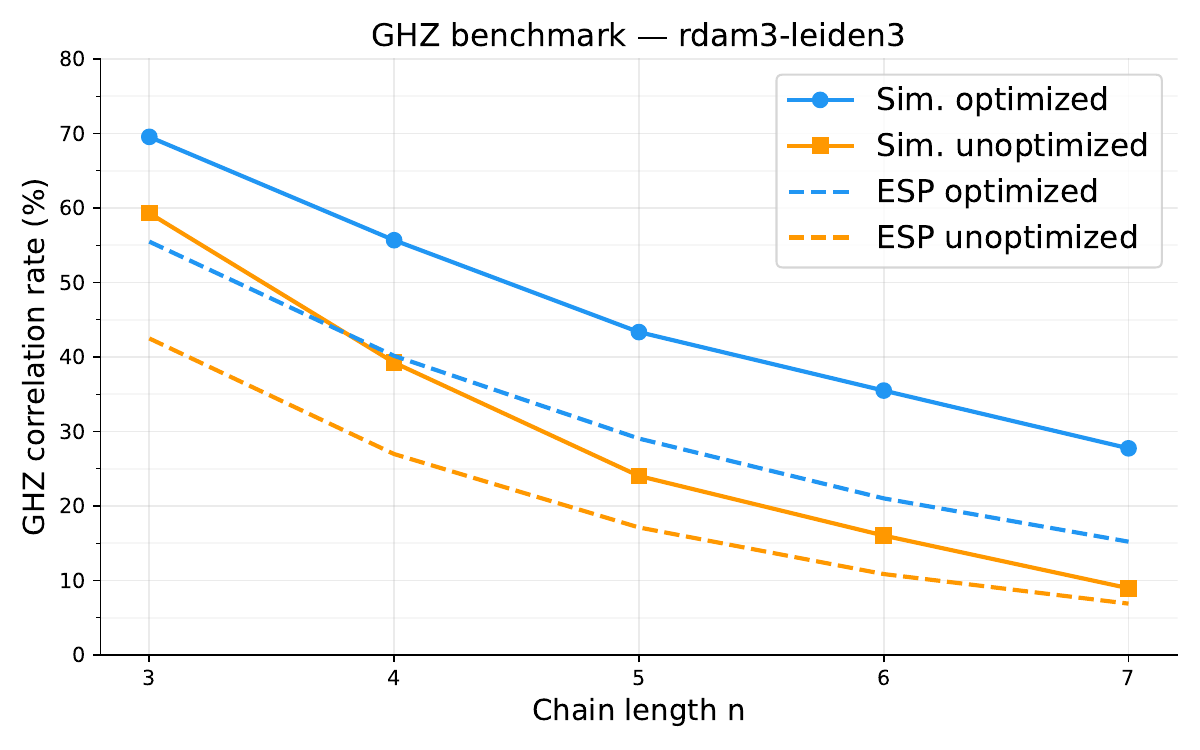}
    \caption{GHZ correlation rate vs chain length $n$ in the Rotterdam~3 -- Leiden~3 configuration. Solid lines: simulated fraction of iterations with all $n$ outcome bits agreeing, averaged over $10{,}000$ density-matrix iterations. Dashed lines: application-level ESP (product of per-node analytic ESPs) computed from the static qubit-lifetime analysis.}
    \label{fig:ghz-correlation}
\end{figure}

\paragraph{Correlation metric.}
The chain protocol described above produces a GHZ state of the form $|\Psi\rangle = \tfrac{1}{\sqrt{2}}\bigl(|+\rangle^{\otimes n} + |-\rangle^{\otimes n}\bigr)$ across the $n$ ``local'' qubits, one per node \cite{greenberger1989going}. Applying $H$ at each node before a $Z$-basis measurement maps $|\Psi\rangle$ to the canonical $Z$-basis GHZ state $\tfrac{1}{\sqrt{2}}\bigl(|0\rangle^{\otimes n} + |1\rangle^{\otimes n}\bigr)$, whose outcome distribution is supported entirely on the all-zeros and all-ones bit strings. The natural noiseless-vs-decohered signature is therefore the \emph{GHZ correlation rate}
\begin{equation}
  P_\mathrm{corr} \;=\; \Pr\!\left[o_1 = o_2 = \cdots = o_n\right],
  \label{eq:ghz-corr}
\end{equation}
where $o_i \in \{0,1\}$ is the classical outcome reported by node $i$. For the ideal state $|\Psi\rangle$ measured as above one has $P_\mathrm{corr} = 1$; for a fully decohered (i.e.\ uniformly distributed) outcome string, $P_\mathrm{corr} = 2^{1-n}$, so the random baseline shrinks rapidly with $n$. The same quantity is what is plotted against simulation in \autoref{fig:ghz-correlation} and what ESP estimates are compared against. We do not use the looser ``parity is zero'' rate ($\Pr[\bigoplus_i o_i = 0]$): under independent per-qubit dephasing it remains close to its decohered ceiling of $50\%$, which makes it nearly useless as a discriminator between optimized and unoptimized variants. Note that $P_\mathrm{corr}$ is not the GHZ-state fidelity reported in multi-node quantum-network demonstrations \cite{pompili2021multinode}, which is extracted from several correlation measurements. Writing $z_i = (-1)^{o_i}$, one has for $n = 3$ that $P_\mathrm{corr} = \bigl(1 + \langle z_1 z_2\rangle + \langle z_1 z_3\rangle + \langle z_2 z_3\rangle\bigr)/4$: it is built only from the two-body correlators in the measurement basis, i.e., from part of the data such an experiment combines into a fidelity. We use it as a simple, comparable indicator of how well the GHZ correlations survive compilation, not as a fidelity estimate.

\paragraph{Simulation results.}
\autoref{fig:ghz-correlation} shows the simulated GHZ correlation rate together with the application-level ESP (product of per-node ESPs) for the Rotterdam~3 -- Leiden~3 configuration as a function of chain length $n$. The optimization gap grows with $n$ up to $n=5$ and then stays at about $0.19$: at $n=3$ the optimized variant retains $0.696$ versus $0.593$ unoptimized, at $n=5$ the gap widens to $0.433$ vs $0.240$, and at $n=7$ it is $0.278$ vs $0.090$, i.e.\ the optimized variant retains about three times the correlation rate of the unoptimized one (the random baseline at $n=7$ is $2^{-6} \approx 0.016$). The mean absolute error between ESP and simulation across $n=3,\dots,7$ is $0.14$ (optimized) and $0.09$ (unoptimized); ESP under-predicts the absolute correlation rate (no entanglement-link infidelity term in the analytic model) but the optimized-vs-unoptimized ordering is preserved at every $n$.

\section{Conclusion and outlook}
\label{sec:conclusion}

This work presents the first end-to-end compiler pipeline for quantum internet programs. By staging Qoala programs through three MLIR-based intermediate representations aligned with the Qoala execution model --- a value-based \texttt{qnet} IR for algebraic gate-level rewrites, a memory-based \texttt{qmem} IR for explicit quantum-memory management and angle discretization, and a low-level IR built from \texttt{qoalahost}, \texttt{netqasm}, and \texttt{qremote} shaped to mirror the iQoala block structure --- the pipeline exposes optimization opportunities that are visible at neither the high-level programming abstraction nor the executable level alone. On top of this representation we implement quantum dead-code elimination, a family of peephole rewrites that uniformly covers float- and integer-angle rotations, a MILP-based block-reordering pass that minimizes total qubit lifetime under Qoala block-type semantics, and a deadline-estimation MILP that derives per-block deadlines for the runtime scheduler. The accompanying static analyses --- gate counts, qubit lifetimes, Estimated Success Probability, and quantum-memory efficiency --- operate directly on the compiler IRs and let one compare compilation strategies in seconds rather than hours of full-stack simulation.

The evaluation supports two main observations. First, compile-time transformations significantly affect execution fidelity in regimes where qubit idle time during entanglement generation dominates the error budget: block reordering provides the greatest benefit at intermediate inter-node distances, where communication latency is large enough for memory dephasing to matter but not so large that the entire computation is dominated by entanglement-generation failure. Second, the IR-derived ESP reproduces the qualitative optimized-vs-unoptimized gap observed in density-matrix simulation, validating its use as a fast proxy during compiler development and optimization-strategy comparison.

Several directions follow naturally from this work.

\paragraph{Improved fidelity analysis.}
The current ESP estimator is a coarse approximation intended for relative comparison rather than precise prediction. We are developing a refined fidelity-estimation framework that operates compositionally on individual node programs, rather than requiring global visibility of the full application, so that the analysis remains scalable as applications grow in complexity.

\paragraph{Composition with distributed-quantum-computing compilers.}
The pipeline assumes that each node already has a written program. A complementary line of work, distributed quantum computing (DQC), starts from a single logical circuit and produces multiple node programs by partitioning and inserting remote operations \cite{Nishio2023InQuIR, NetQIR2024, InQASM2025, chatterjee2022qurzon, cuomo2023optimized, ferrari2021compiler, ferrari2023modular, Martinez2024}. Composing our compiler with such a DQC front-end would yield an end-to-end stack that accepts logical circuits and emits optimized \texttt{.iqoala} executables for every node, closing the gap between application-level intent and per-node executable.

\paragraph{Protocol-level correctness validation.}
The current compiler treats protocol correctness as the programmer's responsibility (see \nameref{dc:correctness} and \nameref{dc:private-programs}). We plan to extend the pipeline with a verification layer based on multiparty session types (MPST)~\cite{honda2016multiparty}, which have recently been extended to quantum protocols~\cite{qmpst}, both to detect protocol mismatches at compile time and to provide stronger guarantees that compilation and optimization passes preserve intended communication semantics. The same MPST machinery is a natural foundation for the capability-negotiation mechanism around which Qoala's executable format is designed (\autoref{sec:system_model}), but for which we currently emit single-variant executables only. Related formal approaches to quantum distributed programs include typed choreographic programming~\cite{qoreo} and an algebraic specification language for quantum networks with an equational theory for verifying protocols~\cite{buckley2024algebraic}. Type systems can also sharpen the analyses: QDCE and the dependency analysis conservatively treat every multi-qubit gate as potentially entangling, and type systems that reason soundly about purity and entanglement, such as Twist~\cite{twist}, could refine this over-approximation.

\paragraph{Exploring new use cases.}
The optimization surface presented here was driven by the use cases we considered (rotation merging, blind quantum computation, teleportation, GHZ-state generation). Other quantum internet applications --- privacy-enhancing protocols, distributed-consensus algorithms, secure multi-party computation --- will likely surface optimization opportunities our current pipeline does not exploit. Cataloguing such opportunities and adding the corresponding passes is an open and ongoing effort.

\paragraph{Broader evaluation regimes.}
An interesting future direction is to broaden the evaluation in two complementary ways. The benchmarks reported here are deliberately compact to make optimized-vs-unoptimized differences interpretable, but richer protocols such as anonymous transmission \cite{Christandl2004QuantumAT}, leader election \cite{tani2012leader}, and multi-round verification of delegated computation \cite{FitzsimonsKashefi2017Verification} involve more nodes, longer block sequences, and more measurement-conditioned branching, and would stress the compiler in ways the current benchmarks do not. On the network side, extending beyond the two-node configurations and the homogeneous GHZ chain parameterised over points on the SURF topology to multi-hop repeater chains and heterogeneous node mixes would expose how compilation interacts with link-quality variation and entanglement-distribution scheduling across the network.

Together, these directions aim to evolve the compiler from a translation and optimization framework into a foundation for both performance engineering and correctness assurance in quantum internet software stacks.

\section*{Acknowledgements}
The authors thank Samuel Oslovich and Milen Kolev for reviewing earlier draft versions of this paper. S.~Bernheim, B.~van der Vecht, D.~Rivera, and S.~Wehner acknowledge funding from the Dutch Research Council (NWO) project ``QuTech Part II Applied-oriented research'' (601.QT.001-2), an NWO VICI grant (S.~Wehner), and the NWO Zwaartekracht programme Quantum Software Consortium (QSC).

The authors used generative AI tools to assist in preparing this manuscript and the accompanying software pipeline. ChatGPT~5.4 was used to shorten portions of the text and to identify references on mixed-integer linear programming. Claude Sonnet~4.6 was used to assist in writing parts of the evaluation pipeline and generating plotting scripts for the simulations, and was further used to draft text in response to reviewer comments on the short version of this paper~\cite{bernheim2026multilevel}. Claude Opus~5.5 was used to format the bibliography references. All references suggested by these tools, all generated text, and all generated code were reviewed, edited, and validated by the authors. All technical design, experimental methodology, and final validation of results were carried out by the authors.

\section*{Code and Data availability}
\label{sec:code-data}

The compiler suite presented in this paper is open source and freely available. The \texttt{euqalyptus} front-end SDK~\cite{euqalyptus} and \texttt{qoala-mlir}~\cite{qoala-mlir} (which builds the \texttt{qoala-opt} and \texttt{qoala-translate} tools and the \texttt{qnet} Python bindings consumed by \texttt{euqalyptus}) are hosted on GitHub. The benchmark programs used in \autoref{sec:evaluation}, together with the evaluation scripts that drive the experiments, are available in \texttt{qoala-bench}~\cite{qoala-bench}. The raw simulation output used to produce the figures of \autoref{sec:evaluation} is archived in~\cite{bernheim2026multilevel-data}, as a new version of the dataset of the conference version of this paper~\cite{bernheim2026multilevel}, whose first version holds the results obtained with the uncorrected simulator.

\printbibliography

% ----------------------------------------------------------------------
% Supplementary materials
% ----------------------------------------------------------------------

\title{Supplementary Materials}

\maketitle

\begin{appendices}

\AppendixTOC
\clearpage
\onecolumn

\section{Full iQoala source for the running example}
\label{apx:running-example}

This appendix contains the complete \texttt{.iqoala} program emitted by our compiler for the running \texttt{teleport} example. The Python source is shown in \autoref{fig:frontend-examples-decorator}, and the IRs through which it travels are shown in \autoref{fig:hir-example-teleport} (HIR), \autoref{fig:mir-example-teleport} (MIR), and \autoref{fig:lir-example-teleport} (LIR). \autoref{fig:iqoala-teleport-full} reproduces the final iQoala output to which all the snippets in \autoref{subsubsec:system_model-qoala_program} belong.

\paperlisting{qoala}%
  {A0-running-example/assets/send_teleport.iqoala}%
  {Full \texttt{.iqoala} source for the \texttt{teleport} example. The meta section, the host-code blocks (\texttt{\^{}b0}--\texttt{\^{}b5}), the local subroutines \texttt{\_\_qoala\_wrapper0} and \texttt{\_\_qoala\_wrapper2}, and the request routine \texttt{\_\_qoala\_wrapper1} are the assembled forms of the snippets shown throughout \autoref{subsubsec:system_model-qoala_program}.}%
  {fig:iqoala-teleport-full}

\section{Representative Time Scales of Local and Network Operations}
\label{appx:times}

The execution time of quantum operations is strongly hardware dependent, and the comparison between local and network operations in the main text is meant only at the level of orders of magnitude. In this appendix we summarize representative numbers from several platforms.

For a rough reference, \autoref{tab:timescales} lists representative
values discussed above.

\begin{table}[h!]
  \centering
  \begin{tabular}{ll}
    \hline\hline
    \textbf{Operation} & \textbf{Typical time scale} \\
    \hline
    Local classical (CPU clock, 3–5\,GHz)
      & $\sim 0.2$–$0.3$\,ns per cycle \\
    Superconducting 1-qubit gate
      & $\sim 10$–$20$\,ns \cite{barends2014} \\
    Superconducting 2-qubit gate
      & $\sim 30$–$200$\,ns \cite{kjaergaard2020, fan2025} \\
    Trapped-ion 1-qubit gate
      & few\,$\mu$s \cite{bruzewicz2019} \\
    Trapped-ion 2-qubit gate
      & $\sim 10$–$100$\,$\mu$s \cite{bruzewicz2019} \\
    NV center 1-qubit (electron spin) gate
      & $\sim 10$–$100$\,ns \cite{robledo2011} \\
    NV center 2-qubit (electron–nuclear) gate
      & $\sim 1$–$100$\,$\mu$s \cite{robledo2011} \\
    NV center single-shot readout
      & few\,$\mu$s–$100$\,$\mu$s \cite{robledo2011} \\
    Fiber propagation (one way)
      & $\sim 5$\,$\mu$s/km \cite{agrawal2002fiber} \\
    Remote entanglement attempt (50\,km link)
      & $\sim 500$\,$\mu$s per attempt \cite{krutyanskiy2019} \\
    Heralded entanglement rate (2\,km fiber)
      & $\sim 1.6$\,kHz \cite{heralded_path_ent} \\
    Heralded NV--NV entanglement rate (10\,km metropolitan link)
      & $\sim 0.5$\,Hz \cite{stolk2024} \\
    \hline\hline
  \end{tabular}
  \caption{Representative orders of magnitude for local and network
           operation times in current experimental platforms.
           Values are indicative and highly hardware-dependent.}
  \label{tab:timescales}
\end{table}

\subsection{Local classical operations}

Modern CPUs and control electronics operate at clock rates of a few gigahertz. For example, a 3\,GHz processor has a clock period of approximately $0.33$\,ns, and a 5\,GHz processor one of $0.2$\,ns. Thus, local classical control logic can react on the order of sub-nanoseconds to a few nanoseconds per clock cycle.

\subsection{Local quantum gates}

\paragraph{Superconducting qubits.}
In superconducting circuits, single-qubit gate pulses are typically $\mathcal{O}(10)$\,ns in duration, with two-qubit gates in the $\sim 30$–$200$\,ns range. For instance, single-qubit gates of $10$–$20$\,ns and a controlled-phase gate of about $40$\,ns were demonstrated in a five-qubit processor \cite{barends2014}, high-fidelity two-qubit gates of various types take between about $30$ and $200$\,ns \cite{kjaergaard2020}, and recent experiments report two-qubit gates with durations around $100$\,ns \cite{fan2025}.

\paragraph{Trapped ions.}
In trapped-ion platforms, gate operations are significantly slower but can reach very high fidelities. A recent review reports typical single-qubit gate times of a few microseconds and two-qubit gates in the range of $10$–$100$\,$\mu$s,\cite{bruzewicz2019}. Overall, local quantum gates across leading platforms span roughly from $\sim 10$\,ns (superconducting) to $\sim 10^2$\,$\mu$s (trapped ions).

\paragraph{NV centers in diamond.}
Nitrogen–vacancy (NV) centers in diamond offer long-lived electronic and nuclear spin qubits and coherent microwave control. Single-qubit gates on the electronic spin typically require $\sim 10$–$100$\,ns microwave pulses, while two-qubit gates between the electron and proximal $^{13}$C nuclear spins are much slower, often $\sim 1$–$100$\,$\mu$s due to weaker hyperfine couplings.\cite{robledo2011} Single-shot optical readout of the electronic spin can take from a few $\mu$s up to hundreds of $\mu$s depending on the readout protocol and experimental conditions.\cite{robledo2011}

\subsection{Remote entanglement generation}

In contrast, remote entanglement generation in current quantum networks is limited by both photon propagation and probabilistic protocols.

As a concrete example, light-matter entanglement over $50$\,km of optical fiber requires waiting for the photon round-trip time to learn whether a given attempt has succeeded. For a $50$\,km link this wait time is about $500$\,$\mu$s, implying a maximum attempt rate of only $\sim 2$\,kHz \cite{krutyanskiy2019}. Even at this attempt rate, the success probability per attempt can be very small, so the average time to generate one high-fidelity Bell pair is often in the millisecond–second regime.

Heralded entanglement distribution experiments over shorter links report higher rates but are still orders of magnitude slower than local gates. For example, one experiment realizes heralded path entanglement over $2$\,km of optical fiber at a rate of $\sim 1.6$\ kHz \cite{heralded_path_ent} while recent metropolitan-scale experiments with solid-state qubits achieve heralded entanglement generation rates on the order of $0.5$\,Hz over $\sim 10$\,km fiber links \cite{stolk2024}.

Heralded entanglement between quantum memories over metropolitan-scale fiber links has by now been demonstrated in a variety of platforms, including NV centers \cite{stolk2024}, silicon-vacancy centers \cite{knaut2024nanophotonic}, single neutral atoms \cite{vanleent2022entangling}, and atomic-ensemble memories \cite{liu2024metropolitan}; with trapped ions, a repeater node has distributed entanglement over a $50$\,km fiber channel \cite{krutyanskiy2023telecom}. Their rates are limited largely by photon loss, probabilistic spin--photon emission, and the need for classical heralding signals.

\subsection{Classical communication latency}

Classical communication over optical fiber is ultimately constrained by the finite speed of light in the medium. The group index of silica fiber is about $1.46$ \cite{agrawal2002fiber}, so light travels at approximately $2\times10^8$\,m/s, a latency of about $5$\,$\mu$s per kilometer of fiber (one way). Thus, a $100$\,km link already imposes a minimum one-way latency of $\sim 0.5$\,ms, or $\sim 1$\,ms round-trip, regardless of local processing.

\section{Compiler IRs and command-line interface}

\subsection{List of available operations in the compiler}
\label{apx:all-ops}

\subsubsection{Front-end SDK (\texttt{euqalyptus})}
\label{subapx:front-ops}

The user-facing surface exposed by the \texttt{euqalyptus} Python frontend is summarized in \autoref{tab:frontend-ops}. All entries are imported from submodules of the \texttt{euqalyptus} package; the second column shows the canonical signature, and the third column gives a short description of the construct's effect on the recorded program. SDK calls inside a \texttt{@QoalaProgram} body do not perform their nominal action: they record AST nodes that, on \texttt{compile()}, are emitted as the corresponding QoalaHIR operations from \autoref{tab:qnet-ops}.

\begin{center}
\renewcommand{\arraystretch}{1.35}
\setlength{\tabcolsep}{6pt}

\begin{longtable}{p{3.4cm} p{6.8cm} p{6.8cm}}

\hline
\textbf{Construct} & \textbf{Signature} & \textbf{Description} \\
\hline
\endfirsthead

\hline
\textbf{Construct} & \textbf{Signature} & \textbf{Description} \\
\hline
\endhead

\hline
\multicolumn{3}{r}{\textit{continued on next page}}\\
\hline
\endfoot

\hline
\endlastfoot

\multicolumn{3}{l}{\textbf{Programs (\texttt{euqalyptus})}}\\
\hline

@QoalaProgram
& \texttt{@QoalaProgram} on a \texttt{def f(): ...}
& Decorator marking a function as a Qoala program. Calling \texttt{f.compile()} returns \texttt{(return\_value, QoalaModule)}. \\
\hline

QoalaProgramBase
& \texttt{class P(QoalaProgramBase): def main(self): ...}
& Abstract base class for class-style programs. \texttt{P().compile()} executes \texttt{main} under the SDK's recording mode. Equivalent to the decorator form. \\
\hline

QoalaModule.compile
& \texttt{compile(*args, compile\_lazy=False, singular\_comm\_ops=False)}
& Drive the recording-and-emission pipeline. With \texttt{compile\_lazy=True}, only the pseudo-AST is built. With \texttt{singular\_comm\_ops=True}, classical sends that carry a single value are emitted as the scalar HIR ops \texttt{qnet.send\_int} / \texttt{qnet.send\_float} instead of the default one-element-tensor forms \texttt{qnet.send\_ints} / \texttt{qnet.send\_floats}; this is the form used in every figure of \autoref{sec:architecture} and \autoref{sec:implemenation}. The flag does not affect receives: \texttt{recv\_int} / \texttt{recv\_float} are first-class scalar SDK calls and always emit \texttt{qnet.recv\_int} / \texttt{qnet.recv\_float} (the variadic \texttt{recv\_ints} / \texttt{recv\_floats} are separate calls). \texttt{compile()} acquires a process-wide lock and uses class-level state on \texttt{QoalaProgram} to track the current recording context, so two programs cannot be compiled concurrently from the same process. \\
\hline

\multicolumn{3}{l}{\textbf{Classical types (\texttt{euqalyptus.types.classical})}}\\
\hline

Int / Int32
& \texttt{Int(value)}, \texttt{Int(other=v)}
& 32-bit signed integer. \texttt{Int} is an alias of \texttt{Int32}. Records a numeric SSA value. \\
\hline

UInt32
& \texttt{UInt32(value)}
& 32-bit unsigned integer. \\
\hline

Bit
& \texttt{Bit(value)}
& Single-bit value, typically a measurement outcome. \\
\hline

Float / Double
& \texttt{Float(value)}
& 32-bit floating-point value. \texttt{Double} is an alias of \texttt{Float}. \\
\hline

Bool
& \texttt{Bool(value)}
& Boolean value, used in branching predicates. \\
\hline

IntArray
& \texttt{IntArray(*elems)}, \texttt{IntArray(length=N)}
& Fixed- or variable-length array of \texttt{Int}. Supports \texttt{a[i]} and \texttt{a.store(v)}. \\
\hline

FloatArray
& \texttt{FloatArray(*elems)}, \texttt{FloatArray(length=N)}
& Same as \texttt{IntArray}, for \texttt{Float}. \\
\hline

\multicolumn{3}{l}{\textbf{Quantum types (\texttt{euqalyptus.types.quantum})}}\\
\hline

LocalQubit
& \texttt{q = LocalQubit()}
& Allocates a local qubit; records \texttt{qnet.new\_qubit}. \\
\hline

Entangle
& \texttt{q = Entangle("Bob", n=1)}
& Generates an entangled pair with a previously declared remote; records \texttt{qnet.eprs}. With \texttt{n>1}, returns a tuple. \\
\hline

EntangledQubit
& \texttt{EntangledQubit("Bob")}
& Underlying class returned by \texttt{Entangle} for \texttt{n=1}. \\
\hline

ScopedQubit
& \texttt{ScopedQubit(q)}
& Scoped wrapper for a qubit that must survive a branching region. Used inside \texttt{with if\_cond(...)}; see \autoref{subsec:impl-branching}. \\
\hline

\multicolumn{3}{l}{\textbf{Qubit operations (methods on \texttt{LocalQubit}, \texttt{EntangledQubit}, \texttt{ScopedQubit})}}\\
\hline

X / Y / Z
& \texttt{q.X()}, \texttt{q.Y()}, \texttt{q.Z()}
& Pauli gates. Record \texttt{qnet.x}/\texttt{qnet.y}/\texttt{qnet.z}. \\
\hline

H, S, T
& \texttt{q.H()}, \texttt{q.S()}, \texttt{q.T()}
& Hadamard, S = \(R_z(\pi/2)\), T = \(R_z(\pi/4)\). \texttt{q.H()} records \texttt{qnet.hadamard}; \texttt{q.S()} and \texttt{q.T()} are aliases recorded as the corresponding \(R_z\) HIR rotations. \\
\hline

rot\_X, rot\_Y, rot\_Z
& \texttt{q.rot\_X(n=0, d=0, angle=None)}
& Single-qubit rotation. Either an integer pair \((n,d)\) for an angle of \(n\pi/2^{d}\), or an explicit \texttt{angle} (the integer pair is then ignored). \\
\hline

cnot
& \texttt{q.cnot(target)}
& CNOT controlled by \texttt{q}. Records \texttt{qnet.cnot}. \\
\hline

cphase / cz
& \texttt{q.cphase(target)}, \texttt{q.cz(target)}
& CZ gate; \texttt{cphase} and \texttt{cz} are aliases. Record \texttt{qnet.cz}. \\
\hline

measure
& \texttt{m = q.measure()}
& Standard-basis measurement; returns a \texttt{Bit}. Records \texttt{qnet.measure}; the qubit value is consumed. \\
\hline

\multicolumn{3}{l}{\textbf{Operations (\texttt{euqalyptus.operations})}}\\
\hline

Remote
& \texttt{Remote("Bob")}
& Declares a remote node and records the corresponding \texttt{qnet.remote} symbol. Idempotent within a \texttt{compile()}. \\
\hline

\multicolumn{3}{l}{\textbf{Communication (\texttt{euqalyptus.operations.communication})}}\\
\hline

send\_int
& \texttt{send\_int(remote, v)}
& Send a single \texttt{Int} value. Alias of \texttt{SendInts}; records \texttt{qnet.send\_ints} on a one-element tensor by default and \texttt{qnet.send\_int} when \texttt{compile(singular\_comm\_ops=True)}. \\
\hline

recv\_int / RecvInt
& \texttt{v = recv\_int(remote)}
& Receive a single \texttt{Int}. Records \texttt{qnet.recv\_int}. Note: the underlying integer is always treated as signed. \\
\hline

send\_float
& \texttt{send\_float(remote, v)}
& Send a single \texttt{Float}. Alias of \texttt{SendFloats}; records \texttt{qnet.send\_floats} on a one-element tensor by default and \texttt{qnet.send\_float} when \texttt{compile(singular\_comm\_ops=True)}. \\
\hline

recv\_float / RecvFloat
& \texttt{v = recv\_float(remote)}
& Receive a single \texttt{Float}. Records \texttt{qnet.recv\_float}. \\
\hline

send\_ints / SendInts
& \texttt{send\_ints(remote, *vs)}
& Send a variadic group of integer values; lifted to \texttt{qnet.send\_ints} on a tensor.\footnote{The tensor-based send/recv operations are scheduled to be reworked into \texttt{memref}-based variants; see issue \#72.} Single-value form (\texttt{qnet.send\_int}) emitted instead when \texttt{compile(singular\_comm\_ops=True)}. \\
\hline

recv\_ints / RecvInts
& \texttt{xs = recv\_ints(remote, length)}
& Receive a fixed-length integer array. \\
\hline

send\_floats / SendFloats
& \texttt{send\_floats(remote, *vs)}
& Variadic float send. \\
\hline

recv\_floats / RecvFloats
& \texttt{xs = recv\_floats(remote, length)}
& Fixed-length float receive. \\
\hline

\multicolumn{3}{l}{\textbf{Branching (\texttt{euqalyptus.operations.branching})}}\\
\hline

if\_cond / IfCondition
& \texttt{with if\_cond(c) as (t, f): ...}
& Generic conditional. Body opens \texttt{with t:} / \texttt{with f:} sub-blocks. See \autoref{subsec:impl-branching}. \\
\hline

if\_eq, if\_neq, if\_lt, if\_le, if\_gt, if\_ge
& \texttt{with if\_eq(a, b) as (t, f):}, \dots
& Comparison-based variants of \texttt{if\_cond}; the corresponding comparison is recorded as the predicate. \\
\hline

ScopedVar
& \texttt{v = ScopedVar(x)}
& Classical-value scoped wrapper for branch-yielded values; counterpart of \texttt{ScopedQubit}. \\
\hline

t.yield\_value, f.yield\_value
& \texttt{t.yield\_value(scoped\_val)}
& Marks a scoped wrapper as a yield value of the \texttt{then}/\texttt{else} arm; required when a branch arm modifies a value the program needs after the branch. \\
\hline

\multicolumn{3}{l}{\textbf{Control flow (\texttt{euqalyptus.operations.control\_flow})}}\\
\hline

return\_results / ReturnResults
& \texttt{return\_results(*vs)}
& Records \texttt{qnet.return} with the given operands. Lists/tuples are flattened. Implicit empty return inserted at end of program if not called. \\
\hline

\caption{User-facing constructs of the \texttt{euqalyptus} front-end SDK. Each row is recorded by the SDK's interpreter pass and emitted as the corresponding QoalaHIR operation (or, in the case of branching, as an \texttt{scf.if} carrying QoalaHIR ops in its regions). The qubit-method rows additionally apply to the proxy classes used inside branching blocks.}
\label{tab:frontend-ops}
\end{longtable}
\end{center}

\subsubsection{QNet dialect (in QoalaHIR)}
\label{subapx:hir-ops}

All available MLIR operations available in QNet are summarized in \autoref{tab:qnet-ops}.

\begin{center}
\renewcommand{\arraystretch}{1.35}
\setlength{\tabcolsep}{6pt}

\begin{longtable}{p{3cm} p{7cm} p{7cm}}

\hline
\textbf{Operation} & \textbf{Syntax (informal)} & \textbf{Description} \\
\hline
\endfirsthead

\hline
\textbf{Operation} & \textbf{Syntax (informal)} & \textbf{Description} \\
\hline
\endhead

\hline
\multicolumn{3}{r}{\textit{continued on next page}}\\
\hline
\endfoot

\hline
\endlastfoot

\multicolumn{3}{l}{\textbf{Module and function structure}}\\
\hline

qnet.func 
& \texttt{qnet.func @f(...)\{...\}} 
& Function declaration/definition for Qoala programs. MLIR function with QNet semantics. \\
\hline

qnet.return 
& \texttt{qnet.return [vals]} 
& Terminator returning optional values to the caller. \\
\hline

\multicolumn{3}{l}{\textbf{Remote declarations and communication}}\\
\hline

qnet.remote 
& \texttt{qnet.remote @Bob} 
& Declares a remote node used as the target of communication or entanglement generation. \\
\hline

qnet.eprs 
& \texttt{\%q = qnet.eprs \{remote=@Bob\} : !qnet.qubit} 
& Requests the generation of an entangled qubit pair with remote node \texttt{@Bob}. Returns the local half. \\
\hline

qnet.eprs\_measure\textsuperscript{$\dagger$}
& \texttt{\%m = qnet.eprs\_measure \{remote=@Bob\} : i1}
& Requests entanglement but directly measures the local half; output is a classical bit. \\
\hline

qnet.send\_int
& \texttt{qnet.send\_int \%v \{remote=@Bob\} : i32}
& Sends a single 32-bit integer to \texttt{@Bob}. \\
\hline

qnet.recv\_int
& \texttt{\%v = qnet.recv\_int \{remote=@Bob\} : i32}
& Receives a single 32-bit integer from \texttt{@Bob}. \\
\hline

qnet.send\_float
& \texttt{qnet.send\_float \%v \{remote=@Bob\} : f32}
& Sends a single 32-bit floating-point value. \\
\hline

qnet.recv\_float
& \texttt{\%v = qnet.recv\_float \{remote=@Bob\} : f32}
& Receives a single 32-bit floating-point value. \\
\hline

qnet.send\_ints
& \texttt{qnet.send\_ints \%t \{remote=@Bob\} : tensor<...xi32>}
& Multi-value variant: sends a tensor of 32-bit integers to \texttt{@Bob}. Decomposed into single-value sends by \texttt{unfold-comm-ops} at MIR level. \\
\hline

qnet.recv\_ints
& \texttt{\%t = qnet.recv\_ints \{remote=@Bob, length=N:i32\} : tensor<Nxi32>}
& Multi-value variant of \texttt{qnet.recv\_int}. \\
\hline

qnet.send\_floats
& \texttt{qnet.send\_floats \%t \{remote=@Bob\} : tensor<...xf32>}
& Multi-value variant of \texttt{qnet.send\_float}. \\
\hline

qnet.recv\_floats
& \texttt{\%t = qnet.recv\_floats \{remote=@Bob, length=N:i32\} : tensor<Nxf32>}
& Multi-value variant of \texttt{qnet.recv\_float}. \\
\hline

\multicolumn{3}{l}{\textbf{Local qubit management and single-qubit gates}}\\
\hline

qnet.new\_qubit
& \texttt{\%q = qnet.new\_qubit : !qnet.qubit}
& Allocates and initializes a local qubit; produces a fresh SSA quantum value. \\
\hline

qnet.x
& \texttt{\%q' = qnet.x \%q : !qnet.qubit}
& Pauli-\(X\) gate. Hermitian, self-inverse. \\
\hline

qnet.y
& \texttt{\%q' = qnet.y \%q : !qnet.qubit}
& Pauli-\(Y\) gate. Hermitian. \\
\hline

qnet.z
& \texttt{\%q' = qnet.z \%q : !qnet.qubit}
& Pauli-\(Z\) gate. Hermitian. \\
\hline

qnet.hadamard
& \texttt{\%q' = qnet.hadamard \%q : !qnet.qubit}
& Applies the Hadamard gate (Hermitian, self-inverse). \\
\hline

qnet.rot\_x
& \texttt{\%q' = qnet.rot\_x \%q, \%angle : !qnet.qubit}
& \(X\)-axis rotation by floating-point angle \texttt{\%angle : f32}. Produces a new quantum value. \\
\hline

qnet.rot\_y
& \texttt{\%q' = qnet.rot\_y \%q, \%angle : !qnet.qubit}
& \(Y\)-axis rotation, floating-point angle. \\
\hline

qnet.rot\_z
& \texttt{\%q' = qnet.rot\_z \%q, \%angle : !qnet.qubit}
& \(Z\)-axis rotation, floating-point angle. \\
\hline

qnet.rot\_x\_int
& \texttt{\%q' = qnet.rot\_x\_int \%q, \%n, \%e : !qnet.qubit}
& \(X\)-rotation with integer-encoded angle \(\theta = n\pi / 2^{e}\). \texttt{\%n}, \texttt{\%e} are \texttt{i32} SSA values. \\
\hline

qnet.rot\_y\_int
& \texttt{\%q' = qnet.rot\_y\_int \%q, \%n, \%e : !qnet.qubit}
& Integer-angle \(Y\)-rotation. \\
\hline

qnet.rot\_z\_int
& \texttt{\%q' = qnet.rot\_z\_int \%q, \%n, \%e : !qnet.qubit}
& Integer-angle \(Z\)-rotation. \\
\hline

\multicolumn{3}{l}{\textbf{Two-qubit gates and controlled rotations}}\\
\hline

qnet.cnot
& \texttt{\%q0', \%q1' = qnet.cnot \%q0, \%q1 : !qnet.qubit, !qnet.qubit}
& Applies a controlled-NOT gate. Hermitian and reversible. \\
\hline

qnet.cz
& \texttt{\%q0', \%q1' = qnet.cz \%q0, \%q1 : !qnet.qubit, !qnet.qubit}
& Controlled-\(Z\) gate (Hermitian). \\
\hline

qnet.crot\_x\textsuperscript{$\dagger$}
& \texttt{\%q0', \%q1' = qnet.crot\_x \%q0, \%q1, \%angle : !qnet.qubit, !qnet.qubit}
& Controlled \(X\)-axis rotation by floating-point angle \texttt{\%angle : f32}. \\
\hline

qnet.crot\_x\_int\textsuperscript{$\dagger$}
& \texttt{\%q0', \%q1' = qnet.crot\_x\_int \%q0, \%q1, \%n, \%e : !qnet.qubit, !qnet.qubit}
& Controlled \(X\)-axis rotation with integer-encoded angle \(\theta = n\pi / 2^{e}\). \\
\hline

\multicolumn{3}{l}{\textbf{Measurement}}\\
\hline

qnet.measure
& \texttt{\%m = qnet.measure \%q : i1}
& Measures qubit \texttt{\%q} in the standard basis and returns a classical bit. The qubit value is consumed. \\
\hline

\caption{Operations in the QNet dialect used in QoalaHIR. Quantum data flows through \texttt{!qnet.qubit} SSA values: each gate consumes its qubit operand(s) and produces fresh result value(s). Operations marked \textsuperscript{$\dagger$} are defined in the dialect but not yet exposed by the front-end SDK; they are listed here for completeness and may be produced by hand-written or alternative front-ends, and are accepted by all downstream passes.}
\label{tab:qnet-ops}
\end{longtable}
\end{center}

\subsubsection{QMem dialect (in QoalaMIR)}
\label{subapx:mir-ops}

All available MLIR operations available in QMem are summarized in \autoref{tab:qmem-ops}.

\begin{center}
\renewcommand{\arraystretch}{1.35}
\setlength{\tabcolsep}{6pt}

\begin{longtable}{p{3cm} p{7cm} p{7cm}}

\hline
\textbf{Operation} & \textbf{Syntax (informal)} & \textbf{Description} \\
\hline
\endfirsthead

\hline
\textbf{Operation} & \textbf{Syntax (informal)} & \textbf{Description} \\
\hline
\endhead

\hline
\multicolumn{3}{r}{\textit{continued on next page}}\\
\hline
\endfoot

\hline
\endlastfoot

% ---------------------------------------------------
% Module and function structure
% ---------------------------------------------------

\multicolumn{3}{l}{\textbf{Module and function structure}} \\ \hline

qmem.func 
& \texttt{qmem.func @f(...)\{...\}} 
& Function definition in the QMem dialect. Encodes a QoalaMIR function whose body may contain quantum and classical operations. \\ \hline

qmem.return 
& \texttt{qmem.return [vals]} 
& Terminator for \texttt{qmem.func} bodies. Returns zero or more SSA values to the caller. \\ \hline

% ---------------------------------------------------
% Remote declarations and entanglement
% ---------------------------------------------------

\multicolumn{3}{l}{\textbf{Remote declarations and entanglement}} \\ \hline

qmem.remote 
& \texttt{qmem.remote @Bob} 
& Declares a remote node (\texttt{@Bob}) used as a target of entanglement generation or classical communication. \\ \hline

qmem.eprs 
& \texttt{qmem.eprs \%q \{remote=@Bob\}} 
& Requests the generation of an entangled pair with \texttt{@Bob}. The local half is returned into quantum memory location \texttt{\%q}. \\ \hline

qmem.eprs\_measure\textsuperscript{$\dagger$}
& \texttt{\%m = qmem.eprs\_measure \%q \{remote=@Bob\} : i1}
& Requests entanglement and immediately measures the local qubit. Returns classical bit \texttt{\%m : i1}. \\ \hline

% ---------------------------------------------------
% Classical communication (tensor)
% ---------------------------------------------------

\multicolumn{3}{l}{\textbf{Classical communication (tensor variants)}} \\ \hline

qmem.send\_ints 
& \texttt{qmem.send\_ints \%t \{remote=@Bob\} : tensor<...xi32>} 
& Sends a tensor of 32-bit integers to \texttt{@Bob}. \\ \hline

qmem.recv\_ints 
& \texttt{\%t = qmem.recv\_ints \{remote=@Bob, length=N:i32\} : tensor<Nxi32>} 
& Receives a fixed-length integer tensor from \texttt{@Bob}. \\ \hline

qmem.send\_floats 
& \texttt{qmem.send\_floats \%t \{remote=@Bob\} : tensor<...xf32>} 
& Sends a tensor of 32-bit floating-point values to \texttt{@Bob}. \\ \hline

qmem.recv\_floats 
& \texttt{\%t = qmem.recv\_floats \{remote=@Bob, length=N:i32\} : tensor<Nxf32>} 
& Receives a fixed-length floating-point tensor from \texttt{@Bob}. \\ \hline

% ---------------------------------------------------
% Classical communication (scalar)
% ---------------------------------------------------

\multicolumn{3}{l}{\textbf{Classical communication (scalar variants)}} \\ \hline

qmem.send\_int 
& \texttt{qmem.send\_int \%v \{remote=@Bob\} : i32} 
& Sends a single 32-bit integer to \texttt{@Bob}. \\ \hline

qmem.recv\_int 
& \texttt{\%v = qmem.recv\_int \{remote=@Bob\} : i32} 
& Receives a single 32-bit integer from \texttt{@Bob}. \\ \hline

qmem.send\_float 
& \texttt{qmem.send\_float \%v \{remote=@Bob\} : f32} 
& Sends a single 32-bit floating-point value. \\ \hline

qmem.recv\_float 
& \texttt{\%v = qmem.recv\_float \{remote=@Bob\} : f32} 
& Receives a single 32-bit floating-point value from \texttt{@Bob}. \\ \hline

% ---------------------------------------------------
% Local qubit management and single-qubit gates
% ---------------------------------------------------

\multicolumn{3}{l}{\textbf{Local qubit management and single-qubit gates}} \\ \hline

qmem.qalloc 
& \texttt{\%q = qmem.qalloc : i32} 
& Allocates a new logical qubit and returns its memory address. \\ \hline

qmem.init 
& \texttt{qmem.init \%q} 
& Initializes the qubit at memory location \texttt{\%q}. \\ \hline

qmem.x
& \texttt{qmem.x \%q}
& Pauli-\(X\) gate; side-effecting, mutates the slot at \texttt{\%q}. \\ \hline

qmem.y
& \texttt{qmem.y \%q}
& Pauli-\(Y\) gate. \\ \hline

qmem.z
& \texttt{qmem.z \%q}
& Pauli-\(Z\) gate. \\ \hline

qmem.hadamard
& \texttt{qmem.hadamard \%q}
& Applies a Hadamard gate. \\ \hline

qmem.rot\_x
& \texttt{qmem.rot\_x \%q, \%angle}
& Applies an \(X\)-axis rotation by floating-point angle \texttt{\%angle : f32}. \\ \hline

qmem.rot\_y
& \texttt{qmem.rot\_y \%q, \%angle}
& Applies a \(Y\)-axis rotation, floating-point angle. \\ \hline

qmem.rot\_z
& \texttt{qmem.rot\_z \%q, \%angle}
& Applies a \(Z\)-axis rotation, floating-point angle. \\ \hline

% ---------------------------------------------------
% Two-qubit gates
% ---------------------------------------------------

\multicolumn{3}{l}{\textbf{Two-qubit gates and controlled rotations}} \\ \hline

qmem.cnot
& \texttt{qmem.cnot \%q0, \%q1}
& Applies a controlled-NOT (CNOT) gate. \\ \hline

qmem.cz
& \texttt{qmem.cz \%q0, \%q1}
& Applies a controlled-\(Z\) gate. \\ \hline

qmem.crot\_x\textsuperscript{$\dagger$}
& \texttt{qmem.crot\_x \%q0, \%q1, \%angle}
& Controlled \(X\)-axis rotation, floating-point angle \texttt{\%angle : f32}. \\ \hline

% ---------------------------------------------------
% Measurement
% ---------------------------------------------------

\multicolumn{3}{l}{\textbf{Measurement}} \\ \hline

qmem.measure
& \texttt{\%m = qmem.measure \%q : i1}
& Measures qubit \texttt{\%q} and returns classical bit \texttt{\%m}. \\ \hline

% ---------------------------------------------------
% Integer-angle rotations
% ---------------------------------------------------

\multicolumn{3}{l}{\textbf{Integer-angle rotation encodings}} \\ \hline

qmem.rot\_x\_int
& \texttt{qmem.rot\_x\_int \%q, \%n, \%e}
& \(X\)-rotation with integer-encoded angle \(\theta = n\pi / 2^{e}\). \texttt{\%n}, \texttt{\%e} are \texttt{i32} SSA values produced upstream (e.g.\ by \texttt{arith.constant} or \texttt{\_\_qoala\_convert\_float\_angle}). \\ \hline

qmem.rot\_y\_int
& \texttt{qmem.rot\_y\_int \%q, \%n, \%e}
& Integer-angle \(Y\)-rotation. \\ \hline

qmem.rot\_z\_int
& \texttt{qmem.rot\_z\_int \%q, \%n, \%e}
& Integer-angle \(Z\)-rotation. \\ \hline

qmem.crot\_x\_int\textsuperscript{$\dagger$}
& \texttt{qmem.crot\_x\_int \%q0, \%q1, \%n, \%e}
& Integer-angle controlled \(X\)-rotation. \\ \hline

\caption{Summary of the QMem dialect operations used in QoalaMIR. Quantum data is represented through \texttt{i32} qubit pointers; gates are side-effecting (no SSA result) and only \texttt{qmem.measure} and \texttt{qmem.eprs\_measure} produce classical results. Operations marked \textsuperscript{$\dagger$} are defined in the dialect but not yet emitted by the standard front-end SDK and HIR-to-MIR lowering; they are listed for completeness.}
\label{tab:qmem-ops}
\end{longtable}
\end{center}

\subsubsection{QoalaHost dialect (in QoalaLIR)}
\label{subapx:lir-ops}

All available MLIR operations available in QoalaHost are summarized in \autoref{tab:qoalahost-ops}.

\begin{center}
\renewcommand{\arraystretch}{1.35}
\setlength{\tabcolsep}{6pt}

\begin{longtable}{p{3cm} p{7cm} p{7cm}}
\hline
\textbf{Operation} & \textbf{Syntax (informal)} & \textbf{Description} \\
\hline
\endfirsthead

\hline
\textbf{Operation} & \textbf{Syntax (informal)} & \textbf{Description} \\
\hline
\endhead

\hline
\multicolumn{3}{r}{\textit{continued on next page}}\\
\hline
\endfoot

\hline
\endlastfoot

% ---------------- Main function and control structure ----------------

\multicolumn{3}{l}{\textbf{Main function and control structure}}\\
\hline

qoalahost.main\_func
& \texttt{qoalahost.main\_func @main(...)\{...\}}
& Wrapper for the host-side (CPS) entry function. Contains only operations from \texttt{qoalahost}, \texttt{arith}, \texttt{memref}, and \texttt{cf} dialects. Its body is partitioned into basic blocks that map one-to-one to Qoala blocks in the \texttt{.iqoala} program. \\
\hline

qoalahost.return
& \texttt{qoalahost.return [vals]}
& Terminator for \texttt{qoalahost.main\_func} bodies. Returns optional values to the environment or simply terminates host execution. \\
\hline

qoalahost.blk\_meta
& \texttt{qoalahost.blk\_meta \{ block\_id = "...", predecessors = [...], dependencies = [...], prev\_comm = "...", prev\_ent = "...", deadlines = \{...\} \}}
& No-op used to attach metadata to the current basic block. Records the Qoala block identifier, precedence and dependency information, links to the previous communication and entanglement blocks, and optional per-block deadlines. This information is consumed by analysis and scheduling passes but does not affect semantics. \\
\hline

qoalahost.remote\_id\_ref
& \texttt{qoalahost.remote\_id\_ref \{ remote=@Bob, classical=true, quantum=true \}}
& Placeholder declaring that the program reserves a runtime-assigned classical and/or quantum socket identifier for remote node \texttt{@Bob}. Carries no semantics on its own; consumed during the LIR$\rightarrow$\texttt{.iqoala} translation to populate the meta section's \texttt{csockets}/\texttt{epr\_sockets} maps. \\
\hline

% ---------------- Calls and host--QPS interaction ----------------

\multicolumn{3}{l}{\textbf{Calls and host--QPS interaction}}\\
\hline

qoalahost.call
& \texttt{qoalahost.call @routine(\dots) : (arg\_tys) -> (res\_tys)}
& Calls a \texttt{netqasm.local\_routine} or \texttt{netqasm.request\_routine} from the CPS. Acts as a terminator: each basic block may contain at most one \texttt{qoalahost.call}, placed at the end. In the final \texttt{.iqoala} program this becomes a \texttt{run\_routine} or \texttt{run\_request} instruction. \\
\hline

% ---------------- Classical communication (scalar) ----------------

\multicolumn{3}{l}{\textbf{Classical communication (scalar variants)}}\\
\hline

qoalahost.send\_int
& \texttt{qoalahost.send\_int \%v \{remote=@Bob\} : i32}
& Sends a single 32-bit integer value \texttt{\%v} from the CPS to the remote node \texttt{@Bob}. Encodes a Qoala classical-communication (CC) block when used as the sole operation in a block. \\
\hline

qoalahost.recv\_int
& \texttt{\%v = qoalahost.recv\_int \{remote=@Bob\} : i32}
& Receives a single 32-bit integer value from remote node \texttt{@Bob}. Acts as a terminator: CC blocks containing \texttt{qoalahost.recv\_int} may not contain any other terminator. \\
\hline

qoalahost.send\_float
& \texttt{qoalahost.send\_float \%v \{remote=@Bob\} : f32}
& Sends a single 32-bit floating-point value to a remote peer. Used for scalar classical communication between nodes. \\
\hline

qoalahost.recv\_float
& \texttt{\%v = qoalahost.recv\_float \{remote=@Bob\} : f32}
& Receives a single 32-bit floating-point value from a remote node. Terminator for scalar receive blocks. \\
\hline

% ---------------- Classical communication (tensor) ----------------

\multicolumn{3}{l}{\textbf{Classical communication (vector/tensor variants)}}\\
\hline

qoalahost.send\_ints
& \texttt{qoalahost.send\_ints \%t \{remote=@Bob\} : tensor<...xi32>}
& Sends a tensor of 32-bit integers from the CPS to the remote node \texttt{@Bob}. The number of elements and shape are encoded in the tensor type. \\
\hline

qoalahost.recv\_ints
& \texttt{\%t = qoalahost.recv\_ints \{remote=@Bob, length=N:i32\} : tensor<...xi32>}
& Receives a fixed-length tensor of 32-bit integers from a remote node. Terminator for multi-value integer receive blocks. \\
\hline

qoalahost.send\_floats
& \texttt{qoalahost.send\_floats \%t \{remote=@Bob\} : tensor<...xf32>}
& Sends a tensor of 32-bit floating-point values to a remote node. Intended for batched transmission of classical floating-point data. \\
\hline

qoalahost.recv\_floats
& \texttt{\%t = qoalahost.recv\_floats \{remote=@Bob, length=N:i32\} : tensor<...xf32>}
& Receives a fixed-length tensor of 32-bit floating-point values from a remote node. Terminator for multi-value floating-point receive blocks. \\
\hline

% ---------------- No-ops and structural helpers ----------------

\multicolumn{3}{l}{\textbf{No-ops and structural helpers}}\\
\hline

qoalahost.nop
& \texttt{qoalahost.nop}
& Non-terminating no-op used within \texttt{qoalahost.main\_func}. Semantically inert; useful to model explicit timing slots or to preserve structure during transformations without affecting control flow. \\
\hline

qoalahost.nop\_term
& \texttt{qoalahost.nop\_term}
& Terminating no-op operation. Used to close blocks that conceptually represent pure CL blocks (no communication or QPS calls) while still satisfying MLIR's requirement that every block ends with a terminator. Translates to an empty Qoala CL block in \texttt{.iqoala}. \\
\hline

\caption{Summary of operations in the \texttt{QoalaHost} dialect (\texttt{qoalahost}), used in QoalaLIR to model host-side (CPS) behavior, classical communication, and block-level metadata. The \texttt{recv\_*} operations carry the \texttt{Terminator} trait and must therefore be the only terminator of their block. The QoalaHost dialect contains no quantum gates: those live in the NetQASM dialect (\autoref{tab:netqasm-ops}).}
\label{tab:qoalahost-ops}
\end{longtable}
\end{center}

\subsubsection{NetQASM dialect (in QoalaLIR)}
\label{subapx:netqasm-ops}

All available MLIR operations available in QoalaHost are summarized in \autoref{tab:netqasm-ops}.

\begin{center}
\renewcommand{\arraystretch}{1.3}
\setlength{\tabcolsep}{6pt}

\begin{longtable}{p{3cm} p{7cm} p{7cm}}
\hline
\textbf{Operation} & \textbf{Syntax (informal)} & \textbf{Description} \\
\hline
\endfirsthead

\hline
\textbf{Operation} & \textbf{Syntax (informal)} & \textbf{Description} \\
\hline
\endhead

\hline
\multicolumn{3}{r}{\textit{continued on next page}}\\
\hline
\endfoot

\hline
\endlastfoot

% ---------------- Routine structure ----------------

\multicolumn{3}{l}{\textbf{Routine structure}}\\
\hline

netqasm.local\_routine
& \texttt{netqasm.local\_routine @r(\%args) -> res\_types \{ ... \}}
& Declares or defines a local NetQASM routine. The body is restricted to operations from a small set of dialects (\texttt{netqasm}, \texttt{arith}, \texttt{memref}, \texttt{cf}), making it directly translatable to a Qoala local routine. \\
\hline

netqasm.request\_routine
& \texttt{netqasm.request\_routine @req(\%args) -> res\_types \{ ... \}}
& Declares or defines a NetQASM request routine, intended for entanglement generation and network interaction. Lowered one-to-one to a Qoala request routine. \\
\hline

netqasm.return
& \texttt{netqasm.return [vals]}
& Terminator for both local and request routines, returning optional values to the caller. Mirrors \texttt{func.return} but scoped to NetQASM routines. \\
\hline

% ---------------- Qubit allocation and lifetime ----------------

\multicolumn{3}{l}{\textbf{Qubit allocation and lifetime}}\\
\hline

netqasm.qalloc
& \texttt{\%q = netqasm.qalloc : i32}
& Allocates a new logical qubit in the local quantum memory and returns an integer identifier (qubit index). \\
\hline

netqasm.init
& \texttt{netqasm.init \%q}
& Initializes the qubit at memory location \%q to a standard basis state (typically \(|0\rangle\)). \\
\hline

% ---------------- Single-qubit gates ----------------

\multicolumn{3}{l}{\textbf{Single-qubit gates}}\\
\hline

netqasm.x
& \texttt{netqasm.x \%q}
& Pauli-\(X\) gate. \\
\hline

netqasm.y
& \texttt{netqasm.y \%q}
& Pauli-\(Y\) gate. \\
\hline

netqasm.z
& \texttt{netqasm.z \%q}
& Pauli-\(Z\) gate. \\
\hline

netqasm.hadamard
& \texttt{netqasm.hadamard \%q}
& Applies a single-qubit Hadamard gate. \\
\hline

netqasm.rot\_x
& \texttt{netqasm.rot\_x \%q, \%n, \%e}
& Applies an \(X\)-axis rotation to qubit \texttt{\%q} by integer-encoded angle \(\theta = n\pi/2^{e}\). \texttt{\%n} and \texttt{\%e} are \texttt{i32} SSA operands. NetQASM does not accept floating-point rotation angles. \\
\hline

netqasm.rot\_y
& \texttt{netqasm.rot\_y \%q, \%n, \%e}
& Integer-encoded \(Y\)-axis rotation. \\
\hline

netqasm.rot\_z
& \texttt{netqasm.rot\_z \%q, \%n, \%e}
& Integer-encoded \(Z\)-axis rotation. \\
\hline

% ---------------- Two-qubit gates and controlled rotations ----------------

\multicolumn{3}{l}{\textbf{Two-qubit gates and controlled rotations}}\\
\hline

netqasm.cnot
& \texttt{netqasm.cnot \%q1, \%q2}
& Applies a controlled-NOT (CNOT) gate with control qubit \texttt{\%q1} and target qubit \texttt{\%q2}. \\
\hline

netqasm.cz
& \texttt{netqasm.cz \%q1, \%q2}
& Applies a controlled-\(Z\) gate between \texttt{\%q1} and \texttt{\%q2}. \\
\hline

netqasm.crot\_x\textsuperscript{$\dagger$}
& \texttt{netqasm.crot\_x \%q1, \%q2, \%n, \%e}
& Controlled \(X\)-axis rotation with integer-encoded angle \(\theta = n\pi/2^{e}\); \texttt{\%q1} is control, \texttt{\%q2} target. \\
\hline

% ---------------- Measurement ----------------

\multicolumn{3}{l}{\textbf{Measurement}}\\
\hline

netqasm.measure
& \texttt{\%m = netqasm.measure \%q : i1}
& Measures qubit \%q in the computational basis and returns a classical bit \%m of type \texttt{i1}. The measurement follows NetQASM semantics and is used to derive classical outcomes for QoalaHost code. \\
\hline

% ---------------- Entanglement and network operations ----------------

\multicolumn{3}{l}{\textbf{Entanglement and network operations}}\\
\hline

netqasm.eprs
& \texttt{netqasm.eprs \%q \{ remote=@Bob \}}
& Requests generation of an entangled pair between the local node and remote node \texttt{@Bob}. The local half of the pair is stored at memory location \%q; the remote half is delivered to \texttt{@Bob} via the network stack. \\
\hline

\caption{Summary of operations in the \texttt{NetQASM} dialect used in QoalaLIR. Routine bodies are restricted to operations from a small set of dialects (\texttt{netqasm}, \texttt{arith}, \texttt{memref}, \texttt{cf}); a region verifier rejects anything else. Operations marked \textsuperscript{$\dagger$} are defined in the dialect but not yet emitted by the standard MIR-to-LIR lowering; they are listed for completeness.}
\label{tab:netqasm-ops}
\end{longtable}
\end{center}

\subsubsection{QRemote dialect (in QoalaLIR)}
\label{subapx:qremote-ops}

The QRemote dialect contains a single declarative operation, summarized in \autoref{tab:qremote-ops}. It exists so that \texttt{qoalahost.send\_*}, \texttt{qoalahost.recv\_*}, \texttt{netqasm.eprs}, and \texttt{netqasm.eprs\_measure} can resolve their \texttt{remote} symbol attribute against a unique module-scope declaration in QoalaLIR. The \texttt{qmem.remote} and \texttt{qnet.remote} ops used in earlier IRs are rewritten to \texttt{qremote.remote} during the MIR$\rightarrow$LIR lowering.

\begin{center}
\renewcommand{\arraystretch}{1.35}
\setlength{\tabcolsep}{6pt}

\begin{longtable}{p{3cm} p{7cm} p{7cm}}
\hline
\textbf{Operation} & \textbf{Syntax (informal)} & \textbf{Description} \\
\hline
\endfirsthead

\hline
\textbf{Operation} & \textbf{Syntax (informal)} & \textbf{Description} \\
\hline
\endhead

\hline
\endlastfoot

qremote.remote
& \texttt{qremote.remote @Bob}
& Module-scope declaration of a remote node. Acts as a \texttt{Symbol} so other LIR ops can reference it via a \texttt{FlatSymbolRefAttr} named \texttt{remote}. Carries no executable semantics on its own. \\
\hline

\caption{Summary of the QRemote dialect used in QoalaLIR.}
\label{tab:qremote-ops}
\end{longtable}
\end{center}

\subsection{Compiler flags and pass pipelines}
\label{apx:flags}

The compiler is driven by two binaries, \texttt{qoala-opt} (analyses, optimizations, lowering) and \texttt{qoala-translate} (LIR$\rightarrow$\texttt{.iqoala}), both built on the standard \texttt{mlir-opt} / \texttt{mlir-translate} drivers. They expose:

\begin{itemize}
    \item a small set of cost-model flags declared as \texttt{cl::opt} in \texttt{tools/qoala-opt/qoala-opt.cpp} (\autoref{tab:qoala-opt-flags}); these are read by the analysis and reordering passes;
    \item every dialect-specific pass declared in the \texttt{Passes.td} files of \texttt{include/Dialect/.../} and the conversion \texttt{.td} files (\autoref{tab:qoala-opt-passes}); pass options are passed inside the pass argument as \texttt{--pass-name=opt1=val1,opt2=val2};
    \item the standard MLIR debugging knobs inherited from \texttt{MlirOptMain} (\texttt{--debug}, \texttt{--debug-only=}, \texttt{--mlir-print-op-generic}, \texttt{--mlir-print-assume-verified}, \texttt{--mlir-disable-threading}, \texttt{--mlir-print-value-users}, \texttt{--print-ir-after=}, \texttt{--print-after-all}, \texttt{--print-ir-before=}, \texttt{--print-before-all}, \texttt{--view-op-graph}).
\end{itemize}

\texttt{qoala-translate} registers a single translation, \texttt{--mlir-to-iqoala}, which prints the textual \texttt{.iqoala} form of an LIR module; it carries no cost-model flags of its own.

\subsubsection{Cost-model flags of \texttt{qoala-opt}}

\begin{center}
\renewcommand{\arraystretch}{1.3}
\setlength{\tabcolsep}{6pt}
\begin{longtable}{p{5.2cm} l r p{6.2cm}}
\hline
\textbf{Flag} & \textbf{Type} & \textbf{Default} & \textbf{Description} \\
\hline
\endfirsthead

\hline
\textbf{Flag} & \textbf{Type} & \textbf{Default} & \textbf{Description} \\
\hline
\endhead

\hline
\multicolumn{4}{r}{\textit{continued on next page}}\\
\hline
\endfoot

\hline
\endlastfoot

\texttt{--qoala-opt-single-gate-duration} & \texttt{uint32} & 10  & Time taken by a single-qubit gate. \\
\hline
\texttt{--qoala-opt-single-gate-error}    & \texttt{float}  & 0.01 & Error rate of a single-qubit gate. \\
\hline
\texttt{--qoala-opt-two-gate-duration}    & \texttt{uint32} & 50  & Time taken by a two-qubit gate. \\
\hline
\texttt{--qoala-opt-dual-gate-error}      & \texttt{float}  & 0.05 & Error rate of a two-qubit gate. \\
\hline
\texttt{--qoala-opt-latency}              & \texttt{uint32} & 100 & Generic latency parameter (the registration provides no description string). \\
\hline
\texttt{--qoala-opt-link-duration}        & \texttt{uint64} & 1000 & Time taken to generate an entangled pair (\texttt{eprs}). \\
\hline
\texttt{--qoala-opt-host-instr-time}      & \texttt{uint32} & 1   & Time taken by a classical operation on the host (CPS). \\
\hline
\texttt{--qoala-opt-host-peer-latency}    & \texttt{uint32} & 1   & Latency of receiving a classical-communication message. \\
\hline
\texttt{--qoala-opt-qnos-instr-time}      & \texttt{uint32} & 1   & Time taken by a classical instruction on the QPS. \\
\hline
\texttt{--qoala-opt-qubit-lifetime}       & \texttt{uint64} & 500 & Maximum allowed lifetime of a qubit. The same value is reused as the dephasing time \(T_2\) in the fidelity-estimate analysis (the name predates that use). \\
\hline
\texttt{--qoala-opt-group-ent-reqs}       & \texttt{bool}   & \texttt{false} & Group entanglement requests targeting the same remote into a single request routine. \\
\hline
\texttt{--qoala-opt-program-horizon}      & \texttt{uint32} & 0   & Program horizon: the maximum allowed end-to-end execution time. The default value \(0\) is a sentinel meaning ``derive automatically from the program''; the deadline-estimation MILP then uses \(H = 2 \sum_{o \in O} \mathrm{dur}(o)\) (\autoref{eq:deadline-H}). A user-supplied positive value below \(\sum_{o} \mathrm{dur}(o)\) is rejected with a warning and the default is used instead. \\
\hline
\texttt{--qoala-opt-unoptimize}           & \texttt{bool}   & \texttt{false} & Hidden flag (\texttt{ReallyHidden}). Run anti-optimization passes used in worst-vs-best-case comparison studies. \\
\hline

\caption{Cost-model flags exposed by \texttt{qoala-opt}. They feed the analysis-print passes and the MILP-driven block reorderer; they do not affect lowering correctness.}
\label{tab:qoala-opt-flags}
\end{longtable}
\end{center}

\subsubsection{Compiler passes registered by \texttt{qoala-opt}}

In addition to all standard MLIR passes (\texttt{--canonicalize}, \texttt{--cse}, \texttt{--sccp}, \texttt{--inline}, \dots) registered via \texttt{mlir::registerAllPasses()}, \texttt{qoala-opt} registers every pass declared in the dialect \texttt{Passes.td} files and the conversion \texttt{.td} files. \autoref{tab:qoala-opt-passes} lists them grouped by IR target.

\begin{center}
\renewcommand{\arraystretch}{1.3}
\setlength{\tabcolsep}{6pt}
\begin{longtable}{p{5.2cm} p{4.6cm} p{5.6cm}}
\hline
\textbf{Pass mnemonic} & \textbf{Options (default)} & \textbf{Effect} \\
\hline
\endfirsthead

\hline
\textbf{Pass mnemonic} & \textbf{Options (default)} & \textbf{Effect} \\
\hline
\endhead

\hline
\multicolumn{3}{r}{\textit{continued on next page}}\\
\hline
\endfoot

\hline
\endlastfoot

\multicolumn{3}{l}{\textbf{HIR passes (operate on \texttt{qnet})}}\\
\hline

\texttt{qnet-check-linear}
& ---
& Verifier: each \texttt{!qnet.qubit} value is used at most once (linear-types invariant). \\
\hline

\texttt{qnet-dead-code-}\linebreak[1]\texttt{elimination}
& \texttt{with-classical-}\linebreak[1]\texttt{awareness=bool} (\texttt{false})
& QDCE on \texttt{qnet.func}; with classical awareness, only measurements whose classical result is observably consumed are treated as liveness roots. \\
\hline

\texttt{qnet-peephole-}\linebreak[1]\texttt{optimizations}
& \texttt{hermitian-cancel=bool} (\texttt{true}) \newline
  \texttt{rotation-folding=bool} (\texttt{true}) \newline
  \texttt{pauli-to-rotations=bool} (\texttt{false}) \newline
  \texttt{two-pi-epsilon=double} (\texttt{0.0}) \newline
  \texttt{normalize-angles=bool} (\texttt{true})
& Hermitian self-inverse cancellation, rotation merging, optional Pauli$\to$rotation conversion, full-turn elimination, angle normalization. \\
\hline

\texttt{qnet-show-}\linebreak[1]\texttt{analysis-gate-count}
& ---
& Print the gate-count analysis at HIR level. Does not transform the IR. \\
\hline

\multicolumn{3}{l}{\textbf{HIR$\rightarrow$MIR conversion}}\\
\hline

\texttt{lower-qoala-hir-to-mir}
& ---
& Full \texttt{qnet}$\to$\texttt{qmem} lowering. Mandatory before MIR-level passes. \\
\hline

\multicolumn{3}{l}{\textbf{MIR helper passes (operate on \texttt{qmem})}}\\
\hline

\texttt{lower-float-rotations}
& ---
& Rewrite f32-angle \texttt{qmem.rot\_*} ops to integer-angle \texttt{qmem.rot\_*\_int} (mandatory; NetQASM does not accept f32). \\
\hline

\texttt{unfold-comm-ops}
& ---
& Decompose multi-value classical-comm ops (\texttt{qmem.send\_ints}, \texttt{recv\_ints}, \texttt{send\_floats}, \texttt{recv\_floats}) into sequences of single-value variants. \\
\hline

\texttt{functionize}
& \texttt{use-simple-}\linebreak[1]\texttt{functionize=bool} (\texttt{false}) \newline
  \texttt{max-ops-per-}\linebreak[1]\texttt{group=uint32} (\texttt{0})
& Extract groups of contiguous quantum ops from \texttt{qmem.func} into NetQASM routines and replace each group with a \texttt{qoalahost.call}. \texttt{max-ops-per-group=0} is a sentinel meaning ``no cap'', producing the largest legal groups (the ``selfish'' compilation strategy of \cite{oslovich2025compilation}); a positive integer enforces that bound (the ``cooperative'' strategy). The exception noted in \autoref{subsubsec:impl-functionization} (an allocation and its initialization are never split) holds regardless of this setting. \\
\hline

\texttt{simple-functionize}
& ---
& Per-op functionize variant (one routine per quantum op). \textbf{PoC; not for production use.} \\
\hline

\texttt{fold-constants}
& ---
& Generic constant folding inside nested operations of the module. \\
\hline

\texttt{insert-convert-}\linebreak[1]\texttt{float-angle}
& ---
& Insert the \texttt{netqasm.local\_routine private @\_\_qoala\_convert\_float\_angle(f32) -> (i32, i32)} declaration to support runtime angle discretization. Run unconditionally. \\
\hline

\multicolumn{3}{l}{\textbf{MIR$\rightarrow$LIR conversion}}\\
\hline

\texttt{lower-qoala-mir-to-lir}
& \texttt{use-simple-}\linebreak[1]\texttt{functionize=bool} (\texttt{false}) \newline
  \texttt{use-sccp=bool} (\texttt{false}) \newline
  \texttt{max-ops-per-}\linebreak[1]\texttt{group=uint32} (\texttt{0}) \newline
  \texttt{disable-unfold-}\linebreak[1]\texttt{comm-ops=bool} (\texttt{false}) \newline
  \texttt{use-online-}\linebreak[1]\texttt{scheduler=bool} (\texttt{false})
& Wrapper that runs the full MIR$\rightarrow$LIR pipeline as a single pass (the intermediate IR is invalid between sub-stages, so they cannot be invoked individually from the command line). The sub-passes, in order, are listed below. \\
& & \raggedright\hangindent=1.2em\hangafter=1\makebox[1.2em][l]{1.}\texttt{convert-scf-to-cf} — upstream MLIR pass that lowers structured control flow (\texttt{scf.if}, \texttt{scf.yield}) to the unstructured basic-block form (\texttt{cf.br}, \texttt{cf.cond\_br}) that QoalaLIR uses. \tabularnewline
& & \raggedright\hangindent=1.2em\hangafter=1\makebox[1.2em][l]{2.}\texttt{insert-convert-float-angle} — adds, when not already present, the declaration \texttt{netqasm.local\_routine private @\_\_qoala\_convert\_float\_angle(f32) -> (i32, i32)}; this runtime helper is the target of dynamic-angle rotations emitted by step~5 (\autoref{subsubsec:angle-discretization}). \tabularnewline
& & \raggedright\hangindent=1.2em\hangafter=1\makebox[1.2em][l]{3.}\textit{(optional, when \texttt{use-sccp=true})} \texttt{sccp} — upstream Sparse Conditional Constant Propagation; folds constants across the branches that step~1 has just introduced. \tabularnewline
& & \raggedright\hangindent=1.2em\hangafter=1\makebox[1.2em][l]{4.}\texttt{fold-constants} (function-level) — generic constant folding inside each \texttt{qmem.func}. \tabularnewline
& & \raggedright\hangindent=1.2em\hangafter=1\makebox[1.2em][l]{5.}\texttt{lower-float-rotations} — rewrites every \texttt{qmem.rot\_*} with an \texttt{f32} angle into its integer-encoded counterpart \texttt{qmem.rot\_*\_int} (NetQASM does not accept \texttt{f32}). When the angle is a compile-time constant the discretization is performed at compile time; otherwise the pass emits a call to the helper declared in step~2 (see \autoref{subsubsec:angle-discretization}). \tabularnewline
& & \raggedright\hangindent=1.2em\hangafter=1\makebox[1.2em][l]{6.}\texttt{fold-constants} (module-level) — second constant-folding pass, run after step~5 to clean up the constants that have just become orphan. \tabularnewline
& & \raggedright\hangindent=1.2em\hangafter=1\makebox[1.2em][l]{7.}\textit{(unless \texttt{disable-unfold-comm-ops=true})} \texttt{unfold-comm-ops} — decomposes tensor-form classical-communication ops (\texttt{qmem.send\_ints}, \texttt{recv\_ints}, \texttt{send\_floats}, \texttt{recv\_floats}) into sequences of single-value variants, so step~8 can isolate each send or receive into its own block without special-casing the variadic forms. \tabularnewline
& & \raggedright\hangindent=1.2em\hangafter=1\makebox[1.2em][l]{8.}\texttt{functionize} (forwarding \texttt{use-simple-functionize} and \texttt{max-ops-per-group}) — extracts contiguous groups of quantum-memory operations from the monolithic \texttt{qmem.func} into separate routines, replaces each group by a single \texttt{qoalahost.call}, and partitions the host program into \texttt{qoalahost} blocks (\autoref{subsubsec:impl-functionization}). \tabularnewline
& & \raggedright\hangindent=1.2em\hangafter=1\makebox[1.2em][l]{9.}\texttt{lower-qmem-to-lower-dialects} (forwarding \texttt{use-online-scheduler}) — final structural lowering from QMem to QoalaHost / NetQASM / QRemote (\autoref{subsubsec:impl-dialect-mapping}); also runs the precedence-tracking analysis that materializes \texttt{qoalahost.blk\_meta} (\autoref{subsubsec:precedences}). \texttt{use-online-scheduler=true} enables the floater-to-branch propagation step described there; the default lets the static scheduler pipeline EPR generation with Pauli corrections. \tabularnewline
\hline

\texttt{lower-qmem-to-}\linebreak[1]\texttt{lower-dialects}
& \texttt{use-online-}\linebreak[1]\texttt{scheduler=bool} (\texttt{false})
& Lower \texttt{qmem} ops to \texttt{qoalahost} / \texttt{netqasm} / \texttt{qremote}. Bundled because the IR is invalid between intermediate rewrites. \\
\hline

\multicolumn{3}{l}{\textbf{LIR passes (operate on \texttt{qoalahost})}}\\
\hline

\texttt{qoalahost-}\linebreak[1]\texttt{add-block-precedences}
& \texttt{use-online-}\linebreak[1]\texttt{scheduler=bool} (\texttt{false})
& Materialize predecessor / dependency edges in \texttt{qoalahost.blk\_meta}. Mandatory before \texttt{qoala-translate}; the runtime expects \texttt{blk\_meta} to be populated. \\
\hline

\texttt{qoalahost-reorder-blocks}
& \texttt{with-deadlines=bool} (\texttt{false})
& MILP-driven block reordering minimizing total qubit lifetime, subject to all precedence and Qoala block-type constraints. With \texttt{with-deadlines=true}, also computes per-block deadlines and writes them to \texttt{blk\_meta.deadlines}. Optional. \\
\hline

\texttt{qoalahost-show-}\linebreak[1]\texttt{analysis-qmem-eff}
& ---
& Print the quantum-memory-efficiency analysis. Does not transform IR. \\
\hline

\texttt{qoalahost-show-}\linebreak[1]\texttt{analysis-qubit-life}
& ---
& Print the qubit-lifetime analysis. \\
\hline

\texttt{qoalahost-show-}\linebreak[1]\texttt{analysis-gate-count}
& ---
& Print the gate-count analysis at LIR level. \\
\hline

\texttt{qoalahost-show-}\linebreak[1]\texttt{analysis-esp}
& ---
& Print the estimated success probability (ESP) analysis. \\
\hline

\caption{Pass surface registered by \texttt{qoala-opt}, in the order in which a typical pipeline applies them. Pass names match the \texttt{mnemonic} fields of the corresponding \texttt{Pass<...>} entries in the \texttt{Passes.td} / conversion \texttt{.td} files. Pass options are passed embedded in the pass argument: e.g.\ \texttt{--lower-qoala-mir-to-lir=use-online-scheduler=true,max-ops-per-group=4}.}
\label{tab:qoala-opt-passes}
\end{longtable}
\end{center}

\section{Angle discretization algorithm}
\label{apx:angle-discretization}

\begin{algorithm}
\DontPrintSemicolon
\KwIn{Angle $a$ (in radians)}
\KwOut{Integers $(n,e)$ such that $a \approx n\pi/2^e$}

\If(\tcp*[f]{rotations are $2\pi$-periodic}){$a < 0$}{
  $(n', e) \gets$ this algorithm applied to $-a$\;
  \Return $(k\,2^{e+1} - n',\ e)$ for the smallest integer $k \ge 0$ that makes $k\,2^{e+1} - n' \ge 0$\;
}

$n \gets \lceil a / 3 \rceil$\;
$bestN \gets n$\;
$bestE \gets 0$\;

\If{$a = \dfrac{n\pi}{2^0}$}{
  \Return $(0,0)$\;
}

\While{$a \le \dfrac{n\pi}{2^0}$}{
  $n \gets n - 1$\;
}
$n \gets n + 1$\;
$bestN \gets n$\;
$bestE \gets 0$\;

$highestE \gets 0$\;
$currentAngle \gets \dfrac{bestN\pi}{2^{bestE}}$\;
$bestApproxAngle \gets currentAngle$\;
$bestThreshold \gets |a - currentAngle|$\;

\For{$n$ up to MAX\_SEARCH\_ITERATIONS}{
  $lastCurrentAngle \gets currentAngle$\;

  \For{$e \gets highestE$ \KwTo $31$}{
    $lastCurrentAngle \gets currentAngle$\;
    $currentAngle \gets \dfrac{n\pi}{2^e}$\;
    \If{$currentAngle \le a$}{
      $highestE \gets e - 1$\;
      \textbf{break}\;
    }
  }

  $thresholdDown \gets |a - lastCurrentAngle|$\;
  $thresholdUp \gets |a - currentAngle|$\;

  \If{$thresholdDown < bestThreshold$}{
    $bestN \gets n$, $bestE \gets e-1$\;
    $bestApproxAngle \gets lastCurrentAngle$\;
    $bestThreshold \gets thresholdDown$\;
  }
  \If{$thresholdUp < bestThreshold$}{
    $bestN \gets n$, $bestE \gets e$\;
    $bestApproxAngle \gets currentAngle$\;
    $bestThreshold \gets thresholdUp$\;
  }

  \If{$bestApproxAngle = a$ \textbf{or} $bestThreshold \le \text{ALMOST\_PERFECT\_THRESHOLD}$}{
    \textbf{break}\;
  }
}

\Return $(bestN, bestE)$\;

\caption{Discrete search algorithm for angle discretization.}
\label{alg:transform-double}
\end{algorithm}

\section{Compiler-Exposed Execution Constraints and Runtime Behavior}

This appendix discusses execution constraints that are not fully captured by linear program order or by classical dataflow alone, but which critically affect the runtime behavior of Qoala programs. In particular, we focus on two closely related aspects: explicit block-level precedence tracking during lowering, and the allocation of virtual qubit identifiers (VirtIDs). Both points are illustrated using Alice's side of the ping-pong protocol, where Alice teleports a quantum state to Bob and Bob teleports it back. The block structure of Alice's program, together with the two VirtID-allocation strategies discussed below, is shown in \autoref{fig:pingpong-overview}.

\begin{figure*}[h!]
    \centering

    \begin{subfigure}[t]{0.95\linewidth}
        \centering
        \begin{tikzpicture}[
            >=Latex,
            font=\small,
            block/.style={draw, rounded corners, minimum width=5.6cm, minimum height=0.65cm, align=center},
            cl/.style={block, fill=gray!15},
            qc/.style={block, fill=blue!12},
            ql/.style={block, fill=green!15},
            cc/.style={block, fill=orange!15},
            prec/.style={->, thick},
            deadlock/.style={->, dashed, thick, red!70!black},
            node distance=2mm
        ]
            \node[cl]              (b0) {\textbf{\^{}b0} (CL): allocate $q$, declare \texttt{Bob}};
            \node[qc, below=of b0] (b1) {\textbf{\^{}b1} (QC): \texttt{EPR\_1} $\rightarrow V_1$};
            \node[ql, below=of b1] (b2) {\textbf{\^{}b2} (QL): BSM($q$, $V_1$) $\rightarrow m_x, m_z$};
            \node[cl, below=of b2] (b3) {\textbf{\^{}b3} (CL): \texttt{send\_cmsg}($m_x, m_z$) to \texttt{Bob}};
            \node[qc, below=of b3] (b4) {\textbf{\^{}b4} (QC): \texttt{EPR\_2} $\rightarrow V_2$};
            \node[cc, below=of b4] (b5) {\textbf{\^{}b5} (CC): \texttt{recv\_cmsg} from \texttt{Bob}};
            \node[ql, below=of b5] (b6) {\textbf{\^{}b6} (QL): apply corrections to $V_2$, measure};

            \draw[prec] (b0.south) -- (b1.north);
            \draw[prec] (b1.south) -- (b2.north);
            \draw[prec] (b2.south) -- (b3.north);
            \draw[prec] (b3.south) -- (b4.north);
            \draw[prec] (b4.south) -- (b5.north);
            \draw[prec] (b5.south) -- (b6.north);

            % Implicit ack-wait edge that creates the deadlock under strict
            % linear-order execution.
            \draw[deadlock]
                (b1.east) .. controls +(3,0) and +(3,0) ..
                node[midway, right=4pt, font=\scriptsize, align=left]
                    {ack of \texttt{EPR\_1} on the QPS\\depends on Bob having received\\the corrections sent in \textbf{\^{}b3}}
                (b3.east);
        \end{tikzpicture}
        \caption{Block-level precedence DAG of Alice's program. Solid arrows are explicit dependencies emitted by the compiler in \texttt{qoalahost.blk\_meta} and respected by the runtime. The dashed arrow is an implicit ack-wait dependency induced by Bob's behavior: under a strict linear-order execution model, the post-task of \texttt{\^{}b1} cannot complete until Bob acknowledges the EPR pair, but that acknowledgement requires Bob to have received the corrections sent in \texttt{\^{}b3}, which under strict linear order cannot run until \texttt{\^{}b1} has finished. Explicit precedences resolve the deadlock by letting \texttt{\^{}b3} start before \texttt{\^{}b1}'s post-task completes.}
        \label{subfig:pingpong-deps}
    \end{subfigure}

    \medskip

    \begin{subfigure}[t]{0.48\linewidth}
        \centering
        \begin{tikzpicture}[
            >=Latex,
            font=\small,
            block/.style={draw, rounded corners, minimum width=3.4cm, minimum height=0.5cm, align=center, font=\scriptsize},
            qc/.style={block, fill=blue!12},
            ql/.style={block, fill=green!15},
            node distance=1.5mm
        ]
            % Runtime execution order under fresh VirtIDs:
            % EPR_2 is hoisted ahead of BSM because V_1 != V_2 and the QPS
            % is otherwise idle while waiting for entanglement.
            \node[qc]              (b1) {\textbf{\^{}b1}: \texttt{EPR\_1} $\rightarrow V_1$};
            \node[qc, below=of b1] (b4) {\textbf{\^{}b4}: \texttt{EPR\_2} $\rightarrow V_2$};
            \node[ql, below=of b4] (b2) {\textbf{\^{}b2}: BSM($q$, $V_1$)};
            \node[ql, below=of b2] (b6) {\textbf{\^{}b6}: correct $V_2$, measure};

            % Lifetime bars
            \draw[blue!50!black, line width=2.6pt, line cap=round]
                ($(b1.east)+(0.45,0)$) -- ($(b2.east)+(0.45,0)$);
            \node[blue!50!black, font=\scriptsize, right]
                at ($(b1.east)+(0.55,0)$) {$V_1$};
            \draw[orange!70!black, line width=2.6pt, line cap=round]
                ($(b4.east)+(1.6,0)$) -- ($(b6.east)+(1.6,0)$);
            \node[orange!70!black, font=\scriptsize, right]
                at ($(b4.east)+(1.7,0)$) {$V_2$};
        \end{tikzpicture}
        \caption{Fresh VirtIDs: $V_1 \ne V_2$. With no resource conflict, the runtime schedules \texttt{\^{}b4} (\texttt{EPR\_2}) before \texttt{\^{}b2} (BSM); $V_1$ therefore has to remain coherent through the entire \texttt{EPR\_2} attempt.}
        \label{subfig:pingpong-fresh}
    \end{subfigure}\hfill
    \begin{subfigure}[t]{0.48\linewidth}
        \centering
        \begin{tikzpicture}[
            >=Latex,
            font=\small,
            block/.style={draw, rounded corners, minimum width=3.4cm, minimum height=0.5cm, align=center, font=\scriptsize},
            qc/.style={block, fill=blue!12},
            ql/.style={block, fill=green!15},
            node distance=1.5mm
        ]
            % Reused VirtIDs: V_2 aliases V_1, so EPR_2 cannot start
            % until BSM has freed V_1.
            \node[qc]              (b1) {\textbf{\^{}b1}: \texttt{EPR\_1} $\rightarrow V_1$};
            \node[ql, below=of b1] (b2) {\textbf{\^{}b2}: BSM($q$, $V_1$) — frees $V_1$};
            \node[qc, below=of b2] (b4) {\textbf{\^{}b4}: \texttt{EPR\_2} $\rightarrow V_1$ (reused)};
            \node[ql, below=of b4] (b6) {\textbf{\^{}b6}: correct $V_1$, measure};

            \draw[blue!50!black, line width=2.6pt, line cap=round]
                ($(b1.east)+(0.45,0)$) -- ($(b2.east)+(0.45,0)$);
            \node[blue!50!black, font=\scriptsize, right]
                at ($(b1.east)+(0.55,0)$) {$V_1$};
            \draw[blue!50!black, line width=2.6pt, line cap=round]
                ($(b4.east)+(0.45,0)$) -- ($(b6.east)+(0.45,0)$);
            \node[blue!50!black, font=\scriptsize, right]
                at ($(b4.east)+(0.55,0)$) {$V_1$};
        \end{tikzpicture}
        \caption{Reused VirtIDs: $V_2$ aliases $V_1$. The runtime cannot start \texttt{\^{}b4} until \texttt{\^{}b2} has freed $V_1$; the first entangled pair therefore has a much shorter coherent lifetime.}
        \label{subfig:pingpong-reuse}
    \end{subfigure}

    \caption{Alice's program in the ping-pong protocol. \textbf{(\subref{subfig:pingpong-deps})} Block-level precedence DAG used to motivate explicit dependency tracking by the compiler; the dashed red edge is the ack-wait that creates a deadlock under a naive strict-linear-order execution model. \textbf{(\subref{subfig:pingpong-fresh})} and \textbf{(\subref{subfig:pingpong-reuse})} Two backend VirtID-allocation strategies and their effect on the runtime execution order and on qubit lifetime; colored bars on the right of each panel show the time during which the corresponding qubit has to remain coherent.}
    \label{fig:pingpong-overview}
\end{figure*}

Both mechanisms influence how the runtime schedules classical and quantum tasks, how long qubits remain alive, and whether execution can proceed without deadlock. Although these constraints could, in principle, be inferred at runtime, doing so would require reconstructing information that is readily available during compilation. We therefore argue that they must be made explicit by the compiler and encoded directly in the generated \texttt{.iqoala} program.

\subsection{Why explicit precedence tracking is required}
\label{apx:non-linear}

This appendix motivates the explicit tracking of block-level precedences during the lowering from QoalaMIR to QoalaLIR. In particular, we show, by constructing a deadlock in Alice's side of the ping-pong protocol (\autoref{subfig:pingpong-deps}), that relying on linear program order or on runtime inference alone is insufficient to guarantee executable programs, and can lead to deadlocks even when the source program is semantically correct.

\subsection{Implicit ordering is insufficient}

After lowering to QoalaLIR, a program consists of a sequence of QoalaHost blocks, each of which may:
(i) execute purely classical code,
(ii) perform classical communication, or
(iii) invoke a NetQASM routine that performs quantum operations, or
(iv) perform entanglement-generation requests.
While the MLIR representation preserves a lexical order of blocks, this order alone does not fully characterize which blocks must precede others for correct execution.

In particular, quantum operations are encapsulated inside NetQASM routines and act on implicit quantum state rather than on SSA values visible in the host program. As a result, standard SSA def-use dependencies capture only classical dataflow and do not reflect constraints induced by quantum memory usage, communication protocols, or the semantics of request routines.

\subsection{Deadlock caused by missing precedence information}

The consequences of missing precedence information are illustrated by the ping-pong protocol introduced above. The block-level dependency graph of Alice's side is shown in \autoref{subfig:pingpong-deps}.

Although several blocks are independent at the protocol level (e.g., local qubit preparation and the first entanglement request), their relative ordering matters once the execution model of the runtime is taken into account. In the current execution model, each quantum block is internally expanded into a sequence of tasks consisting of:
(i) a classical pre-task,
(ii) a quantum task, and
(iii) a classical post-task.

If the runtime constructs a linear task graph without explicit block-level precedences, it may implicitly enforce that all tasks of a block must complete before any task of the next block begins. In the Pingpong example, this can lead to the following situation:
the classical post-task of an entanglement request block waits for an acknowledgment from the remote node, but that acknowledgment itself depends on classical messages (measurement outcomes) that are sent in a later block. Since the later block cannot start until the post-task completes, the system enters a deadlock.

Importantly, this deadlock does not arise from an error in the protocol logic, but from insufficient information about which blocks are truly dependent and which are merely ordered lexically.

\subsection{Why the compiler must expose precedences}

In principle, a runtime could attempt to infer a correct dependency graph by analyzing the executable program. However, doing so requires reconstructing information that is already available during compilation, such as: explicit control-flow structure, classical data dependencies, ordering constraints between communication operations, and memory side effects of quantum routines.

Encoding this information explicitly during compilation shifts complexity away from the runtime, which is expected to be lightweight and latency-sensitive. The compiler, by contrast, can afford expensive analyses and can emit a fully annotated executable, see \nameref{dc:offline}.

For this reason, the Qoala compiler performs explicit precedence tracking during the MIR$\rightarrow$LIR lowering phase and materializes the resulting block-level dependency graph in \texttt{qoalahost.blk\_meta} operations. This makes the \texttt{.iqoala} program a complete and authoritative description of the permitted execution order, enabling the runtime to schedule tasks without inferring dependencies or risking deadlock.

\subsection{Impact of Virtual Qubit Identifier Allocation}
\label{apx:virtids}

Virtual qubit identifiers (VirtIDs) are a symbolic abstraction used by Qoala programs to name logical qubits independently of the underlying physical quantum memory. Although VirtIDs do not correspond directly to physical qubits, their allocation has a significant impact on execution order, qubit lifetimes, and ultimately on the success probability of quantum internet applications. This appendix illustrates how different VirtID allocation strategies can lead to markedly different runtime behavior, even when the high-level program logic remains unchanged.

We illustrate this effect on the same ping-pong example introduced earlier in this appendix; the two strategies are depicted side-by-side in \autoref{subfig:pingpong-fresh} and \autoref{subfig:pingpong-reuse}. In each panel, the blocks are drawn in the order in which the runtime executes them, time progresses from top to bottom, and the colored bars indicate the time during which the corresponding qubit must remain coherent.

\paragraph{Allocating fresh VirtIDs.}
In the first scenario (\autoref{subfig:pingpong-fresh}), each qubit allocation is assigned a fresh VirtID. After the first entanglement-generation request (EPR~1) completes, the second request (EPR~2) no longer depends on the first and therefore becomes immediately executable. Because EPR~2 uses a new VirtID, it does not conflict with any existing live qubits and can be scheduled on the QPS before the Bell-state measurement (BSM) associated with the first pair.

As a result, the qubits created by EPR~1 must remain alive throughout the execution of EPR 2. Since entanglement generation is slow and probabilistic, this significantly extends the lifetime of the first pair of qubits, leading to increased decoherence and a substantial reduction in overall success probability.

\paragraph{Reusing VirtIDs.}
In the second scenario (\autoref{subfig:pingpong-reuse}), the backend reuses a VirtID for EPR 2 that becomes available only after the BSM completes. Because the VirtID is not freed until the measurement finishes, EPR 2 cannot be scheduled before the BSM. This enforces an execution order in which the first entangled pair is measured before the second entanglement-generation request begins.

This VirtID reuse strategy shortens qubit lifetimes and prevents unnecessary overlap between independent entanglement-generation operations. As a consequence, the program achieves substantially better physical performance by reducing exposure to decoherence during long network operations.

\paragraph{Relation to block ordering.}
These examples demonstrate that the effect of block ordering optimizations is tightly coupled to VirtID allocation. Even if block reordering determines that one operation should occur before another, assigning distinct VirtIDs may still allow the runtime to execute them out of the intended order. Conversely, reusing VirtIDs can be used to enforce ordering constraints indirectly by creating resource conflicts that delay execution.

In principle, VirtID allocation could be informed by the optimized schedule produced by the MILP-based block-reordering pass. For example, if the schedule indicates that a measurement must complete before a subsequent allocation begins, reusing the corresponding VirtID ensures that this ordering is respected at runtime. In the current implementation, VirtID allocation follows a linear reuse strategy as described in \nameref{subsec:backend-virtid}.

\section{About Quantum Dead Code Elimination}
\label{appx:qdce}

\subsection{Formal Definition of Quantum Dead Code Elimination}
\label{appx:qdce-formal}

This appendix provides a formal, mathematical characterization of the Quantum Dead Code Analysis (QDCE) analysis introduced in \nameref{subsubsec:qdce}. While the body of the paper focuses on intuition and illustrative examples, the definitions below precisely specify the notions of quantum liveness and quantum dead code elimination used by our compiler.

\newcommand{\defop}{\mathrm{def}}
\newcommand{\Opnd}{\mathrm{Opnd}}
\newcommand{\Res}{\mathrm{Res}}
\newcommand{\meas}{\mathrm{meas}}

\paragraph{Quantum liveness.}
Let a QoalaHIR function contain a finite set of SSA values $V$, partitioned into quantum values $V_q$ and classical values $V_c$. Each SSA value $v \in V$ is defined by a unique operation $\defop(v)$. For an operation $o$, let $\Opnd(o) \subseteq V$ denote its operands and $\Res(o) \subseteq V$ its results.

Let $\mathcal{O} \subseteq V_c$ be the set of classically observable values, i.e., classical SSA values whose value is consumed by the classical program (e.g., used in control flow, stored, or communicated to another node). For a measurement operation producing a classical value $m$ from a quantum value $q$, we write $\meas(q) = m$.

We define the set of quantum roots as
\begin{equation}
R \;=\; \{\, q \in V_q \mid \meas(q) \in \mathcal{O} \,\}.
\end{equation}

The set of live quantum values $L \subseteq V_q$ is defined as the least set satisfying the following closure rules:
\begin{enumerate}
  \item \textbf{Roots:}
  \begin{equation}
    R \subseteq L.
  \end{equation}

  \item \textbf{Backward def--use closure:}
  for any $v \in L$ and any quantum operand
  $q \in \Opnd(\defop(v)) \cap V_q$,
  \begin{equation}
    q \in L.
  \end{equation}

  \item \textbf{Multi-result closure:}
  for any $v \in L$ with defining operation $o = \defop(v)$,
  \begin{equation}
    \Res(o) \cap V_q \;\subseteq\; L.
  \end{equation}
\end{enumerate}

Equivalently, $L$ is the least fixed point of the monotone function $F : \mathcal{P}(V_q) \to \mathcal{P}(V_q)$ defined by
\begin{equation}
\begin{aligned}
F(S) =\;& R
\\ &\cup
\{\, q \in V_q \mid \exists v \in S.\ q \in \Opnd(\defop(v)) \,\}
\\ &\cup
\{\, r \in V_q \mid \exists v \in S.\ r \in \Res(\defop(v)) \,\}.
\end{aligned}
\end{equation}

\paragraph{Quantum dead code elimination.}
A quantum operation $o$ is considered dead if it is not required by the protocol specification and none of its quantum results are live, i.e.,
\begin{equation}
(\Res(o) \cap V_q) \cap L = \varnothing.
\end{equation}
Such operations, along with any now-unused classical operands (e.g., rotation angles), may be safely eliminated without affecting any classically observable behavior of the program.

\subsection{Worked examples}
\label{appx:qdce-examples}

We illustrate the three policy cases listed in \nameref{subsubsec:qdce} on small worked examples.

Locally initialized qubits that are never measured and never affect a measured qubit can be removed entirely, including their initialization and subsequent gates, see \autoref{fig:hir-dce-local}.

\begin{figure}
    \centering
    \begin{subfigure}[t]{0.485\linewidth}
        \begin{hircode}
module {
  qnet.func @local_unmeasured_qubit() {
    %q1 = qnet.new_qubit : !qnet.qubit

    %pi = arith.constant 3.141592 : f32

    %q2 = qnet.rot_x %q1, %pi : !qnet.qubit
    %q3 = qnet.hadamard %q2   : !qnet.qubit

    qnet.return
  }
}
        \end{hircode}
        \caption{Original QoalaHIR: a locally initialized qubit undergoes single-qubit gates but is never measured and its state never affects any observable.}
        \label{subfig:hir-dce-local-before}
    \end{subfigure}\hfill
    \begin{subfigure}[t]{0.485\linewidth}
        \begin{hircode}
module {
  qnet.func @local_unmeasured_qubit() {
    qnet.return
  }
}
        \end{hircode}
        \caption{After QDCE: the local qubit allocation, gates, and constant are all removed since they cannot influence any measurement or classical behavior.}
        \label{subfig:hir-dce-local-after}
    \end{subfigure}

    \caption{Quantum dead code elimination on a completely unused local qubit.}
    \label{fig:hir-dce-local}
\end{figure}

For entangled pairs created via \texttt{qnet.eprs}, the entanglement-generation operation is preserved (it is part of the protocol specification across nodes; see \nameref{dc:correctness}), but purely local gates on the entangled qubit are removed if the qubit is never measured or otherwise used, see \autoref{fig:hir-dce-epr}.

\begin{figure}
    \centering
    \begin{subfigure}[t]{0.485\linewidth}
        \begin{hircode}
module {
  qnet.remote @Bob
  qnet.func @epr_unmeasured() {
    %q1 = qnet.eprs {remote = @Bob} : !qnet.qubit

    %pi = arith.constant 3.141592 : f32

    %q2 = qnet.rot_x %q1, %pi : !qnet.qubit
    %q3 = qnet.hadamard %q2   : !qnet.qubit

    qnet.return
  }
}
        \end{hircode}
        \caption{Original QoalaHIR: an EPR pair is created with a remote node, and local gates are applied to the qubit, but the state is never measured or otherwise observed.}
        \label{subfig:hir-dce-epr-before}
    \end{subfigure}\hfill
    \begin{subfigure}[t]{0.485\linewidth}
        \begin{hircode}
module {
  qnet.remote @Bob
  qnet.func @epr_unmeasured() {
    %q1 = qnet.eprs {remote = @Bob} : !qnet.qubit
    qnet.return
  }
}
        \end{hircode}
        \caption{After QDCE: the entanglement-generation operation is preserved as part of the protocol specification, but the unused local gates and the constant are removed.}
        \label{subfig:hir-dce-epr-after}
    \end{subfigure}

    \caption{Quantum dead code elimination on an unmeasured entangled qubit.}
    \label{fig:hir-dce-epr}
\end{figure}

When a qubit is entangled with another qubit that is eventually measured, the pass preserves all operations that can influence the measured subsystem (for example, two-qubit gates that generate entanglement), while eliminating operations on unmeasured subsystems that occur after the last point at which they can affect any measurement outcome, see \autoref{fig:hir-dce-entangled}.

\begin{figure}
    \centering
    \begin{subfigure}[t]{0.485\linewidth}
        \begin{hircode}
module {
  qnet.func @example() {
    %q1 = qnet.new_qubit : !qnet.qubit
    %q2 = qnet.new_qubit : !qnet.qubit

    %q3, %q4 = qnet.cnot %q1, %q2
                 : !qnet.qubit, !qnet.qubit

    %pi = arith.constant 3.141592 : f32

    %q5 = qnet.rot_x %q4, %pi : !qnet.qubit

    %m  = qnet.measure %q3 : i1

    qnet.return %m : i1
  }
}
        \end{hircode}
        \caption{Original QoalaHIR: two qubits are initialized and acted upon by a two-qubit CNOT gate, which is conservatively treated as generating entanglement in our analysis. One of them (\texttt{\%q3}) is measured; the other (\texttt{\%q4}) receives an additional rotation but is never measured or used.}
        \label{subfig:hir-dce-entangled-before}
    \end{subfigure}\hfill
    \begin{subfigure}[t]{0.485\linewidth}
        \begin{hircode}
module {
  qnet.func @example() {
    %q1 = qnet.new_qubit : !qnet.qubit
    %q2 = qnet.new_qubit : !qnet.qubit

    %q3, %q4 = qnet.cnot %q1, %q2
                 : !qnet.qubit, !qnet.qubit

    %m  = qnet.measure %q3 : i1

    qnet.return %m : i1
  }
}
        \end{hircode}
        \caption{After QDCE: the initialization and CNOT remain, since they can influence the measured qubit \texttt{\%q3}. The rotation on the unmeasured partner \texttt{\%q4} and the unused constant are removed.}
        \label{subfig:hir-dce-entangled-after}
    \end{subfigure}

    \caption{Quantum dead code elimination on a locally entangled but partially unobserved two-qubit state.}
    \label{fig:hir-dce-entangled}
\end{figure}

\subsection{Quantum Dead Code Elimination Algorithm}
\label{apx:qdce-algorithm}

Algorithm~\ref{alg:qnet-dce} gives the pseudocode of the QDCE pass, including the optional classical-awareness refinement.

\begin{algorithm}[tbp]
\DontPrintSemicolon
\SetKwInOut{Input}{Input}
\SetKwInOut{Output}{Output}
\Input{\texttt{qnet.func} body $F$, flag \texttt{withClassicalAwareness}}
\Output{$F$ with dead quantum operations removed}
\BlankLine

\textbf{Candidate operations:}\;
\[
\begin{aligned}
Cand \gets \{&
\texttt{new\_qubit}, \texttt{x}, \texttt{y}, \texttt{z},\\
&\texttt{rot\_x}, \texttt{rot\_y}, \texttt{rot\_z},\\
&\texttt{hadamard}, \texttt{cnot}, \texttt{cz}, \texttt{crot\_x}
\}\;
\end{aligned}
\]
\textbf{Must-keep operations:}\;
$\{\texttt{eprs}, \texttt{eprs\_measure}\}$\;

$worklist \gets [\;]$\;
$live \gets \emptyset$\;

\BlankLine
\textbf{Initialize liveness roots:}\;
\ForEach{operation $op$ in $F$}{
  \If{$op$ is \texttt{qnet.measure}}{
    \If{\texttt{withClassicalAwareness} \textbf{and} outcome of $op$ is observably consumed}{
      push $op$ onto $worklist$\;
    }
    \ElseIf{\textbf{not} \texttt{withClassicalAwareness}}{
      push $op$ onto $worklist$\;
    }
  }
  \If{$op$ is in \texttt{Must-keep}}{
    $live \gets live \cup \{op\}$\;
  }
}

\BlankLine
\textbf{Backward liveness propagation:}\;
\While{$worklist$ not empty}{
  $op \gets pop(worklist)$\;
  \If{$op \notin live$}{
    $live \gets live \cup \{op\}$\;
    \ForEach{operand value $v$ of $op$}{
      \If{$v$ has defining operation $def(v)$}{
        push $def(v)$ onto $worklist$\;
      }
    }
  }
}

\BlankLine
\textbf{Collect and erase dead operations:}\;
\ForEach{operation $op$ in $F$ in reverse order}{
  \If{$op \notin live$ \textbf{and}
      ($op \in \textit{Cand}$ \textbf{or}
       (\texttt{withClassicalAwareness} \textbf{and} $op$ is \texttt{qnet.measure}))}{
    erase $op$\;
  }
}

\caption{QDCE implementation with optional classical-awareness refinement.}
\label{alg:qnet-dce}
\end{algorithm}
\section{About MILP models}

\subsection{Extracting MILP sets and parameters from QoalaHost IR}
\label{apx:milp-extraction}

Both MILP models in \autoref{subsec:reordering} and \autoref{subsec:deadline-model} operate on the same semantic objects: blocks, tasks, operations (with durations), precedence edges, and
qubit lifetimes. This section explains how the compiler constructs these sets and parameters from the QoalaHost/NetQASM MLIR module, and makes explicit which parts come from IR metadata (\texttt{qoalahost.blk\_meta}) versus which are derived by analysis (inlining, memory-effects tracking, alias resolution).

The extraction procedure is implemented by \texttt{buildMILPFromMLIR(ModuleOp\&)}. It performs three conceptual steps:
\begin{enumerate}
  \item Collect all NetQASM routines into a symbol map, used to resolve \texttt{qoalahost.call}targets.
  \item Traverse the \texttt{qoalahost.main\_func} and build the MILP block structure: create one MILP block per MLIR block (identified by \texttt{qoalahost.blk\_meta}), populate it with MILP operations (including inlined routine bodies when required), derive block types, and derive tasks.
  \item Recover the set of logical qubits and their allocation/measurement endpoints by walking inlined routines, reading memory-effect annotations, and resolving value aliases across calls.
\end{enumerate}

The rest of this section defines the resulting MILP objects and indicates precisely how each model input is obtained.

\subsubsection{Routines and symbol resolution}

The extraction starts by constructing a fast symbol table
\begin{equation}
  \mathrm{routineMap} : \mathrm{StringRef} \to \mathrm{Operation}^\ast,
  \label{eq:milp-routine-map}
\end{equation}
containing every \texttt{netqasm.local\_routine} and \texttt{netqasm.request\_routine} in the module.
This is implemented by \texttt{collectRoutineMap}, which walks the module and inserts entries keyed by
\texttt{getSymName()}.

A call site \texttt{qoalahost.call} resolves its callee using its symbol name (\texttt{callOp.getCallee()}) and a constant-time lookup in \texttt{routineMap}(\texttt{resolveCallee(callOp, routineMap)}). If resolution fails, the extraction aborts.

\subsubsection{Blocks: set \texorpdfstring{$B$}{B} and types}

Let $B$ be the set of MILP blocks. One MILP block is created for each MLIR block inside \texttt{qoalahost.main\_func} that contains exactly one \texttt{qoalahost.blk\_meta}. The block identifier is taken directly from the metadata:
\begin{equation}
  \mathrm{id}(b) = \texttt{blk\_meta.block\_id}.
  \label{eq:milp-block-id}
\end{equation}

Block typing uses the first non-\texttt{blk\_meta} operation of the MLIR block. If that operation implements \texttt{QuantumOpInterface}, the type is derived via \texttt{getBlockType(routineMap)}; otherwise it defaults to $\mathrm{CL}$:
\begin{equation}
  \mathrm{type}(b) \in \{\mathrm{CL},\mathrm{CC},\mathrm{QL},\mathrm{QC}\}.
  \label{eq:milp-block-type}
\end{equation}

Two classes of blocks are intentionally excluded from MILP modeling:
\begin{enumerate}
  \item Any block containing \texttt{qoalahost.return} is skipped (it should always be the last one).
  \item If entanglement requests are globally grouped (\texttt{qoalaOptGroupEntReqs=true}), any QC block that corresponds to the grouped request routine placement at the beginning of the program is skipped to prevent reordering of that prefix.
\end{enumerate}

\subsubsection{Operations: set \texorpdfstring{$O$}{O} and durations}

Each MILP block $b$ contains an ordered list of MILP operations. We denote the set of all MILP operations by $O$. Every MILP operation is associated with: (i) a stable identifier, (ii) a pointer to the original MLIR operation, and (iii) a fixed duration.

\paragraph{Operation identifiers.}
Within a block $b$ with identifier $\mathrm{id}(b)$, operations are numbered in program order, yielding:
\begin{equation}
  \mathrm{id}(o) = \mathrm{id}(b) \mathbin{\|} \texttt{"::"} \mathbin{\|} k,
  \label{eq:milp-op-id}
\end{equation}
for a counter $k \in \mathbb{N}$ incremented as operations are appended to the block. This includes both operations originating from the caller block and operations inlined from callees.

\paragraph{Durations.}
An MLIR operation is admitted into $O$ only if it implements \texttt{helpers::QuantumOpInterface}. The duration parameter is extracted as:
\begin{equation}
  \mathrm{dur}(o) = \texttt{durationOp.getDuration()}.
  \label{eq:milp-op-dur}
\end{equation}
If any inlined callee contains an operation without a known duration, extraction fails.

\subsubsection{Inlining \texttt{qoalahost.call} into QL/QC blocks}

For blocks of type $\mathrm{QL}$ or $\mathrm{QC}$, the MILP model must “see” the internal NetQASM routine operations to correctly account for qubit allocation/measurement and to attribute durations to the quantum middle task. The extraction therefore inlines the callee routine body into the MILP block.

Concretely, upon encountering \texttt{qoalahost.call} in a QL/QC block, the extractor:
\begin{enumerate}
  \item Resolves the callee routine using \autoref{eq:milp-routine-map}.
  \item Walks the callee body and appends a MILP operation for each duration-bearing operation.
  \item Stops inlining when it encounters \texttt{netqasm.return}.
\end{enumerate}

\paragraph{Synthetic post-task marker.}
Immediately after inlining \texttt{netqasm.return}, the extractor inserts a synthetic \texttt{qoalahost.nop} in the caller MLIR block and also appends it as a MILP operation. This marker makes the post-call transition explicit in the MILP representation, ensuring QL/QC blocks always decompose into three tasks (pre / quantum / post). Note that at the end of the apss, this operation is removed as it would leave the IR in an illegal state.

Inlining fails if the callee does not end in \texttt{netqasm.return} (checked explicitly).

\subsubsection{Tasks: set \texorpdfstring{$T$}{T} and decomposition by block type}

Let $T$ be the set of tasks. Tasks are derived per block after the block’s MILP operation list has been built. A task is a maximal contiguous sequence executed on a single resource group
\begin{equation}
  \mathrm{group}(\tau) \in \{\mathrm{C},\mathrm{Q}\}.
  \label{eq:milp-task-group}
\end{equation}

The actual decomposition used by the implementation is structural (by block type), matching the Qoala runtime model:

\paragraph{CC blocks.}
A CC block must contain exactly one operation (the communication op), yielding exactly one task:
\begin{equation}
  \mathrm{type}(b)=\mathrm{CC} \Rightarrow |\mathrm{tasks}(b)|=1,\ \mathrm{group}(\tau)=\mathrm{C}.
  \label{eq:milp-task-cc}
\end{equation}

\paragraph{CL blocks.}
A CL block forms a single classical task containing all its operations:
\begin{equation}
  \mathrm{type}(b)=\mathrm{CL} \Rightarrow |\mathrm{tasks}(b)|=1,\ \mathrm{group}(\tau)=\mathrm{C}.
  \label{eq:milp-task-cl}
\end{equation}

\paragraph{QL and QC blocks.}
A QL/QC block must contain at least three operations and is split into three tasks:
\begin{equation}
  \mathrm{type}(b)\in\{\mathrm{QL},\mathrm{QC}\} \Rightarrow
  \mathrm{tasks}(b) = [\tau_0,\tau_1,\tau_2],
  \label{eq:milp-task-q}
\end{equation}
where:
\begin{equation}
  \mathrm{group}(\tau_0)=\mathrm{C},\quad
  \mathrm{group}(\tau_1)=\mathrm{Q},\quad
  \mathrm{group}(\tau_2)=\mathrm{C}.
  \label{eq:milp-task-q-groups}
\end{equation}
Task $\tau_0$ contains the first operation (the “pre-task”), task $\tau_2$ contains the last operation (the “post-task”, including the synthetic \texttt{qoalahost.nop}), and task $\tau_1$ contains all middle operations (the inlined routine body).

For any task $\tau$ with ordered operations $\mathrm{ops}(\tau)=[o_{\tau,1},\dots,o_{\tau,n_\tau}]$, the task duration parameter is:
\begin{equation}
  \mathrm{dur}(\tau) = \sum_{i=1}^{n_\tau} \mathrm{dur}(o_{\tau,i}).
  \label{eq:milp-task-dur}
\end{equation}

\subsubsection{Precedence edges: extracting \texorpdfstring{$E$}{E} from \texttt{blk\_meta}}

The precedence relation used by the MILP is extracted from \texttt{qoalahost.blk\_meta} attributes. For optimization purposes, all precedence sources are treated uniformly as edges in a single DAG:
\begin{equation}
  G=(B,E).
  \label{eq:milp-prec-graph}
\end{equation}

For a block $b$ with id $\mathrm{id}(b)$, the extractor adds edges from each referenced predecessor id $p$ to $b$ when $p$ is resolvable to a block in the MILP set $B$. Edges are collected from:
\begin{enumerate}
  \item \texttt{blk\_meta.predecessors} (control-flow predecessors),
  \item \texttt{blk\_meta.dependencies} (SSA/data and memory-effect dependencies),
  \item \texttt{blk\_meta.prev\_comm} (serialization of CC operations),
  \item \texttt{blk\_meta.prev\_ent} (serialization of request-routine calls).
\end{enumerate}

If a referenced id cannot be resolved, the extractor records an unresolved edge. Unresolved edges are treated as a hard error unless entanglement grouping is enabled (in which case unresolved edges may legitimately point to skipped QC-prefix blocks).

\subsubsection{Qubits: set \texorpdfstring{$Q$}{Q} and endpoints}

The reordering and deadline models use the set of logical qubits $Q$ and, for each qubit $q\in Q$, an allocation endpoint and a measurement endpoint. These endpoints are derived from routine bodies using MLIR memory effects and value-alias resolution across calls.

\paragraph{Step 1: collect qubit-using operations via memory effects.}
For each \texttt{qoalahost.call}, the extractor: (i) resolves the callee, (ii) maps formal routine arguments to actual call operands, and (iii) walks the callee collecting every \texttt{MemoryEffectOpInterface} instance. For each effect instance, the associated \texttt{Value} is mapped through the argument map, then canonicalized, and the memory-effecting operation is appended to a vector keyed by that canonical value:
\begin{equation}
  \mathrm{qubitToOps} : \mathrm{Value} \to [\mathrm{Operation}^\ast].
  \label{eq:milp-qubit-to-ops}
\end{equation}

\paragraph{Step 2: alias resolution for call results.}
If a call returns SSA values that alias a \texttt{netqasm.qalloc} result inside the callee, the extractor records a transitive alias map:
\begin{equation}
  \mathrm{alias} : \mathrm{Value} \to \mathrm{Value},
  \label{eq:milp-alias}
\end{equation}
and uses it to canonicalize qubit identities across routine boundaries.

\paragraph{Step 3: build qubit objects and identify endpoints.}
For each canonical qubit value key in \autoref{eq:milp-qubit-to-ops}, the extractor creates one MILP qubit object and scans its associated operations list to find:
\begin{enumerate}
  \item the allocation endpoint: the MILP operation corresponding to \texttt{netqasm.init} or \texttt{netqasm.eprs},
  \item the measurement endpoint: the MILP operation corresponding to \texttt{netqasm.measure}.
\end{enumerate}

These are the operations used by the models as $\mathrm{alloc}(q)$ and $\mathrm{meas}(q)$ when defining qubit lifetime constraints and objectives.

\subsection{Operation-level reordering model}
\label{apx:reordering-ops}

This section presents an operation-level variant of the reordering MILP introduced in \autoref{subsec:reordering}.  The formulation is structurally identical, but is defined directly over individual operations rather than compiler-generated blocks. It serves as a conceptual reference model and is not used directly in the current implementation.

\subsubsection{Sets and parameters}

Let $O$ denote the set of all operations in the program, and let $G = (O, E)$ be the operation-level precedence DAG extracted from the IR. An edge $(o, o') \in E$ indicates that operation $o$ must complete before $o'$ can begin. We write $E^+$ for the transitive closure of $E$.

Operations are partitioned by resource type into classical and quantum subsets:
$O = O_C \cup O_Q$, where
$O_C = O_{CL} \cup O_{CC}$ and
$O_Q = O_{QL} \cup O_{QC}$,
corresponding to local and communication operations in each domain.

Each operation $o \in O$ has a fixed duration $\mathrm{dur}(o)$.

Let $Q$ be the set of logical qubits in the program. Each qubit $q \in Q$ is created by a unique allocation operation $\mathrm{alloc}(q) \in O_Q$ and destroyed by a unique measurement operation $\mathrm{meas}(q) \in O_{QL}$. We assume that allocation and measurement operations are unique per qubit.

We define a sufficiently large constant
\begin{equation}
  M = 2 \sum_{o \in O} \mathrm{dur}(o),
  \label{eq:op-level-M}
\end{equation}
used to encode disjunctive ordering constraints.

\subsubsection{Decision variables}

For each operation $o \in O$, we introduce a non-negative integer start time (in ticks; see \autoref{subsec:reordering})
\begin{equation}
  \mathrm{start}(o) \in \mathbb{Z}_{\ge 0}.
\end{equation}

For every unordered pair $(o, o')$ of operations that:
(i) use the same resource type (both in $O_C$ or both in $O_Q$), and
(ii) are not ordered by the precedence relation
(i.e.\ $(o,o') \notin E^+$ and $(o',o) \notin E^+$),
we introduce a binary ordering variable
\begin{equation}
  z_{oo'} \in \{0,1\},
\end{equation}
where $z_{oo'} = 1$ indicates that $o$ is scheduled before $o'$.

For each qubit $q \in Q$, we define its lifetime
\begin{equation}
  l_q
  =
  \mathrm{start}(\mathrm{meas}(q))
  +
  \mathrm{dur}(\mathrm{meas}(q))
  -
  \bigl(
    \mathrm{start}(\mathrm{alloc}(q))
    +
    \mathrm{dur}(\mathrm{alloc}(q))
  \bigr).
  \label{eq:op-level-lifetime}
\end{equation}

\subsubsection{Constraints}

\paragraph{Precedence constraints.}
All explicit dataflow dependencies must be respected:
\begin{equation}
  \mathrm{start}(o')
  \ge
  \mathrm{start}(o) + \mathrm{dur}(o),
  \qquad \forall (o,o') \in E.
  \label{eq:op-level-precedence}
\end{equation}

\paragraph{Exclusive resource ordering.}
For each unordered pair $(o,o')$ sharing the same resource type and not related by $E^+$,
we enforce a total order using a big-$M$ disjunction:
\begin{equation}
  \mathrm{start}(o')
  \ge
  \mathrm{start}(o) + \mathrm{dur}(o) - M(1 - z_{oo'}),
  \label{eq:op-level-order-forward}
\end{equation}
\begin{equation}
  \mathrm{start}(o)
  \ge
  \mathrm{start}(o') + \mathrm{dur}(o') - M z_{oo'}.
  \label{eq:op-level-order-backward}
\end{equation}

Together, \autoref{eq:op-level-order-forward}–\autoref{eq:op-level-order-backward}
ensure that exactly one of $o \prec o'$ or $o' \prec o$ holds.

\paragraph{Qubit lifetime feasibility.}
Each qubit must have a strictly positive lifetime:
\begin{equation}
  l_q \ge 0,
  \qquad \forall q \in Q.
  \label{eq:op-level-positive-lifetime}
\end{equation}

\subsubsection{Objective}

The objective is to minimize the total qubit lifetime:
\begin{equation}
  \min \sum_{q \in Q} l_q .
  \label{eq:op-level-objective}
\end{equation}

This objective is identical to the block-level formulation and captures the same physical
intuition: schedules that delay measurements relative to allocations are penalized.
The operation-level model simply exposes finer-grained reordering freedom than the
block-level abstraction used in practice.

\subsection{Operation-level deadlines estimation model}
\label{apx:deadlines-ops}

This section presents an operation-level variant of the deadline estimation MILP introduced in \autoref{subsec:deadline-model}.  The formulation is structurally identical, but is defined directly over individual operations rather than compiler-generated blocks. It serves as a conceptual reference model and is not used directly in the current implementation.

\subsubsection{Sets and parameters}

Let $O$ denote the set of all operations in the program. The compiler provides a
fixed linear order
\begin{equation}
  \langle o_1, o_2, \dots, o_{|O|} \rangle,
  \label{eq:op-fixed-order}
\end{equation}
which is the order in which operations appear in the lowered IR (or any other
canonical order chosen for annotation).

Each operation $o \in O$ has a fixed duration $\mathrm{dur}(o)$.

Let $Q$ be the set of logical qubits. Each qubit $q \in Q$ is allocated at a
unique operation $\mathrm{alloc}(q) \in O_Q$ and measured at a unique operation
$\mathrm{meas}(q) \in O_{QL}$. The maximum allowed qubit lifetime is a given parameter
$L_{\max}$.

We use a global horizon bound
\begin{equation}
  H = 2 \sum_{o \in O} \mathrm{dur}(o),
  \label{eq:op-deadline-H}
\end{equation}
which bounds the completion time of every feasible timing assignment and, as in the deadline model of \autoref{sec:implemenation}, sets the slack budget available to the gaps.

\subsubsection{Decision variables}

For each operation $o \in O$, introduce a non-negative integer start time variable (in ticks; same convention as \autoref{subsec:reordering})
\begin{equation}
  \mathrm{start}(o) \in \mathbb{Z}_{\ge 0}.
  \label{eq:op-start-var}
\end{equation}

For every consecutive pair $(o_i,o_{i+1})$ in the fixed order
\autoref{eq:op-fixed-order}, define the inter-operation gap
\begin{equation}
  G_i
  =
  \mathrm{start}(o_{i+1})
  -
  \Bigl(
    \mathrm{start}(o_i) + \mathrm{dur}(o_i)
  \Bigr),
  \qquad i = 1,\dots,|O|-1.
  \label{eq:op-gap-def}
\end{equation}

We introduce a scalar variable $g_{\min} \in \mathbb{Z}_{\ge 0}$ representing
the minimum inter-operation gap across the entire sequence (in ticks).

\subsubsection{Constraints}

\paragraph{Fixed-order non-overlap.}
Consecutive operations in the fixed order must not overlap:
\begin{equation}
  \mathrm{start}(o_{i+1})
  \ge
  \mathrm{start}(o_i) + \mathrm{dur}(o_i),
  \qquad i = 1,\dots,|O|-1.
  \label{eq:op-deadline-chain}
\end{equation}

\paragraph{Minimum-gap consistency.}
Each consecutive gap must be at least $g_{\min}$:
\begin{equation}
  G_i \ge g_{\min},
  \qquad i = 1,\dots,|O|-1.
  \label{eq:op-deadline-min-gap}
\end{equation}

\paragraph{Qubit lifetime feasibility.}
For every qubit $q \in Q$, the total lifetime must not exceed $L_{\max}$:
\begin{equation}
\begin{split}
  0 \le \mathrm{start}(\mathrm{meas}(q))
  +
  \mathrm{dur}(\mathrm{meas}(q))
  \\
  \quad -
  \Bigl(
    \mathrm{start}(\mathrm{alloc}(q))
    +
    \mathrm{dur}(\mathrm{alloc}(q))
  \Bigr)
  \le
  L_{\max}.
\end{split}
\label{eq:op-deadline-lifetime}
\end{equation}

\paragraph{Program horizon bound.}
The program must finish before $H$:
\begin{equation}
  \mathrm{start}(o_{|O|}) + \mathrm{dur}(o_{|O|})
  \le H.
  \label{eq:op-deadline-horizon}
\end{equation}

\subsubsection{Objective}

The objective is to maximize the minimum inter-operation gap:
\begin{equation}
  \max\; g_{\min}.
  \label{eq:op-deadline-objective}
\end{equation}

As in \autoref{subsec:deadline-model}, the objective may admit multiple optimal
timing assignments. A two-phase lexicographic optimization can be used: first
maximize $g_{\min}$ to obtain $g_{\min}^\star$, then re-solve with the additional
constraint $g_{\min} = g_{\min}^\star$ and a deterministic tie-breaking
objective.

\subsection{Deterministic MILP solving with SCIP}
\label{apx:scip-determinism}

Both MILP models used in this work are solved with SCIP \cite{Achterberg2009, scip9.0}, and share the same engineering requirements: (i) solutions must be reproducible across platforms and compilers, and (ii) the selected schedule must be deterministic even when the primary objective admits many equivalent optima. Both requirements follow from the role of these models in the compiler: the block order chosen by the reordering model (\autoref{subsec:reordering}) and the deadlines derived by the deadline model (\autoref{subsec:deadline-model}) are written into the emitted \texttt{.iqoala} program, so any nondeterminism in the solver would make the same source program compile to different executables depending on the machine or solver run, and would make the results of \autoref{sec:evaluation} irreproducible. This section documents the common solver configuration and the two-phase optimization scheme used throughout.

\subsubsection{SCIP configuration for reproducibility}
\label{apx:solver-determinism}

All time-related variables (operation or task start times, inter-block gaps) are modeled as integer decision variables in units of one tick (1\,ns); see \autoref{subsec:reordering}. To reduce nondeterminism in the branch-and-bound process and in internal heuristics, SCIP is executed in a fully deterministic configuration:
\begin{itemize}
  \item single-threaded execution,
  \item fixed random seeds,
  \item tightened numerical tolerances,
  \item symmetry handling explicitly disabled via \texttt{misc/usesymmetry = 0}.
\end{itemize}

Disabling symmetry handling is important because symmetry-breaking can change the explored search tree and lead to different (yet still optimal) solutions across platforms or SCIP builds, even when the mathematical model is unchanged \cite{Margot2003}.

\paragraph{Strict ordering on integer time.}
The mathematical formulation in \autoref{subsec:reordering} and \autoref{subsec:deadline-model} occasionally relies on strict inequalities to prevent two operations from sharing a start time on the same resource (for instance, in the FCFS disjunctions for resource-sharing block pairs). SCIP, like every MILP solver, only accepts non-strict $\le$ / $\ge$ constraints. Because all start times are integer ticks, ``$a < b$'' is equivalent to ``$a + 1 \le b$'', so wherever the model would call for a strict ordering we add a constant offset $\varepsilon = 1$ tick. This is a true equivalent of the strict constraint, not a numerical relaxation, and it disappears as soon as the unit-tick assumption is changed (e.g.\ if a finer time resolution were chosen, $\varepsilon$ would correspond to the new unit).

\subsubsection{Why two-phase (lexicographic) optimization is needed}

In both models, the primary objective (e.g., minimizing total qubit lifetime or maximizing a minimum slack) typically has multiple optimal schedules. If a solver stops after proving optimality, it may return any optimal solution, and the particular returned schedule can vary due to innocuous sources of nondeterminism (tie-breaking in branching, presolve order, floating-point noise, etc.). To ensure a canonical schedule is selected, we do not rely on a single objective with small $\varepsilon$-perturbations; instead, we use an exact two-phase lexicographic procedure.

\paragraph{Phase 1 (primary optimization).}
Solve the original MILP and obtain the optimal primary objective value (denote it $z^\star$ for a minimization objective, or $g_{\min}^\star$ for a maximization objective). The exact definition of the primary objective is model-specific and is stated in the main text.

\paragraph{Phase 2 (tie-breaking under fixed primary optimum).}
Rebuild the model with an additional constraint that fixes the primary optimum to the value found in Phase 1. For a minimization objective with value $z^\star$, this constraint is:
\begin{equation}
  z = z^\star,
  \label{eq:apx-fix-primary-min}
\end{equation}
and for a maximization objective with value $g_{\min}^\star$, it is:
\begin{equation}
  g_{\min} = g_{\min}^\star.
  \label{eq:apx-fix-primary-max}
\end{equation}
Then introduce a secondary objective whose sole purpose is deterministic tie-breaking. The exact secondary objective is described with each model (because it depends on what should be kept stable: IR order, oldest-first measurement bias, etc.). The key property is that Phase 2 cannot degrade the primary objective, because \autoref{eq:apx-fix-primary-min} or \autoref{eq:apx-fix-primary-max} enforces the primary optimum exactly.

\paragraph{Relation to multicriteria optimization.}
This two-phase approach is a standard lexicographic (hierarchical) multicriteria optimization scheme \cite{Ehrgott2005, Miettinen1999, Steuer1986}. It is mathematically equivalent to the limiting case of classical $\varepsilon$-perturbation methods, but avoids the practical difficulty of choosing a numerically safe~$\varepsilon$ and prevents scaling artifacts that can arise when objectives have very different magnitudes \cite{Dantzig1963, Chvatal1983, Schrijver1986, NemhauserWolsey1988, BertsimasTsitsiklis1997, Vanderbei2014}. In practice, it yields deterministic, reproducible schedules while preserving the exact optimum of the primary metric.

\section{Benchmark programs}
\label{apx:benchmark-programs}

This appendix reproduces the \texttt{euqalyptus} source code of the benchmark applications used in \autoref{sec:evaluation}: the rotation-merging benchmark of \autoref{sec:eval_rotation}, the BQC (teleportation) benchmark of \autoref{sec:eval_bqc}, its RSP variant of \autoref{sec:eval_bqc_rsp}, the ping-pong teleportation benchmark of \autoref{sec:eval_pingpong}, and the multi-node GHZ-chain benchmark of \autoref{sec:eval_ghz}. Each application is split into one program per role (client/server for the two-node benchmarks, start/middle/end for GHZ), all compiled independently from the same source tree. The full repository, including the YAML configurations used for each evaluated $n$ and the scripts used to drive the simulations, is referenced from the \nameref{sec:code-data} section.

\subsection{Rotation merging}
\label{apx:benchmark-rotation}

The client (\autoref{lst:rotation-client}) holds no qubits: it generates $n$ rotation angles classically and sends them sequentially to the server over the classical channel. The server (\autoref{lst:rotation-server}) allocates a single qubit, receives the $n$ angles one by one, applies the corresponding $\mathrm{R}_Y$ rotations, and finally measures the qubit in the $Z$ basis.

\paperlisting{Python}%
  {A7-benchmark-programs/assets/rotation/client.py}%
  {Rotation-merging benchmark --- client-side program.}%
  {lst:rotation-client}

\paperlisting{Python}%
  {A7-benchmark-programs/assets/rotation/server.py}%
  {Rotation-merging benchmark --- server-side program.}%
  {lst:rotation-server}

\subsection{BQC over a 1-D cluster state}
\label{apx:benchmark-bqc}

The BQC client (\autoref{lst:bqc-client}) prepares and teleports $n$ qubits to the server. The BQC server (\autoref{lst:bqc-server}) entangles the received qubits into a 1-D cluster state, then performs adaptive measurements according to the BQC protocol \cite{broadbent2009universal}; the receiver-side conditional Pauli corrections are expressed using the \texttt{ScopedQubit} branching mechanism described in \autoref{subsec:impl-branching}.

\paperlisting{Python}%
  {A7-benchmark-programs/assets/bqc/client.py}%
  {BQC benchmark --- client-side program.}%
  {lst:bqc-client}

\paperlisting{Python}%
  {A7-benchmark-programs/assets/bqc/server.py}%
  {BQC benchmark --- server-side program.}%
  {lst:bqc-server}

\subsection{BQC with remote state preparation}
\label{apx:benchmark-bqc-rsp}

The BQC-RSP client (\autoref{lst:bqc-rsp-client}) prepares the server's $|+\rangle$ states by measuring the client half of each EPR pair in the $X$ basis and sending a single classical correction bit per round, rather than teleporting a locally allocated $|+\rangle$. The BQC-RSP server (\autoref{lst:bqc-rsp-server}) applies the $Z^m$ correction on its EPR half, then performs the same line-graph construction and adaptive-measurement protocol as the teleportation variant.

\paperlisting{Python}%
  {A7-benchmark-programs/assets/bqc-rsp/client.py}%
  {BQC-RSP benchmark --- client-side program.}%
  {lst:bqc-rsp-client}

\paperlisting{Python}%
  {A7-benchmark-programs/assets/bqc-rsp/server.py}%
  {BQC-RSP benchmark --- server-side program.}%
  {lst:bqc-rsp-server}

\subsection{Ping-pong teleportation}
\label{apx:benchmark-ping-pong}

The ping-pong client (\autoref{lst:ping-pong-client}) prepares a $|+\rangle$ payload, allocates $n$ EPR pairs upfront (intentional worst-case ordering), and teleports the payload back and forth $n$ times. On even trips ($0$-indexed) it is the sender (Bell measurement of the payload against this trip's EPR half, send the two correction bits); on odd trips it is the receiver (recv the bits, apply $Z^a X^b$ to this trip's EPR half, which becomes the new payload). The ping-pong server (\autoref{lst:ping-pong-server}) is the mirror image. For odd $n$ the payload ends on the server, which $X$-measures it and sends the outcome back; for even $n$ the client measures it locally. The deterministic expected outcome is $0$.

\paperlisting{Python}%
  {A7-benchmark-programs/assets/ping-pong/client.py}%
  {Ping-pong teleportation --- client-side program.}%
  {lst:ping-pong-client}

\paperlisting{Python}%
  {A7-benchmark-programs/assets/ping-pong/server.py}%
  {Ping-pong teleportation --- server-side program.}%
  {lst:ping-pong-server}

\subsection{GHZ-state generation across a chain of nodes}
\label{apx:benchmark-ghz}

The GHZ benchmark uses three program templates --- one per role along the chain. The start node (\autoref{lst:ghz-start}) prepares the GHZ origin, splices it with a second local qubit, and teleports that second qubit to the next node. Each middle node (\autoref{lst:ghz-middle}) prepares a local $|+\rangle$, receives the teleported chain qubit from its predecessor (with the standard $Z^a X^b$ Pauli correction), CNOTs the local qubit into the chain, then teleports the chain qubit onward. The end node (\autoref{lst:ghz-end}) simply receives the last teleported qubit, applies the Pauli correction, and $X$-basis measures it. Each node returns one classical bit; the joint distribution of those bits is what the correlation metric of \autoref{sec:eval_ghz} aggregates over.

\paperlisting{Python}%
  {A7-benchmark-programs/assets/ghz/start.py}%
  {GHZ benchmark --- start-node program.}%
  {lst:ghz-start}

\paperlisting{Python}%
  {A7-benchmark-programs/assets/ghz/middle.py}%
  {GHZ benchmark --- middle-node program.}%
  {lst:ghz-middle}

\paperlisting{Python}%
  {A7-benchmark-programs/assets/ghz/end.py}%
  {GHZ benchmark --- end-node program.}%
  {lst:ghz-end}

\end{appendices}

\end{document}